\documentclass[preprints,article,accept,pdftex,moreauthors]{Definitions/mdpi}
\usepackage{longtable}
\usepackage{booktabs,tabularx,threeparttable,siunitx,float}

\usepackage{geometry}

\usepackage{graphicx}
\usepackage{tikz}
\usepackage{amsmath}

\usepackage{enumitem}
\usepackage{setspace}

\usepackage{caption}
\usepackage{subcaption}

\usepackage{pgfplots}
\usepackage{pgfplotstable}

\usepgfplotslibrary{statistics, groupplots}

\usepackage{booktabs}

\usepackage{xcolor}

\definecolor{SeqDark}{RGB}{28,92,171}    
\definecolor{SeqLight}{RGB}{134,182,239} 
\definecolor{SeqDot}{RGB}{42,120,214}    
\definecolor{SeqDeep}{RGB}{13,54,107}    
\definecolor{SeqPale}{RGB}{205,226,251}  
\definecolor{ZeroCell}{RGB}{244,243,240} 
\definecolor{InkMain}{RGB}{11,11,11}
\definecolor{InkSec}{RGB}{82,81,78}
\definecolor{InkMuted}{RGB}{137,135,129}
\definecolor{GridLine}{RGB}{225,224,217}
\definecolor{BackOff}{RGB}{176,92,52}
\definecolor{BackPale}{RGB}{250,236,228}
\definecolor{UpPale}{RGB}{232,241,252}

\usepackage{float}
\usetikzlibrary{matrix,arrows.meta,positioning,calc,decorations.pathreplacing}

\usepackage[edges]{forest}

\usepackage{forest}

\forestset{
  qnode/.style={
    draw,
    rounded corners,
    align=left,
    inner xsep=6pt,
    inner ysep=3pt,
    font=\small,
    edge={-},
  },
  qtree/.style={
    before typesetting nodes={
      for tree={
        qnode,
        l sep=6pt,
        s sep=6pt,
      },
    },
  },
}

\newcounter{maprule}
\newcommand{\maprule}[1]{\par\medskip\refstepcounter{maprule}\noindent\textbf{Rule~\themaprule\ (#1).}\ \ignorespaces}

\firstpage{1} 
\pubvolume{1}
\issuenum{1}
\articlenumber{0}
\pubyear{2026}
\copyrightyear{2026}
\datereceived{ } 
\daterevised{ } 
\dateaccepted{ } 
\datepublished{ } 
\pdfoutput=1 

\Title{From Narrative to Scene: Translating Life Review Interviews into 3D Virtual Reality Design Specifications for VR Reminiscence Therapy for People with Dementia}

\Author{Nicholas Quentin Smith $^{1}$\orcidA{}, Christopher Bull $^{2}$\orcidB{}, Vasilis Vlachokyriakos$^{3}$\orcidC{}}

\AuthorNames{Nicholas Quentin Smith, Christopher Bull, Vasilis Vlachokyriakos}

\address{%
$^{1}$ \quad Open Lab, Newcastle University; n.smith1@newcastle.ac.uk\\
$^{2}$ \quad Open Lab, Newcastle University; christopher.bull@newcastle.ac.uk\\
$^{3}$ \quad Open Lab, Newcastle University; vasilis.vlachokyriakos1@newcastle.ac.uk}

\corres{Correspondence: n.smith1@newcastle.ac.uk}

        \abstract{
\textbf{Background:} VR-based reminiscence therapy (VR-RT) shows promise across cognitive, psychological and identity-related outcomes for people with dementia (PwD), but repeatable methods for translating life-review narratives into `instantiable' — ready to implement — VR scene specifications are under-explored.
\textbf{Objective:} To assess the feasibility of using the Life Review Experiencing Form (LREF) to propose VR scene design artefacts derived from narrative material recorded during life review.
\textbf{Methods:} Semi-structured life-review interviews with 8 PwDs were coded using manifest content analysis, sensitised by Van Manen's lifeworld existentials, and mapped to an S-Level Abstraction Hierarchy: S0 scene context, S1 background, S2 contextual geometry, S3 fundamental geometry, and S4 interactive objects; methodological illustrations recorded mapping rationales.
\textbf{Results:} Codes were mapped to all S-Levels, yielding VR scene design artefacts at every instantiable level (S1--S4), with prominence of S4 and S2 but fewer S3 artefacts, suggesting limited spatial affordance elicitation from a life review transcript. Child contextual codes were often aggregated under S4 anchors, increasing S4 child-code counts and indicating interactive talk can serve as an effective ``source of truth'' for derivation. Participants reported therapeutic value from the process.
\textbf{Conclusions:} LREF interviews, coded and mapped with the S-Level Abstraction Hierarchy, give an evidence-traceable route from life-review narratives to prospective VR scene design artefacts; findings support its feasibility, and participants reported the process itself to be therapeutic.
}

\keyword{virtual reality; reminiscence therapy; dementia; life review; qualitative analysis; scene design; personalisation; human-centred design}

\begin{document}



\section{Introduction}

This study introduces a mapping framework for transforming a Life Review transcript from a Person with Dementia (PwD) into actionable VR scene design artefacts. This mapping can be undertaken directly by a qualitative researcher, with minimal interpretation, using an `S-Level' Abstraction Hierarchy. This hierarchy allows us to map a textual data corpus, in this case, the narrative recorded following a Life Review \cite{villar_conversational_2023, haight_therapeutic_1988, morgan_life_2012, butler_life_1963} interview, as textual transcript material, into VR scene design artefacts. These are digitised variants of `props' \cite{woods_reminiscence_2018}, acknowledged within Traditional Reminiscence Therapy (RT) approaches. This mapping is undertaken at explicit levels of abstraction fidelity, thereby reducing ad hoc interpretation, aiming to mitigate researcher bias, and improve traceability from evidence to prospective design. Procedurally underpinned by the Life Review Experiencing Form (LREF) \cite{kunz_transformational_2007}, and sensitised by Max van Manen's lifeworld existentials \cite{van_manen_researching_2016} during scene artefact mapping, the framework operationalises narrative material into a proposed 3D-Virtual Reality (VR) scene artefact, suitable for the early prototyping of idiosyncratically relevant environments for VR-based reminiscence therapy (VR-RT). The process enables a non-clinician to derive a transcript data corpus within 1–2 hours, and after further analysis, output an initial, evidence-traceable prospective VR scene design `blueprint', identifying initial `actionable insights'— to be implemented as VR scene design artefacts— for later prospective implementation into a VR-RT 3D scene. These insights can further be elucidated with targeted follow-ups to resolve gaps in spatial or contextual detail. We position this as a pragmatic pathway for producing prospective baseline design blueprints for VR-RT — quickly, requiring no specialised resources — other than the textual corpus derived from life review sessions, employing the LREF, with PwDs.

 Reminiscence—everyday conversation and overall reflection on the past, involving personally meaningful events — is an existing non-pharmacological intervention for PwDs \cite{nhs_what_2023}, and has been employed as a broad intervention over approximately the last 60 years \cite{bozkurt_trip_2022}. When structured as `Traditional' Reminiscence Therapy (RT), we define that as not involving or employing technology in the therapeutic processes. It can mitigate negative aspects of the disease, such as some Behavioural and Psychological Symptoms of Dementia (BPSDs) \cite{li_comparative_2021}, typically associated with an increased caregiving burden \cite{ballard_impact_2000}, as well as improving PwDs' overall quality of life and mood \cite{pardini_exploring_2025}, and their reported life satisfaction \cite{zhong_effectiveness_2023}. Reminiscence is also capable of arising naturally in daily lay conversation, not explicitly confined to formal RT sessions \cite{wank_eavesdropping_2020}. In practice, RT is widely used in care settings, deemed the `most popular psychosocial intervention' \cite{woods_reminiscence_2018}. It can also involve the application of tangible prompts, or `props', i.e. photographs or music to further evoke memories and stimulate conversation \cite{woods_reminiscence_2018}. These can be personalised to the individual \cite{mohler_personally_2018}. Yet, as a present-day therapeutic modality, traditional RT has limitations. Some of its clinical outcomes may be enhanced through technology such as VR \cite{pardini_exploring_2025}.

\subsection{ICT-RT and VR-RT as existing technologies}

 Information Communication Technology Reminiscence Therapy (ICT-RT) brings together media in a singular digital system. It can draw from digitised archives, and online repositories to support and prompt reminiscence \cite{lazar_systematic_2014}. These resources are generally specific in an idiosyncratic manner to the PwD the therapy is targeting \cite{subramaniam_towards_2010} following the same procedure as for RT, when utilising physical prop artefacts \cite{woods_reminiscence_2018}. To take digital approaches a step further, many developments have occurred within the VR space, comprising present era VR-RT. VR situates people within `realistic and interactive environments' \cite{guo_applications_2020}, deriving positive clinical impacts on the PwD when comprising a reminiscence context \cite{ng_virtual_2024, kim_effectiveness_2019}. Across both ICT-supported reminiscence therapy and VR-based reminiscence therapy, prior syntheses converge on a set of implementation constraints: delivery can be limited by resource and infrastructure realities, the need for technical expertise and caregiver training, and operational practicality (e.g. session setup and support) \cite{matsangidou_virtual_2025, lazar_systematic_2014}. However, a persistent bottleneck remains across RT, ICT-RT, and VR-RT interventions alike; delivery is resource-intensive \cite{lazar_systematic_2014,alm_cognitive_2004}. These technologies are promising modalities for delivery, but the literature in particular identifies personalisation as vital to effectiveness \cite{hodge_exploring_2018}, which in turn mandates the acquisition of such person-specific resources in digital form.

 ICT-RT and VR-RT can thus leverage technology through displaying such personal digital content for reminiscence. In doing so, they do not always require the specific physical retrieval of personalised reminiscence resources, such as physical artefacts (i.e. heirlooms, memorabilia). From the outset, this can be prospectively more scalable than Traditional RT's physical artefact acquisition process, involving content such as movies, videos, images, or 3D-rendered scenes \cite{mao_effects_2024}, which can be acquired from a myriad of online and offline data sources, potentially being a far easier process than the bespoke retrieval of niche physical artefacts. It is furthermore acknowledged to possess a greater therapeutic benefit to PwDs than with RT \cite{khirallah_abd_el_fatah_effect_2024}. VR-RT offers an ability to preserve cognitive function of the PwD over the period of the administered VR-RT intervention \cite{huang_long-term_2022}, further enhancing their sense of self \cite{siriaraya_recreating_2014}. However, the process of ensuring that one possesses sufficient context of a PwD's life in order to source and display relevant, idiosyncratic reminiscence resources, without `confabulation' — fabricating details to varying extents— is not entirely straightforward nor easy to undertake as a process \cite{pardini_exploring_2025}. \newline

\subsection{Reminiscence Resources, and tailoring to PwDs' idiosyncratic needs}

 There is no clear nomothetic, universally applicable definition as to what should constitute a `reminiscence resource'. As with the case of VR-RT as a high level intervention, personalisation, in the individualistic scene artefact components of the VR-RT experience, remains a vital characteristic in upholding the efficacy of the VR-RT \cite{harrison_dening_reminiscence_2021,yanagida_evaluating_2024,national_institute_for_health_and_care_excellence_dementia_2018,pardini_exploring_2025}. We can therefore confidently state that in order to produce an effective, impactful reminiscence experience for a PwD, we must possess a sufficient context surrounding their life; their interests, likes, dislikes, and overall past life experience for us to be able to claim to deliver an idiosyncratic VR-RT experience, and scene artefacts, for the PwD.

 Seeking to attain a `sufficient context' of a PwD's entire life, suitable for reproducing an RT, ICT-RT or VR-RT experience, is not always an easy task \cite{alarcao_developing_2025}, the issue noted with life-story work being a lack of time \cite{gridley_improving_2016}. Further, one cannot presume that every caregiver will, from the outset, possess any, or a sufficient known context regarding the individual they are attempting to tailor and ultimately deliver the RT experience to, potentially lacking a close relationship, or familiarity. It is acknowledged that kinship ties can play a substantial role in revealing these life stories \cite{mckeown_you_2015}; however, one cannot always assume that the PwD themself is not estranged from, or devoid of close familial, spousal, or other platonic relations. PwDs may be living alone \cite{miranda-castillo_people_2010}, be widowed, or just generally be an individual who leads a more reclusive life. This makes it naïve to assume one can unequivocally rely on individuals possessing such relations to the PwD for supporting the elicitation of the context surrounding the PwD's life and overall identity. 

\subsection{Narrative approaches: for therapy, and information elicitation}

 Narrative approaches are acknowledged to possess significant value within care contexts \cite{villar_conversational_2023}. They have been designated for sustaining and eliciting personal life narratives, these in fact constituting a designated form of dementia therapy in itself \cite{haight_therapeutic_1988}. Narrative approaches have demonstrated improvements to PwD autobiographical memory \cite{morgan_life_2012}, cognition, communication, and mood \cite{haight_northern_2006}. Additionally, they are acknowledged for their ability in mitigating negative symptoms of PwD, frequently comorbid with dementia, such as depression \cite{li_bibliometric_2025}.

  Life story work (LSW) can also extend past solely narrative life review, involving activities which allow for the creation of life story folders or books, also involving relevant photographs, text, and documents. Such activities can be facilitated with technology such as tablet computers \cite{gridley_improving_2016}. 

 A pre-existing structured approach is following the principles of Life Reviews \cite{butler_life_1963}, notably the Life Review Experiencing Form (LREF) \cite{kunz_transformational_2007}. This is a pre-existing scaffold for undertaking a Life Review, designated for recalling and examining a past life, in a 1-1, autobiographical fashion \cite{burnside_reminiscence_1992}. It is in many ways synonymous with more general reminiscence activities, also specifically RT. However, with RT, the premise of the therapy is that it focuses on more granular aspects of an individual's life: a stage, or notable action. A life review runs across a PwD's entire life span, garnering a broader, more holistic and higher-level picture than more focused, granular RT or for the case of broader volitional, or non-volitional reminiscence activities \cite{bluck_reminiscence_1998}.

\subsection{The gap in bridging reminiscence content to VR}

 While reminiscence and life-review interventions are well evidenced and life story work can generate rich mixed-media artefacts, many simply do not, leaning on the inherent therapeutic value alone. Those which do derive outputs or artefacts rarely specify how narrative outputs can be transformed into structured resources that directly support VR content creation or instantiation. In practice, life story books and similar artefacts intrinsically remain human-readable, context-dense records rather than production-ready specifications that encode scene elements such as ambience, spatial layout, fixtures, interactive objects, and associated constraints. Much overhead is required to digitise (and in the process of doing so, normalise) any of the rich context into an `instantiable' format for transposing these unstructured corpora into VR scene artefacts. We employ the term `instantiable' to mean a scene artefact that can be built as an object within the VR scene.

 Prior work details researchers attaining and applying insights from the life review process in producing `mixed' LSW resources in co-operation with the PwD \cite{haight_northern_2006}. However, as it stands, there is no widely defined `end-to-end' pathway for specifically detailing the elicitation process from PwD to a final VR-RT therapeutic, including the completed 3D-VR scene.

 Although narrative approaches — such as LSW — do exist, a gap remains with provisioning insights for informing VR-RT resources directly and efficiently, allowing the outcomes to be transposed to specific, detailed scene artefacts.

 Producing 3D-VR scenes is a costly, time-consuming process \cite{mergen_reviewing_2024}, requiring trained professional content creators. Due to frequent idiosyncrasy/personalisation \cite{ng_virtual_2024}, thus the unique nature of each VR-RT 3D-VR scene that must be created, if one wishes to immerse a PwD in  a personalised 3D-VR world, this would mandate dedicated, ad-hoc creation for them respectively. This is identified as expensive \cite{baniasadi_challenges_2020}, and subsequently, skill and resource intensive. This has been identified as a pre-existing barrier to the scalability of VR-RT \cite{matsangidou_virtual_2025}, and in lieu of contracting professionals to undertake said design work, is understandably a substantial barrier for smaller teams such as research groups, or any SME, startup, or sole-proprietor scale operation. Without high-fidelity VR content creation skills, this ``obstructs most of the consumers from creating their content for specific purposes and relies on very limited choices of VR experiences developed by others'' \cite{halbig_opportunities_2022}. In addition to the content creation demands, there remains an underlying philosophical issue with transposing existing context to 3D-VR. This remains with respect to how we ensure the resultant VR-RT experience is phenomenologically representative to the PwD who narrated their life story, or played a role in the creation of their respective LSW resources.

For cases of general 3D and 3D-VR content creation, the 3D world must be constructed to the best of a content creator's ability and insight. It is worth considering that such a creator is likely an unrelated individual to the PwD, thus respectively unlikely to possess any substantial context of the PwD, their life, and thus the grander holistic purpose of the VR-RT experience. This begs the question: how many `gaps' in the creator's true knowledge of the PwD's life context, thus provisioned life story, will simply be filled in, or assumptions made based upon the creator's own subjective epistemic stance? The genuine consequence can be inadvertent banalisation of the derived VR-RT experience.

This links in with the concept of `Hermeneutic Composability' \cite{bruner_narrative_1991}, where it is identified as being a fundamental challenge for the interpreter to truly interpret the meaning the narrator wishes to express. This may cause the resultant 3D-VR experience to not be fully accurately representative of the intended life story narrated by the PwD in the first place, whatsoever. This same challenge is noted in LSW of the more traditional sense (i.e. Life Story books) \cite{mckeown_you_2015}. It is also imperative that the experiences do not evoke negative experiences via negative memories \cite{lu_application_2023}, further underscoring the need for phenomenologically grounded, evidence-traceable derivation of design insights. 

 \subsubsection{The gap in pre-existing state of the art solutions}

 There are examples of high-fidelity systems affording instantiation of scenes for reminiscence. However, although systematically impressive, the methodological pipeline for transposing ground truth to objects lacks traceable provenance and reproducibility in a technologically agnostic manner. As an existing example, Li et al.'s RemVerse \cite{li_remverse_2025} demonstrates functional mapping from elicited ground truth to instantiated objects. However, this work is not implemented in an entirely technology-agnostic nor reproducible manner, limiting implementation pathways with respect to the technology employed for the end therapeutic facilitation. \newline

 \noindent Within this study, we seek to answer the following research question:

\begin{enumerate}

    \item \textbf{How can the experiences that people with dementia recount during a Life Review Experiencing Form (LREF) interview, and the objects and settings within those experiences, be translated into \textit{prospective} scene design artefacts for VR-RT?}
  
\end{enumerate}

\section{Materials and Methods}

\subsection{Recruitment}

\subsubsection{Participants \& Ethical Considerations}

 We recruited 8 participants, $\geq$ 50 years of age, with very mild to mild dementia. This meant they possessed a Clinical Dementia Rating \cite{berg_clinical_1984} (CDR) of 0.5–1.0. We followed the stipulation that the participant `must be of an age to have a life to review' \cite{burnside_reminiscence_1992}. We acknowledge this does not constrain a definitive age; therefore, we recruited on the basis of the participants being of a sufficient age to have gone through the stages of adulthood, even if not older adulthood. 

 ‘Mild’ CDR aligns with CDR = 1.0; CDR = 0.5 indicates very mild or questionable impairment. Decision-making capacity was assessed case-by-case in accordance with the UK Mental Capacity Act 2005 \cite{noauthor_mental_nodate} (decision-specific, presumption of capacity), and only individuals judged to have capacity were allowed to provide written informed consent, ultimately coming down to the pragmatic and reasonable judgement of the researcher \cite{warner_participation_2008}.

\begin{table}[H]
\caption{Participant characteristics.\label{tab:participants}}
\begin{tabularx}{\textwidth}{CCC}
\toprule
\textbf{ID} & \textbf{Age (years)} & \textbf{Gender}\\
\midrule
P1 & 87 & Female\\
P2 & 57 & Female\\
P3 & 67 & Male\\
P4 & 53 & Male\\
P5 & 59 & Non-binary\\
P6 & 56 & Male\\
P7 & 56 & Male\\
P8 & 57 & Male\\
\bottomrule
\end{tabularx}
\end{table}

 No prospective participants who stipulated they required the assistance of a caregiver passed the pre-screening, even in the case of their CDR rating being classified as 1.0 and below. 

\subsubsection{Session Format}

 Participants were recruited in an \textit{online synchronous} format via Microsoft Teams. This allowed us to recruit a diverse set of participants from around the world, diversifying our participant base demographic. We questioned these participants in accordance with a derivation of the LREF \cite{kunz_transformational_2007} (Section~\ref{sec:3.2}). While preserving the original structure, we refined the wording to align with contemporary equality, diversity and inclusion expectations and culturally sensitive practice \cite{sage_inclusive_nodate}.

\subsection{Deriving our version of the LREF}

\label{sec:3.2}
 We began with structuring the interviews, and determining what this structure would comprise. This involved a balance between enforcement of a rigorously predefined interview structure upon PwD, and a more open-ended, participant steered structure. A decision was made to bestow maximal participant autonomy, within the confines of the LREF's predefined categories. This was in a bid to minimise researcher imposed biases. When adhering closely to a semi-structured interview style of questioning, this could potentially curtail the scope of the querying, undesirably.
 
 The LREF itself contains the categories of \textbf{Childhood}, \textbf{Adolescence}, \textbf{Family \& Home} and \textbf{Adulthood}, broadly delineating the narrative from the PwD's life into logical, chronological stages. Within the LREF, these delineated stages further possess suggested prompts within them. 

 The decision was made to not employ these prompts specifically within the scope of this study, bestowing more autonomy on the PwD to lead the conversation. The researcher rather followed up with sensible and appropriate prompts if the conversation ever happened to stall. This affirms a means of Epistemic Justice \cite{unesco_epistemic_2023}, in ensuring the PwDs are truly authoring their own life stories. This means, to the best of our ability, we intended as researchers to not overbear, thus impede their life story narration. We therefore allowed the PwDs' narratives to be spun naturally, and organically, as within an ordinary conversation. Furthermore, some of the prompts within the LREF, given its age, were deemed to lack a degree of relevance for an audience of the present day. Some questions were also pre-screened and determined as being overly imposing, resulting in us deciding to rather adhere to the higher level themes. Not mandating adherence to the lower-level prompts was something stipulated as being permitted by definition of the LREF framework itself \cite{kunz_transformational_2007}, so this still ensured we were following the LREF process in a valid and rigorous manner.

\subsection{Executing the `LREF Questioning'}

We conducted semi-structured interviews organised by the LREF stages. We introduced each topic as the theme, ensuring the participant understood that this was not constrained by further sub-questions, allowing the narration of each section to be fully participant steered. Each stage had a soft 20-minute guide; if any said stage exceeded this, where appropriate, the interviewer gently cued progression to ensure coverage of all stages without curtailing participant narratives. This approach was taken to maximise personal relevance and preserve lifeworld-rich accounts to underpin the phenomenologically oriented analysis \cite{harper_qualitative_2011}. This, however, was not a hard limit, and we did not forcefully stop participants' verbal accounts early.

 We finished off the questioning with a reflection section, asking for feedback from the participants as to how the session was for them. We made sure they understood that these reflections could be holistic, or specific to any high or low level aspect of the session.

\subsection{Qualitative Analysis}

 We collected participant transcript data, transcribed from audio to text by Microsoft Teams. These were imported into NVivo 15 \cite{noauthor_nvivo_nodate} as text transcripts, subsequent to a manual review and clean to ensure validity. 

 These steps are demonstrated below in Figure~\ref{fig:pipeline} and elaborated upon further in subsequent sections.

\subsection{Peer Debriefing}

To ensure analytical rigour, we undertook peer debriefing with a researcher who was familiar with the project and domain but not involved in data collection \cite{lincoln_naturalistic_1985}. As first-cycle coding was predominantly in vivo and low-inference, debriefing focused on the two interpretive steps: how codes were read against lifeworld existentials in Step 2, and how these were mapped to the S-Levels in Step 3. Samples of codes were reviewed for their fit to the data and to their assigned level. This included the abstraction hierarchy for Step 3, and the mapping rules which it implies for which codes fall at which level (S0--S4). 

\subsection{Qualitative Analysis Session Structure}

\label{sec:fig:pipeline}

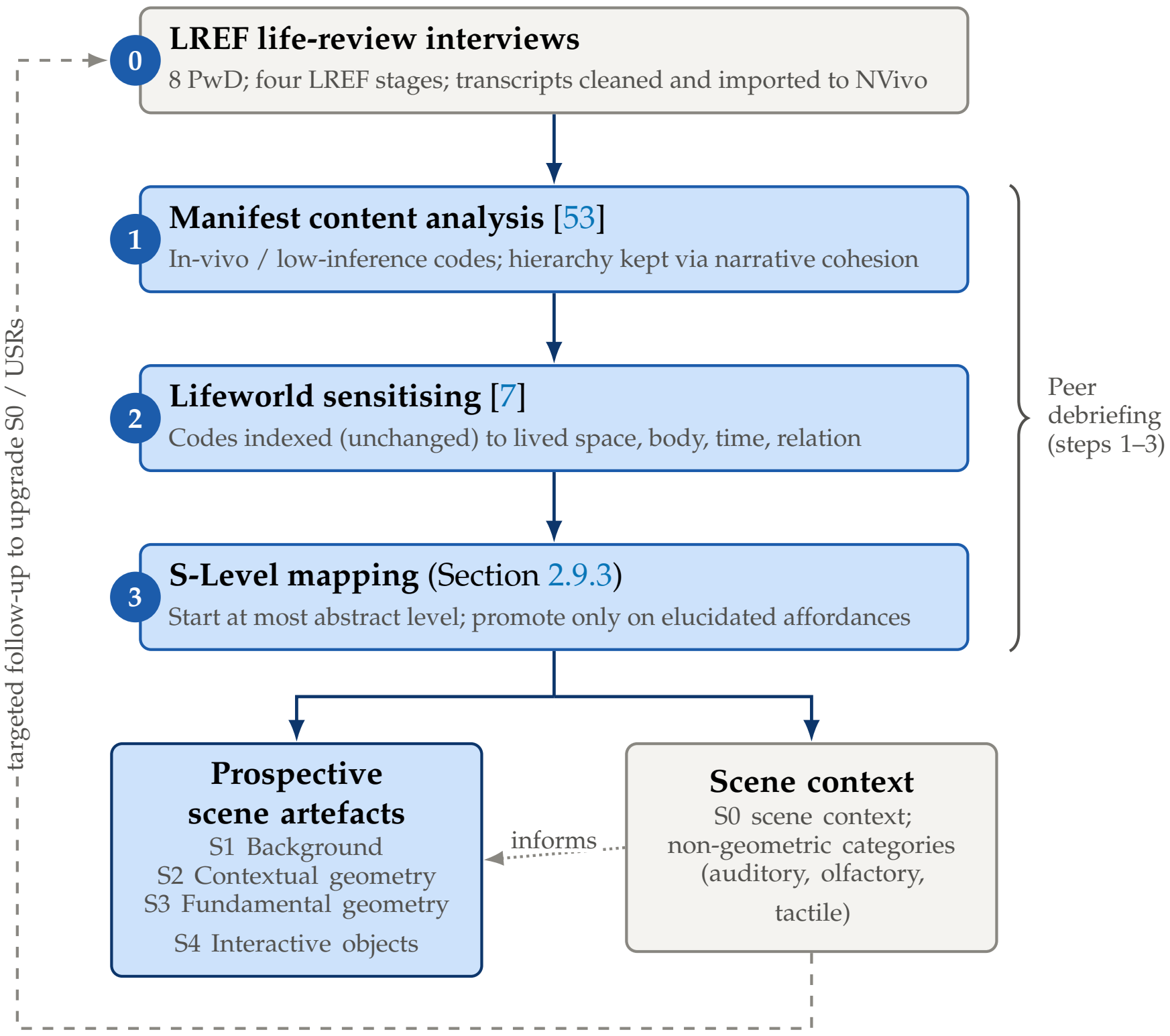
\begin{figure}[H]
\centering
\begin{tikzpicture}[
  font=\small,
  node distance=7mm,
  stage/.style={draw=SeqDark, line width=0.8pt, fill=SeqPale, rounded corners=3pt,
                text width=7.6cm, inner xsep=8pt, inner ysep=5pt, align=flush left},
  src/.style={stage, draw=InkMuted, fill=ZeroCell},
  outbox/.style={draw=SeqDeep, line width=0.8pt, rounded corners=3pt, inner sep=5pt,
              text width=3.3cm, align=center, minimum height=2.05cm},
  badge/.style={circle, fill=SeqDark, text=white, font=\footnotesize\bfseries,
                inner sep=0pt, minimum size=5mm},
  sub/.style={font=\scriptsize, text=InkSec},
  flow/.style={-{Latex[length=2.2mm]}, line width=0.9pt, draw=SeqDeep},
  loop/.style={-{Latex[length=2mm]}, line width=0.8pt, draw=InkMuted, dashed},
]

\node[src] (S0) {\textbf{LREF life-review interviews}\\
  \textcolor{InkSec}{\scriptsize 8 PwD; four LREF stages; transcripts cleaned and imported to NVivo}};
\node[stage, below=of S0] (S1) {\textbf{Manifest content analysis} \cite{krippendorff_content_2019}\\
  \textcolor{InkSec}{\scriptsize In-vivo / low-inference codes; hierarchy kept via narrative cohesion}};
\node[stage, below=of S1] (S2) {\textbf{Lifeworld sensitising} \cite{van_manen_researching_2016}\\
  \textcolor{InkSec}{\scriptsize Codes indexed (unchanged) to lived space, body, time, relation}};
\node[stage, below=of S2] (S3) {\textbf{S-Level mapping} (Section~\ref{sec:abshier})\\
  \textcolor{InkSec}{\scriptsize Start at most abstract level; promote only on elucidated affordances}};

\foreach \n/\k in {S0/0,S1/1,S2/2,S3/3}
  \node[badge] at ([xshift=-1pt]\n.west) {\k};

\node[outbox, fill=SeqPale, below=9mm of S3.south, anchor=north east, xshift=-7mm] (A)
  {\textbf{Prospective scene artefacts}\\[1pt]\textcolor{InkSec}{\scriptsize S1 Background\\S2 Contextual geometry\\S3 Fundamental geometry\\S4 Interactive objects}};
\node[outbox, fill=ZeroCell, draw=InkMuted, below=9mm of S3.south, anchor=north west, xshift=7mm] (C)
  {\textbf{Scene context}\\[1pt]\textcolor{InkSec}{\scriptsize S0 scene context;\\non-geometric categories\\(auditory, olfactory,\\tactile)}};

\draw[flow] (S0) -- (S1);
\draw[flow] (S1) -- (S2);
\draw[flow] (S2) -- (S3);
\coordinate (split) at ($(S3.south)+(0,-4.5mm)$);
\draw[line width=0.9pt, draw=SeqDeep] (S3.south) -- (split);
\draw[flow] (split) -| (A.north);
\draw[flow] (split) -| (C.north);
\draw[-{Latex[length=2mm]}, line width=0.8pt, draw=InkMuted, densely dotted]
  (C.west) -- (A.east) node[midway, above, sub, fill=white, inner sep=1pt] {informs};

\draw[decorate, decoration={brace, amplitude=5pt}, line width=0.8pt, draw=InkSec]
  ([xshift=4mm]S1.north east) -- ([xshift=4mm]S3.south east)
  node[midway, right=7pt, sub, align=left, text width=1.7cm] {Peer\\debriefing\\(steps 1--3)};

\coordinate (low) at ($(A.south)+(0,-5mm)$);
\draw[loop] (C.south) -- (C.south |- low) -- ([xshift=-12mm]S0.west |- low)
  -- node[midway, sub, rotate=90, fill=white, inner sep=1.5pt] {targeted follow-up to upgrade S0 / USRs}
  ([xshift=-12mm]S0.west) -- ([xshift=-3mm]S0.west);

\end{tikzpicture}
\caption{Analysis pipeline. Transcripts from LREF interviews pass through manifest
content analysis, lifeworld sensitising and S-Level mapping. Codes with sufficiently
elucidated affordances become prospective scene artefacts (S1--S4); the remainder are
retained as scene context, which informs artefact instantiation and can be upgraded
through targeted follow-up.}
\label{fig:pipeline}
\end{figure}


\subsection{Step 1: Manifest Content Analysis}

 Content analysis \cite{krippendorff_content_2019} served as the basis for the initial qualitative analytic coding step. Coding in this phase was predominantly in-vivo \cite{saldana_coding_2025}, supplemented by low-inference descriptive codes \cite{saldana_coding_2025} where verbatim labelling was not practicable. Our aim at this stage was to maintain phenomenological fidelity of the participants’ lived accounts, retaining their own terms and emphases as far as possible. In this sense, the analysis was conducted at a manifest, semantic level, attending to the surface structure of “what has been said” rather than to latent meanings \cite{bengtsson_how_2016}, and thereby laying the groundwork for the subsequent analysis in a hermeneutic phenomenological reflection \cite{pietkiewicz_practical_2014} adjacent manner.

 This emphasis on manifest, low-inference coding is a key attribute of our content-analytic approach. We sought to specify a procedure that could, in principle, be applied consistently by other researchers and later provide a basis for algorithmic auto-coding, by constraining early coding decisions to semantic summaries closely anchored in the transcript text. In doing so, we aimed to reduce idiosyncratic interpretive leaps at the initial stage and enhance the transparency and dependability of the coding, while recognising that more interpretive work occurs in the subsequent lifeworld and VR-abstraction phases.

\subsection{Step 2: Lifeworld Sensitising}

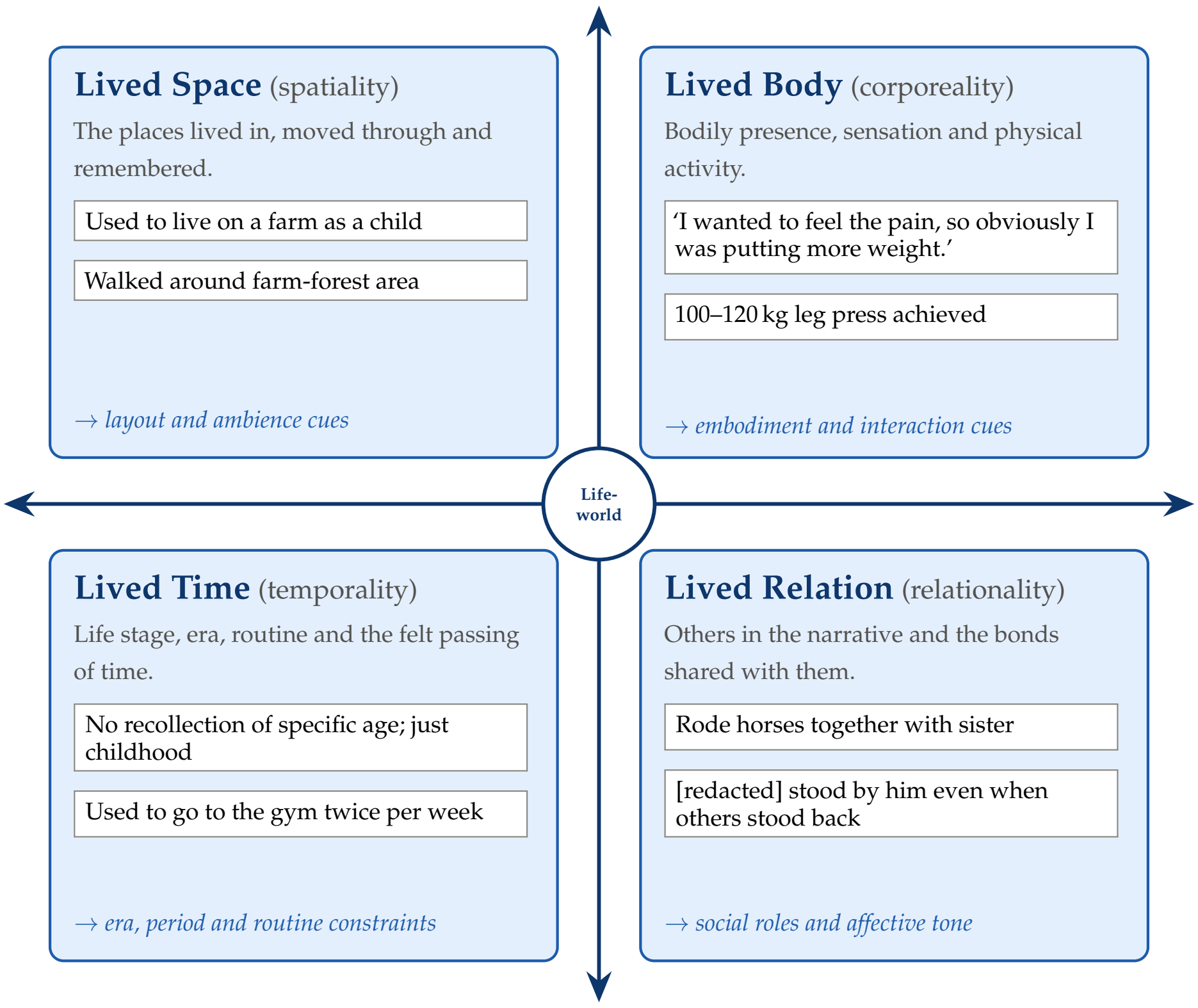
\begin{figure}[H]
\centering
\begin{tikzpicture}[font=\small]
\newcommand{\lcode}[2]{\par\vspace{1.6mm}\noindent%
  \fcolorbox{InkMuted}{white}{\parbox[t]{4.45cm}{\raggedright\scriptsize #2}}}
\newcommand{\facetbox}[7]{%
  \node[draw=SeqDark, line width=0.8pt, fill=SeqPale!55, rounded corners=4pt,
        inner sep=7pt, anchor=center] at #7 {\parbox[t][3.75cm][t]{4.75cm}{\raggedright
    {\normalsize\bfseries\color{SeqDeep}#1}~{\footnotesize\color{InkSec}(#2)}\par
    \vspace{0.6mm}{\scriptsize\color{InkSec}#3}\par
    #4#5\par
    \vspace{2.2mm}\vfill{\scriptsize\itshape\color{SeqDark}$\rightarrow$ #6}}};}

\draw[{Stealth[length=3.2mm,width=2.6mm]}-{Stealth[length=3.2mm,width=2.6mm]},
      line width=1.1pt, draw=SeqDeep] (-6.15,0) -- (6.15,0);
\draw[{Stealth[length=3.2mm,width=2.6mm]}-{Stealth[length=3.2mm,width=2.6mm]},
      line width=1.1pt, draw=SeqDeep] (0,-5.15) -- (0,5.15);

\facetbox{Lived Space}{spatiality}
  {The places lived in, moved through and remembered.}
  {\lcode{S3}{Used to live on a farm as a child}}
  {\lcode{S2}{Walked around farm-forest area}}
  {layout and ambience cues}{(-3.05,2.6)}

\facetbox{Lived Body}{corporeality}
  {Bodily presence, sensation and physical activity.}
  {\lcode{S4.1}{`I wanted to feel the pain, so obviously I was putting more weight.'}}
  {\lcode{S4.1}{100--120\,kg leg press achieved}}
  {embodiment and interaction cues}{(3.05,2.6)}

\facetbox{Lived Time}{temporality}
  {Life stage, era, routine and the felt passing of time.}
  {\lcode{S0}{No recollection of specific age; just childhood}}
  {\lcode{S0}{Used to go to the gym twice per week}}
  {era, period and routine constraints}{(-3.05,-2.6)}

\facetbox{Lived Relation}{relationality}
  {Others in the narrative and the bonds shared with them.}
  {\lcode{S4.1}{Rode horses together with sister}}
  {\lcode{S0}{[redacted] stood by him even when others stood back}}
  {social roles and affective tone}{(3.05,-2.6)}

\node[circle, fill=white, draw=SeqDeep, line width=1.1pt, align=center,
      font=\tiny\bfseries, text=SeqDeep, inner sep=0.5pt, minimum size=11.5mm]
  at (0,0) {Life-\\world};
\end{tikzpicture}
\caption{The four lifeworld existentials \cite{van_manen_researching_2016} used as a
secondary index in Step~2, each with illustrative first-cycle codes from the study and
its principal implication for scene design. Codes were left unchanged and may index to
more than one existential.}
\label{fig:lifeworld}
\end{figure}

Step 1 produced manifest, low-inference codes, deliberately staying close to what the participants said. Before mapping these to scene design, we introduced a reflexive checkpoint, informed by Van Manen's account of the lifeworld existentials \cite{van_manen_researching_2016}. He offers these as `guides to reflection' on lived experience. We did not undertake a full hermeneutic phenomenological analysis, but rather drew on these existentials as a sensitising device for prompting the coder to consider each code alongside its source excerpt, in terms of the four dimensions of lived experience (Figure~\ref{fig:lifeworld}).

Codes were not altered, condensed, or reworded at this stage. Retaining the codes as in-vivo and low-inference statements kept us in adherence to Van Manen's selective or highlighting approach to isolating thematic statements \cite{van_manen_researching_2016}. Each code was instead read against the four existentials as a secondary index; within which, a code could relate to more than one, simultaneously, to varying degrees. As Van Manen identifies the existentials as being fundamental structures of the lifeworld, they offer a theoretically grounded alternative to undertaking ad-hoc topical clustering of codes. This supported a more cautious reading of what aspects of lived experience were at stake for participants \cite{rich_navigating_2013}.

This step served two purposes. Firstly, it widened attention beyond spatial content: Lived Space often offered direct cues for layout and ambience, while Lived Body, Lived Time and Lived Relation surfaced contextual constraints on how a prospective artefact might be implemented, and what role it may play, as well as how it may be perceived \cite{houde_what_1997}. Secondly, it foregrounded affective and relational tone prior to any design decisions being made. For example, a richly specified spatial element associated with a strongly negative memory could be flagged for omission or abstraction in Step 3, despite having a high spatial fidelity (see Section~\ref{sec:illaffordances}). 

Spatial detail in isolation can rarely signal such an association; and these factors will more likely surface through other existentials, e.g. a difficult relationship (Lived Relation), a painful life stage (Lived Time) or an uncomfortable bodily experience (Lived Body). Reflecting across all of these lifeworld existentials therefore allows us to help surface affective risks that a purely spatial reading may miss.

The lifeworld index was therefore used to inform, not determine, subsequent S-Level mapping. It performed no exclusion of codes, and those without an evident lifeworld existential could still be carried forward, retained as Scene Context (S0), if appropriate.

\subsection{Step 3: Mapping to S-Levels}

In the third step, each code was read alongside its lifeworld sensitising notes from Step 2, and was assessed as a candidate scene artefact. It was then assigned to an S-Level (Figure~\ref{fig:slevels}). This was an interpretive judgement, constrained by the S-Level ladder, and its back-off and upgrade rules (Figure~\ref{fig:abstraction_ladder}), subsequently reviewed through peer debriefing. Candidate artefacts could range from abstract S1 background scenery, to richly specified S3 settings, or a detailed S4 (interactive) object, its affordances defined by the codes beneath it.

Throughout this, we sought to maintain ownership of the mappings to the participants they were derived from. Codes were carried across verbatim wherever possible, parent codes being mapped together with their child codes rather than separately. Hierarchies formed through narrative cohesion \cite{halliday_cohesion_2014} were not split so that details of memories were retained within the cohesive groups they belonged to. Retaining these structures therefore preserved the context that informs each artefact's affordances, potentially lost if the hierarchy were flattened.

\noindent The S-Levels draw on Cutting and Vishton's personal, action and vista spaces \cite{cutting_perceiving_1995} and on the scene components set out in The VR Book \cite{jerald_vr_2016} (Figure~\ref{fig:slevels}). Jerald describes these components as similar to those defined by Eastgate et al. An early form appears in Eastgate's thesis, which divides virtual environment objects, for the purpose of resource acquisition, into background objects, context objects, and visual and functional primary features, each needing a different level of modelling accuracy \cite[pp.~116--117]{eastgate_structured_2001}.

\newcommand{\aff}[3][white]{{\setlength{\fboxsep}{1.8pt}\colorbox{#2}{\textcolor{#1}{\footnotesize\bfseries\strut #3}}}}
\newcommand{\affI}{\aff{SeqDeep}{interactive}}
\newcommand{\affV}{\aff{SeqDark}{viewable}}
\newcommand{\affN}{\aff{InkMuted}{not built}}
\newcommand{\affG}{\aff{InkSec}{non-geometric}}
\newcommand{\affD}[1]{\aff[SeqDeep]{white}{#1}}
\begin{figure}[H]
\centering
\begin{tikzpicture}[
  font=\normalsize,
  lab/.style={font=\normalsize, inner sep=0pt, align=center, anchor=north},
  zone/.style={font=\footnotesize\itshape, text=InkSec, align=center, anchor=north},
  ind/.style={draw=InkMuted, dashed, line width=0.7pt, fill=ZeroCell, rounded corners=2.5pt,
              font=\normalsize, inner sep=4pt, text width=2.5cm, align=left,
              minimum height=1.45cm},
  band/.style={rounded corners=10pt, line width=0.8pt},
]
\def\wP{2.1}  \def\hP{1.6}   
\def\wN{3.45} \def\hN{2.95}   
\def\wF{4.65} \def\hF{4.3}   
\def\wV{5.75} \def\hV{5.65}   

\fill[band, SeqPale!30]  (-\wV,0) |- (\wV,\hV) -- (\wV,0) -- cycle;
\fill[band, SeqPale!65]  (-\wF,0) |- (\wF,\hF) -- (\wF,0) -- cycle;
\fill[band, SeqPale]     (-\wN,0) |- (\wN,\hN) -- (\wN,0) -- cycle;
\fill[band, SeqLight!70] (-\wP,0) |- (\wP,\hP) -- (\wP,0) -- cycle;
\draw[band, GridLine!50!InkMuted] (-\wV,0) |- (\wV,\hV) -- (\wV,0);
\draw[band, GridLine!50!InkMuted, densely dashed] (-\wF,0) |- (\wF,\hF) -- (\wF,0);
\draw[band, GridLine!50!InkMuted] (-\wN,0) |- (\wN,\hN) -- (\wN,0);
\draw[band, GridLine!50!InkMuted] (-\wP,0) |- (\wP,\hP) -- (\wP,0);
\draw[InkMuted, line width=0.8pt] (-\wV-0.15,0) -- (\wV+0.15,0);

\fill[SeqDeep] (0,0.29) circle (0.13);
\fill[SeqDeep] (-0.16,0) -- (0.16,0) -- (0.11,0.13) -- (-0.11,0.13) -- cycle;

\node[lab] at (0,\hP-0.1)  {\textbf{S4} Interactive objects\\[2pt]\affI\,\affD{touch, grab, use}};
\node[lab] at (0,\hN-0.12) {\textbf{S3} Fundamental geometry\\[2pt]\affV\,\affD{high-fidelity 3D}\,\affD{blocks, supports}};
\node[lab] at (0,\hF-0.12) {\textbf{S2} Contextual geometry\\[2pt]\affV\,\affD{low-fidelity 3D / billboard}\,\affD{wayfinding}};
\node[lab] at (0,\hV-0.12) {\textbf{S1} Background\\[2pt]\affV\,\affD{skybox / colour gradient}};

\node[zone] at (0,-0.07) {personal $<$2\,m};
\foreach \s in {-1,1} {
  \node[zone] at (\s*3.4,-0.07) {action\\2--20\,m};
  \node[zone] at (\s*5.2,-0.07) {vista\\$>$20\,m};}

\draw[-{Stealth[length=3mm]}, line width=1pt, SeqDeep] (-\wV-0.3,0.1) -- (-\wV-0.3,\hV)
  node[midway, sloped, above, font=\footnotesize, text=SeqDeep] {more abstract, fewer affordances};
\node[font=\normalsize\bfseries, text=SeqDeep, anchor=south] at (0,\hV+0.08)
  {Instantiable scene artefacts (after \cite{cutting_perceiving_1995, jerald_vr_2016})};

\node[font=\normalsize\bfseries, text=InkSec, anchor=north] at (0,-0.98)
  {Added inductively: inform the scene, not built as geometry};
\node[ind] at (-4.33,-2.3) {\textbf{S0 Context}\\[2pt]\affN\\[1pt]\affD{constrains}};
\node[ind] at (-1.44,-2.3) {\textbf{Auditory}\\[2pt]\affG\\[1pt]\affD{audio asset}};
\node[ind] at ( 1.44,-2.3) {\textbf{Olfactory}\\[2pt]\affG\\[1pt]\affD{smell, taste}};
\node[ind] at ( 4.33,-2.3) {\textbf{Tactile}\\[2pt]\affG\\[1pt]\affD{touch, feel}};
\end{tikzpicture}
\caption{The S-Level categories used in Step~3 and what each affords. Top: Jerald's four
scene components \cite{jerald_vr_2016}, labelled S1--S4, as nested bands around the user.
S4 sits in personal space; S3 and S2 both sit in action space, S3 nearer and S2 farther
(dashed boundary); S1 forms the vista. Only S4 is interactive; S3 is viewable
high-fidelity 3D geometry that blocks movement and supports placing objects; S2 is
viewable low-fidelity 3D or billboard geometry with no affordances beyond aiding
wayfinding; S1 is a skybox or colour gradient. Bottom: categories added inductively in
this study. S0 context is not built but constrains the artefacts that are; auditory,
olfactory and tactile codes are non-geometric and inform the scene without being
modelled as geometry. Not to scale.}
\label{fig:slevels}
\end{figure}
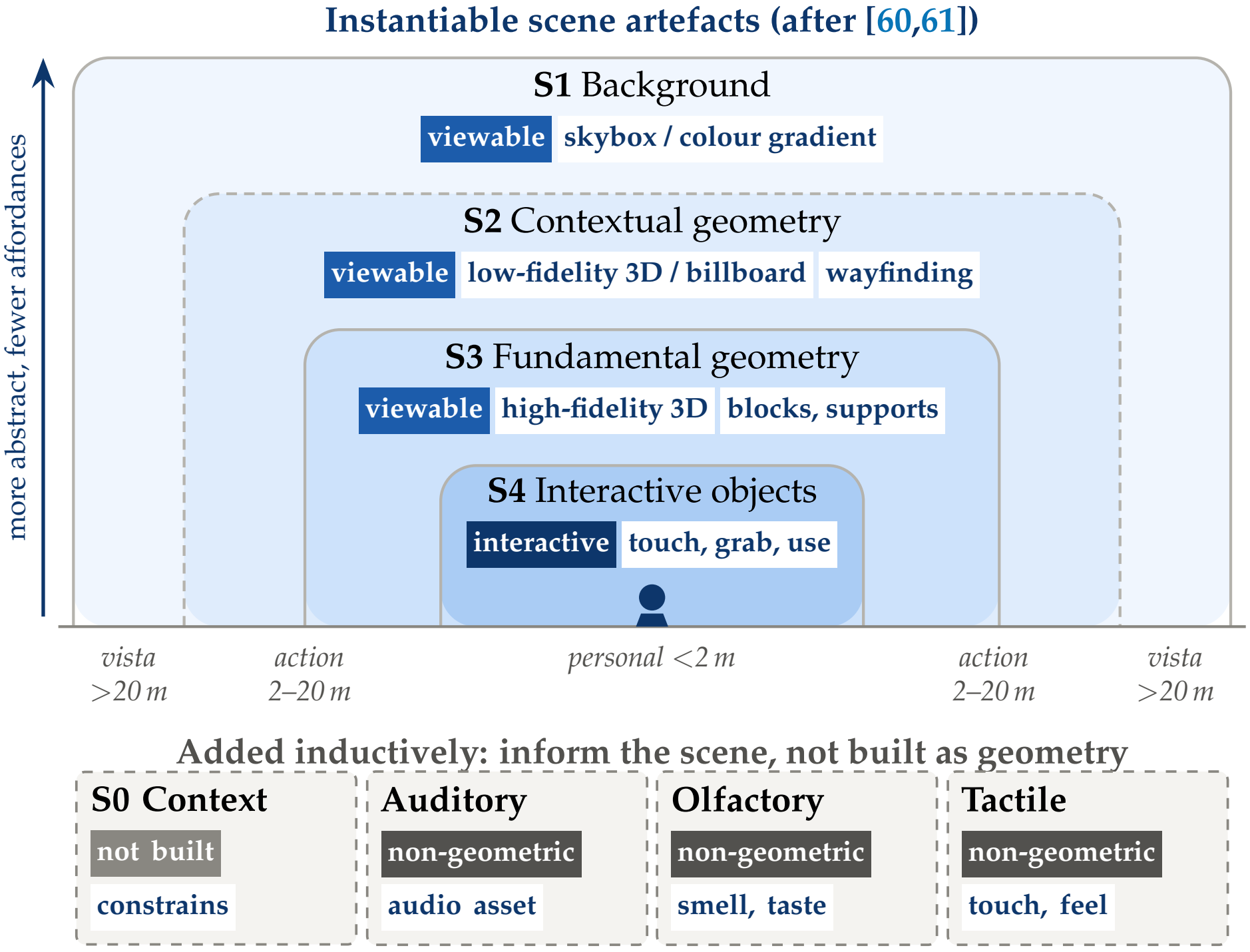

\begin{figure}[H]
\centering
\begin{tikzpicture}[
  font=\footnotesize,
  cxb/.style={align=flush left, inner sep=5pt, anchor=north west},
  cxbox/.style={rounded corners=3pt, line width=0.8pt},
  cxflow/.style={-{Stealth[length=2.4mm]}, line width=0.9pt},
]
\newcommand{\cxsub}[1]{{\scriptsize\textcolor{InkSec}{#1}}}
\newcommand{\cxeg}[1]{{\scriptsize\textcolor{SeqDark}{\bfseries e.g.}\ \itshape #1}}
\newcommand{\cxlc}[1]{{\setlength{\fboxsep}{1.4pt}\fcolorbox{InkMuted}{ZeroCell}{\textcolor{InkSec}{\scriptsize\bfseries\strut #1}}}}
\newcommand{\cxlb}[1]{{\setlength{\fboxsep}{1.4pt}\fcolorbox{SeqDark}{SeqDark}{\textcolor{white}{\scriptsize\bfseries\strut #1}}}}
\newcommand{\cxcd}[1]{{\setlength{\fboxsep}{1.6pt}\setlength{\fboxrule}{0.5pt}\fcolorbox{InkMuted}{white}{\scriptsize\strut #1}}}
\newcommand{\cxpc}[1]{{\setlength{\fboxsep}{1.6pt}\setlength{\fboxrule}{1pt}\fcolorbox{InkMain}{white}{\scriptsize\bfseries\strut #1}}}
\newcommand{\cxdots}[1]{\hspace*{#1}{\scriptsize\textcolor{InkMuted}{$\vdots$}}}
\def\cxh{3.85}   
\draw[cxbox, draw=InkMuted, dashed, fill=white]            (0,0)     rectangle (3.3,-\cxh);
\draw[cxbox, draw=SeqDeep, line width=1pt, fill=SeqPale!60] (4.6,0)   rectangle (8.9,-\cxh);
\draw[cxbox, draw=InkMuted, dashed, fill=ZeroCell]         (10.15,0) rectangle (13.45,-\cxh);
\node[cxb, text width=2.95cm] (ctx) at (0,0)
  {\textbf{Context codes (S0)}\\ \cxsub{held, not built; they constrain the artefact}\\[5pt]
   \cxlc{S0}\ \cxcd{Code 1}\\[-1pt]
   \cxdots{0.95cm}\\[1pt]
   \cxlc{S0}\ \cxcd{Code $n$}};
\node[cxb, text width=3.95cm] (art) at (4.6,0)
  {\textbf{Prospective artefact}\\ \cxsub{a parent code and its child codes; they define what is built and what it affords}\\[5pt]
   \cxlb{S1--S4}\ \cxpc{Parent code}\\[2pt]
   \hspace*{0.4cm}\cxlb{S1--S4}\ \cxcd{Child code 1}\\[-1pt]
   \cxdots{2.05cm}\\[1pt]
   \hspace*{0.4cm}\cxlb{S1--S4}\ \cxcd{Child code $n$}};
\node[cxb, text width=2.95cm] (ng) at (10.15,0)
  {\textbf{Non-geometric codes}\\ \cxsub{an asset where elicited, a gap where not}\\[5pt]
   \cxlc{\makebox[1.2cm][c]{Auditory}}\ \cxcd{Code 1 \ldots\ $n$}\\[2pt]
   \cxlc{\makebox[1.2cm][c]{Olfactory}}\ \cxcd{Code 1 \ldots\ $n$}\\[2pt]
   \cxlc{\makebox[1.2cm][c]{Tactile}}\ \cxcd{Code 1 \ldots\ $n$}};
\draw[cxflow, draw=InkSec] (3.3,-0.5*\cxh) -- (4.6,-0.5*\cxh);
\draw[cxflow, draw=InkMuted, densely dashed] (10.15,-0.5*\cxh) -- (8.9,-0.5*\cxh);
\node[rounded corners=3pt, draw=SeqDeep, line width=0.8pt, fill=white, anchor=north west,
      text width=13.0cm, inner sep=5.5pt, align=flush left] (spec) at (0.03,-\cxh-0.65)
  {\textbf{Resulting specification} \cxsub{(prospective)}\\[3pt]
   \renewcommand{\arraystretch}{1.25}%
   \begin{tabular}{@{}>{\raggedright\arraybackslash}p{2.75cm}>{\raggedright\arraybackslash}p{3.45cm}>{\raggedright\arraybackslash}p{5.85cm}@{}}
   \textbf{\color{SeqDeep}What is built} & \cxsub{from the parent and child codes} & \cxeg{an old, plate-loaded leg press, loadable to 100--120\,kg}\\
   \textbf{\color{SeqDeep}How it is specified} & \cxsub{from the context codes} & \cxeg{framed as a routine, regular session}\\
   \textbf{\color{SeqDeep}What is still to ask} & \cxsub{from categories with no codes} & \cxeg{``What could you hear in the gym?''}\\
   \end{tabular}};
\draw[cxflow, draw=SeqDeep, line width=1pt] (6.75,-\cxh) -- (6.75,-\cxh-0.62);
\end{tikzpicture}
\caption{How context informs a prospective scene artefact, with codes shown as placeholders
(Code~1 to Code~$n$). The artefact's parent and child codes (S1--S4) define what is built
and what it affords. Context codes (S0) are held and not built, but constrain how the
artefact is specified. Non-geometric codes fall into three categories (auditory, olfactory,
tactile): each adds an asset where codes were elicited and, where none were, leaves a gap
that becomes a prompt for follow-up questioning (Section~\ref{sec:iterative}).}
\label{fig:context}
\end{figure}
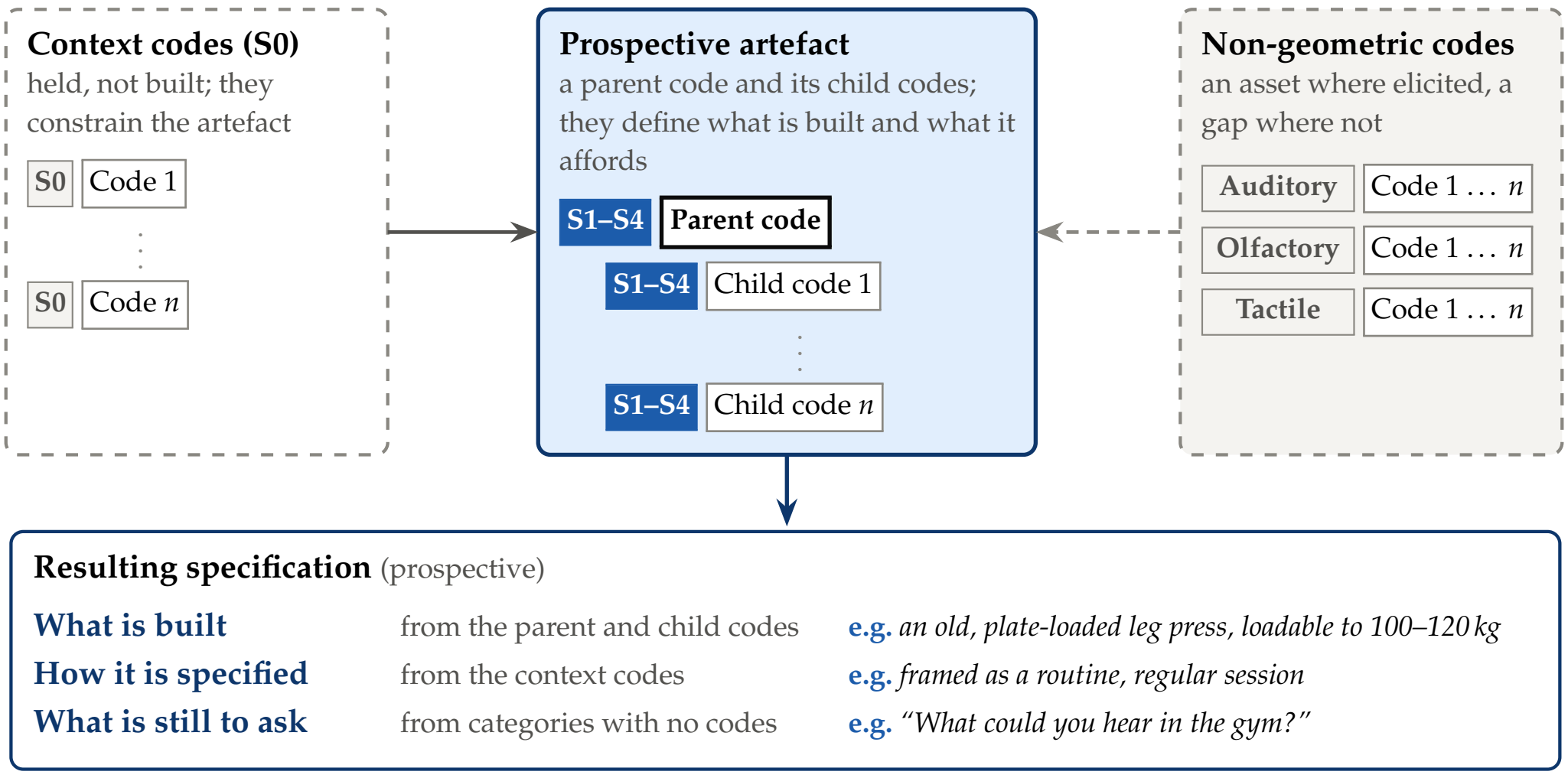

We use the term `scene design artefact' (hereafter `scene artefact') to denote a coded, evidence-traceable specification of a single component of a prospective VR-RT scene, assigned to one of the four instantiable S-Levels (S1--S4). The S0 and non-geometric categories are not instantiated in the same manner, though these can still shape the affordances of the artefacts that are later built (Figure~\ref{fig:context}).

During analysis, the fact presented itself that some codes could not be instantiated directly without being shoehorned into categories on a `best-match' basis. We therefore added four categories on an inductive basis (see Figure~\ref{fig:slevels}). The first was scene context (S0), holding codes too abstract to instantiate. The other three were auditory, olfactory, and tactile, all holding non-geometric sensory content. None of these are scene artefacts, but they retain context that would otherwise be lost, informing affordances of the artefacts that are.

Although the sensory categories arose, inductively, from the data, their value is well established from pre-existing literature. Senses act as cues that can provoke vivid, emotional autobiographical memories \cite{van_campen_proust_2014}. This same phenomenon has been demonstrated to be the case in virtual environments, where use of auditory, olfactory, and tactile cues can increase both sense of presence, and memory for the environment \cite{dinh_evaluating_1999}. Therefore, retaining these three as categories, including tactile, which no codes were elicited for in this study, was done with purposeful intention. This is so the framework can accommodate multisensory VR-RT, as olfactory \cite{tewell_review_2024} and haptic \cite{wang_haptic_2019} technologies develop and mature.

\subsubsection{Affordances}

To explain how codes were mapped to S-Levels, we first set out what we mean by an affordance. The term was originally coined by Gibson:

\begin{center}
    ``The affordances of the environment are what it offers the animal, what it provides or furnishes, either for good or ill.'' \cite{gibson_ecological_2015}
\end{center}

For Gibson, an affordance is a relation between an animal and its environment, and it exists whether or not it is perceived. In design and HCI, the definition was kept, but the emphasis shifted to perception. Norman defines an affordance as a relationship between the properties of an object, and the capabilities of an agent, holding that affordances exist even when they are not visible. For designers, what matters is their visibility: perceived affordances tell people what actions are possible, and a `signifier' signals an affordance that could not otherwise be perceived \cite[pp.~11--13]{norman_design_2013}. Gaver, keeping Gibson's definition, likewise separates an affordance from the information that makes it perceptible \cite{gaver_technology_1991}. Jerald, whose scene components we adopt, defines an affordance in the same relational way, as `a relationship between the capabilities of a user and the properties of a thing' \cite[pp.~278--279]{jerald_vr_2016}. In describing the scene, however, he applies the term more narrowly, to what a user can physically do with an object: contextual geometry has `no affordances' because it cannot be picked up, although it aids wayfinding \cite[p.~237]{jerald_vr_2016}.

In this paper, an affordance is a relation between a particular person (in most cases, a PwD) and a prospective scene artefact: what the artefact would offer that person, for good or ill. This keeps the relational definition that Gibson, Norman, Gaver and Jerald share, and we specify it in three ways. First, our affordances are \textit{prospective}. Because an affordance exists whether or not it is perceived, it can be specified in advance, from what the participant said they did, or said was there, before anything is built. Second, they are biographical: the actor is not a generic user but the PwD whose life review the codes come from. Third, they are not limited to physical manipulation: being able to orient by a landmark, or to recognise a place, is also a relation between what the person can do and what the scene offers, so contextual geometry and backgrounds afford something even where nothing can be picked up. An affordance, so defined, tells the designer what must be built, and what must not be built from any unreasonable assumptions (Section~\ref{sec:illaffordances}). How an affordance is then made perceptible in the built scene, through what Norman calls signifiers, is a later design decision and outside the scope of this paper.

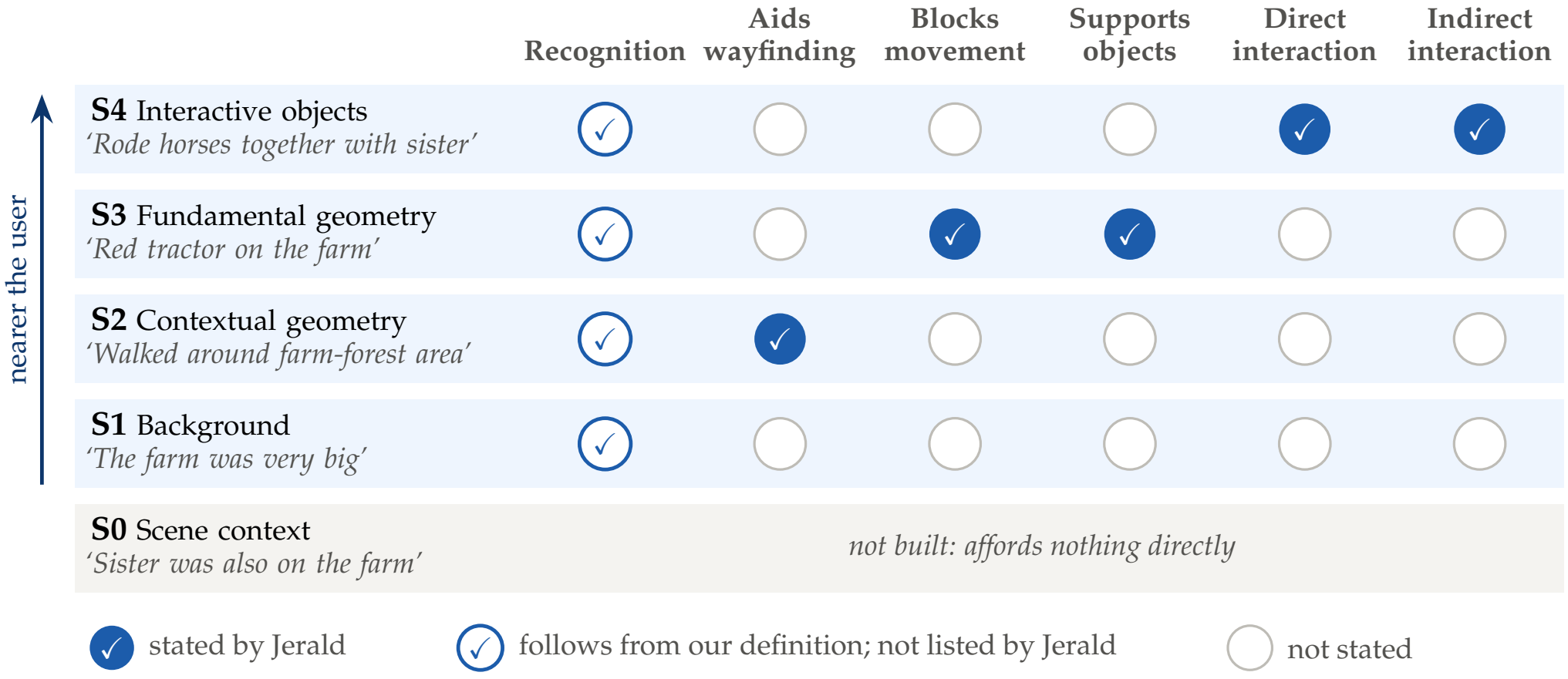
\begin{figure}[H]
\centering
\begin{tikzpicture}[font=\scriptsize,
  yes/.style={circle, fill=SeqDark, minimum size=4.4mm, inner sep=0pt, text=white, font=\scriptsize\bfseries},
  seen/.style={circle, draw=SeqDark, line width=0.9pt, fill=white, minimum size=4.4mm, inner sep=0pt, text=SeqDark, font=\scriptsize\bfseries},
  no/.style={circle, draw=GridLine!60!InkMuted, line width=0.6pt, fill=white, minimum size=4.4mm, inner sep=0pt},
  colh/.style={font=\scriptsize\bfseries, text=InkSec, align=center, anchor=south, text width=1.45cm, inner sep=0pt},
  rowh/.style={anchor=west, align=left, text width=3.6cm, inner sep=0pt},
]
\def\cx{4.5}     
\def\dx{1.5}     
\def\rh{0.38}    
\def\xr{12.72}   
\foreach \i/\t in {0/{\strut\\Recognition\strut}, 1/{Aids\\wayfinding\strut}, 2/{Blocks\\movement\strut}, 3/{Supports\\objects\strut},
                   4/{Direct\\interaction\strut}, 5/{Indirect\\interaction\strut}}
  \node[colh] at (\cx+\i*\dx,0.5) {\t};
\newcommand{\afrow}[5]{%
  \fill[SeqPale!35] (-0.05,#1-\rh) rectangle (\xr,#1+\rh);
  \node[rowh] at (0.08,#1) {{\footnotesize\bfseries #2}\ #3\\ {\itshape\color{InkSec}#4}};
  \foreach \c [count=\k from 0] in {#5} {
    \ifnum\c=2 \node[yes]  at (\cx+\k*\dx,#1) {\checkmark};\fi
    \ifnum\c=1 \node[seen] at (\cx+\k*\dx,#1) {\checkmark};\fi
    \ifnum\c=0 \node[no]   at (\cx+\k*\dx,#1) {};\fi}}
\afrow{0}{S4}{Interactive objects}{`Rode horses together with sister'}{1,0,0,0,2,2}
\afrow{-0.9}{S3}{Fundamental geometry}{`Red tractor on the farm'}{1,0,2,2,0,0}
\afrow{-1.8}{S2}{Contextual geometry}{`Walked around farm-forest area'}{1,2,0,0,0,0}
\afrow{-2.7}{S1}{Background}{`The farm was very big'}{1,0,0,0,0,0}
\fill[ZeroCell] (-0.05,-3.6-\rh) rectangle (\xr,-3.6+\rh);
\node[rowh] at (0.08,-3.6) {{\footnotesize\bfseries S0}\ Scene context\\ {\itshape\color{InkSec}`Sister was also on the farm'}};
\node[font=\scriptsize\itshape, text=InkSec] at ({\cx+2.5*\dx},-3.6) {not built: affords nothing directly};
\draw[-{Stealth[length=2.5mm]}, SeqDeep, line width=0.9pt] (-0.33,-3.05) -- (-0.33,0.3)
  node[midway, sloped, above, text=SeqDeep] {nearer the user};
\begin{scope}[shift={(0.08,-4.45)}]
  \node[yes, minimum size=3.8mm] (l1) at (0.19,0) {\checkmark};
  \node[anchor=west, text=InkSec] at (l1.east) {stated by Jerald};
  \node[seen, minimum size=3.8mm] (l2) at (3.35,0) {\checkmark};
  \node[anchor=west, text=InkSec] at (l2.east) {follows from our definition; not listed by Jerald};
  \node[no, minimum size=3.8mm] (l3) at (9.95,0) {};
  \node[anchor=west, text=InkSec] at (l3.east) {not stated};
\end{scope}
\end{tikzpicture}
\caption{What each S-Level affords the user, with an example code from one participant's
farm unit (Figure~\ref{fig:s3farm}). Columns
use the terms of Jerald's scene components \cite[pp.~237--238]{jerald_vr_2016}. Filled
ticks are functions Jerald states: interactive objects (S4) can be interacted with,
directly in personal space and indirectly in action space; fundamental geometry (S3) stops
users walking through it and lets objects be set upon it; far landmarks in contextual
geometry (S2) aid wayfinding. Outlined ticks follow from the definition of an affordance
adopted in this paper: every built level offers the person something to recognise,
although Jerald does not list this and describes contextual geometry as having `no
affordances'. Levels do not inherit the affordances of those behind them; what a given
artefact affords is set by its codes. S0 context is not built and affords nothing
directly.}
\label{fig:affordances}
\end{figure}

Which affordances can be specified depends on where an artefact sits (Figure~\ref{fig:affordances}). Interactive objects (S4) lie in personal space ($<$2\,m) or action space (2--20\,m), where they can be interacted with directly or indirectly. Contextual geometry (S2) and backgrounds (S1) are placed far enough from the user that they afford no close interaction, and offer orientation and recognition instead \cite{jerald_vr_2016}. Levels nearer the user therefore permit more kinds of affordance, but do not inherit those of the levels behind them by rule; what a given artefact affords is set by its codes.

It was therefore our responsibility to pragmatically interpret and derive prospective affordances for scene props, or even prospective scenes as a whole, considering whether we could validly formulate a scene comprising said derived artefacts without too much ambiguity, ensuring contextual validity would persist to any prospectively derived spatiality (Figure~\ref{fig:buildup}). We derived this from the codes, child codes, and their related excerpts, and considered the overall context from the broader narrative of each respective Life Review transcript.

\definecolor{OldFrame}{RGB}{168,186,170}
\definecolor{OldRust}{RGB}{150,82,40}
\definecolor{OldSeat}{RGB}{128,52,48}
\definecolor{OldTape}{RGB}{185,185,178}
\definecolor{BlockGrey}{RGB}{196,198,200}
\newcommand{\bchip}[1]{{\setlength{\fboxsep}{1.4pt}\fcolorbox{SeqDeep}{white}{\textcolor{SeqDeep}{\scriptsize\bfseries\strut #1}}}}
\newcommand{\blvl}[1]{{\setlength{\fboxsep}{1.4pt}\colorbox{SeqDark}{\textcolor{white}{\scriptsize\bfseries\strut #1}}}}
\newcommand{\bfrom}[1]{{\setlength{\fboxsep}{1.4pt}\fcolorbox{InkMuted}{white}{\textcolor{InkSec}{\scriptsize\bfseries\strut #1}}}}
\newcommand{\btrack}[3]{\tikz[baseline=-0.6ex]{%
  \foreach \i/\l in {0/S0,1/S1,2/S2,3/S3,4/S4} {
    \pgfmathtruncatemacro{\btnow}{\i==#2 ? 1 : 0}
    \pgfmathtruncatemacro{\btwas}{(\i==#1 && #1!=#2) ? 1 : 0}
    \ifnum\btnow=1
      \fill[SeqDark, rounded corners=1pt] (\i*0.7-0.33,-0.17) rectangle (\i*0.7+0.33,0.17);
      \node[anchor=center, text width={}, inner sep=0pt, font=\scriptsize\bfseries, text=white] at (\i*0.7,0) {#3};
    \else\ifnum\btwas=1
      \draw[SeqDark, line width=0.7pt, rounded corners=1pt] (\i*0.7-0.33,-0.17) rectangle (\i*0.7+0.33,0.17);
      \node[anchor=center, text width={}, inner sep=0pt, font=\scriptsize\bfseries, text=SeqDeep] at (\i*0.7,0) {\l};
    \else
      \draw[GridLine!50!InkMuted, line width=0.4pt, rounded corners=1pt] (\i*0.7-0.33,-0.17) rectangle (\i*0.7+0.33,0.17);
      \node[anchor=center, text width={}, inner sep=0pt, font=\scriptsize, text=InkMuted] at (\i*0.7,0) {\l};
    \fi\fi}
  \ifnum#1<#2\relax
    \draw[-{Stealth[length=1.6mm]}, SeqDeep, line width=0.7pt, rounded corners=1.5pt]
      (#1*0.7,0.2) -- (#1*0.7,0.37) -- (#2*0.7,0.37) -- (#2*0.7,0.2);
  \fi}}
\newcommand{\lpframe}[2]{
  \fill[#1, draw=InkMain!70, line width=0.5pt] (0,0) rectangle (4.1,0.2);
  \fill[#1, draw=InkMain!70, line width=0.5pt] (1.0,0.2) -- (3.55,1.9) -- (3.72,1.76) -- (1.22,0.2) -- cycle;
  \fill[#1, draw=InkMain!70, line width=0.5pt] (3.25,0.2) rectangle (3.42,1.62);
  \fill[#2, draw=InkMain!70, line width=0.5pt, rounded corners=2pt]
    (0.15,0.2) -- (1.0,0.2) -- (1.0,0.42) -- (0.6,1.15) -- (0.25,1.08) -- cycle;
  \begin{scope}[shift={(2.6,1.2)}, rotate=33.7]
    \fill[#1, draw=InkMain!70, line width=0.5pt] (-0.5,-0.13) rectangle (0.5,0.13);
    \fill[#1!70!InkMain, draw=InkMain!70, line width=0.5pt] (-0.56,0.13) rectangle (-0.42,0.85);
  \end{scope}}
\newcommand{\lpold}{
  \fill[OldRust, opacity=0.85] (0.6,0.07) ellipse (0.14 and 0.05) (2.4,0.1) ellipse (0.18 and 0.06)
        (1.9,0.97) circle (0.07) (3.33,0.9) ellipse (0.05 and 0.12);
  \foreach \bx in {0.3,1.3,2.3,3.3} \fill[InkMain!70] (\bx,0.1) circle (0.03);
  \draw[white, opacity=0.6, line width=0.35pt] (0.4,0.45) -- (0.5,0.62) -- (0.45,0.75);
  \begin{scope}[shift={(0.5,0.85)}, rotate=-25]
    \fill[OldTape] (-0.18,-0.06) rectangle (0.18,0.06);
  \end{scope}}
\newcommand{\lpplates}[1]{
  \begin{scope}[shift={(2.6,1.2)}, rotate=33.7]
    \draw[InkMain, line width=1.4pt] (0.15,0.13) -- (0.15,0.6);
  \end{scope}
  \foreach \r/\dx [count=\n] in {0.4/0, 0.34/0.11, 0.28/0.21} {
    \ifnum\n>#1\relax\else
      \fill[InkMain!85, draw=white, line width=0.5pt] (2.33+\dx,1.85+\dx*0.3) circle (\r);
      \draw[InkMain!45, line width=0.35pt] (2.33+\dx,1.85+\dx*0.3) circle (\r-0.06);
    \fi}
  \fill[white] (2.33,1.85) circle (0.05);}
\newcommand{\lphot}{
  \foreach \hx/\hy in {0.6/0.7, 1.95/1.45, 2.33/1.85}
    \draw[SeqDark, line width=0.9pt, fill=SeqLight, fill opacity=0.35] (\hx,\hy) circle (0.2);}
\newcommand{\lphotlite}{
  \foreach \hx/\hy in {0.6/0.7, 1.95/1.45, 2.33/1.85}
    \draw[SeqDark!70, line width=0.5pt] (\hx,\hy) circle (0.2);}
\newcommand{\lpperson}[1]{
  \begin{scope}[line cap=round, line join=round]
    \foreach \col/\lw in {white/4.8pt, InkMain!78/3.1pt} {
      \draw[\col, line width=\lw] (0.98,0.52) -- (0.56,1.16);                 
      \draw[\col, line width=\lw*0.75] (0.64,1.02) -- (1.1,0.78);}            
    \draw[white, line width=4.8pt] (0.98,0.52) -- (1.5,1.16) -- (1.9,1.36);
    \draw[#1, line width=3.1pt] (0.98,0.52) -- (1.5,1.16) -- (1.9,1.36);      
    \fill[InkMain!78, draw=white, line width=0.8pt] (0.46,1.47) circle (0.2); 
  \end{scope}}
\newcommand{\lplegglow}{
  \draw[OldRust, opacity=0.3, line width=9pt, line cap=round, line join=round] (0.98,0.52) -- (1.5,1.16) -- (1.9,1.36);
  \foreach \ang in {100,135,170} \draw[OldRust, line width=0.7pt] ($(1.5,1.16)+(\ang:0.32)$) -- ($(1.5,1.16)+(\ang:0.5)$);}
\newcommand{\gperson}{
  \begin{scope}[line cap=round, line join=round]
    \foreach \col/\lw in {white/4.8pt, InkMain!78/3.1pt} {
      \draw[\col, line width=\lw] (0.8,1.5) -- (0.85,0.8);                    
      \draw[\col, line width=\lw] (0.85,0.8) -- (0.62,0.02) (0.85,0.8) -- (1.08,0.02);  
      \draw[\col, line width=\lw*0.75] (0.82,1.38) -- (1.42,1.3);}            
    \fill[InkMain!78, draw=white, line width=0.8pt] (0.76,1.78) circle (0.2);
  \end{scope}}
\newcommand{\gmachines}[2]{%
  \fill[#1, draw=InkMain!70, line width=0.5pt] (0.3,0) rectangle (0.42,0.45) (1.0,0) rectangle (1.12,0.45);
  \fill[#2, draw=InkMain!70, line width=0.5pt, rounded corners=1pt] (0.1,0.45) rectangle (1.3,0.62);
  \fill[#1, draw=InkMain!70, line width=0.5pt] (1.65,0) rectangle (1.79,1.7) (2.43,0) rectangle (2.57,1.7) (1.65,1.58) rectangle (2.57,1.72);
  \fill[#1!75!InkMain, draw=InkMain!70, line width=0.5pt] (1.9,0) rectangle (2.32,0.85);
  \foreach \sy in {0.17,0.34,0.51,0.68} \draw[InkMain!45, line width=0.3pt] (1.9,\sy) -- (2.32,\sy);
  \draw[InkMain!60, line width=0.5pt] (2.11,0.85) -- (2.11,1.58);
  \fill[#1, draw=InkMain!70, line width=0.5pt] (3.72,0) rectangle (3.86,1.55) (3.1,1.43) rectangle (3.86,1.55) (3.2,0) rectangle (3.32,0.45);
  \fill[#2, draw=InkMain!70, line width=0.5pt, rounded corners=1pt] (2.98,0.45) rectangle (3.55,0.6);
  \fill[#2, draw=InkMain!70, line width=0.5pt, rounded corners=1pt] (3.5,0.6) rectangle (3.64,1.2);}
\newcommand{\gmold}{
  \fill[OldRust, opacity=0.85] (0.36,0.2) ellipse (0.04 and 0.1) (1.72,0.6) ellipse (0.04 and 0.12) (2.1,1.65) ellipse (0.14 and 0.04)
        (2.5,1.1) ellipse (0.04 and 0.1) (3.79,0.7) ellipse (0.04 and 0.12) (3.4,1.49) ellipse (0.12 and 0.04);
  \draw[white, opacity=0.6, line width=0.35pt] (0.5,0.5) -- (0.62,0.58) -- (0.7,0.5) (3.1,0.5) -- (3.2,0.57);
  \fill[OldTape] (0.85,0.47) rectangle (1.1,0.6);
  \foreach \cx/\cy in {1.72/1.3, 2.5/0.4, 3.79/1.2, 1.06/0.25} \fill[white, opacity=0.8] (\cx,\cy) circle (0.025);}
\newcommand{\gplate}[3]{
  \fill[InkMain!80, draw=white, line width=0.45pt] (#1,#2) circle (#3);
  \draw[InkMain!40, line width=0.3pt] (#1,#2) circle (#3*0.78); \fill[white] (#1,#2) circle (#3*0.13);}
\newcommand{\gplatemachines}{%
  \begin{scope}[shift={(2.0,0.2)}]   
    \fill[OldFrame!75!white, draw=InkMain!55, line width=0.45pt] (0,0) rectangle (0.95,0.08) (0.78,0.08) rectangle (0.88,1.42) (0.38,0.08) rectangle (0.46,0.4);
    \fill[OldSeat!75!white, draw=InkMain!55, line width=0.45pt, rounded corners=1pt] (0.18,0.4) rectangle (0.62,0.5);
    \fill[OldSeat!75!white, draw=InkMain!55, line width=0.45pt, rounded corners=1pt] (0.58,0.5) rectangle (0.68,1.1);
    \draw[InkMain!55, line width=2.2pt, line cap=round] (0.83,1.4) -- (0.2,1.24);
    \draw[OldFrame!75!white, line width=1.4pt, line cap=round] (0.83,1.4) -- (0.2,1.24);
    \draw[InkMain!55, line width=1.2pt, line cap=round] (0.2,1.24) -- (0.2,1.08);
    \gplate{0.6}{1.5}{0.24}
    \fill[OldRust, opacity=0.8] (0.83,0.7) ellipse (0.03 and 0.1);
    \node[font=\scriptsize\bfseries, text=InkMain!60] at (0.45,1.95) {?};
  \end{scope}
  \begin{scope}[shift={(3.24,0.2)}]   
    \fill[OldFrame!75!white, draw=InkMain!55, line width=0.45pt] (0.24,0) rectangle (0.3,0.36) (0.84,0) rectangle (0.9,0.36) (0.0,0) rectangle (0.09,1.0);
    \fill[OldSeat!75!white, draw=InkMain!55, line width=0.45pt, rounded corners=1pt] (0.12,0.36) rectangle (1.0,0.47);
    \gplate{0.045}{1.02}{0.28}
    \fill[OldRust, opacity=0.8] (0.045,0.45) ellipse (0.03 and 0.1);
    \node[font=\scriptsize\bfseries, text=InkMain!60] at (0.5,1.55) {?};
  \end{scope}
  \gplate{1.62}{1.3}{0.34}}
\newcommand{\lpstack}[1]{%
  \begin{scope}[shift={(2.6,1.2)}, rotate=33.7]
    \draw[InkMain, line width=1.4pt] (0.15,0.13) -- (0.15,0.95);
    \foreach \n in {1,...,#1}
      \fill[InkMain!85, draw=white, line width=0.45pt, rounded corners=0.7pt] (0.15-0.46,0.13+\n*0.125-0.05) rectangle (0.15+0.46,0.13+\n*0.125+0.05);
  \end{scope}}
\newcommand{\gnote}[1]{\node[font=\scriptsize\itshape, text=InkSec, inner sep=1pt, anchor=west] at (0.25,2.12) {#1};}
\newcommand{\bpanel}[9]{%
  \begin{scope}[shift={(#1,#2)}]
    \fill[SeqPale!30, draw=GridLine!60!InkMuted, line width=0.5pt, rounded corners=3pt] (0,0) rectangle (3.85,2.45);
    \fill[GridLine!70] (0.08,0.08) rectangle (3.77,0.42);                       
    \begin{scope}[shift={(0.55,0.3)}, scale=0.66] #3 \end{scope}
    \node[circle, fill=SeqDeep, text=white, font=\scriptsize\bfseries, inner sep=0pt, minimum size=4.4mm] at (0.33,2.12) {#4};
    \node[anchor=north east, inner sep=2pt] at (3.8,2.4) {#9};
    \node[anchor=north west, text width=3.8cm, align=left, font=\scriptsize, inner sep=1pt] at (0,-0.08) {%
      \setlength{\lineskiplimit}{2pt}\setlength{\lineskip}{2.5pt}%
      \textcolor{InkSec}{#5}\\#6\\[3pt]#7\\[2pt]#8};
  \end{scope}}

\begin{figure}[H]
\centering
\begin{tikzpicture}[font=\footnotesize]
\def\rb{-6.0}   
\bpanel{0}{0}{%
   \draw[InkMuted, dashed, line width=0.6pt, rounded corners=2pt] (0,0) rectangle (4.1,2.1);
   \node[font=\scriptsize\itshape, text=InkSec, align=center] at (2.05,1.05) {activity only:\\nothing to build yet};}
  {1}{parent}{Gym: lifting weights was a `big thing' for him}
  {{\bfseries\color{InkSec}Nothing to build yet}\\[3pt]\btrack{0}{0}{S0}}
  {\textcolor{InkSec}{context only: affords nothing directly}}{}
\bpanel{4.25}{0}{%
   \gmachines{BlockGrey}{BlockGrey}\gnote{generic gym equipment}}
  {2}{+ child}{Used machines at the gym}
  {{\bfseries\color{SeqDeep}Raises the unit to S3}\\[3pt]\btrack{0}{3}{S3}}
  {\bchip{recognition} \bchip{blocks movement}\\[1pt]{\itshape\color{InkSec}no interaction is named; only their spatial presence is presumed}}
  {}
\bpanel{8.5}{0}{%
   \gmachines{OldFrame}{OldSeat}\gmold\gnote{generic, now worn}}
  {3}{+ grandchild (of 2)}{Machines themselves were `old'}
  {{\bfseries\color{InkSec}Refines it: still S3}\\[3pt]\btrack{3}{3}{S3}}
  {\bchip{look: worn, rusting}\\[1pt]{\itshape\color{InkSec}still no interaction named}}{}
\bpanel{0}{\rb}{%
   \gplatemachines\gperson
   \draw[SeqDark, line width=0.9pt, fill=SeqLight, fill opacity=0.35] (1.62,1.3) circle (0.2);
   \draw[SeqDark!70, line width=0.5pt] (2.6,1.7) circle (0.17) (3.285,1.22) circle (0.17);}
  {4}{+ grandchild (of 2)}{Preferred machines one could add `hard weights' onto}
  {{\bfseries\color{SeqDeep}Raises the unit to S4.1}\\[3pt]\btrack{3}{4}{S4.1}}
  {\bchip{direct interaction: load plates}\\[1pt]{\itshape\color{InkSec}plate-loaded, but which machine is not given: candidates behind}}
  {}
\bpanel{4.25}{\rb}{%
   \lpframe{OldFrame}{OldSeat}\lpold\lpstack{6}\lpperson{InkMain!78}\lphotlite
   \node[font=\scriptsize\bfseries, text=InkMain, anchor=west] at (-0.55,2.18) {100--120\,kg};}
  {5}{+ child}{100--120\,kg leg press achieved}
  {{\bfseries\color{SeqDeep}Names the machine: still S4.1}\\[3pt]\btrack{4}{4}{S4.1}}
  {\bchip{leg press: sit, push} \bchip{load: 100--120\,kg}}{}
\bpanel{8.5}{\rb}{%
   \lpframe{OldFrame}{OldSeat}\lpold\lpstack{6}\lplegglow\lpperson{OldRust}\lphotlite
   \node[font=\scriptsize\bfseries, text=InkMain, anchor=west] at (-0.55,2.18) {100--120\,kg};
   \fill[white, draw=InkMain!60, line width=0.4pt] (-0.35,0.3) rectangle (-0.15,1.9);
   \fill[OldRust] (-0.35,0.3) rectangle (-0.15,1.75);
   \node[font=\scriptsize, text=InkSec, rotate=90] at (-0.6,1.1) {effort};}
  {6}{+ child}{`I wanted to feel the pain, so obviously I was putting more weight.'}
  {{\bfseries\color{InkSec}Refines it: still S4.1}\\[3pt]\btrack{4}{4}{S4.1}}
  {\bchip{interaction: strenuous} \bchip{legs working}}{}
\foreach \x in {3.88,8.13} {
  \draw[-{Stealth[length=2.2mm]}, SeqDeep, line width=0.9pt] (\x,1.22) -- (\x+0.34,1.22);
  \draw[-{Stealth[length=2.2mm]}, SeqDeep, line width=0.9pt] (\x,\rb+1.22) -- (\x+0.34,\rb+1.22);}
\draw[-{Stealth[length=2.2mm]}, SeqDeep, line width=0.9pt, rounded corners=5pt]
  (12.38,1.22) -- (12.48,1.22) -- (12.48,\rb+2.83) -- (1.92,\rb+2.83) -- (1.92,\rb+2.48);
\end{tikzpicture}
\caption{Building affordances up within one code unit. The same prospective artefact is
shown after each successive code, with the S-Level the unit supports so far marked on the
ladder beneath it (filled; on a rise, the level before is outlined and an arrow marks
the step). The parent alone
describes an activity, so nothing can yet be built~(1). A child code establishes machines
as viewable, blocking geometry, raising the unit to S3. No machine or interaction is named,
so they are drawn as generic gym equipment whose spatial presence can safely be presumed,
here as a grey block-out~(2), and a grandchild specifies their worn appearance~(3). The
next code makes them interactive, as machines that take plates, raising the unit to S4.1,
though which machine is still not given: plate-loaded candidates, such as a shoulder press
and a bench press, stand behind, each marked `?'~(4). Only the following code names it, as a leg
press loaded to 100--120\,kg~(5), and the last adds the effort sought, shown in the
highlighted legs~(6). Chips list what each code adds or refines. Illustrative; abstract
shapes stand in for assets.}
\label{fig:buildup}
\end{figure}
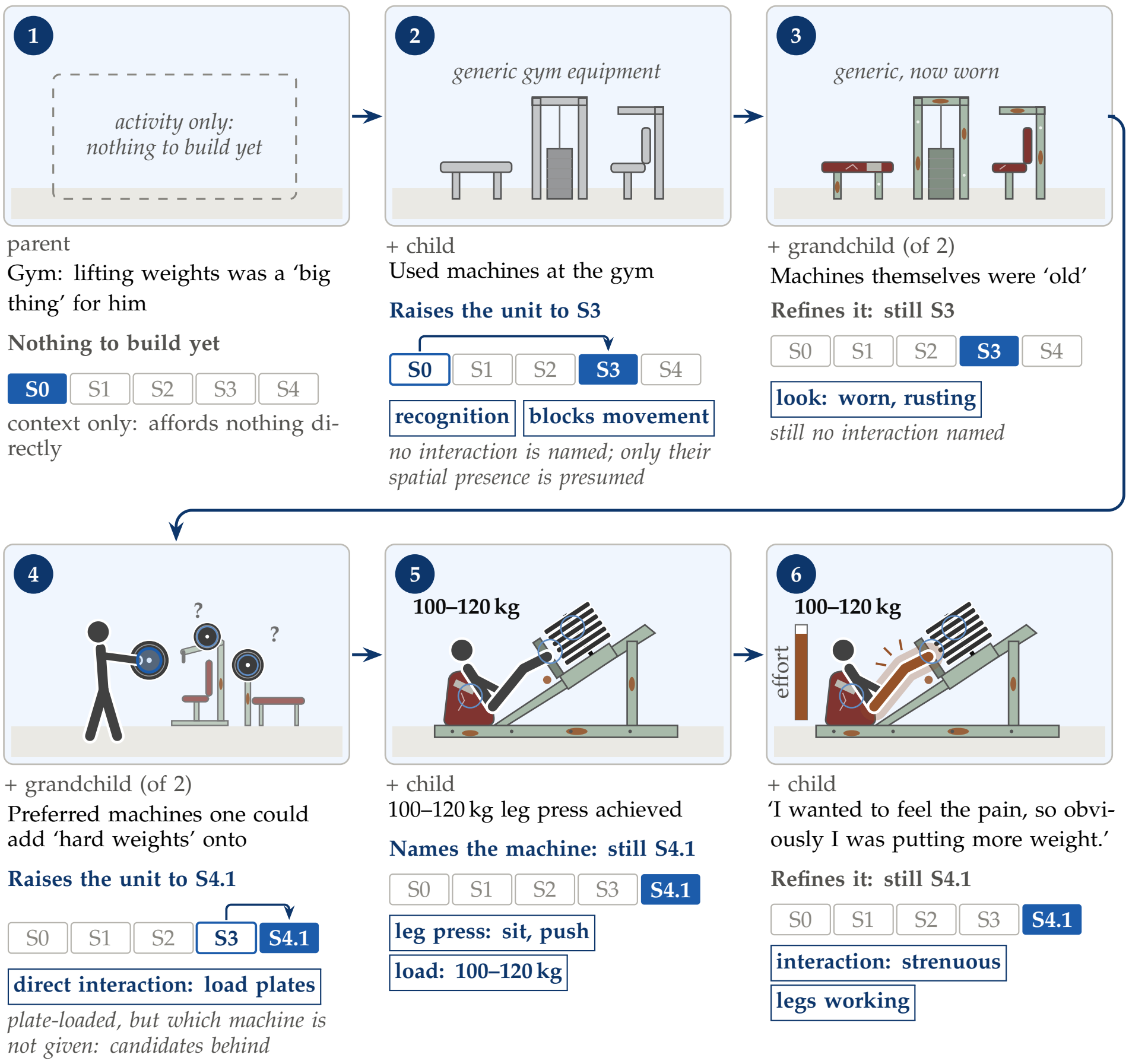

\subsubsection{Environmental Conceptualisation}

We speak of and consider `prospective conceptualisation' of the environmental scene design artefacts throughout the paper. We assume that this would be undertaken within a 3D-VR space, but there is no explicit implication intended that this must necessitate one donning a head-mounted display (HMD) as the canonical display modality for viewing the experience. We hypothesise the 3D-VR space to be implemented within a 3D environmental software development stack such as WebXR \cite{w3c_webxr_nodate}, where the software, thus 3D-scene, can be rendered within an HTML element (a \texttt{<canvas>}) of, for instance, a web application. Therefore, prospectively, this may be served via various display modalities, including, not exhaustively: non-VR desktop/mobile, Augmented Reality, Mixed Reality or various VR modalities alike. As the proposed outputs will be in the format of multimedia assets and 3D object files (i.e. GL Transmission format— glTF/GLB \cite{the_khronos_3d_formats_working_group_gltf_2021} object files), this permits display modality agnosticism. 

This work is considering 3D scene design for VR, but we are looking at the overarching concept of the 3D scene design as opposed to imposing too much rigidity to the specific technological modality behind its delivery. This means, future subsequent work can be somewhat modality agnostic, intending for VR-RT to be delivered with, or without a PwD donning an HMD: an intention for future technological agnosticism. This is additionally valuable due to the fact that there is some speculation regarding the benefits and drawbacks of a PwD donning an HMD as the viewing modality, including isolation risks \cite{sayma_are_2020} and high, albeit lesser immersion than an HMD VR-experience, still derived from non HMD, desktop-VR \cite{lonne_effect_2023}.

\subsubsection{Mapping to S-Levels: \textit{`The Abstraction Hierarchy}'}
\label{sec:abshier}
Part of the process of undertaking this mapping involved us conceptualising scene designs, without actually augmenting the original qualitatively derived codes to reflect this. This involves the researcher hypothesising the pragmatic implementations whereby a code or hierarchical linkage of codes could be represented in a 3D-VR space. It required the specification of an `abstraction hierarchy' for which we could determine whether a scene object can be conceptualised, or `instantiated' based on the information provided, or the lack thereof, with regard to its affordances. 

We used a 5-level `S-Level' ladder (S1–S4) + S0, to guide the specificity of prospective scene artefacts. Levels indicate how concretely an element is represented, from \textbf{Scene Context (S0)} to highly specific, identifiable, and potentially \textbf{Interactive Objects (S4)}. S4 is split into two tiers. S4.1 denotes a generic interactive object, specified by its function with no brand or likeness (e.g.\ a jukebox, or generic car that is driven). S4.2 denotes a specific interactive object with an identifiable brand or likeness (e.g.\ a Ford Cortina). A code moves from S4.1 to S4.2 only when that identity is explicitly given, and backs off to S4.1 when it is uncertain or contested. These two tiers annotate how specifically an object is to be rendered; they are aggregated as S4 in all counts and analyses reported in this study. Selection is evidence-led and reversible: coders start at the lowest (most abstract) level consistent with the evidence, stepping up levels (reducing abstraction) only when warranted by clearly defined and/or elucidated affordances. We treat these levels as prospective scene artefacts— ``Plans and accounts are distinguished from action as such by the fact that, to represent our actions, we must in some way make an object of them''\cite{suchman_plans_1999}.

We treat object specificity as situated and reversible, privileging meanings achieved in the participant’s own circumstances, vis-à-vis themselves, serving as the actor within their own narration, rather than imposing decontextualised ‘social facts’ \cite{suchman_plans_1999}; hence the heuristic ladder with documented back-offs:

\newcommand{\lchip}[3]{{\setlength{\fboxsep}{1.4pt}\fcolorbox{GridLine!40!InkMuted}{#1}{\textcolor{#2}{\scriptsize\bfseries\strut #3}}}}
\newcommand{\cS}[1][]{\lchip{ZeroCell}{InkSec}{S0}}
\newcommand{\cA}{\lchip{SeqPale!45}{InkMain}{S1}}
\newcommand{\cB}{\lchip{SeqPale}{InkMain}{S2}}
\newcommand{\cC}{\lchip{SeqLight!55}{InkMain}{S3}}
\newcommand{\cD}{\lchip{SeqDark}{white}{S4.1}}
\newcommand{\cE}{\lchip{SeqDeep}{white}{S4.2}}
\newcommand{\cX}{{\setlength{\fboxsep}{1.4pt}\fcolorbox{BackOff}{white}{\textcolor{BackOff}{\scriptsize\bfseries\strut omit}}}}
\newcommand{\rex}{\scriptsize\itshape\color{InkSec}}
\begin{figure}[H]
\centering
\resizebox{\linewidth}{!}{%
\begin{tikzpicture}[
  font=\small,
  rung/.style={rounded corners=3pt, draw=GridLine!40!InkMuted, line width=0.6pt,
               text width=5.5cm, minimum height=1.3cm, align=left, inner sep=5pt},
  up/.style={-{Stealth[length=2.8mm]}, line width=1.3pt, SeqDark},
  dn/.style={-{Stealth[length=2.8mm]}, line width=1.3pt, BackOff},
  ucard/.style={rounded corners=2.5pt, draw=SeqDark, line width=0.6pt, fill=UpPale,
                text width=3.65cm, align=flush left, inner sep=4pt, font=\scriptsize,
                anchor=west, execute at begin node={\hyphenpenalty=10000}},
  dcard/.style={rounded corners=2.5pt, draw=BackOff, line width=0.6pt, fill=BackPale,
                text width=3.65cm, align=flush left, inner sep=4pt, font=\scriptsize,
                anchor=east, execute at begin node={\hyphenpenalty=10000}},
  uh/.style={text=SeqDeep}, dh/.style={text=BackOff},
]
\def\gap{2.4}
\def\rx{3.2}   
\def\cx{3.6}   

\coordinate (RR) at (\rx,0); \coordinate (RL) at (-\rx,0);
\coordinate (CR) at (\cx,0); \coordinate (CL) at (-\cx,0);
\node[rung, fill=ZeroCell, dashed] (s0) at (0,0)
  {\textcolor{InkSec}{\textbf{S0} Scene context}\\[-1pt]{\scriptsize Non-instantiable context tag}\\[-1pt]{\rex e.g.\ `moving house', `new job'}};
\node[rung, fill=SeqPale!45] (s1) at (0,\gap)
  {\textbf{S1} Background\\[-1pt]{\scriptsize Ambience, time, era, surround only}\\[-1pt]{\rex e.g.\ `evening by the sea'}};
\node[rung, fill=SeqPale] (s2) at (0,2*\gap)
  {\textbf{S2} Contextual geometry\\[-1pt]{\scriptsize Generic place-type or shell, no identity}\\[-1pt]{\rex e.g.\ `local pub', `promenade'}};
\node[rung, fill=SeqLight!55] (s3) at (0,3*\gap)
  {\textbf{S3} Fundamental geometry\\[-1pt]{\scriptsize Layout and non-identifying fixtures}\\[-1pt]{\rex e.g.\ `bar with two hand-pulls'}};
\node[rung, fill=SeqDark, text=white] (s41) at (0,4*\gap)
  {\textbf{S4.1} Interactive object (generic)\\[-1pt]{\scriptsize Function-level, no brand or likeness}\\[-1pt]{\scriptsize\itshape\color{SeqPale} e.g.\ `jukebox', `car (drive)'}};
\node[rung, fill=SeqDeep, text=white] (s42) at (0,5*\gap)
  {\textbf{S4.2} Interactive object (specific)\\[-1pt]{\scriptsize Identifiable brand, likeness or place}\\[-1pt]{\scriptsize\itshape\color{SeqPale} e.g.\ `Ford Cortina'}};

\foreach \a/\b/\tgt/\cue in {
    s1/s2/\cB/{a place-type is mentioned},
    s2/s3/\cC/{stable fixtures or layout are given},
    s3/s41/\cD/{a clear object function is given (press, pull, dial)},
    s41/s42/\cE/{a specific model or venue is acceptable}} {
  \draw[up] (\a.north east -| RR) -- (\b.south east -| RR);
  \path (\a.north) -- (\b.south) coordinate[midway] (m);
  \node[ucard] at (m -| CR) {{\color{SeqDeep}\textbf{Upgrade to}} \tgt\\[1pt] when \cue};
}
\draw[up, dashed] (s0.east) -- (s0.east -| CR);
\node[ucard] at (s0.east -| CR) {{\color{SeqDeep}\textbf{Upgrade to}} \cB\,\cC\,\cD\\[1pt] when a concrete place (S2/S3), object or action (S4.1) emerges};

\foreach \a/\b/\tgt/\cue in {
    s2/s1/{\cA}/{layout or affordances would be guesswork},
    s3/s2/{\cB}/{geometry is vague or conflicting},
    s41/s3/{\cC\\[1pt]\textcolor{BackOff}{or skip to} \cB\,\cS}/{the affordance is vague or unsafe},
    s42/s41/{\cD\\[1pt]\textcolor{BackOff}{or skip to} \cC\,\cB}/{identity is uncertain or contested}} {
  \draw[dn] (\a.south west -| RL) -- (\b.north west -| RL);
  \path (\a.south) -- (\b.north) coordinate[midway] (m);
  \node[dcard] at (m -| CL) {{\color{BackOff}\textbf{Back off to}} \tgt\\[1pt] when \cue};
}
\draw[dn, dashed] ($(s1.west)+(0,-0.2)$) -- ($(s1.west -| CL)+(0,-0.2)$);
\node[dcard] at ($(s1.west -| CL)+(0,-0.2)$) {{\color{BackOff}\textbf{Back off to}} \cX\\[1pt] when uncertain or aversive};

\node[font=\small\bfseries, text=BackOff, anchor=south] at ($(s42.north -| CL)+(-1.85,0.25)$) {Back off: less detail};
\node[font=\small\bfseries, text=SeqDeep, anchor=south] at ($(s42.north -| CR)+(1.85,0.25)$) {Upgrade: more detail};
\node[font=\scriptsize\itshape, text=InkSec, anchor=north] at ($(s0.south)+(0,-0.3)$)
  {Solid arrows: one step. Dashed: jumps to a non-adjacent level, or out of the ladder.};
\end{tikzpicture}%
}
\caption{Heuristic abstraction ladder. Each level is defined with an example (centre).
Back-off cues (left) move a code to a more abstract level when detail is uncertain;
upgrade cues (right) move it to a less abstract level when further detail is given.}
\label{fig:abstraction_ladder}
\end{figure}
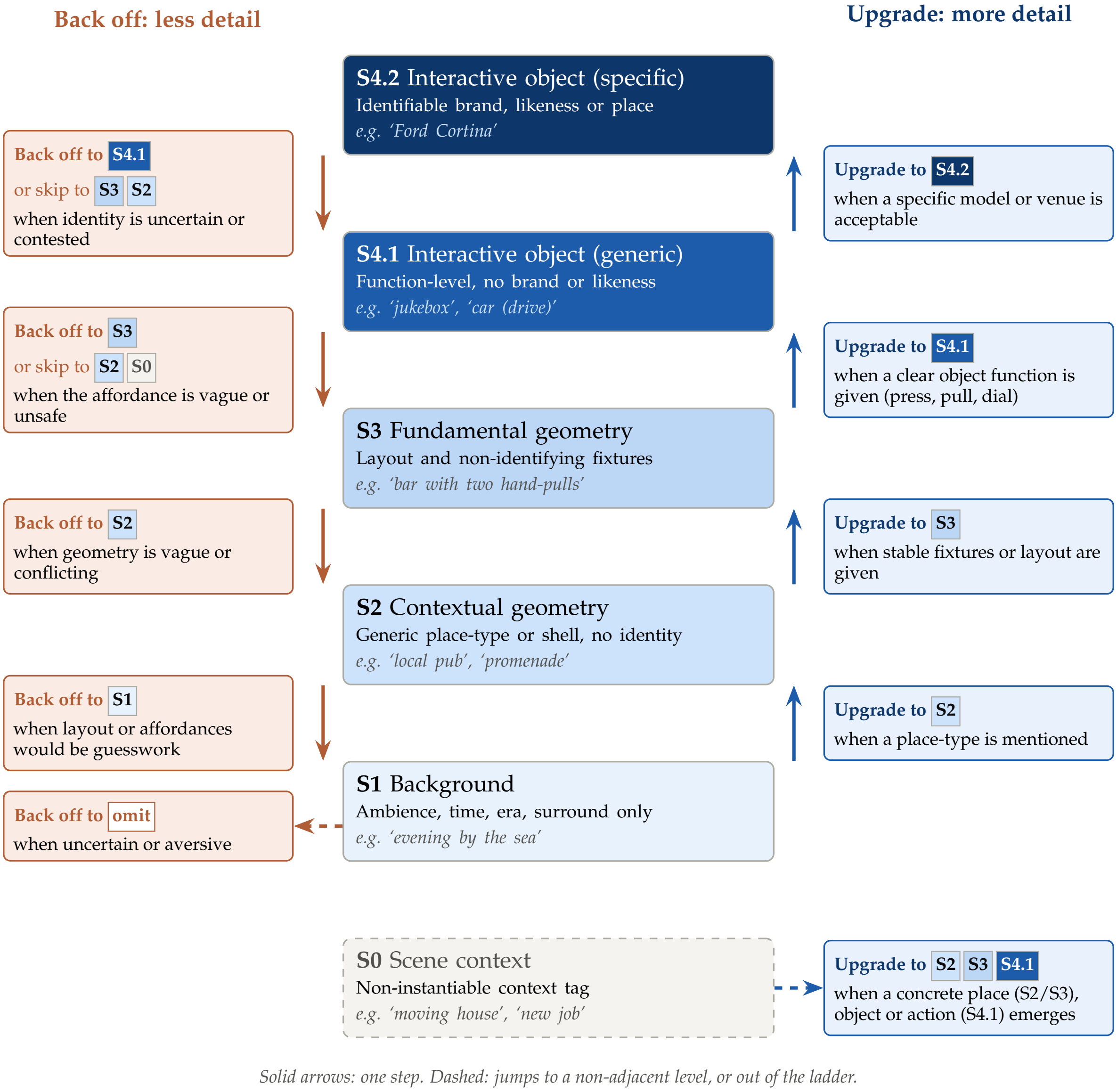

\maprule{Override}\label{rule:override}

When narrative cohesion \cite{halliday_cohesion_2014} binds multiple elements into a single meaningful coded unit, we map the unit as a whole, rather than splitting it up, then mapping it by individual respective child codes. The unit will be retained at the highest level supported by the core meaning of its parent code, provided the child codes elucidate the parent's affordances to the extent that level requires.
Retention of the underlying semantics and context of the unit takes priority over any single code within it. A unit containing an S4 child code will therefore not automatically be mapped to S4. If the parent code is read at S3, the unit will be mapped accordingly to S3, the S4 child code retained as a constituent within it (Figure~\ref{fig:retention}). Child codes can afford a promotion for the parent element, but the semantics and coding context of the unit are the determining factor.

\providecommand{\lchip}[3]{{\setlength{\fboxsep}{1.4pt}\fcolorbox{GridLine!40!InkMuted}{#1}{\textcolor{#2}{\scriptsize\bfseries\strut #3}}}}
\providecommand{\rS}{\lchip{ZeroCell}{InkSec}{S0}}
\providecommand{\rA}{\lchip{SeqPale!45}{InkMain}{S1}}
\providecommand{\rB}{\lchip{SeqPale}{InkMain}{S2}}
\providecommand{\rC}{\lchip{SeqLight!55}{InkMain}{S3}}
\providecommand{\rD}{\lchip{SeqDark}{white}{S4.1}}
\providecommand{\code}[1]{{\setlength{\fboxsep}{1.6pt}\fbox{\scriptsize #1}}}
\providecommand{\hcode}[1]{{\setlength{\fboxsep}{1.6pt}\setlength{\fboxrule}{1.1pt}\fcolorbox{SeqDark}{UpPale}{\scriptsize #1}}}
\providecommand{\xcode}[1]{{\setlength{\fboxsep}{1.6pt}\setlength{\fboxrule}{1.1pt}\fcolorbox{BackOff}{BackPale}{\scriptsize #1}}}
\providecommand{\pcode}[1]{{\setlength{\fboxsep}{1.8pt}\setlength{\fboxrule}{1.1pt}\fcolorbox{InkMain}{white}{\scriptsize\bfseries #1}}}
\providecommand{\icode}[1]{{\setlength{\fboxsep}{1.6pt}\setlength{\fboxrule}{0.9pt}\fcolorbox{SeqDark}{UpPale}{\scriptsize\color{InkMain}#1}}}
\providecommand{\ccode}[1]{{\setlength{\fboxsep}{1.6pt}\setlength{\fboxrule}{0.5pt}\fcolorbox{GridLine!30!InkMuted}{white}{\scriptsize\color{InkSec}#1}}}
\definecolor{FieldGreen}{RGB}{150,182,120}
\definecolor{HillGreen}{RGB}{176,198,150}
\definecolor{BarnRed}{RGB}{160,70,58}
\definecolor{HorseBrown}{RGB}{122,84,56}
\definecolor{OldSkin}{RGB}{226,186,150}
\definecolor{PoolGreen}{RGB}{70,130,90}
\tikzset{
  tnode/.style={anchor=west, inner sep=1pt, font=\scriptsize},
  tline/.style={InkMuted, line width=0.5pt},
  okarr/.style={-{Stealth[length=2.8mm]}, SeqDark, line width=1.2pt},
  noarr/.style={-{Stealth[length=2.8mm]}, BackOff, line width=1.2pt, dashed},
  okframe/.style={rounded corners=5pt, line width=1.2pt, draw=SeqDark},
  noframe/.style={rounded corners=5pt, line width=1.2pt, draw=BackOff, dashed},
  vlab/.style={font=\small\bfseries, anchor=south west, inner sep=1pt},
  vnote/.style={font=\scriptsize, text=InkSec, align=left, anchor=north west, inner sep=1pt, execute at begin node={\hyphenpenalty=10000}},
  afm/.style={circle, fill=white, draw=SeqDeep, line width=0.8pt, inner sep=0pt, minimum size=3.5mm,
              font=\scriptsize\bfseries, text=SeqDeep},
  afx/.style={circle, fill=white, draw=BackOff, line width=0.8pt, inner sep=0pt, minimum size=3.5mm,
              font=\scriptsize\bfseries, text=BackOff},
  horse/.pic={
    \fill[HorseBrown] (0,0.5) ellipse (0.55 and 0.24);
    \fill[HorseBrown] (0.35,0.55) -- (0.62,1.02) -- (0.8,0.96) -- (0.55,0.45) -- cycle;
    \fill[HorseBrown, rotate around={-28:(0.86,0.98)}] (0.86,0.98) ellipse (0.22 and 0.1);
    \fill[HorseBrown] (-0.42,0.38) -- (-0.34,0.38) -- (-0.385,0) -- (-0.455,0) -- cycle (-0.24,0.34) -- (-0.16,0.34) -- (-0.145,0) -- (-0.215,0) -- cycle (0.21,0.34) -- (0.29,0.34) -- (0.255,0) -- (0.185,0) -- cycle (0.38,0.38) -- (0.46,0.38) -- (0.495,0) -- (0.425,0) -- cycle;
    \draw[HorseBrown!70!black, line width=1.2pt] (-0.54,0.55) .. controls (-0.75,0.45) .. (-0.72,0.18);
  },
  riders/.pic={
    \fill[HorseBrown] (0,0.5) ellipse (0.55 and 0.24);
    \fill[HorseBrown] (0.35,0.55) -- (0.62,1.02) -- (0.8,0.96) -- (0.55,0.45) -- cycle;
    \fill[HorseBrown, rotate around={-28:(0.86,0.98)}] (0.86,0.98) ellipse (0.22 and 0.1);
    \fill[HorseBrown] (-0.42,0.38) -- (-0.34,0.38) -- (-0.385,0) -- (-0.455,0) -- cycle (-0.24,0.34) -- (-0.16,0.34) -- (-0.145,0) -- (-0.215,0) -- cycle (0.21,0.34) -- (0.29,0.34) -- (0.255,0) -- (0.185,0) -- cycle (0.38,0.38) -- (0.46,0.38) -- (0.495,0) -- (0.425,0) -- cycle;
    \draw[HorseBrown!70!black, line width=1.2pt] (-0.54,0.55) .. controls (-0.75,0.45) .. (-0.72,0.18);
    \fill[SeqDeep] (-0.29,0.66) -- (-0.11,0.66) -- (-0.15,1.05) -- (-0.25,1.05) -- cycle;
    \fill[OldSkin] (-0.2,1.15) circle (0.1);
    \fill[BarnRed!80] (-0.01,0.68) -- (0.17,0.68) -- (0.13,1.02) -- (0.03,1.02) -- cycle;
    \fill[OldSkin] (0.08,1.12) circle (0.09);
    \fill[SeqDeep] (-0.25,0.7) -- (-0.15,0.7) -- (-0.1,0.4) -- (-0.18,0.4) -- cycle;
    \fill[BarnRed!80] (0.03,0.7) -- (0.13,0.7) -- (0.18,0.4) -- (0.1,0.4) -- cycle;
  },
  cow/.pic={
    \fill[white, draw=InkMuted, line width=0.3pt] (0,0.22) ellipse (0.26 and 0.13);
    \fill[InkMain] (-0.08,0.26) circle (0.05) (0.1,0.18) circle (0.04);
    \fill[white, draw=InkMuted, line width=0.3pt] (0.3,0.28) ellipse (0.08 and 0.06);
    \draw[InkMuted, line width=0.8pt] (-0.15,0.12) -- (-0.15,0) (0.15,0.12) -- (0.15,0);
  },
  hen/.pic={\fill[ZeroCell!60!BarnRed] (0,0.06) ellipse (0.07 and 0.05); \fill[BarnRed] (0.06,0.11) circle (0.025);},
  tractor/.pic={
    \fill[BarnRed] (0,0.25) rectangle (1.0,0.65); \fill[BarnRed] (0.55,0.65) rectangle (0.95,1.05);
    \fill[SeqPale] (0.62,0.7) rectangle (0.88,0.98);
    \fill[InkMain!80] (0.2,0.22) circle (0.24) (0.92,0.18) circle (0.17);
  },
  house/.pic={
    \fill[ZeroCell] (0,0) rectangle (1.6,0.9); \fill[BarnRed] (-0.12,0.9) -- (0.8,1.4) -- (1.72,0.9) -- cycle;
    \fill[SeqDeep!70] (0.62,0) rectangle (0.98,0.5); \fill[SeqPale] (0.18,0.45) rectangle (0.48,0.7) (1.12,0.45) rectangle (1.42,0.7);
  },
  rtree/.pic={\fill[HorseBrown!80] (-0.05,0) rectangle (0.05,0.2); \fill[PoolGreen!85!black] (-0.3,0.15) -- (0,0.95) -- (0.3,0.15) -- cycle;},
  person/.pic={
    \fill[InkMuted] (0,0.62) circle (0.11);
    \fill[InkMuted, rounded corners=2pt] (-0.12,0) rectangle (0.12,0.48);
  },
  aircon/.pic={
    \fill[white, draw=InkMuted, line width=0.5pt, rounded corners=1.5pt] (0,0) rectangle (1.2,0.42);
    \foreach \v in {0.1,0.18,0.26} \draw[InkMuted, line width=0.3pt] (0.12,\v) -- (1.08,\v);
    \foreach \x in {0.25,0.6,0.95} \draw[SeqLight, line width=0.7pt] (\x,-0.08) .. controls (\x+0.08,-0.22) and (\x-0.08,-0.32) .. (\x,-0.46);
  },
  pooltable/.pic={
    \fill[PoolGreen, draw=OldSeat, line width=1.2pt] (0,0.3) rectangle (0.9,0.55);
    \draw[OldSeat, line width=1pt] (0.08,0.3) -- (0.08,0) (0.82,0.3) -- (0.82,0);
  },
}
\begin{figure}[H]
\centering
\resizebox{\linewidth}{!}{%
\begin{tikzpicture}
\def\dy{0.55}
\node[tnode] (p) at (0,2.2) {\rC\ \pcode{Used to live on a farm as a child}};
\foreach \i/\t in {
  1/{\rS\ \ccode{Grandfather was also at the farm}},
  2/{\rC\ \icode{Poultry on the farm}},
  3/{\rC\ \icode{Red tractor on the farm}},
  4/{\rD\ \xcode{Rode horses together with sister}},
  5/{\rA\ \icode{The farm was very big}},
  6/{\rC\ \icode{There were cows on the farm}},
  7/{\rB\ \icode{Walked around farm-forest area}\ {\scriptsize\color{InkMuted}(+4)}},
  8/{{\scriptsize\itshape\color{InkMuted}\ldots\ further child codes (S0--S3)}}} {
  \node[tnode] (c\i) at (0.6,2.2-\i*\dy) {\t};
  \draw[tline] (0.27,2.2-\i*\dy) -- (0.58,2.2-\i*\dy);
}
\draw[tline] (0.27,2.0) -- (0.27,2.2-8*\dy);
\foreach \i/\n in {2/1, 3/2, 5/3, 6/4, 7/5} \node[afm] at ($(c\i.east)+(0.27,0)$) {\n};

\node[anchor=north west, inner sep=1pt, font=\scriptsize\bfseries, text=SeqDeep] at (0,-2.75) {Child codes play different roles in the unit};
\tikzset{kchip/.style={anchor=north west, inner sep=1pt, font=\scriptsize},
         ktext/.style={anchor=north west, inner sep=1pt, font=\scriptsize, text=InkSec, align=left, text width=3.45cm,
                       execute at begin node={\hyphenpenalty=10000\raggedright}}}
\node[kchip] at (0,-3.22) {\icode{affordance-bearing}};
\node[ktext] at (2.75,-3.2) {1--5: each gives the farm something to build, so the unit can be mapped at S3};
\node[kchip] at (0,-4.27) {\xcode{interactive}};
\node[ktext] at (2.75,-4.25) {S4.1: built \emph{within} the farm; it does not set the unit's level};
\node[kchip] at (0,-5.02) {\ccode{context}};
\node[ktext] at (2.75,-5.0) {S0: held, not built};

\def\sx{7.6} \def\sc{0.78}
\begin{scope}[shift={(\sx,0.75)}, scale=\sc]
  \begin{scope}
    \clip[rounded corners=5pt] (0,0) rectangle (6.3,4.2);
    \shade[top color=SeqLight!70, bottom color=SeqPale!50!white] (0,0) rectangle (6.3,4.2);
    \fill[HillGreen] (0,2.15) .. controls (1.6,2.75) and (3.4,2.2) .. (6.3,2.55) -- (6.3,0) -- (0,0) -- cycle;
    \foreach \x/\s in {2.5/0.62, 2.9/0.8, 3.32/0.58, 3.72/0.72} \pic[scale=\s] at (\x,2.3) {rtree};
    \fill[FieldGreen] (0,0) -- (0,1.75) -- (6.3,1.85) -- (6.3,0) -- cycle;
    \pic at (0.3,1.55) {house};
    \pic at (4.85,1.45) {tractor};
    \pic at (4.95,0.78) {cow}; \pic at (5.6,1.0) {cow}; \pic at (5.65,0.38) {cow};
    \foreach \x/\y in {0.35/0.5, 0.6/0.35, 0.8/0.55, 1.05/0.4} \pic at (\x,\y) {hen};
    \pic[scale=0.85] at (3.0,0.12) {riders};
  \end{scope}
  \draw[okframe] (0,0) rectangle (6.3,4.2);
  \draw[white, line width=3pt, rounded corners=3pt] (2.07,0.04) rectangle (4.38,1.6);
  \draw[SeqDeep, line width=1.4pt, dash pattern=on 3.2pt off 2.2pt, rounded corners=3pt] (2.07,0.04) rectangle (4.38,1.6);
  \coordinate (chipat) at (1.98,0.8);
  \node[afm] at (0.72,0.95) {1};
  \node[afm] at (4.42,2.1) {2};
  \node[afm] at (5.72,3.72) {3};
  \node[afm] at (4.72,0.36) {4};
  \node[afm] at (3.12,3.32) {5};
\end{scope}
\node[anchor=east, inner sep=1pt] at (chipat) {\rD};
\node[vlab, text=SeqDeep] at (\sx,0.75+4.2*\sc+0.05) {\checkmark\ Mapped at \rC: the scene is the farm};
\node[vnote, text width=4.9cm] at (\sx,0.68) {The parent is a \emph{place}; children 1--5 furnish it. Horse riding is kept as an interactive object \emph{within} the farm.};

\begin{scope}[shift={(\sx,-4.6)}, scale=\sc]
  \begin{scope}
    \clip[rounded corners=5pt] (0,0) rectangle (6.3,4.2);
    \fill[ZeroCell] (0,0) rectangle (6.3,4.2);
    \begin{scope}[opacity=0.24, transparency group]
      \shade[top color=SeqLight!70, bottom color=SeqPale!50!white] (0,0) rectangle (6.3,4.2);
      \fill[HillGreen] (0,2.15) .. controls (1.6,2.75) and (3.4,2.2) .. (6.3,2.55) -- (6.3,0) -- (0,0) -- cycle;
      \foreach \x/\s in {2.5/0.62, 2.9/0.8, 3.32/0.58, 3.72/0.72} \pic[scale=\s] at (\x,2.3) {rtree};
      \fill[FieldGreen] (0,0) -- (0,1.75) -- (6.3,1.85) -- (6.3,0) -- cycle;
      \pic at (0.3,1.55) {house};
      \pic at (4.85,1.45) {tractor};
      \pic at (4.95,0.78) {cow}; \pic at (5.6,1.0) {cow}; \pic at (5.65,0.38) {cow};
      \foreach \x/\y in {0.35/0.5, 0.6/0.35, 0.8/0.55, 1.05/0.4} \pic at (\x,\y) {hen};
    \end{scope}
  \end{scope}
  \draw[noframe] (0,0) rectangle (6.3,4.2);
  \begin{scope}
    \clip[rounded corners=3pt] (1.2,0.12) rectangle (4.72,2.78);
    \fill[white] (1.2,0.12) rectangle (4.72,2.78);
    \fill[GridLine!70] (1.2,0.12) rectangle (4.72,0.62);
    \fill[InkMain, opacity=0.16] (2.95,0.33) ellipse (1.2 and 0.09);
    \pic[scale=1.42] at (2.78,0.3) {riders};
  \end{scope}
  \draw[BackOff, line width=1.6pt, rounded corners=3pt] (1.2,0.12) rectangle (4.72,2.78);
  \coordinate (boxtab) at (1.2,2.83);
  \coordinate (boxchip) at (1.32,2.66);
  \coordinate (fadeat) at (0.14,4.08);
  \foreach \n/\x/\y in {1/0.62/1.0, 2/5.6/2.86, 3/5.72/3.72, 4/5.06/0.36, 5/3.55/3.72} {
    \node[afx] (x\n) at (\x,\y) {\n};
    \draw[BackOff, line width=0.6pt] ($(x\n.south west)+(-0.05,-0.05)$) -- ($(x\n.north east)+(0.05,0.05)$);
  }
\end{scope}
\node[anchor=south west, inner xsep=3pt, inner ysep=1.5pt, fill=BackOff, text=white, font=\scriptsize\bfseries, rounded corners=1.5pt] at (boxtab) {built: the ride only};
\node[anchor=north west, inner sep=1pt] at (boxchip) {\rD};
\node[anchor=north west, inner sep=1pt, font=\scriptsize\itshape, text=InkSec] at (fadeat) {faded: left out};
\node[vlab, text=BackOff] at (\sx,-4.6+4.2*\sc+0.05) {$\times$\ Promoted to \rD: the scene is a horse ride};
\node[vnote, text width=4.9cm] at (\sx,-4.67) {Only what is inside the box is built. Children 1--5 have nowhere to go, and the farm itself is left out.};

\draw[okarr] (p.east) to[out=0, in=180] (\sx-0.08,2.2);
\draw[noarr] (c4.east) to[out=0, in=180] (\sx-0.08,-2.95);
\end{tikzpicture}%
}
\caption{Retention of the cohesive unit and its underlying semantics, shown on the farm
unit. Its child codes play different roles. Affordance-bearing children (numbered) each
give the scene something to build, which lets the unit be mapped at S3, the level its
parent supports; the S4.1 child, horse riding, is kept as an interactive object within
the farm and does not set the unit's level; an S0 child is held as context (top).
Promoted by its S4.1 child, the memory would be recast as a horse ride: only the ride is
built (boxed), and what that reading leaves out is shown faded around it, with its numbers
crossed (bottom). Scenes
are illustrative renderings.}
\label{fig:retention}
\end{figure}
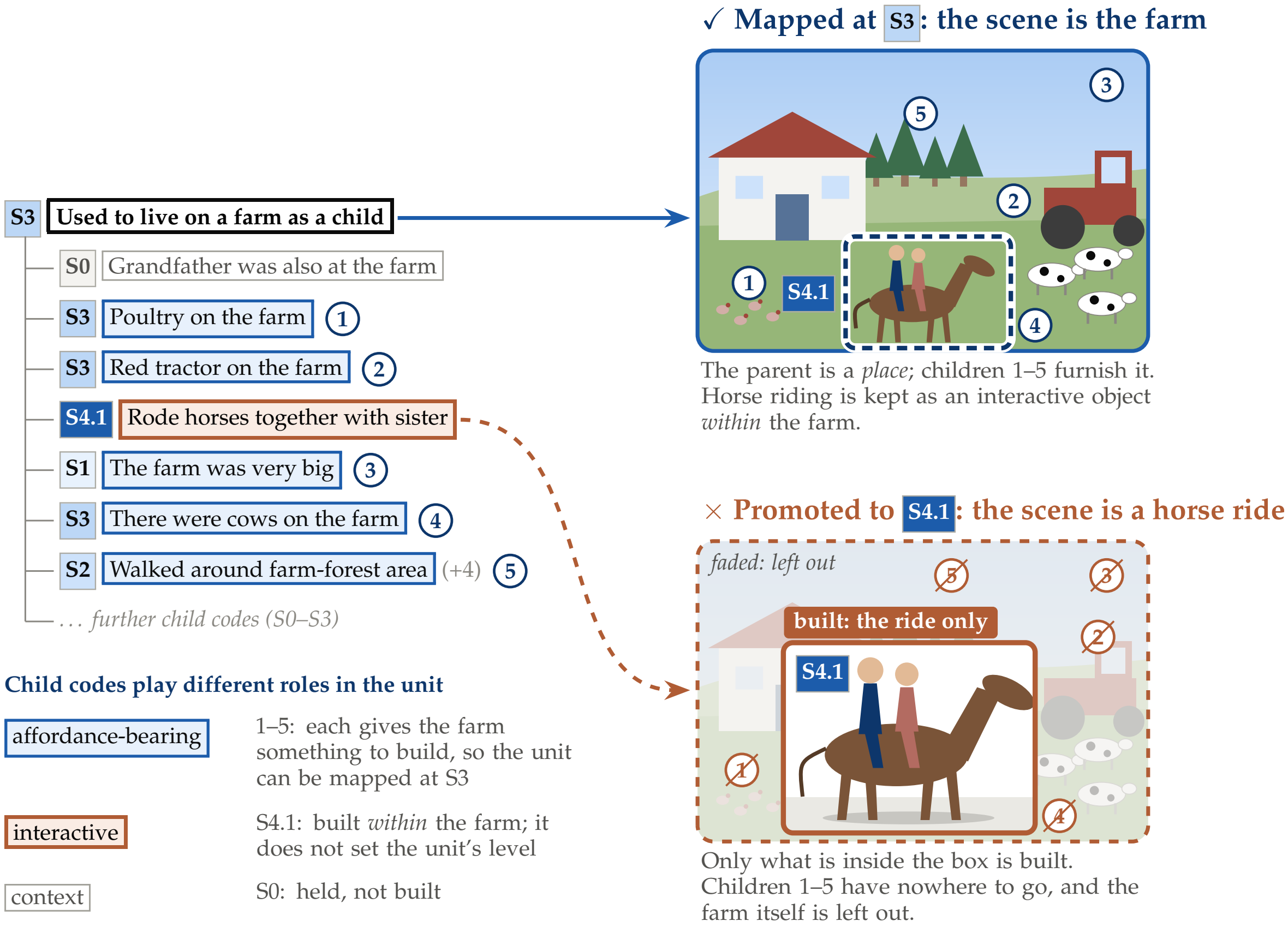

\maprule{Downgrading Scene Artefacts}\label{rule:downgradingsceneartefactsnuance}\noindent 

Theoretically, any scene-level element can be downgraded from its originally mapped S-Level to a more abstract S-Level. Therefore S3 codes (and some S4 codes, see nuance below) can be abstracted to S2 or S1 levels. This can allow prospective derivation of more abstract scene artefacts from scene artefacts higher on the abstraction hierarchy. This can have purposes for when one may wish to derive other components of the prospective VR scene from a less abstract source of truth, to build the entire 3D-VR scene up as a scene must often be comprised of S-Level artefacts spanning all S-Levels. This can in most cases be done, so long as the affordances of the less abstract code allow for it. \newline

\maprule{The nuance and exception for S4 codes}\label{rule:s4nuance}

S4 codes are an exception with respect to their location on the ladder. Despite being positioned at the top, it is worth noting, they are not always less abstract than S3 elements. They may possess more detailed affordances, but in cases, they may inherently possess very few affordances, a lower quantity than S3 scene artefacts. This comes down to the fact that a spatial scene can require numerous explicitly defined affordances to reduce confabulation risks, yet an interactive object will solely require sufficient affordances for the object and any interactions, not necessarily with attributed spatial context. This does possess the caveat that it leaves them unable to, in all cases, serve as S3, S2, or even as a more abstract S1 background scene artefact, thus requiring a direct downgrade to S0 in cases of insufficient affordance elucidation. This is, however, highly nuanced to the code itself — many with adequate spatial context will be able to be portrayed adequately as an S3 — or even at more abstract levels as more abstract scene artefacts (S2, S1).

Taking the code of S4.1 \fbox{Played tennis}, we can prospectively derive some S3 or S2 level scenery of a generic tennis court and any related scene artefacts. This would be highly generic, but there is still some extent of spatial certainty. Even when we lack the confidence to instantiate the scene artefacts, mapped at an S3 granularity, the scene could be further downgraded, i.e. a (S3) detailed tennis court abstracted to a less detailed static peripheral texture of the court in the distance (S2), and even further abstracted to a generic skybox (S1), abstracting more details. 

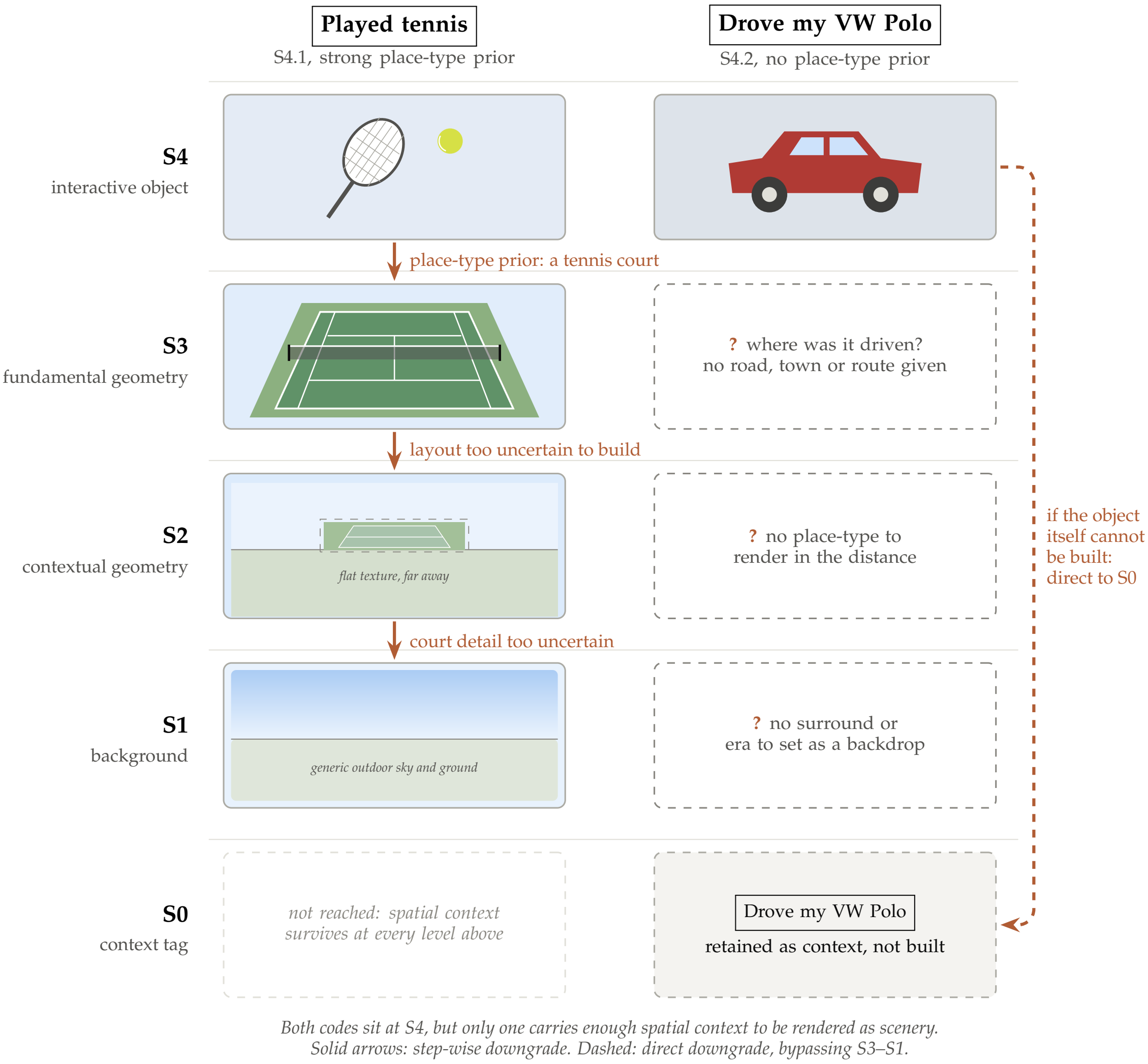
\begin{figure}[H]
\centering
\resizebox{\linewidth}{!}{%

\definecolor{CourtGreen}{RGB}{96,146,104}
\definecolor{CourtOut}{RGB}{140,176,128}
\definecolor{BallYellow}{RGB}{214,224,70}
\definecolor{CarRed}{RGB}{176,58,52}
\definecolor{TyreGrey}{RGB}{60,60,58}
\begin{tikzpicture}[
  font=\small,
  cell/.style={rounded corners=3pt, draw=GridLine!40!InkMuted, line width=0.6pt,
               minimum width=4.6cm, minimum height=1.95cm},
  empty/.style={cell, dashed, draw=InkMuted, fill=white},
  lvl/.style={anchor=east, font=\small\bfseries, align=right},
  sub/.style={font=\scriptsize, text=InkSec, align=right},
  capt/.style={font=\scriptsize, text=InkSec, align=center, text width=4.4cm},
  dn/.style={-{Stealth[length=2.6mm]}, line width=1.2pt, BackOff},
  head/.style={font=\small\bfseries, align=center, text width=4.6cm},
]
\def\ca{4.2}  \def\cb{10.0}            
\def\yA{0} \def\yB{-2.55} \def\yC{-5.1} \def\yD{-7.65} \def\yE{-10.2}

\foreach \y/\l/\s in {\yA/S4/interactive object, \yB/S3/fundamental geometry,
                      \yC/S2/contextual geometry, \yD/S1/background, \yE/S0/context tag} {
  \node[lvl] at (1.55,\y+0.15) {\l};
  \node[sub, anchor=east] at (1.55,\y-0.3) {\s};
  \draw[GridLine, line width=0.4pt] (1.7,\y+1.15) -- (12.6,\y+1.15);
}

\node[head] at (\ca,1.75) {\fbox{Played tennis}\\[1pt]{\scriptsize\normalfont\textcolor{InkSec}{S4.1, strong place-type prior}}};
\node[head] at (\cb,1.75) {\fbox{Drove my VW Polo}\\[2pt]{\scriptsize\normalfont\textcolor{InkSec}{S4.2, no place-type prior}}};

\node[cell, fill=SeqDark!12] (a4) at (\ca,\yA) {};
\begin{scope}[shift={(\ca-0.35,\yA+0.1)}, rotate=-35]
  \draw[InkSec, line width=1.6pt] (0,-0.3) -- (0,-0.95);
  \draw[InkSec, line width=1pt, fill=white] (0,0.12) ellipse (0.36 and 0.48);
  \foreach \x in {-0.2,-0.1,0,0.1,0.2} \draw[GridLine!40!InkMuted, line width=0.3pt] (\x,-0.3) -- (\x,0.55);
  \foreach \y in {-0.15,0,0.15,0.3} \draw[GridLine!40!InkMuted, line width=0.3pt] (-0.3,\y) -- (0.3,\y);
\end{scope}
\fill[BallYellow] (\ca+0.75,\yA+0.35) circle (0.17);
\draw[white, line width=0.5pt] (\ca+0.62,\yA+0.42) arc (150:250:0.14);

\node[cell, fill=SeqLight!25] (a3) at (\ca,\yB) {};
\begin{scope}[shift={(\ca,\yB)}]
  \fill[CourtOut] (-1.95,-0.82) -- (1.95,-0.82) -- (1.25,0.72) -- (-1.25,0.72) -- cycle;
  \fill[CourtGreen] (-1.6,-0.7) -- (1.6,-0.7) -- (1.0,0.6) -- (-1.0,0.6) -- cycle;
  \draw[white, line width=0.7pt] (-1.6,-0.7) -- (1.6,-0.7) -- (1.0,0.6) -- (-1.0,0.6) -- cycle;
  \draw[white, line width=0.5pt] (-1.3,-0.7) -- (-0.8,0.6) (1.3,-0.7) -- (0.8,0.6);
  \draw[white, line width=0.5pt] (-1.15,-0.32) -- (1.15,-0.32) (-0.9,0.28) -- (0.9,0.28);
  \draw[white, line width=0.5pt] (0,-0.32) -- (0,0.28);
  \fill[InkMain!70, opacity=0.55] (-1.42,-0.04) rectangle (1.42,0.14);
  \draw[white, line width=0.6pt] (-1.42,0.14) -- (1.42,0.14);
  \draw[InkMain, line width=0.9pt] (-1.42,-0.06) -- (-1.42,0.16) (1.42,-0.06) -- (1.42,0.16);
\end{scope}

\node[cell, fill=SeqPale!70] (a2) at (\ca,\yC) {};
\begin{scope}[shift={(\ca,\yC)}]
  \fill[SeqPale!40!white] (-2.2,-0.05) rectangle (2.2,0.85);
  \fill[ZeroCell!70!CourtOut] (-2.2,-0.95) rectangle (2.2,-0.05);
  \draw[InkMuted, line width=0.4pt] (-2.2,-0.05) -- (2.2,-0.05);
  \fill[CourtOut!80!white] (-0.95,-0.05) rectangle (0.95,0.32);
  \fill[CourtGreen!55!white] (-0.75,-0.02) -- (0.75,-0.02) -- (0.55,0.27) -- (-0.55,0.27) -- cycle;
  \draw[white, line width=0.3pt] (-0.75,-0.02) -- (0.75,-0.02) -- (0.55,0.27) -- (-0.55,0.27) -- cycle (-0.65,0.12) -- (0.65,0.12);
  \draw[InkMuted, line width=0.35pt, dashed] (-1.0,-0.08) rectangle (1.0,0.36);
  \node[font=\tiny\itshape, text=InkSec] at (0,-0.42) {flat texture, far away};
\end{scope}

\node[cell, fill=SeqPale!45] (a1) at (\ca,\yD) {};
\begin{scope}[shift={(\ca,\yD)}]
  \shade[top color=SeqLight!70, bottom color=SeqPale!40!white, rounded corners=2pt] (-2.2,-0.05) rectangle (2.2,0.88);
  \fill[ZeroCell!80!CourtOut, rounded corners=2pt] (-2.2,-0.88) rectangle (2.2,-0.05);
  \draw[InkMuted, line width=0.4pt] (-2.2,-0.05) -- (2.2,-0.05);
  \node[font=\tiny\itshape, text=InkSec] at (0,-0.45) {generic outdoor sky and ground};
\end{scope}

\node[empty, draw=GridLine] (a0) at (\ca,\yE) {};
\node[capt, text=InkMuted] at (\ca,\yE) {\itshape not reached: spatial context\\ survives at every level above};

\foreach \u/\l/\t in {a4/a3/{place-type prior: a tennis court},
                      a3/a2/{layout too uncertain to build},
                      a2/a1/{court detail too uncertain}} {
  \draw[dn] ($(\u.south)+(0,-0.03)$) -- ($(\l.north)+(0,0.03)$)
    node[midway, right, font=\scriptsize, text=BackOff, xshift=2pt] {\t};
}

\node[cell, fill=SeqDeep!14] (b4) at (\cb,\yA) {};
\begin{scope}[shift={(\cb,\yA-0.2)}]
  \fill[CarRed] (-1.25,-0.15) -- (1.25,-0.15) -- (1.3,0.25) -- (0.75,0.32) -- (0.45,0.68) -- (-0.55,0.68) -- (-0.85,0.32) -- (-1.3,0.25) -- cycle;
  \fill[SeqPale] (-0.48,0.36) -- (-0.32,0.6) -- (-0.02,0.6) -- (-0.02,0.36) -- cycle;
  \fill[SeqPale] (0.06,0.36) -- (0.06,0.6) -- (0.38,0.6) -- (0.58,0.36) -- cycle;
  \fill[TyreGrey] (-0.75,-0.17) circle (0.24) (0.75,-0.17) circle (0.24);
  \fill[GridLine] (-0.75,-0.17) circle (0.1) (0.75,-0.17) circle (0.1);
\end{scope}

\foreach \n/\y in {b3/\yB, b2/\yC, b1/\yD} {
  \node[empty] (\n) at (\cb,\y) {};
}
\node[capt] at (\cb,\yB) {\textbf{\textcolor{BackOff}{?}}\enspace where was it driven?\\no road, town or route given};
\node[capt] at (\cb,\yC) {\textbf{\textcolor{BackOff}{?}}\enspace no place-type to\\ render in the distance};
\node[capt] at (\cb,\yD) {\textbf{\textcolor{BackOff}{?}}\enspace no surround or\\ era to set as a backdrop};

\node[cell, fill=ZeroCell, dashed] (b0) at (\cb,\yE) {};
\node[capt, text=InkMain] at (\cb,\yE) {\fbox{\scriptsize Drove my VW Polo}\\[2pt]\scriptsize retained as context, not built};

\draw[dn, dashed, rounded corners=6pt] ($(b4.east)+(0.05,0)$) -- ++(0.45,0) |- ($(b0.east)+(0.05,0)$)
  node[pos=0.25, right, font=\scriptsize, text=BackOff, align=left, xshift=1pt] {if the object\\ itself cannot\\ be built:\\ direct to S0};

\node[font=\scriptsize\itshape, text=InkSec, align=center] at (7.1,-11.75)
  {Both codes sit at S4, but only one carries enough spatial context to be rendered as scenery.\\
   Solid arrows: step-wise downgrade. Dashed: direct downgrade, bypassing S3--S1.};
\end{tikzpicture}
}
\caption{Downgrading S4 codes. A code with a strong place-type prior (left) can be
rendered at progressively more abstract levels; a code without one (right) has no
spatial context to fall back on, and is retained as S0 context if the object itself
cannot be built. S4 codes are therefore not always less abstract than S3.}
\label{fig:s4downgrade}
\end{figure}

\subsubsection{Underspecified Semantics \& Underspecified Scene Referents (USRs)}

\label{sec:underspecsemantics}

\noindent S4.2 \fbox{Drove my VW Polo car} does afford a detailed car scene artefact, but little else. Such a code does not possess the same inherent ability to be downgraded as a sporting action, for instance, playing tennis. This is because such a sporting action holds a strong place-type prior, for instance, a tennis court. We may have the context of driving a car, but we do not have affordances defined as to where, or when it was driven, nor any other necessary context to derive the prospective scene artefact's other affordances, such as further spatial context.

This is underpinned by the theory of underspecified semantics, where this promoted code exists at a higher level down to being ``one `underspecified' representation which in a sense represents all its complete specifications and then use whatever information is available to further specify the result'' \cite{muskens_underspecified_2000}. We refer to each of these underspecified artefacts as an `Underspecified Scene Referent' (USR). 

This is as we wish to construct the scene together where possible, and flattening the scene artefacts into individual objects is, therefore, in no way constructive. This aims to ensure the retention of the baseline context of the original cohesive unit. Including USRs will therefore maintain ecological integrity of the scenes, keeping our intervention to a minimal level. This therefore allows us to retain as much context for the prospective scene as possible from these codes, even if we are not capable of going further in instantiating these USRs. This means we will upgrade an object to S3 and S4, even when the code itself may imply it should be mapped to a more abstract category; the upgrade records the interactions the unit contains, and does not make the referent itself instantiable. \newline

\noindent For example:

\providecommand{\lchip}[3]{{\setlength{\fboxsep}{1.4pt}\fcolorbox{GridLine!40!InkMuted}{#1}{\textcolor{#2}{\scriptsize\bfseries\strut #3}}}}
\providecommand{\rS}{\lchip{ZeroCell}{InkSec}{S0}}
\providecommand{\rA}{\lchip{SeqPale!45}{InkMain}{S1}}
\providecommand{\rB}{\lchip{SeqPale}{InkMain}{S2}}
\providecommand{\rC}{\lchip{SeqLight!55}{InkMain}{S3}}
\providecommand{\rD}{\lchip{SeqDark}{white}{S4.1}}
\providecommand{\code}[1]{{\setlength{\fboxsep}{1.6pt}\fbox{\scriptsize #1}}}
\providecommand{\hcode}[1]{{\setlength{\fboxsep}{1.6pt}\setlength{\fboxrule}{1.1pt}\fcolorbox{SeqDark}{UpPale}{\scriptsize #1}}}
\providecommand{\xcode}[1]{{\setlength{\fboxsep}{1.6pt}\setlength{\fboxrule}{1.1pt}\fcolorbox{BackOff}{BackPale}{\scriptsize #1}}}
\definecolor{FieldGreen}{RGB}{150,182,120}
\definecolor{HillGreen}{RGB}{176,198,150}
\definecolor{BarnRed}{RGB}{160,70,58}
\definecolor{HorseBrown}{RGB}{122,84,56}
\definecolor{OldSkin}{RGB}{226,186,150}
\definecolor{PoolGreen}{RGB}{70,130,90}
\tikzset{
  tnode/.style={anchor=west, inner sep=1pt, font=\scriptsize},
  tline/.style={InkMuted, line width=0.5pt},
  outok/.style={rounded corners=3pt, draw=SeqDark, line width=0.8pt, fill=UpPale, align=flush left, inner sep=5pt, font=\scriptsize},
  okarr/.style={-{Stealth[length=2.8mm]}, SeqDark, line width=1.2pt},
  noarr/.style={-{Stealth[length=2.8mm]}, BackOff, line width=1.2pt, dashed},
  okframe/.style={rounded corners=5pt, line width=1.2pt, draw=SeqDark},
  noframe/.style={rounded corners=5pt, line width=1.2pt, draw=BackOff, dashed},
  vlab/.style={font=\small\bfseries, anchor=south west, inner sep=1pt},
  vnote/.style={font=\scriptsize, text=InkSec, align=left, anchor=north west, inner sep=1pt},
  horse/.pic={
    \fill[HorseBrown] (0,0.5) ellipse (0.55 and 0.24);
    \fill[HorseBrown] (0.35,0.55) -- (0.62,1.02) -- (0.8,0.96) -- (0.55,0.45) -- cycle;
    \fill[HorseBrown, rotate around={-28:(0.86,0.98)}] (0.86,0.98) ellipse (0.22 and 0.1);
    \draw[HorseBrown, line width=1.6pt] (-0.38,0.35) -- (-0.42,0) (-0.2,0.32) -- (-0.18,0) (0.25,0.32) -- (0.22,0) (0.42,0.35) -- (0.46,0);
    \draw[HorseBrown!70!black, line width=1.2pt] (-0.54,0.55) .. controls (-0.75,0.45) .. (-0.72,0.18);
  },
  riders/.pic={
    \pic {horse};
    \fill[SeqDeep] (-0.28,0.68) -- (-0.12,0.68) -- (-0.15,1.05) -- (-0.25,1.05) -- cycle;
    \fill[OldSkin] (-0.2,1.15) circle (0.1);
    \fill[BarnRed!80] (0.0,0.7) -- (0.16,0.7) -- (0.13,1.02) -- (0.03,1.02) -- cycle;
    \fill[OldSkin] (0.08,1.12) circle (0.09);
    \draw[SeqDeep, line width=1.2pt] (-0.2,0.7) -- (-0.15,0.42);
    \draw[BarnRed!80, line width=1.2pt] (0.08,0.7) -- (0.13,0.42);
  },
  cow/.pic={
    \fill[white, draw=InkMuted, line width=0.3pt] (0,0.22) ellipse (0.26 and 0.13);
    \fill[InkMain] (-0.08,0.26) circle (0.05) (0.1,0.18) circle (0.04);
    \fill[white, draw=InkMuted, line width=0.3pt] (0.3,0.28) ellipse (0.08 and 0.06);
    \draw[InkMuted, line width=0.8pt] (-0.15,0.12) -- (-0.15,0) (0.15,0.12) -- (0.15,0);
  },
  hen/.pic={\fill[ZeroCell!60!BarnRed] (0,0.06) ellipse (0.07 and 0.05); \fill[BarnRed] (0.06,0.11) circle (0.025);},
  tractor/.pic={
    \fill[BarnRed] (0,0.25) rectangle (1.0,0.65); \fill[BarnRed] (0.55,0.65) rectangle (0.95,1.05);
    \fill[SeqPale] (0.62,0.7) rectangle (0.88,0.98);
    \fill[InkMain!80] (0.2,0.22) circle (0.24) (0.92,0.18) circle (0.17);
  },
  house/.pic={
    \fill[ZeroCell] (0,0) rectangle (1.6,0.9); \fill[BarnRed] (-0.12,0.9) -- (0.8,1.4) -- (1.72,0.9) -- cycle;
    \fill[SeqDeep!70] (0.62,0) rectangle (0.98,0.5); \fill[SeqPale] (0.18,0.45) rectangle (0.48,0.7) (1.12,0.45) rectangle (1.42,0.7);
  },
  person/.pic={
    \fill[InkMuted] (0,0.62) circle (0.11);
    \fill[InkMuted, rounded corners=2pt] (-0.12,0) rectangle (0.12,0.48);
  },
  aircon/.pic={
    \fill[white, draw=InkMuted, line width=0.5pt, rounded corners=1.5pt] (0,0) rectangle (1.2,0.42);
    \foreach \v in {0.1,0.18,0.26} \draw[InkMuted, line width=0.3pt] (0.12,\v) -- (1.08,\v);
    \foreach \x in {0.25,0.6,0.95} \draw[SeqLight, line width=0.7pt] (\x,-0.08) .. controls (\x+0.08,-0.22) and (\x-0.08,-0.32) .. (\x,-0.46);
  },
  pooltable/.pic={
    \fill[PoolGreen, draw=OldSeat, line width=1.2pt] (0,0.3) rectangle (0.9,0.55);
    \draw[OldSeat, line width=1pt] (0.08,0.3) -- (0.08,0) (0.82,0.3) -- (0.82,0);
  },
}
\definecolor{PitchGreen}{RGB}{112,162,96}
\providecommand{\itag}{{\setlength{\fboxsep}{1.6pt}\setlength{\fboxrule}{1.1pt}\fcolorbox{SeqDark}{UpPale}{\scriptsize\bfseries\itshape\color{SeqDeep}(Interactions)}}}
\tikzset{
  kid/.pic={
    \fill[OldSkin] (0,0.78) circle (0.13);
    \fill[\pgfkeysvalueof{/tikz/kidcol}, rounded corners=2pt] (-0.14,0.32) rectangle (0.14,0.64);
    \draw[InkSec, line width=1.3pt] (-0.06,0.32) -- (-0.12,0) (0.06,0.32) -- (0.14,0.02);
  },
  kidcol/.initial=SeqDark,
  ball/.pic={\fill[white, draw=InkMain, line width=0.4pt] (0,0.1) circle (0.1); \fill[InkMain] (0,0.1) circle (0.035);},
}
\begin{figure}[H]
\centering
\resizebox{\linewidth}{!}{%
\begin{tikzpicture}
\def\dy{0.55}
\node[tnode] (p) at (0,0) {\rS\,{\scriptsize$\rightarrow$}\,\rD};
\node[tnode, anchor=west] (ptag) at ($(p.east)+(0.12,0)$) {\itag};
\node[tnode, anchor=west] (pcode) at ($(ptag.east)+(0.06,0)$) {\code{Friend called [redacted]}};
\node[anchor=south west, font=\scriptsize, text=SeqDeep, align=left, inner sep=1pt] (tagnote) at (3.9,0.32)
  {\textbf{+ tag added:} the highlighted child\\affords an interaction with the friend};
\draw[-{Stealth[length=2mm]}, SeqDark, line width=0.8pt] (tagnote.west) to[out=180, in=60] (ptag.north);
\foreach \i/\t in {
  1/{\rS\ \code{No recollection of specific age; just childhood}},
  2/{\rD\ \hcode{Played football alongside [redacted]}},
  3/{\rS\ \code{Recalls sneaking out of school with [redacted]}},
  4/{\rS\ \code{Remains a friend to this day}}} {
  \node[tnode] (c\i) at (0.6,-\i*\dy) {\t};
  \draw[tline] (0.27,-\i*\dy) -- (0.58,-\i*\dy);
}
\draw[tline] (0.27,-0.2) -- (0.27,-4*\dy);

\node[outok, anchor=north west, text width=4.75cm] at (9.15,1.2) {
  \setlength{\lineskiplimit}{2.5pt}\setlength{\lineskip}{3pt}
  {\normalsize\bfseries\color{SeqDeep} Underspecified scene referent}\\[4pt]
  \textbf{1\enspace Parent alone:} a person, with no place, object or action: \rS.\\[4pt]
  \textbf{2\enspace A child affords an interaction:}\\[2.5pt]
  \hcode{Played football alongside [redacted]}\\[4pt]
  \textbf{3\enspace Tag added:} the parent is tagged \itag, conditionally promoting the unit to \rD\ while the friend stays its referent.};

\def\sc{0.714} \def\sy{-7.2}
\def\xa{0} \def\xb{4.8} \def\xc{9.6}

\begin{scope}[shift={(\xa,\sy)}, scale=\sc]
  \fill[ZeroCell, rounded corners=5pt] (0,0) rectangle (6.3,4.2);
  \draw[noframe] (0,0) rectangle (6.3,4.2);
\end{scope}
\node[align=center, font=\scriptsize, text width=4.1cm] at (\xa+3.15*\sc,\sy+2.1*\sc) {
  \rS\\[3pt]\code{Friend called [redacted]}\\[5pt]
  {\color{BackOff}\itshape Where? Doing what?}\\{\color{InkSec}a person, with nothing to build}};
\node[vlab, text=BackOff] at (\xa,\sy+4.2*\sc+0.05) {$\times$\ Parent read alone: \rS};
\node[vnote, text width=4.45cm] at (\xa,\sy-0.07) {The friendship stays as context only; nothing is built.};

\begin{scope}[shift={(\xb,\sy)}, scale=\sc]
  \begin{scope}
    \clip[rounded corners=5pt] (0,0) rectangle (6.3,4.2);
    \shade[top color=SeqLight!60, bottom color=SeqPale!50!white] (0,0) rectangle (6.3,4.2);
    \fill[PitchGreen] (0,0) rectangle (6.3,2.3);
    \draw[white, line width=0.8pt] (0.3,0.25) -- (6.0,0.25) -- (5.3,2.15) -- (1.0,2.15) -- cycle;
    \draw[white, line width=0.6pt] (3.15,0.25) -- (3.15,2.15);
    \draw[white, line width=0.6pt] (3.15,1.2) ellipse (0.55 and 0.28);
    \draw[white, line width=1.2pt] (4.85,2.15) -- (4.85,2.75) -- (5.65,2.75) -- (5.65,2.15);
    \pic[scale=1.25, kidcol=SeqDark] at (2.2,0.55) {kid};
    \pic[scale=1.25, kidcol=BarnRed!85] at (3.9,0.75) {kid};
    \pic[scale=1.3] at (3.05,0.5) {ball};
  \end{scope}
  \draw[okframe] (0,0) rectangle (6.3,4.2);
  \draw[SeqDark, dashed, line width=0.9pt, rounded corners=3pt] (1.7,0.3) rectangle (4.5,2.15);
\end{scope}
\node[font=\tiny\bfseries, inner sep=1pt, anchor=south east] at (\xb+6.2*\sc,\sy+0.12*\sc) {\rD};
\node[font=\tiny, text=InkSec, fill=white, inner sep=1pt, rounded corners=1pt, anchor=south] at (\xb+3.9*\sc,\sy+2.25*\sc) {the friend};
\node[vlab, text=SeqDeep] at (\xb,\sy+4.2*\sc+0.05) {\checkmark\ USR + \itag: \rD};
\node[vnote, text width=4.45cm] at (\xb,\sy-0.07) {Playing football \emph{with the friend}: the referent stays the subject, and the S0 children keep their meaning.};

\begin{scope}[shift={(\xc,\sy)}, scale=\sc]
  \begin{scope}
    \clip[rounded corners=5pt] (0,0) rectangle (6.3,4.2);
    \shade[top color=SeqLight!60, bottom color=SeqPale!50!white] (0,0) rectangle (6.3,4.2);
    \fill[PitchGreen] (0,0) rectangle (6.3,2.3);
    \draw[white, line width=0.8pt] (0.3,0.25) -- (6.0,0.25) -- (5.3,2.15) -- (1.0,2.15) -- cycle;
    \draw[white, line width=0.6pt] (3.15,0.25) -- (3.15,2.15);
    \draw[white, line width=0.6pt] (3.15,1.2) ellipse (0.55 and 0.28);
    \draw[white, line width=1.2pt] (4.85,2.15) -- (4.85,2.75) -- (5.65,2.75) -- (5.65,2.15);
    \foreach \x/\y in {1.3/0.6, 2.2/1.1, 3.9/0.55, 4.6/1.15, 2.9/1.55} \pic[scale=0.95, kidcol=InkMuted] at (\x,\y) {kid};
    \pic[scale=1.2] at (3.15,0.45) {ball};
  \end{scope}
  \draw[noframe] (0,0) rectangle (6.3,4.2);
\end{scope}
\node[font=\tiny, text=InkSec, fill=white, inner sep=1pt, rounded corners=1pt, anchor=north] at (\xc+3.15*\sc,\sy+4.0*\sc) {which one is the friend?};
\node[vlab, text=BackOff] at (\xc,\sy+4.2*\sc+0.05) {$\times$\ Inverted hierarchy};
\node[vnote, text width=4.6cm] at (\xc,\sy-0.07) {Football becomes the parent, so the memory becomes a game; the friend is one player among many, and the friendship's codes no longer attach:\\[1pt]
  {\color{InkMuted}\st{Still a friend}\enspace\st{Sneaking out}}};

\draw[decorate, decoration={brace, amplitude=6pt, mirror}, SeqDark, line width=0.9pt] (0,-4*\dy-0.3) -- (8.5,-4*\dy-0.3);
\draw[okarr] (4.25,-4*\dy-0.62) to[out=-90, in=90] (\xb+3.15*\sc,\sy+4.2*\sc+0.5);
\draw[noarr] (p.west) -- ++(-0.35,0) |- (\xa+1.2,\sy+4.2*\sc+0.65) -- (\xa+1.2,\sy+4.2*\sc+0.5);
\draw[noarr, rounded corners=6pt] (c2.east) -- ++(0.6,0) |- (\xc+5.6*\sc,-3.5) -- (\xc+5.6*\sc,\sy+4.2*\sc+0.02);
\end{tikzpicture}%
}
\caption{An underspecified scene referent (USR). Read alone, the parent names a person
but no place, object or action, so supports only S0 (left). Retained as a USR, the
referent stays the parent; because a child code affords an interaction, the parent is
tagged \emph{(Interactions)}, conditionally promoting the unit to S4.1 (centre).
Inverting the hierarchy, with football as the parent, recasts the memory as a game in
which the friend is one player among many, and the friendship's other codes no longer
attach (right). Scenes are illustrative renderings.}
\label{fig:usr}
\end{figure}
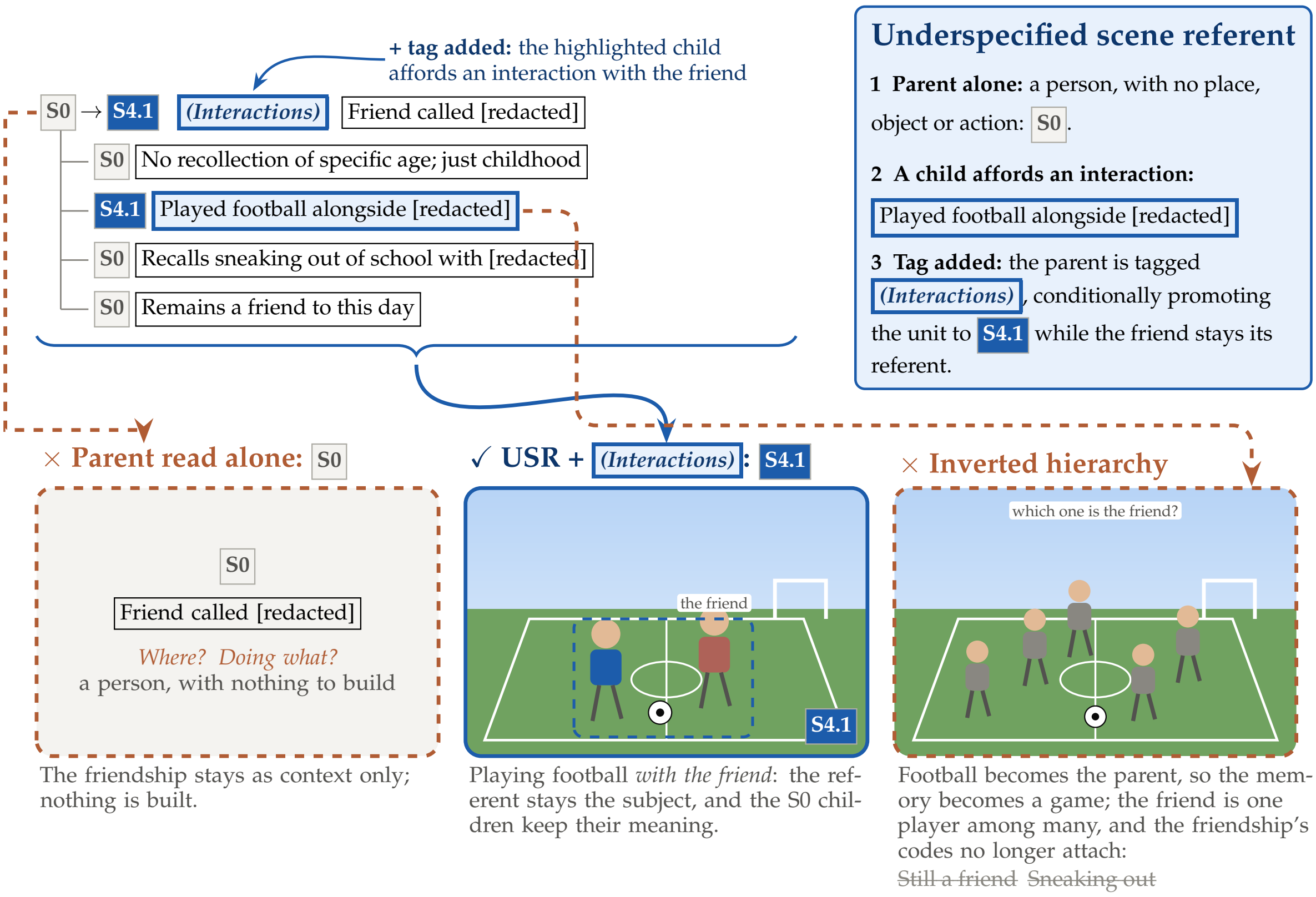

S0 \fbox{Friend called [redacted]} would, on the face of it, be an S0 code. This is as the base code possesses little to no context in how to afford the abstract artefact of a person as an instantiable scene artefact.

\noindent \textbf{Nuance statement:} These levels are guiding heuristics rather than hard rules; coders exercise judgement, document rationale, and prefer under-specification over confabulation.\newline 

\noindent As aforementioned, this code would be mapped to S0, but its constituent child codes allow it to be promoted. We denote this conditional promotion by tagging it with an \fbox{\textit{(Interactions)}} annotation on the specific code being conditionally promoted, indicating that we do not necessarily have sufficient context to instantiate \fbox{`Friend called [redacted]'} alone as an S4.1/S4.2 scene artefact; a caveat of the narrative cohesive units.  They serve as containers, retaining the codes under one larger grouping. \newline

\noindent Although one could invert the coding to, for instance, make \newline 

\fbox{`Played football alongside [redacted]'} \newline 

\noindent the higher level parent code, and the other codes the child codes, we then lose other context, and the crux of the codes' meanings. This is as much of this overlying meaning is defined, and in turn afforded, by the parent code. The child code hierarchy defined by the other child codes also affords the overall code. This subsequently would disrupt the phenomenological nature as to how this series was coded in the first place if we were to invert it. \newline

\subsubsection{Iterative Nature of the LREF Questioning \& Analysis Process}
\label{sec:iterative}

\noindent We also must understand, we are not coding this in a manner where we are stating that the composition of these codes is thereafter permanently fixed, and that there will be no further elucidation. The LREF questioning process and analysis process is iterative, and subsequently, we can follow up where there are definitive gaps, in order to allow the scene artefacts to elucidate further clarity as we derive additional insights.

\subsubsection{Worked Example Employing `The Abstraction Hierarchy'}

\noindent Figure~\ref{fig:workedexample} works through two example excerpts, from coding to S-Level mapping.

\definecolor{CourtGreen}{RGB}{96,146,104}
\definecolor{CourtOut}{RGB}{140,176,128}
\definecolor{BallYellow}{RGB}{214,224,70}
\definecolor{CityGrey}{RGB}{150,156,166}
\definecolor{Stone}{RGB}{204,188,146}
\definecolor{StoneDark}{RGB}{150,132,92}
\definecolor{Slate}{RGB}{88,98,110}
\definecolor{River}{RGB}{150,190,225}
\providecommand{\wcode}[1]{{\setlength{\fboxsep}{1.6pt}\fbox{\scriptsize #1}}}
\providecommand{\kw}[2]{{\setlength{\fboxsep}{1pt}\colorbox{UpPale}{\upshape\bfseries\color{SeqDeep}#1}}\textsuperscript{\tiny\upshape\bfseries\color{SeqDark}#2}}
\providecommand{\cnum}[1]{\tikz[baseline=(n.base)]\node[circle, fill=SeqDark, text=white, font=\tiny\bfseries, inner sep=0pt, minimum size=3.3mm](n){#1};}
\providecommand{\cnumx}[1]{\tikz[baseline=(n.base)]\node[circle, draw=BackOff, dashed, fill=white, text=BackOff, font=\tiny\bfseries, inner sep=0pt, minimum size=3.3mm](n){#1};}
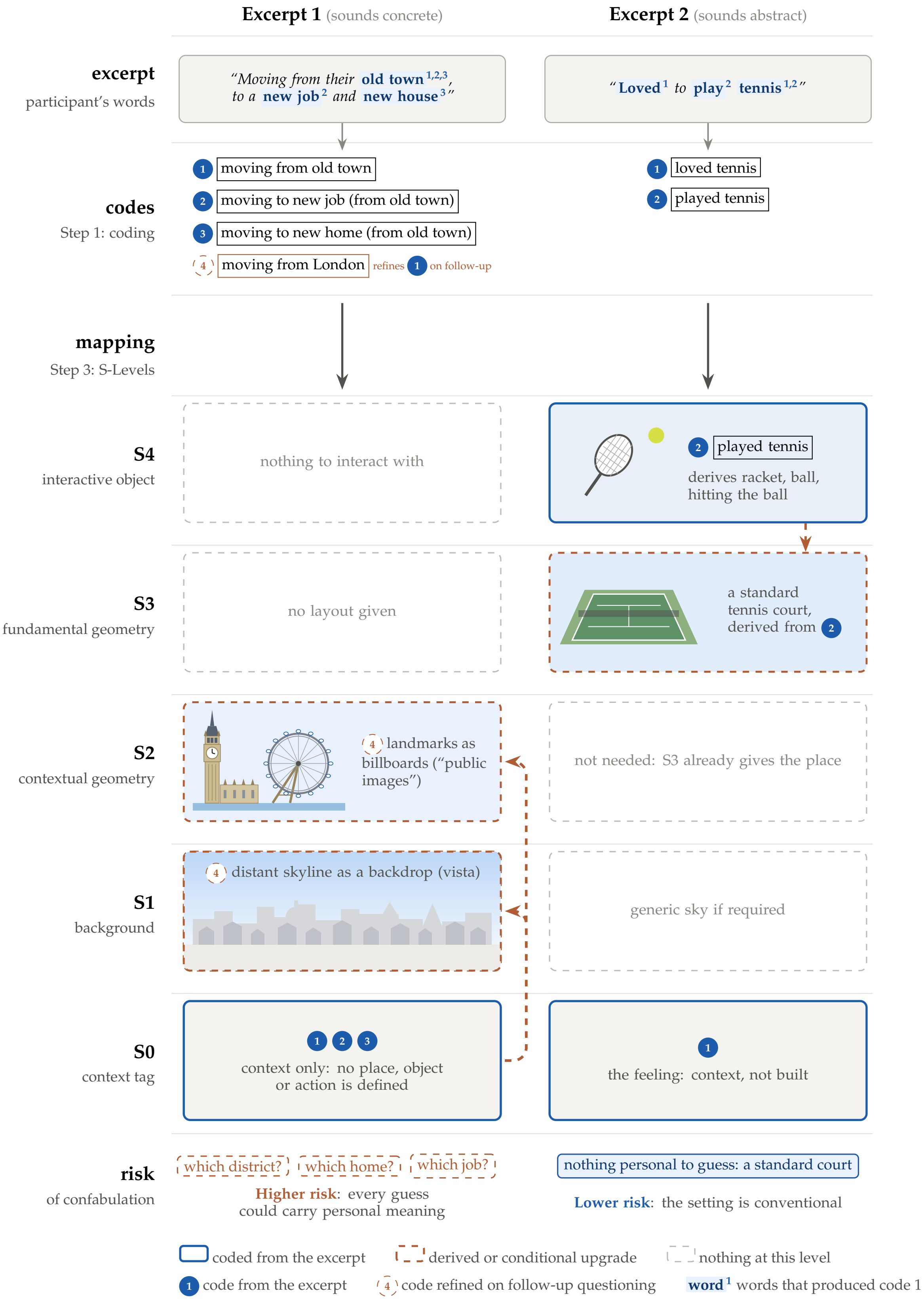
\begin{figure}[H]
\centering
\resizebox{\linewidth}{!}{%
\begin{tikzpicture}[
  font=\small,
  cell/.style={rounded corners=3pt, draw=GridLine!40!InkMuted, line width=0.6pt,
               minimum width=5.2cm, minimum height=1.95cm},
  coded/.style={cell, draw=SeqDark, line width=1pt},
  derived/.style={cell, dashed, draw=BackOff, line width=0.9pt},
  empty/.style={cell, dashed, draw=GridLine!60!InkMuted, fill=white},
  lvl/.style={anchor=east, font=\small\bfseries, align=right},
  sub/.style={font=\scriptsize, text=InkSec, align=right},
  txt/.style={font=\scriptsize, text=InkSec, align=center, text width=4.8cm, execute at begin node={\hyphenpenalty=10000}},
  head/.style={font=\small, align=center, text width=5.4cm},
  up/.style={-{Stealth[length=2.6mm]}, line width=1.2pt, BackOff, dashed},
  meter/.style={rounded corners=2pt, minimum height=0.32cm, inner sep=0pt},
]
\def\ca{4.6}  \def\cb{10.6}
\def\yA{0} \def\yB{-2.45} \def\yC{-4.9} \def\yD{-7.35} \def\yE{-9.8}

\foreach \y/\l/\s in {\yA/S4/interactive object, \yB/S3/fundamental geometry,
                      \yC/S2/contextual geometry, \yD/S1/background, \yE/S0/context tag} {
  \node[lvl] at (1.65,\y+0.15) {\l};
  \node[sub, anchor=east] at (1.65,\y-0.3) {\s};
  \draw[GridLine, line width=0.4pt] (1.8,\y+1.1) -- (13.3,\y+1.1);
}

\foreach \y/\l/\s in {6.2/excerpt/participant's words, 4.05/codes/Step 1: coding} {
  \node[lvl] at (1.65,\y+0.15) {\l};
  \node[sub, anchor=east] at (1.65,\y-0.3) {\s};
}
\node[lvl] at (1.65,1.95) {mapping};
\node[sub, anchor=east] at (1.65,1.5) {Step 3: S-Levels};
\draw[GridLine, line width=0.4pt] (1.8,7.0) -- (13.3,7.0);
\draw[GridLine, line width=0.4pt] (1.8,5.25) -- (13.3,5.25);
\draw[GridLine, line width=0.4pt] (1.8,2.75) -- (13.3,2.75);
\node[font=\small\bfseries, anchor=south] at (\ca,7.05) {Excerpt 1 {\normalfont\scriptsize\color{InkMuted}(sounds concrete)}};
\node[font=\small\bfseries, anchor=south] at (\cb,7.05) {Excerpt 2 {\normalfont\scriptsize\color{InkMuted}(sounds abstract)}};

\node[rounded corners=3pt, fill=ZeroCell, draw=GridLine!40!InkMuted, line width=0.5pt, text width=5.0cm,
      align=center, font=\scriptsize\itshape, inner sep=5pt, minimum height=1.1cm] (q1) at (\ca,6.13)
  {``Moving from their \kw{old town}{1,2,3}, to a \kw{new job}{2} and \kw{new house}{3}''};
\node[anchor=north, align=left, font=\scriptsize, inner sep=1pt] (k1) at (\ca,5.05) {%
  \cnum{1}\ \wcode{moving from old town}\\[3pt]
  \cnum{2}\ \wcode{moving to new job (from old town)}\\[3pt]
  \cnum{3}\ \wcode{moving to new home (from old town)}\\[3pt]
  \cnumx{4}\ {\setlength{\fboxsep}{1.6pt}\fcolorbox{BackOff}{white}{\scriptsize moving from London}}\ {\tiny\color{BackOff}refines \cnum{1} on follow-up}};
\draw[-{Stealth[length=2mm]}, InkMuted, line width=0.7pt] (q1.south) -- (\ca,5.12);

\node[rounded corners=3pt, fill=ZeroCell, draw=GridLine!40!InkMuted, line width=0.5pt, text width=5.0cm,
      align=center, font=\scriptsize\itshape, inner sep=5pt, minimum height=1.1cm] (q2) at (\cb,6.13)
  {``\kw{Loved}{1} to \kw{play}{2} \kw{tennis}{1,2}''};
\node[anchor=north, align=left, font=\scriptsize, inner sep=1pt] (k2) at (\cb,5.05) {%
  \cnum{1}\ \wcode{loved tennis}\\[3pt]
  \cnum{2}\ \wcode{played tennis}};
\draw[-{Stealth[length=2mm]}, InkMuted, line width=0.7pt] (q2.south) -- (\cb,5.12);

\foreach \x in {\ca,\cb} \draw[-{Stealth[length=2.6mm]}, InkSec, line width=1pt] (\x,2.62) -- (\x,1.2);

\node[empty] at (\ca,\yA) {}; \node[txt] at (\ca,\yA) {\textcolor{InkMuted}{nothing to interact with}};
\node[empty] at (\ca,\yB) {}; \node[txt] at (\ca,\yB) {\textcolor{InkMuted}{no layout given}};
\node[derived, fill=UpPale] (a2) at (\ca,\yC) {};
\fill[River] (\ca-2.45,\yC-0.8) rectangle (\ca+0.05,\yC-0.68);
\begin{scope}[shift={(\ca-2.25,\yC-0.68)}, scale=0.68]
  \fill[Stone, draw=StoneDark, line width=0.3pt] (0,0) rectangle (0.34,1.0);
  \foreach \x in {0.085,0.17,0.255} \draw[StoneDark, line width=0.25pt] (\x,0.06) -- (\x,0.94);
  \fill[Stone, draw=StoneDark, line width=0.3pt] (-0.03,1.0) rectangle (0.37,1.42);
  \fill[white, draw=StoneDark, line width=0.4pt] (0.17,1.21) circle (0.14);
  \draw[InkMain, line width=0.4pt] (0.17,1.21) -- (0.17,1.31) (0.17,1.21) -- (0.24,1.19);
  \fill[Stone, draw=StoneDark, line width=0.3pt] (0,1.42) rectangle (0.34,1.62);
  \foreach \x in {0.05,0.14,0.23} \fill[Slate] (\x,1.46) rectangle ++(0.06,0.12);
  \fill[Slate] (0,1.62) -- (0.34,1.62) -- (0.27,1.86) -- (0.07,1.86) -- cycle;
  \fill[Slate] (0.12,1.86) -- (0.22,1.86) -- (0.17,2.25) -- cycle;
  \fill[StoneDark] (-0.03,1.62) -- (0.01,1.76) -- (0.05,1.62) -- cycle (0.29,1.62) -- (0.33,1.76) -- (0.37,1.62) -- cycle;
\end{scope}
\begin{scope}[shift={(\ca-2.0,\yC-0.68)}]
  \fill[Stone!85, draw=StoneDark, line width=0.25pt] (0,0) rectangle (0.62,0.3);
  \foreach \x in {0.05,0.2,0.35,0.5} {\fill[StoneDark] (\x,0.3) -- (\x+0.03,0.4) -- (\x+0.06,0.3) -- cycle; \fill[Slate!70] (\x+0.01,0.08) rectangle ++(0.04,0.13);}
\end{scope}
\begin{scope}[shift={(\ca-0.72,\yC-0.03)}, scale=0.68]
  \draw[StoneDark, line width=1.1pt] (0,0) -- (-0.62,-0.95) (0,0) -- (-0.2,-0.95);
  \draw[StoneDark, line width=0.5pt] (-0.5,-0.76) -- (-0.17,-0.76);
  \foreach \a in {0,22.5,...,337.5} \draw[CityGrey, line width=0.25pt] (0,0) -- (\a:0.72);
  \draw[CityGrey!80!InkMain, line width=0.9pt] (0,0) circle (0.72);
  \draw[CityGrey, line width=0.4pt] (0,0) circle (0.66);
  \foreach \a in {0,22.5,...,337.5} \fill[white, draw=SeqDark, line width=0.3pt] (\a:0.78) ellipse (0.055 and 0.04);
  \fill[InkSec] (0,0) circle (0.06);
\end{scope}
\node[txt, text width=2.2cm, anchor=west, align=flush left, execute at begin node={\hyphenpenalty=10000}] at (\ca+0.2,\yC) {\cnumx{4}\ landmarks as billboards (``public images'')};
\node[derived, fill=white] (a1) at (\ca,\yD) {};
\begin{scope}
  \clip[rounded corners=3pt] (\ca-2.6,\yD-0.975) rectangle (\ca+2.6,\yD+0.975);
  \shade[top color=SeqLight!55, bottom color=SeqPale!35!white] (\ca-2.6,\yD-0.55) rectangle (\ca+2.6,\yD+0.975);
  \fill[GridLine!60] (\ca-2.6,\yD-0.975) rectangle (\ca+2.6,\yD-0.55);
  \begin{scope}[shift={(\ca,\yD-0.55)}]
    \foreach \x/\w/\h in {-2.45/0.35/0.42, -2.1/0.3/0.55, -1.8/0.4/0.35, -1.4/0.28/0.62, -1.12/0.38/0.45,
                          -0.74/0.3/0.66, -0.44/0.42/0.4, -0.02/0.3/0.58, 0.28/0.36/0.5, 0.64/0.28/0.5,
                          0.92/0.4/0.42, 1.32/0.32/0.3, 1.64/0.38/0.38, 2.02/0.43/0.52}
      \fill[CityGrey!40] (\x,0) rectangle ++(\w,\h);
    \fill[CityGrey!40] (-0.93,0.45) arc (180:0:0.17);          
    \fill[CityGrey!40] (-0.79,0.62) rectangle (-0.73,0.72);      
    \fill[CityGrey!40] (0.66,0.5) -- (0.78,0.7) -- (0.9,0.5) -- cycle;   
    \fill[CityGrey!40] (1.32,0.3) -- (1.48,0.68) -- (1.64,0.3) -- cycle; 
    \foreach \x/\w/\h in {-2.35/0.25/0.22, -1.95/0.3/0.3, -1.5/0.22/0.18, -1.05/0.3/0.28, -0.6/0.25/0.2,
                          -0.15/0.3/0.32, 0.35/0.25/0.22, 0.8/0.3/0.27, 1.25/0.22/0.19, 1.7/0.3/0.3, 2.1/0.25/0.21}
      {\fill[CityGrey!62] (\x,0) rectangle ++(\w,\h);
       \fill[CityGrey!62] (\x,\h) -- (\x+\w/2,\h+0.08) -- (\x+\w,\h) -- cycle;}
  \end{scope}
\end{scope}
\draw[BackOff, dashed, line width=0.9pt, rounded corners=3pt] (\ca-2.6,\yD-0.975) rectangle (\ca+2.6,\yD+0.975);
\node[txt, text width=4.8cm] at (\ca,\yD+0.62) {\cnumx{4}\ distant skyline as a backdrop (vista)};
\node[coded, fill=ZeroCell] (a0) at (\ca,\yE) {};
\node[txt, text=InkMain] at (\ca,\yE) {\cnum{1}\ \cnum{2}\ \cnum{3}\\[4pt]{\color{InkSec}context only: no place, object\\or action is defined}};
\draw[up, rounded corners=6pt] ($(a0.east)+(0.05,0)$) -- ++(0.35,0) |- ($(a1.east)+(0.05,0)$);
\draw[up, rounded corners=6pt] ($(a0.east)+(0.05,0)$) -- ++(0.35,0) |- ($(a2.east)+(0.05,0)$);

\node[coded, fill=SeqDark!10] (b4) at (\cb,\yA) {};
\begin{scope}[shift={(\cb-1.6,\yA+0.05)}, rotate=-35, scale=0.75]
  \draw[InkSec, line width=1.4pt] (0,-0.3) -- (0,-0.95);
  \draw[InkSec, line width=0.9pt, fill=white] (0,0.12) ellipse (0.36 and 0.48);
  \foreach \x in {-0.2,-0.1,0,0.1,0.2} \draw[GridLine!40!InkMuted, line width=0.3pt] (\x,-0.3) -- (\x,0.55);
  \foreach \y in {-0.15,0,0.15,0.3} \draw[GridLine!40!InkMuted, line width=0.3pt] (-0.3,\y) -- (0.3,\y);
\end{scope}
\fill[BallYellow] (\cb-0.85,\yA+0.45) circle (0.13);
\node[txt, text width=2.9cm, anchor=west, align=left, text=InkMain] at (\cb-0.45,\yA+0.25) {\cnum{2}\ \wcode{played tennis}};
\node[txt, text width=2.9cm, anchor=west, align=left] at (\cb-0.45,\yA-0.4) {derives racket, ball,\\hitting the ball};
\node[derived, fill=SeqLight!25] (b3) at (\cb,\yB) {};
\begin{scope}[shift={(\cb-1.3,\yB-0.05)}, scale=0.58]
  \fill[CourtOut] (-1.95,-0.82) -- (1.95,-0.82) -- (1.25,0.72) -- (-1.25,0.72) -- cycle;
  \fill[CourtGreen] (-1.6,-0.7) -- (1.6,-0.7) -- (1.0,0.6) -- (-1.0,0.6) -- cycle;
  \draw[white, line width=0.6pt] (-1.6,-0.7) -- (1.6,-0.7) -- (1.0,0.6) -- (-1.0,0.6) -- cycle;
  \draw[white, line width=0.4pt] (-1.15,-0.32) -- (1.15,-0.32) (-0.9,0.28) -- (0.9,0.28) (0,-0.32) -- (0,0.28);
  \fill[InkMain!70, opacity=0.55] (-1.42,-0.04) rectangle (1.42,0.14);
\end{scope}
\node[txt, text width=1.9cm, anchor=west, align=left] at (\cb+0.2,\yB) {a standard\\tennis court,\\derived from \cnum{2}};
\node[empty] at (\cb,\yC) {}; \node[txt] at (\cb,\yC) {\textcolor{InkMuted}{not needed: S3 already gives the place}};
\node[empty] at (\cb,\yD) {}; \node[txt] at (\cb,\yD) {\textcolor{InkMuted}{generic sky if required}};
\node[coded, fill=ZeroCell] (b0) at (\cb,\yE) {};
\node[txt, text=InkMain] at (\cb,\yE) {\cnum{1}\\[4pt]{\color{InkSec}the feeling: context, not built}};
\draw[-{Stealth[length=2.6mm]}, line width=1.1pt, BackOff, dashed] ($(b4.south)+(1.6,0)$) -- ($(b3.north)+(1.6,0)$);

\def\yR{-11.65}
\node[lvl] at (1.65,\yR) {risk};
\node[sub, anchor=east] at (1.65,\yR-0.42) {of confabulation};
\draw[GridLine, line width=0.4pt] (1.8,\yR+0.65) -- (13.3,\yR+0.65);
\tikzset{guess/.style={rounded corners=2pt, draw=BackOff, dashed, line width=0.6pt, fill=white, text=BackOff,
                       font=\scriptsize, inner xsep=3pt, inner ysep=2pt},
         given/.style={rounded corners=2pt, draw=SeqDark, line width=0.6pt, fill=UpPale, text=SeqDeep,
                       font=\scriptsize, inner xsep=3pt, inner ysep=2pt}}
\node[guess] (g2) at (\ca+0.12,\yR+0.12) {which home?};
\node[guess, anchor=east] at ($(g2.west)+(-0.15,0)$) {which district?};
\node[guess, anchor=west] at ($(g2.east)+(0.15,0)$) {which job?};
\node[txt, text width=5.2cm] at (\ca,\yR-0.5) {\textbf{\color{BackOff}Higher risk}: every guess could carry personal meaning};
\node[given] at (\cb,\yR+0.12) {nothing personal to guess: a standard court};
\node[txt, text width=5.2cm] at (\cb,\yR-0.5) {\textbf{\color{SeqDark}Lower risk}: the setting is conventional};

\node[anchor=west, font=\scriptsize, text=InkSec] at (1.8,\yR-1.35) {%
  \tikz{\draw[SeqDark, line width=1pt, rounded corners=1.5pt] (0,0) rectangle (0.45,0.25);}\ coded from the excerpt\qquad
  \tikz{\draw[BackOff, dashed, line width=0.9pt, rounded corners=1.5pt] (0,0) rectangle (0.45,0.25);}\ derived or conditional upgrade\qquad
  \tikz{\draw[GridLine!60!InkMuted, dashed, line width=0.6pt, rounded corners=1.5pt] (0,0) rectangle (0.45,0.25);}\ nothing at this level};
\node[anchor=west, font=\scriptsize, text=InkSec] at (1.8,\yR-1.85) {%
  \cnum{1}\ code from the excerpt\qquad \cnumx{4}\ code refined on follow-up questioning\qquad \kw{word}{1}\ words that produced code 1};
\end{tikzpicture}%
}
\caption{Worked example, from excerpt to S-Level. Highlighted words in each excerpt
produce numbered codes (Step 1), which are then mapped to S-Levels (Step 3). Excerpt 1
sounds concrete, but none of its codes define a place, object or action, so all sit at S0;
only if follow-up questioning specifies `old town' (e.g.\ London, code 4) can S1 and S2
scenery be derived, and even then the risk of confabulation stays high. Excerpt 2 sounds
abstract, yet `played tennis' maps to S4.1 and licenses a standard court at S3, with low
risk, since the affordances of tennis are near-universal. Scenes are illustrative
renderings.}
\label{fig:workedexample}
\end{figure}

\noindent Two example excerpts, and how each may be coded:

    \begin{enumerate}
        \item ``Moving from their \textbf{old town}, to a \textbf{new job} and \textbf{new house}'' 
        \begin{itemize}
            \item S0 \fbox{`moving from old town'} 
            \item S0 \fbox{`moving to new job (from old town)'} 
            \item S0 \fbox{`moving to new home (from old town)'} 
        \end{itemize}
        \item ``\textbf{Loved} to \textbf{play} \textbf{tennis}''
        \begin{itemize}
            \item S0 \fbox{`loved tennis'}
            \item S4.1 \fbox{`played tennis'} 
        \end{itemize}
            
    \end{enumerate}

\noindent We may assume from this, \textit{code 2} is more abstract. The truth is, unless we possess an explanation for what the `\textit{old town}', `\textit{new job}' and `\textit{new home}' are; what they look like, where they are, any properties, we have few, if any defined affordances whatsoever. \textit{Code 1.} can therefore only serve as a contextual scaffold to any subsequent scene design we wish to undertake, and will result in no scene, never mind a less abstract scene, conforming solely to \textbf{S0}.\newline

\noindent If \textit{`old town'} is defined as `London, UK', we can immediately begin to instantiate the `old town' \textbf{S0 (Scene Context)} as more definitive scenery:
\begin{itemize}
    \item S1/S2 \fbox{`moving from \textbf{London}'} 
    \begin{itemize}
        \item from London: \textbf{S1 (Background)}, maybe elements as \textbf{S2 (Contextual Geometry)}
    \end{itemize}
\end{itemize}

\noindent In this instance, we know where the old town was (London), and we can therefore derive some meaning, thus affordances. We can digitally acquire resources on, for instance, the central parts of London, more notably parts for which one can be almost positively confident that most inhabitants possess some knowledge of and familiarity with. Such a phenomenon is acknowledged as ``public images'' \cite{lynch_image_1996}. We can also consider the visibility and salience of landmarks with respect to these being prominent aspects of a real or virtual environment \cite{yesiltepe_landmarks_2021} for recognition. However, this is not by any means individually exhaustive, and just an indicative example in how to approach identifying characteristic artefacts of spaces to appeal on a more universal basis. This does not mean we can be certain, for instance, the individual does not share common experience with those who may live elsewhere (i.e. the city centre) within London, but it certainly reduces the uncertainty by a substantial degree, as opposed to, for instance, solely guessing the location in the very first place. 

While `Loved to play tennis', may appear a very abstract code, and overarching concept, it is safer to reproduce by the universality of `playing tennis' conceptually as an activity. In contrast to this, looking at the code `moving from London', we must consider that London is a large, varied spatial location. This therefore possesses so much nuance as to where one is actually positioned within it, and what implications this has. Ultimately, it does not matter when, or entirely where the narrator played tennis, we know many inherent affordances related to the game of tennis that we can assume there to be some degree of universal applicability and consistency with. We can derive many safe prospective scene artefacts from this, such as:

\begin{itemize}
    \item The tennis racket
    \item The tennis ball
    \item Hitting the tennis ball
    \item A standard tennis court
\end{itemize}

\noindent We may have to go with generic assumptions, but this still permits us to devise \textbf{S4.1} level objects out of many of these examples, and even some potential \textbf{S3} scenery.

This does not, in turn, mean there is no possible prospect that the narrator played a unique game of tennis in, for instance, an atypical location, and in turn, some core elements of the game were not shared with what we may consider a more universal standard basis for the game of tennis. However, this risk is, although not quantifiable, most likely lower than when we are at odds with unknown affordances. The risk will be much higher in guessing the wrong location in a large urban landscape, i.e. London, for instance, thus it coming back to us making informed decisions, evaluated against scene confabulation risks. Furthermore, we can make a fair assumption that if the participant enjoys playing tennis, situating them within a tennis-court setting is a comparatively low-inference assumption, since it aligns with the conventional location of the activity and is unlikely to be unfamiliar or incongruent with their lived experience.

When there are too many unknown affordances, it becomes challenging and potentially risky to make affordance assumptions, increasing the chances of scene confabulation significantly. This is where the potentiality of introducing ill affordances comes in.

\label{sec:illaffordances}
\subsubsection{`Ill Affordances', and the risk of scene confabulation}

If we were to, for instance, lack a fully coherent set of insights to infer context of a scene, we could fictionally postulate what moving from someone's old town, to a new job, and a new house could resemble, and beg the question as to why and whether it matters if some details are to some extent fictionalised; not remaining totally faithful to the distinctly subjective phenomenological life experience that the PwD truly possesses. However, in the process of fictionalising even some specific elements of a scene, how can we be certain that we do not accidentally produce an augmented scene which unintentionally portrays an `ill affordance' to the individual? \newline

\definecolor{BarnRed}{RGB}{160,70,58}
\definecolor{CourtGreen}{RGB}{96,146,104}
\definecolor{CourtOut}{RGB}{140,176,128}
\providecommand{\cnum}[1]{\tikz[baseline=(n.base)]\node[circle, fill=SeqDark, text=white, font=\tiny\bfseries, inner sep=0pt, minimum size=3.3mm](n){#1};}
\providecommand{\itag}{{\setlength{\fboxsep}{1.6pt}\setlength{\fboxrule}{1.1pt}\fcolorbox{SeqDark}{UpPale}{\scriptsize\bfseries\itshape\color{SeqDeep}(Interactions)}}}
\tikzset{
  courtthumb/.pic={\fill[SeqPale!50] (-0.75,0.05) rectangle (0.75,0.95); \fill[CourtOut] (-0.75,-0.5) rectangle (0.75,0.05);
    \fill[CourtGreen] (-0.6,-0.42) -- (0.6,-0.42) -- (0.38,0.0) -- (-0.38,0.0) -- cycle;
    \draw[white, line width=0.3pt] (-0.6,-0.42) -- (0.6,-0.42) -- (0.38,0.0) -- (-0.38,0.0) -- cycle (-0.5,-0.22) -- (0.5,-0.22);
    \draw[InkMuted, line width=0.4pt, rounded corners=1pt] (-0.75,-0.5) rectangle (0.75,0.95);},
  skythumb/.pic={\shade[top color=SeqLight!70, bottom color=SeqPale!40!white] (-0.75,-0.05) rectangle (0.75,0.95);
    \fill[GridLine!70] (-0.75,-0.5) rectangle (0.75,-0.05); \draw[InkMuted, line width=0.4pt, rounded corners=1pt] (-0.75,-0.5) rectangle (0.75,0.95);},
  bluethumb/.pic={\fill[SeqDark!85] (-0.6,-0.5) -- (0.35,-0.5) -- (0.6,-0.25) -- (0.6,0.95) -- (-0.6,0.95) -- cycle;
    \fill[SeqLight!70] (0.35,-0.5) -- (0.35,-0.25) -- (0.6,-0.25) -- cycle;
    \foreach \y in {0.7,0.45,0.2} \draw[white, line width=0.4pt] (-0.42,\y) -- (0.42,\y);
    \draw[white, line width=0.4pt, dashed] (-0.42,-0.05) -- (0.2,-0.05) (-0.42,-0.27) -- (0.05,-0.27);},
  usrthumb/.pic={\fill[ZeroCell!55] (-0.75,-0.5) rectangle (0.75,0.95);
    \draw[InkSec, line width=0.65pt, densely dashed, line cap=round] (-0.38,0.55) circle (0.16)
      (-0.38,0.39) -- (-0.38,-0.02) (-0.63,0.2) -- (-0.13,0.2) (-0.38,-0.02) -- (-0.56,-0.4) (-0.38,-0.02) -- (-0.2,-0.4);
    \node[font=\tiny\bfseries, text=InkSec, inner sep=0pt] at (-0.38,0.55) {?};
    \fill[white, draw=InkMain!80, line width=0.45pt] (0.1,0.42) rectangle (0.64,0.8);
    \draw[InkMain!80, line width=0.45pt] (0.1,0.8) -- (0.37,0.58) -- (0.64,0.8);
    \fill[SeqDark, draw=InkMain!70, line width=0.3pt] (0.04,-0.4) rectangle (0.68,-0.27);
    \fill[BarnRed!80, draw=InkMain!70, line width=0.3pt] (0.1,-0.27) rectangle (0.64,-0.15);
    \fill[SeqLight, draw=InkMain!70, line width=0.3pt] (0.06,-0.15) rectangle (0.6,-0.03);
    \fill[BarnRed, draw=InkMain!70, line width=0.3pt] (0.34,0.08) circle (0.1);
    \draw[InkMain!80, line width=0.45pt] (0.34,0.18) -- (0.38,0.26);
    \draw[InkMuted, line width=0.4pt, rounded corners=1pt] (-0.75,-0.5) rectangle (0.75,0.95);},
  xthumb/.pic={\fill[ZeroCell, draw=InkMuted, line width=0.3pt] (-0.5,-0.45) rectangle (0.5,0.2); \fill[BarnRed!45] (-0.6,0.2) -- (0,0.6) -- (0.6,0.2) -- cycle;
    \draw[BackOff, line width=1.6pt] (-0.62,-0.5) -- (0.62,0.65) (-0.62,0.65) -- (0.62,-0.5);},
}
\begin{figure}[H]
\centering
\resizebox{\linewidth}{!}{%
\begin{tikzpicture}[
  q/.style={rounded corners=8pt, draw=InkSec, line width=0.9pt, fill=white, align=center, font=\scriptsize\bfseries,
            text width=3.4cm, inner sep=5pt, execute at begin node={\hyphenpenalty=10000}},
  okb/.style={rounded corners=3pt, draw=SeqDark, line width=0.9pt, fill=UpPale, align=left, font=\scriptsize,
              text width=3.2cm, inner sep=5pt, minimum height=1.6cm, execute at begin node={\hyphenpenalty=10000}},
  holdb/.style={rounded corners=3pt, draw=SeqDark, line width=0.9pt, fill=ZeroCell, align=left, font=\scriptsize,
              text width=3.6cm, inner sep=5pt, execute at begin node={\hyphenpenalty=10000}},
  badb/.style={rounded corners=3pt, draw=BackOff, dashed, line width=0.9pt, fill=BackPale, align=left, font=\scriptsize,
              text width=3.2cm, inner sep=5pt, minimum height=1.6cm, execute at begin node={\hyphenpenalty=10000}},
  yes/.style={-{Stealth[length=2.4mm]}, SeqDark, line width=1pt},
  no/.style={-{Stealth[length=2.4mm]}, InkSec, line width=1pt},
  bad/.style={-{Stealth[length=2.4mm]}, BackOff, line width=1pt, dashed},
  al/.style={font=\scriptsize\bfseries, fill=white, inner sep=1pt},
]
\node[holdb, text width=3.2cm] (in) at (0,0) {\textbf{A code or gap to build}\\[2pt]e.g.\ \cnum{1}\,\cnum{2}\,\cnum{3} from Excerpt 1};
\node[q] (q1) at (4.6,0) {Do the codes define its affordances?};
\node[okb, anchor=west] (build) at (7.6,0) {\textbf{\color{SeqDeep}\checkmark\ Build at the mapped level}\\[2pt]e.g.\ played tennis $\rightarrow$ S4.1; court at S3};
\pic at ($(build.east)+(0.95,-0.2)$) {courtthumb};
\node[q] (q2) at (4.6,-2.6) {Could a guessed detail carry personal meaning?\\[1pt]{\normalfont (a place, a person, a home, a job)}};
\node[okb, anchor=west] (filler) at (7.6,-2.6) {\textbf{\color{SeqDeep}Generic filler is acceptable}\\[2pt]e.g.\ a generic sky at S1};
\pic at ($(filler.east)+(0.95,-0.2)$) {skythumb};
\node[q] (q3) at (4.6,-5.2) {Do its child codes afford interactions?};
\node[okb, anchor=west] (usr) at (7.6,-5.2) {\textbf{\color{SeqDeep}Hold as a USR}\\[3pt]\itag\\[3pt]its children's artefacts are built; the referent is held\\[2pt]e.g.\ letters, books and food are built; the friend is not};
\pic at ($(usr.east)+(0.95,-0.2)$) {usrthumb};
\node[holdb] (hold) at (4.6,-7.7) {\textbf{Hold at S0}\\[2pt]in the blueprint: provenance kept, nothing built};
\pic[scale=0.85] at ($(hold.south)+(0,-1.15)$) {bluethumb};
\node[holdb] (fu) at (0,-7.7) {\textbf{Follow-up questioning}\\[2pt](Section~\ref{sec:iterative}): which town? which job? what was the house like?};
\node[badb, anchor=west] (guess) at (7.6,-7.7) {\textbf{\color{BackOff}If guessed anyway}\\[2pt]at best no relevance; at worst an \textbf{ill affordance}};
\pic[scale=0.95] at ($(guess.east)+(0.95,-0.05)$) {xthumb};
\foreach \n in {build,filler,usr,guess} \path (\n.east) ++(-1.75,0) coordinate (\n-gap);
\draw[no] (in) -- (q1);
\draw[yes] (q1) -- node[al, text=SeqDark, above] {yes} (build);
\draw[no] (q1) -- node[al, text=InkSec, right] {no} (q2);
\draw[yes] (q2) -- node[al, text=SeqDark, above] {no} (filler);
\draw[no] (q2) -- node[al, text=InkSec, right] {yes} (q3);
\draw[yes] (q3) -- node[al, text=SeqDark, above] {yes} (usr);
\draw[no] (q3) -- node[al, text=InkSec, right] {no} (hold);
\draw[no] (hold) -- (fu);
\draw[no, rounded corners=6pt] (fu.north) -- (0,-1.15) -| ($(q1.south west)+(0.35,0)$);
\node[font=\scriptsize\itshape, text=InkSec, fill=white, inner sep=1pt] at (0.9,-1.15) {re-check};
\draw[bad] (hold) -- node[al, text=BackOff, above=5pt, pos=0.55] {not this} (guess);
\end{tikzpicture}%
}
\caption{Ill affordances: the check applied before any scene artefact is built. If the
codes define an artefact's affordances, it is built at its mapped S-Level. If not, and a
guessed detail could carry no personal meaning, generic filler is acceptable. If a guess
could carry personal meaning, nothing is guessed and the code is held in the blueprint with
its provenance kept. Where its child codes afford interactions, it is held as a USR tagged
\emph{(Interactions)}: its children's artefacts are built, but the referent itself is not.
Otherwise it is held at S0 and nothing is built. Either kind of held code can go to
follow-up questioning, which seeks the missing detail before the code is re-checked.
Filling such a gap by guessing risks, at best, a detail with no relevance and, at worst,
an ill affordance: a detail the PwD completes with a negative meaning, the Beholder's
share \cite{gombrich_art_2000}. Examples are drawn from Figures~\ref{fig:workedexample}
and~\ref{fig:s4friend}; outcomes are hypothetical.}
\label{fig:illaffordances}
\end{figure}
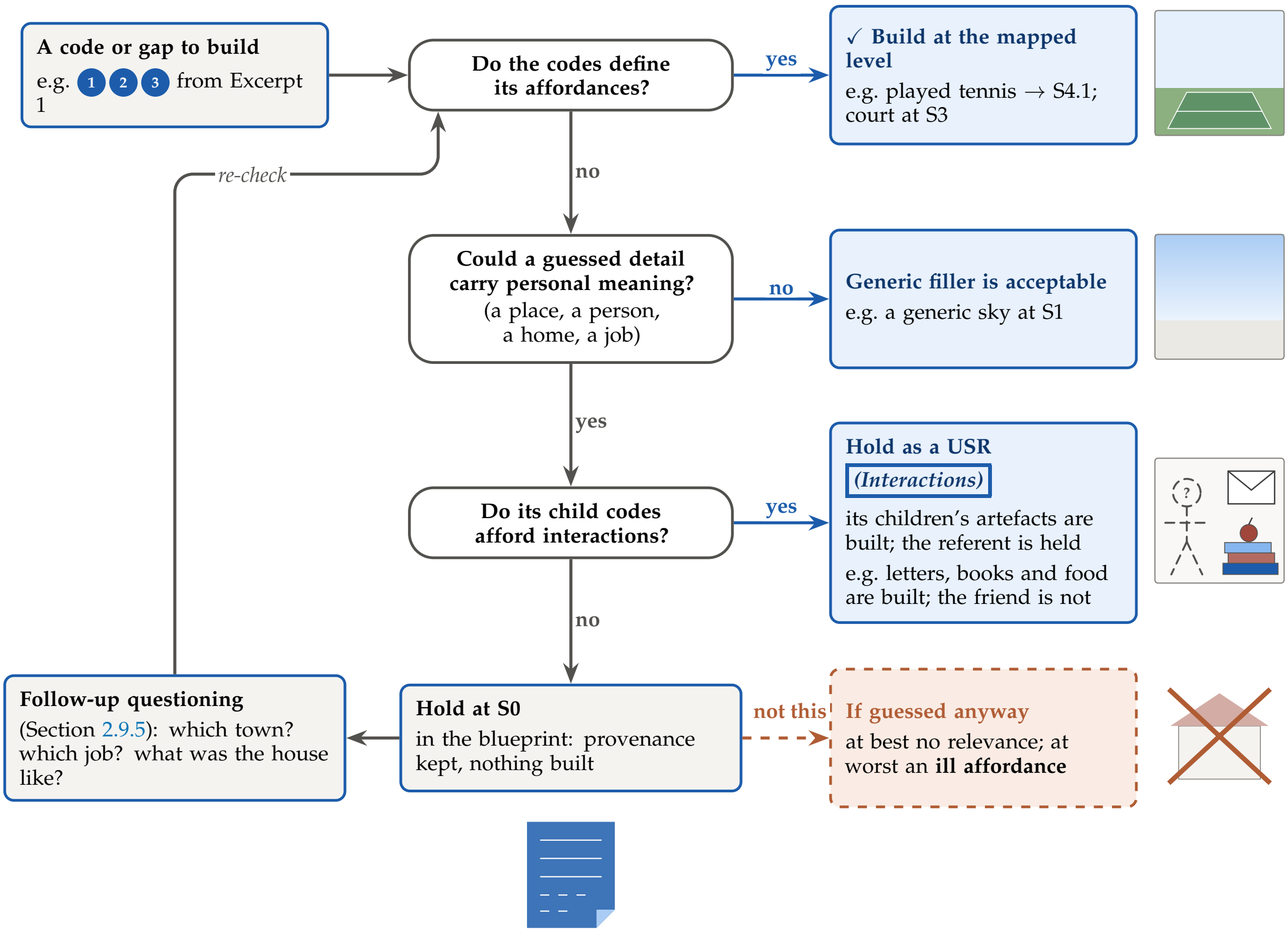

\noindent Aspects of 3D-VR content creation are, indeed, creative work. A narrator will often fail to specify everything that they describe, leaving gaps which the reader fills from their own experience. The same gap can be filled in very different ways \cite{kryeziu_concretization_2021}. With overall 3D scene design being able to largely be deemed a creative process, it may be seen as an opportunity for one to exercise artistic liberty, generally integrating pragmatically hypothesised affordance definitions without total confidence: `filling in the gaps', especially when working from a predominantly textual corpus. However, we must also consider that in the process of exercising such liberties, we risk fabricating details. These will at best possess no relevance, but at worst, possess strong relevance to the wrong thing, or, in fact, a negative thing from a PwD's past life experience.

This possesses conceptual alignment to `The Beholder's Share' \cite{gombrich_art_2000}. By analogy, when considering pictorial representations, the perception of a piece of artwork is completed by the viewer, and their interpretation is largely based upon their own subjective epistemic stance. This may potentially deliver a detrimental impact, especially if it is unintentional, thus uncontrolled. What may superficially appear as nothing more significant than an `incorrectly placed artefact' could pose substantially more detrimental impacts to the PwD, indeterminable to the creator or designer externally from the outset.  

A USR is therefore kept in the blueprint for provenance but is not itself instantiated; only the artefacts defined by its child codes are built. This avoids instantiating scene artefacts with `ill affordances'.

For this reason, a code whose affordances are not defined is never built on a guess. Figure~\ref{fig:illaffordances} shows the check applied and Figure~\ref{fig:outcomes} sets out what happens to the code instead.
\providecommand{\lchip}[3]{{\setlength{\fboxsep}{1.4pt}\fcolorbox{GridLine!40!InkMuted}{#1}{\textcolor{#2}{\scriptsize\bfseries\strut #3}}}}
\providecommand{\rS}{\lchip{ZeroCell}{InkSec}{S0}}
\providecommand{\rA}{\lchip{SeqPale!45}{InkMain}{S1}}
\providecommand{\rC}{\lchip{SeqLight!55}{InkMain}{S3}}
\providecommand{\rD}{\lchip{SeqDark}{white}{S4.1}}
\providecommand{\code}[1]{{\setlength{\fboxsep}{1.6pt}\fbox{\scriptsize #1}}}
\providecommand{\icode}[1]{{\setlength{\fboxsep}{1.6pt}\setlength{\fboxrule}{0.9pt}\fcolorbox{SeqDark}{UpPale}{\scriptsize\color{InkMain}#1}}}
\providecommand{\ccode}[1]{{\setlength{\fboxsep}{1.6pt}\setlength{\fboxrule}{0.5pt}\fcolorbox{GridLine!30!InkMuted}{white}{\scriptsize\color{InkSec}#1}}}
\providecommand{\itag}{{\setlength{\fboxsep}{1.6pt}\setlength{\fboxrule}{1.1pt}\fcolorbox{SeqDark}{UpPale}{\scriptsize\bfseries\itshape\color{SeqDeep}(Interactions)}}}
\providecolor{CourtGreen}{RGB}{96,146,104}
\providecolor{CourtOut}{RGB}{140,176,128}
\providecolor{BallYellow}{RGB}{214,224,70}
\providecolor{BarnRed}{RGB}{160,70,58}
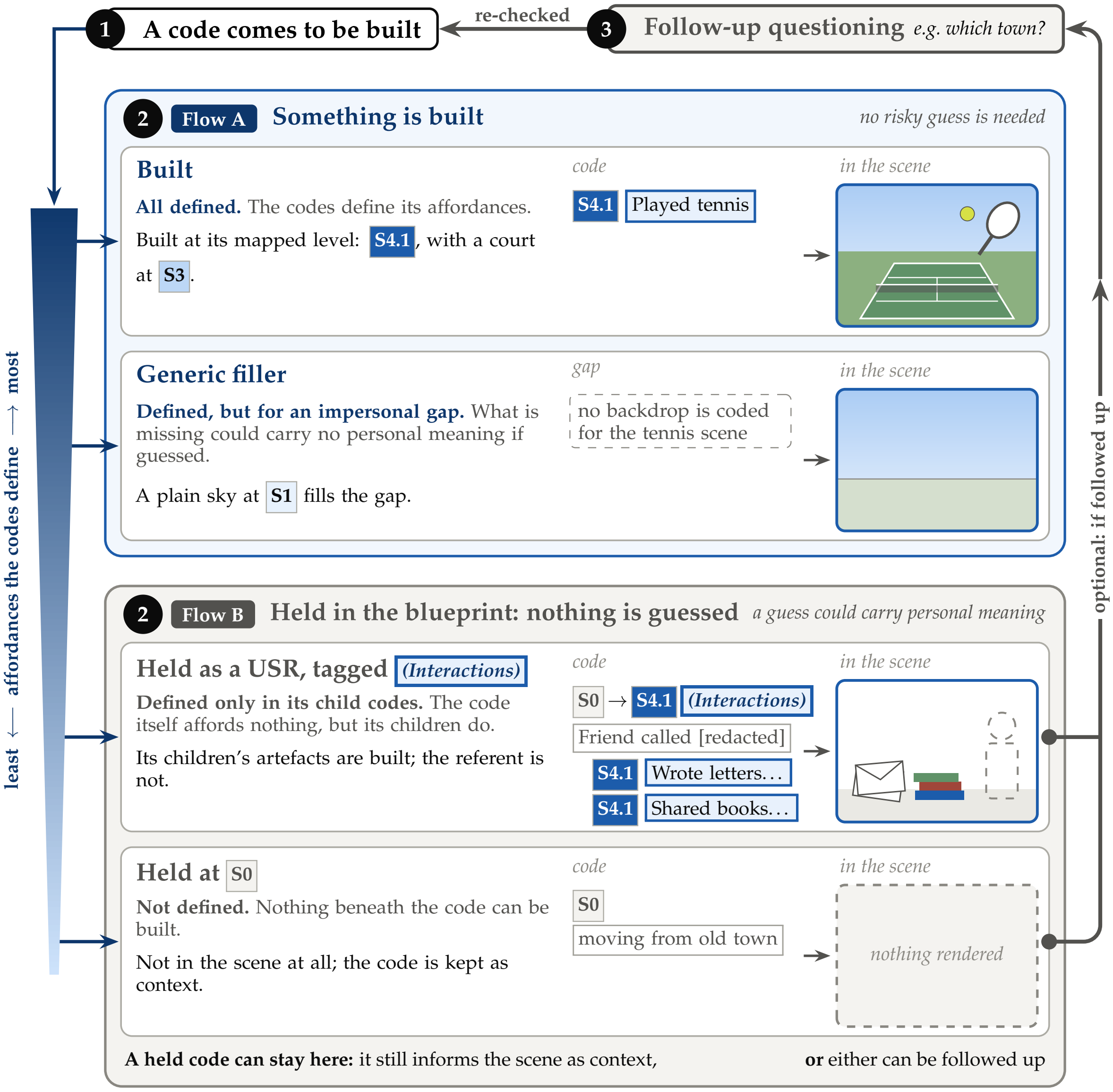
\begin{figure}[H]
\centering
\resizebox{\linewidth}{!}{%
\begin{tikzpicture}[
  font=\scriptsize,
  shell/.style={rounded corners=4pt, draw=GridLine!40!InkMuted, line width=0.6pt, fill=white},
  ttl/.style={anchor=north west, inner sep=1pt, font=\small\bfseries},
  body/.style={anchor=north west, inner sep=1pt, font=\scriptsize, align=left, text width=5.25cm,
               execute at begin node={\hyphenpenalty=10000}},
  src/.style={anchor=north west, inner sep=1pt, font=\scriptsize, align=left, text width=3.0cm},
  lab/.style={anchor=north west, inner sep=1pt, font=\scriptsize\itshape, text=InkMuted},
  pill/.style={anchor=west, rounded corners=2pt, text=white, font=\scriptsize\bfseries, inner xsep=4pt, inner ysep=2.5pt},
  fh/.style={anchor=west, font=\small\bfseries, inner xsep=5pt},
  fsub/.style={anchor=east, font=\scriptsize\itshape, text=InkSec, inner sep=1pt},
  stepno/.style={circle, fill=InkMain, text=white, font=\footnotesize\bfseries, inner sep=0pt, minimum size=5mm},
  feed/.style={-{Stealth[length=2mm]}, line width=0.9pt, draw=InkSec},
  lvl/.style={-{Stealth[length=2.4mm]}, line width=1.2pt, draw=SeqDeep},
  loop/.style={-{Stealth[length=2.8mm]}, line width=1.4pt, draw=InkSec, rounded corners=6pt},
  builtframe/.style={rounded corners=3pt, line width=1pt, draw=SeqDark},
  heldframe/.style={rounded corners=3pt, line width=0.9pt, draw=InkMuted, dashed},
]
\def\xr{1.15}                 
\def\W{11.8} \def\H{2.4}      
\def\ya{-0.72} \def\yb{-3.32} \def\yc{-7.02} \def\yd{-9.62}   
\def\cxo{5.7}                
\def\sxo{9.1} \def\syo{-2.28} \def\sw{2.55} \def\sh{1.8}     

\draw[rounded corners=6pt, line width=0.9pt, draw=SeqDark, fill=UpPale!55] (0.95,0) rectangle (13.15,-5.92);
\draw[rounded corners=6pt, line width=0.9pt, draw=InkMuted, fill=ZeroCell] (0.95,-6.3) rectangle (13.15,-12.66);
\node[stepno] at (1.43,-0.36) {2};
\node[pill, fill=SeqDeep] (f1) at (1.78,-0.36) {Flow A};
\node[fh, text=SeqDeep] at (f1.east) {Something is built};
\node[fsub] at (12.95,-0.36) {no risky guess is needed};
\node[stepno] at (1.43,-6.66) {2};
\node[pill, fill=InkSec] (f2) at (1.78,-6.66) {Flow B};
\node[fh, text=InkSec] at (f2.east) {Held in the blueprint: nothing is guessed};
\node[fsub] at (12.95,-6.66) {a guess could carry personal meaning};

\foreach \y in {\ya,\yb,\yc,\yd} \draw[lvl] (0.3,\y-0.5*\H) -- (\xr-0.03,\y-0.5*\H);
\shade[top color=SeqDeep, bottom color=SeqPale] (0.0,\ya-0.5*\H+0.42) -- (0.6,\ya-0.5*\H+0.42) -- (0.36,\yd-0.5*\H-0.42) -- (0.24,\yd-0.5*\H-0.42) -- cycle;
\node[rotate=90, font=\scriptsize\bfseries, text=SeqDeep, inner sep=1pt] at (-0.25,-6.1)
  {least\enspace$\longleftarrow$\enspace affordances the codes define\enspace$\longrightarrow$\enspace most};

\foreach \py/\col/\zl/\t/\lead/\w/\res in {
  \ya/SeqDeep/code/{Built}/{All defined.}/{The codes define its affordances.}/{Built at its mapped level: \rD, with a court at \rC.},
  \yb/SeqDeep/gap/{Generic filler}/{Defined, but for an impersonal gap.}/{What is missing could carry no personal meaning if guessed.}/{A plain sky at \rA\ fills the gap.},
  \yc/InkSec/code/{Held as a USR, tagged \itag}/{Defined only in its child codes.}/{The code itself affords nothing, but its children do.}/{Its children's artefacts are built; the referent is not.},
  \yd/InkSec/code/{Held at \rS}/{Not defined.}/{Nothing beneath the code can be built.}/{Not in the scene at all; the code is kept as context.}} {
  \draw[shell] (\xr,\py) rectangle (\xr+\W,\py-\H);
  \node[ttl, text=\col] at (\xr+0.15,\py-0.12) {\t};
  \node[body] at (\xr+0.15,\py-0.62) {{\bfseries\color{\col}\lead}\ {\color{InkSec}\w}\\[4pt]{\color{InkMain}\res}};
  \node[lab] at (\xr+\cxo,\py-0.1) {\zl};
  \node[lab] at (\xr+\sxo,\py-0.1) {in the scene};
  \draw[feed] (\xr+\sxo-0.42,\py+\syo+0.5*\sh) -- (\xr+\sxo-0.08,\py+\syo+0.5*\sh);
}

\node[src] at (\xr+\cxo,\ya-0.5) {\rD\ \icode{Played tennis}};
\begin{scope}[shift={(\xr+\sxo,\ya+\syo)}]
  \begin{scope}
    \clip[rounded corners=3pt] (0,0) rectangle (\sw,\sh);
    \shade[top color=SeqLight!70, bottom color=SeqPale!40!white] (0,0) rectangle (\sw,\sh);
    \fill[CourtOut] (0,0) rectangle (\sw,0.95);
    \fill[CourtGreen] (0.3,0.1) -- (2.25,0.1) -- (1.82,0.8) -- (0.73,0.8) -- cycle;
    \draw[white, line width=0.6pt] (0.3,0.1) -- (2.25,0.1) -- (1.82,0.8) -- (0.73,0.8) -- cycle;
    \draw[white, line width=0.4pt] (0.5,0.32) -- (2.05,0.32) (0.65,0.62) -- (1.9,0.62) (1.275,0.32) -- (1.275,0.62);
    \fill[InkMain!70, opacity=0.55] (0.5,0.43) rectangle (2.05,0.53);
    \draw[white, line width=0.5pt] (0.5,0.53) -- (2.05,0.53);
    \begin{scope}[shift={(2.08,1.3)}, rotate=-35, scale=0.5]
      \draw[InkSec, line width=1.3pt] (0,-0.3) -- (0,-0.95);
      \draw[InkSec, line width=0.9pt, fill=white] (0,0.12) ellipse (0.36 and 0.48);
    \end{scope}
    \fill[BallYellow, draw=InkSec, line width=0.3pt] (1.66,1.43) circle (0.09);
  \end{scope}
  \draw[builtframe] (0,0) rectangle (\sw,\sh);
\end{scope}

\node[src, draw=InkMuted, dashed, rounded corners=2pt, inner sep=3pt, text=InkSec, text width=2.6cm] at (\xr+\cxo,\yb-0.54)
  {no backdrop is coded for the tennis scene};
\begin{scope}[shift={(\xr+\sxo,\yb+\syo)}]
  \begin{scope}
    \clip[rounded corners=3pt] (0,0) rectangle (\sw,\sh);
    \shade[top color=SeqLight!70, bottom color=SeqPale!40!white] (0,0) rectangle (\sw,\sh);
    \fill[ZeroCell!70!CourtOut] (0,0) rectangle (\sw,0.66);
    \draw[InkMuted, line width=0.4pt] (0,0.66) -- (\sw,0.66);
  \end{scope}
  \draw[builtframe] (0,0) rectangle (\sw,\sh);
\end{scope}

\node[src] at (\xr+\cxo,\yc-0.5) {%
  \setlength{\lineskiplimit}{2pt}\setlength{\lineskip}{2pt}%
  \mbox{\rS\,{\scriptsize$\rightarrow$}\,\rD\,\itag}\\
  \ccode{Friend called [redacted]}\\
  \hspace*{0.25cm}\rD\ \icode{Wrote letters\ldots}\\
  \hspace*{0.25cm}\rD\ \icode{Shared books\ldots}};
\begin{scope}[shift={(\xr+\sxo,\yc+\syo)}]
  \begin{scope}
    \clip[rounded corners=3pt] (0,0) rectangle (\sw,\sh);
    \fill[white] (0,0) rectangle (\sw,\sh);
    \fill[GridLine!70] (0,0) rectangle (\sw,0.42);
    \foreach \dx/\rot in {0/-8, 0.07/5} {
      \begin{scope}[shift={(0.5+\dx,0.3+\dx)}, rotate=\rot]
        \fill[white, draw=InkSec, line width=0.5pt] (-0.3,0) rectangle (0.3,0.38);
        \draw[InkSec, line width=0.5pt] (-0.3,0.38) -- (0,0.17) -- (0.3,0.38);
      \end{scope}}
    \fill[SeqDark] (1.0,0.28) rectangle (1.62,0.4); \fill[BarnRed] (1.05,0.4) rectangle (1.58,0.51); \fill[CourtGreen] (0.98,0.51) rectangle (1.55,0.62);
    \draw[InkMuted, dashed, line width=0.7pt] (2.1,1.22) circle (0.17);
    \draw[InkMuted, dashed, line width=0.7pt, rounded corners=2pt] (1.9,0.3) rectangle (2.3,1.0);
  \end{scope}
  \draw[builtframe] (0,0) rectangle (\sw,\sh);
\end{scope}

\node[src] at (\xr+\cxo,\yd-0.5) {\rS\ \ccode{moving from old town}};
\begin{scope}[shift={(\xr+\sxo,\yd+\syo)}]
  \fill[ZeroCell, rounded corners=3pt] (0,0) rectangle (\sw,\sh);
  \draw[heldframe] (0,0) rectangle (\sw,\sh);
  \node[font=\scriptsize\itshape, text=InkMuted] at (0.5*\sw,0.5*\sh) {nothing rendered};
\end{scope}

\node[anchor=west, inner sep=1pt, font=\scriptsize, text=InkMain] at (\xr,-12.34) {\textbf{A held code can stay here:} it still informs the scene as context,};
\node[anchor=east, inner sep=1pt, font=\scriptsize, text=InkMain] at (12.95,-12.34) {\textbf{or} either can be followed up};

\node[rounded corners=3pt, draw=InkMain, line width=0.9pt, fill=white, font=\small\bfseries, inner xsep=6pt, inner ysep=4pt, anchor=west] (entry) at (0.95,0.78) {\hspace{7pt}A code comes to be built};
\node[rounded corners=3pt, draw=InkSec, line width=1.1pt, fill=ZeroCell, font=\scriptsize, inner xsep=6pt, inner ysep=4pt, anchor=east, align=left]
  (fu) at (13.15,0.78) {\hspace{7pt}{\small\bfseries\color{InkSec}Follow-up questioning}\enspace\textit{e.g.\ which town?}};
\draw[lvl] (entry.west) -- (0.3,0.78) -- (0.3,\ya-0.5*\H+0.45);
\draw[loop] (\xr+\W,\yd-0.5*\H) -- (13.6,\yd-0.5*\H) -- (13.6,-2.4);
\draw[loop, -] (\xr+\W,\yc-0.5*\H) -- (13.6,\yc-0.5*\H);
\draw[loop] (13.6,-2.4) -- (13.6,0.78) -- (fu.east);
\foreach \y in {\yc,\yd} \node[circle, fill=InkSec, inner sep=0pt, minimum size=2mm] at (\xr+\W,\y-0.5*\H) {};
\draw[loop] (fu.west) -- (entry.east);
\node[rotate=90, font=\scriptsize\bfseries, text=InkSec, fill=white, inner sep=2pt] at (13.6,-5.3) {optional: if followed up};
\path (fu.west) -- (entry.east) node[midway, above=1.5pt, font=\scriptsize\bfseries, text=InkSec, inner sep=1pt] {re-checked};
\node[stepno] at (entry.west) {1};
\node[stepno] at (fu.west) {3};
\end{tikzpicture}%
}
\caption{The four outcomes for a code that comes to be built~(1), on levels ordered by
how much of its affordances the codes define, from most (top) to least (bottom), and
grouped into two flows~(2). Flow~A: something is built, either at the code's mapped S-Level,
where its affordances are defined, or with generic filler, where what is missing could
carry no personal meaning. Flow~B: nothing is guessed and the code is held in the
blueprint, either as a USR tagged \emph{(Interactions)}, where its children's artefacts are
built but the referent itself (dashed outline) is not, or at S0, where it does not appear
in the scene at all. Either kind of held code can remain in the blueprint, where it still informs the
scene as context, or be taken to follow-up questioning~(3), after which the answers are
re-checked from the start. Examples are drawn from Figures~\ref{fig:workedexample}
and~\ref{fig:s4friend}; thumbnails are illustrative.}
\label{fig:outcomes}
\end{figure}

\providecommand{\lchip}[3]{{\setlength{\fboxsep}{1.4pt}\fcolorbox{GridLine!40!InkMuted}{#1}{\textcolor{#2}{\scriptsize\bfseries\strut #3}}}}
\providecommand{\rS}{\lchip{ZeroCell}{InkSec}{S0}}
\providecommand{\rA}{\lchip{SeqPale!45}{InkMain}{S1}}
\providecommand{\rB}{\lchip{SeqPale}{InkMain}{S2}}
\providecommand{\rC}{\lchip{SeqLight!55}{InkMain}{S3}}
\providecommand{\rD}{\lchip{SeqDark}{white}{S4.1}}
\providecommand{\rE}{\lchip{SeqDeep}{white}{S4.2}}
\providecommand{\itag}{{\setlength{\fboxsep}{1.6pt}\setlength{\fboxrule}{1.1pt}\fcolorbox{SeqDark}{UpPale}{\scriptsize\bfseries\itshape\color{SeqDeep}(Interactions)}}}
\providecommand{\pcode}[1]{{\setlength{\fboxsep}{1.8pt}\setlength{\fboxrule}{1.1pt}\fcolorbox{InkMain}{white}{\scriptsize\bfseries #1}}}
\providecommand{\icode}[1]{{\setlength{\fboxsep}{1.6pt}\setlength{\fboxrule}{0.9pt}\fcolorbox{SeqDark}{UpPale}{\scriptsize\color{InkMain}#1}}}
\providecommand{\ccode}[1]{{\setlength{\fboxsep}{1.6pt}\setlength{\fboxrule}{0.5pt}\fcolorbox{GridLine!30!InkMuted}{white}{\scriptsize\color{InkSec}#1}}}
\providecolor{BarnRed}{RGB}{160,70,58}
\providecolor{CourtGreen}{RGB}{96,146,104}
\providecolor{FieldGreen}{RGB}{150,182,120}
\providecolor{HillGreen}{RGB}{176,198,150}
\providecolor{HorseBrown}{RGB}{122,84,56}
\providecolor{OldSkin}{RGB}{226,186,150}
\providecolor{OldFrame}{RGB}{168,186,170}
\providecolor{OldSeat}{RGB}{128,52,48}
\providecolor{OldRust}{RGB}{150,82,40}
\providecolor{PoolBlue}{RGB}{110,170,215}
\providecolor{Glass1}{RGB}{200,80,70}
\providecolor{Glass2}{RGB}{80,120,190}
\providecolor{Glass3}{RGB}{225,185,70}
\tikzset{
  icframe/.style={rounded corners=1.5pt, draw=GridLine!40!InkMuted, line width=0.35pt},
  ic-barn/.pic={\fill[SeqPale!45] (-0.4,-0.28) rectangle (0.4,0.3); \fill[FieldGreen] (-0.4,-0.28) rectangle (0.4,-0.12);
    \fill[BarnRed] (-0.22,-0.14) rectangle (0.18,0.08); \fill[BarnRed!80!black] (-0.27,0.08) -- (-0.02,0.24) -- (0.23,0.08) -- cycle;
    \fill[white] (-0.07,-0.14) rectangle (0.03,0.0); \draw[white, line width=0.3pt] (-0.07,-0.14) -- (0.03,0.0) (0.03,-0.14) -- (-0.07,0.0);
    \fill[GridLine] (0.24,-0.14) rectangle (0.33,0.17); \fill[GridLine!70!InkMuted] (0.24,0.17) arc (180:0:0.045);
    \draw[icframe] (-0.4,-0.28) rectangle (0.4,0.3);},
  ic-animals/.pic={\fill[FieldGreen!60] (-0.4,-0.28) rectangle (0.4,0.3);
    \fill[white, draw=InkMuted, line width=0.25pt] (-0.12,0.0) ellipse (0.17 and 0.09); \fill[InkMain] (-0.17,0.02) circle (0.03) (-0.06,-0.02) circle (0.025);
    \fill[white, draw=InkMuted, line width=0.25pt] (0.07,0.04) ellipse (0.05 and 0.04); \draw[InkMuted, line width=0.5pt] (-0.22,-0.07) -- (-0.22,-0.15) (-0.02,-0.07) -- (-0.02,-0.15);
    \fill[ZeroCell!60!BarnRed] (0.22,-0.17) ellipse (0.06 and 0.045); \fill[BarnRed] (0.27,-0.13) circle (0.022);
    \fill[HorseBrown] (0.24,0.13) ellipse (0.09 and 0.045); \fill[HorseBrown] (0.31,0.14) -- (0.36,0.22) -- (0.33,0.12) -- cycle;
    \draw[icframe] (-0.4,-0.28) rectangle (0.4,0.3);},
  ic-ride/.pic={\fill[FieldGreen!60] (-0.4,-0.28) rectangle (0.4,0.3);
    \fill[HorseBrown] (-0.02,-0.04) ellipse (0.2 and 0.08); \fill[HorseBrown] (0.12,-0.02) -- (0.22,0.14) -- (0.28,0.12) -- (0.19,-0.06) -- cycle;
    \fill[HorseBrown, rotate around={-25:(0.27,0.13)}] (0.27,0.13) ellipse (0.08 and 0.035);
    \draw[HorseBrown, line width=0.9pt] (-0.15,-0.1) -- (-0.17,-0.22) (-0.06,-0.11) -- (-0.05,-0.22) (0.07,-0.1) -- (0.06,-0.22) (0.15,-0.1) -- (0.17,-0.22);
    \fill[SeqDeep] (-0.1,0.04) rectangle (-0.03,0.16); \fill[OldSkin] (-0.065,0.2) circle (0.04);
    \fill[BarnRed!85] (0.0,0.04) rectangle (0.06,0.14); \fill[OldSkin] (0.03,0.18) circle (0.035);
    \draw[icframe] (-0.4,-0.28) rectangle (0.4,0.3);},
  ic-forest/.pic={\fill[SeqPale!45] (-0.4,-0.28) rectangle (0.4,0.3); \fill[FieldGreen!70] (-0.4,-0.28) rectangle (0.4,-0.05);
    \foreach \x/\h in {-0.33/0.3,-0.24/0.38,-0.15/0.32} \fill[CourtGreen!90!black] (\x-0.06,-0.05) -- (\x,-0.05+\h) -- (\x+0.06,-0.05) -- cycle;
    \fill[PoolBlue] (0.12,-0.17) ellipse (0.22 and 0.07); \fill[BarnRed!70] (0.06,-0.16) -- (0.18,-0.16) -- (0.15,-0.12) -- (0.09,-0.12) -- cycle;
    \fill[HorseBrown!80] (0.16,-0.04) rectangle (0.34,0.08); \fill[HorseBrown] (0.14,0.08) -- (0.25,0.16) -- (0.36,0.08) -- cycle;
    \draw[icframe] (-0.4,-0.28) rectangle (0.4,0.3);},
  ic-worker/.pic={\fill[FieldGreen!60] (-0.4,-0.28) rectangle (0.4,0.3);
    \fill[InkSec] (-0.02,0.12) circle (0.06); \fill[InkSec!70] (-0.02,0.08) -- (0.02,0.02) -- (-0.06,0.02) -- cycle;
    \fill[InkSec, rounded corners=1pt] (-0.08,-0.2) rectangle (0.04,0.04);
    \fill[white, draw=InkMuted, line width=0.25pt] (0.2,-0.12) ellipse (0.12 and 0.06); \fill[InkMain] (0.17,-0.1) circle (0.022);
    \draw[icframe] (-0.4,-0.28) rectangle (0.4,0.3);},
  ic-hills/.pic={\shade[top color=SeqLight!70, bottom color=SeqPale!40!white] (-0.4,-0.28) rectangle (0.4,0.3);
    \fill[HillGreen] (-0.4,-0.02) .. controls (-0.2,0.12) and (0.05,0.0) .. (0.4,0.08) -- (0.4,-0.28) -- (-0.4,-0.28) -- cycle;
    \fill[FieldGreen] (-0.4,-0.28) -- (-0.4,-0.12) -- (0.4,-0.1) -- (0.4,-0.28) -- cycle;
    \draw[icframe] (-0.4,-0.28) rectangle (0.4,0.3);},
  ic-letter/.pic={\fill[ZeroCell] (-0.4,-0.28) rectangle (0.4,0.3);
    \fill[white, draw=InkSec, line width=0.4pt] (-0.25,-0.16) rectangle (0.25,0.16); \draw[InkSec, line width=0.4pt] (-0.25,0.16) -- (0,-0.02) -- (0.25,0.16);
    \fill[BarnRed] (0.14,0.06) rectangle (0.21,0.12);
    \draw[icframe] (-0.4,-0.28) rectangle (0.4,0.3);},
  ic-books/.pic={\fill[ZeroCell] (-0.4,-0.28) rectangle (0.4,0.3);
    \fill[SeqDark] (-0.3,-0.2) rectangle (0.02,-0.11); \fill[BarnRed] (-0.27,-0.11) rectangle (0.0,-0.03); \fill[CourtGreen] (-0.3,-0.03) rectangle (0.03,0.05);
    \fill[BarnRed!90] (0.2,-0.1) circle (0.1); \draw[CourtGreen!80!black, line width=0.6pt] (0.2,0.0) -- (0.23,0.07);
    \draw[icframe] (-0.4,-0.28) rectangle (0.4,0.3);},
  ic-press/.pic={\fill[SeqPale!35] (-0.4,-0.28) rectangle (0.4,0.3); \fill[GridLine!80] (-0.4,-0.28) rectangle (0.4,-0.18);
    \begin{scope}[shift={(-0.33,-0.18)}, scale=0.17] \lpframe{OldFrame}{OldSeat}\lpold\lpplates{3} \end{scope}
    \draw[icframe] (-0.4,-0.28) rectangle (0.4,0.3);},
  ic-pool/.pic={\fill[ZeroCell] (-0.4,-0.28) rectangle (0.4,0.3);
    \fill[CourtGreen, draw=OldSeat, line width=0.9pt] (-0.32,0.02) rectangle (0.02,0.2);
    \foreach \x/\y in {-0.32/0.02,0.02/0.02,-0.32/0.2,0.02/0.2,-0.15/0.02,-0.15/0.2} \fill[InkMain] (\x,\y) circle (0.02);
    \fill[PoolBlue] (-0.05,-0.22) rectangle (0.33,-0.04); \draw[white, line width=0.3pt] (0.0,-0.13) -- (0.28,-0.13);
    \draw[icframe] (-0.4,-0.28) rectangle (0.4,0.3);},
  ic-aircon/.pic={\fill[SeqPale!35] (-0.4,-0.28) rectangle (0.4,0.3); \fill[GridLine!80] (-0.4,-0.28) rectangle (0.4,-0.16);
    \fill[white, draw=InkMuted, line width=0.3pt, rounded corners=0.8pt] (-0.2,0.1) rectangle (0.2,0.22);
    \foreach \v in {0.13,0.16,0.19} \draw[InkMuted, line width=0.2pt] (-0.16,\v) -- (0.16,\v);
    \foreach \x in {-0.12,0,0.12} \draw[SeqLight, line width=0.5pt] (\x,0.07) .. controls (\x+0.03,0.0) and (\x-0.03,-0.03) .. (\x,-0.1);
    \draw[icframe] (-0.4,-0.28) rectangle (0.4,0.3);},
  ic-few/.pic={\fill[SeqPale!35] (-0.4,-0.28) rectangle (0.4,0.3); \fill[GridLine!80] (-0.4,-0.28) rectangle (0.4,-0.16);
    \foreach \x/\s in {-0.22/1,0.24/0.7} {\fill[InkMuted] (\x,-0.16+0.36*\s) circle (0.045*\s); \fill[InkMuted, rounded corners=0.8pt] (\x-0.045*\s,-0.16) rectangle (\x+0.045*\s,-0.16+0.27*\s);}
    \draw[icframe] (-0.4,-0.28) rectangle (0.4,0.3);},
  ic-volley/.pic={\fill[SeqPale!45] (-0.4,-0.28) rectangle (0.4,0.3);
    \fill[BarnRed!35!ZeroCell] (-0.34,-0.22) -- (0.34,-0.22) -- (0.24,0.06) -- (-0.24,0.06) -- cycle;
    \draw[white, line width=0.4pt] (-0.34,-0.22) -- (0.34,-0.22) -- (0.24,0.06) -- (-0.24,0.06) -- cycle;
    \draw[InkMain, line width=0.5pt] (-0.29,-0.08) -- (0.29,-0.08); \draw[InkMain, line width=0.4pt] (-0.29,-0.08) -- (-0.29,0.08) (0.29,-0.08) -- (0.29,0.08);
    \draw[InkMain!70, line width=0.2pt] (-0.29,0.06) -- (0.29,0.06);
    \fill[white, draw=InkSec, line width=0.3pt] (0.08,0.19) circle (0.05);
    \draw[icframe] (-0.4,-0.28) rectangle (0.4,0.3);},
  ic-fields/.pic={\shade[top color=SeqLight!60, bottom color=SeqPale!40!white] (-0.4,0.02) rectangle (0.4,0.3);
    \fill[FieldGreen] (-0.4,-0.28) rectangle (0.4,0.02); \draw[white, line width=0.35pt] (-0.3,-0.22) rectangle (0.3,-0.02) (0,-0.22) -- (0,-0.02);
    \fill[GridLine!70!InkMuted] (0.18,0.02) rectangle (0.36,0.16);
    \draw[icframe] (-0.4,-0.28) rectangle (0.4,0.3);},
  ic-church/.pic={\shade[top color=SeqLight!60, bottom color=SeqPale!40!white] (-0.4,-0.28) rectangle (0.4,0.3);
    \fill[GridLine!60!InkMuted] (-0.16,-0.28) -- (-0.16,0.08) arc (180:0:0.16) -- (0.16,-0.28) -- cycle;
    \fill[Glass1] (-0.1,-0.2) rectangle (-0.01,0.04); \fill[Glass2] (0.01,-0.2) rectangle (0.1,0.04);
    \fill[Glass3] (-0.1,0.06) -- (-0.1,0.08) arc (180:0:0.1) -- (0.1,0.06) -- cycle;
    \draw[icframe] (-0.4,-0.28) rectangle (0.4,0.3);},
}

\providecolor{BarnRed}{RGB}{160,70,58}
\providecolor{FieldGreen}{RGB}{150,182,120}
\providecolor{HillGreen}{RGB}{176,198,150}
\providecolor{HorseBrown}{RGB}{122,84,56}
\providecolor{OldSkin}{RGB}{226,186,150}
\providecolor{CourtGreen}{RGB}{96,146,104}
\providecolor{PoolBlue}{RGB}{110,170,215}
\tikzset{
  fs-horse/.pic={
    \fill[HorseBrown] (0,0.5) ellipse (0.55 and 0.24);
    \fill[HorseBrown] (0.35,0.55) -- (0.62,1.02) -- (0.8,0.96) -- (0.55,0.45) -- cycle;
    \fill[HorseBrown, rotate around={-28:(0.86,0.98)}] (0.86,0.98) ellipse (0.22 and 0.1);
    \draw[HorseBrown, line width=1.6pt] (-0.38,0.35) -- (-0.42,0) (-0.2,0.32) -- (-0.18,0) (0.25,0.32) -- (0.22,0) (0.42,0.35) -- (0.46,0);
    \draw[HorseBrown!70!black, line width=1.2pt] (-0.54,0.55) .. controls (-0.75,0.45) .. (-0.72,0.18);},
  fs-riders/.pic={
    \fill[HorseBrown] (0,0.5) ellipse (0.55 and 0.24);
    \fill[HorseBrown] (0.35,0.55) -- (0.62,1.02) -- (0.8,0.96) -- (0.55,0.45) -- cycle;
    \fill[HorseBrown, rotate around={-28:(0.86,0.98)}] (0.86,0.98) ellipse (0.22 and 0.1);
    \draw[HorseBrown, line width=1.6pt] (-0.38,0.35) -- (-0.42,0) (-0.2,0.32) -- (-0.18,0) (0.25,0.32) -- (0.22,0) (0.42,0.35) -- (0.46,0);
    \draw[HorseBrown!70!black, line width=1.2pt] (-0.54,0.55) .. controls (-0.75,0.45) .. (-0.72,0.18);
    \fill[SeqDeep] (-0.28,0.68) -- (-0.12,0.68) -- (-0.15,1.05) -- (-0.25,1.05) -- cycle; \fill[OldSkin] (-0.2,1.15) circle (0.1);
    \fill[BarnRed!80] (0.0,0.7) -- (0.16,0.7) -- (0.13,1.02) -- (0.03,1.02) -- cycle; \fill[OldSkin] (0.08,1.12) circle (0.09);
    \draw[SeqDeep, line width=1.2pt] (-0.2,0.7) -- (-0.15,0.42); \draw[BarnRed!80, line width=1.2pt] (0.08,0.7) -- (0.13,0.42);},
  fs-cow/.pic={\fill[white, draw=InkMuted, line width=0.3pt] (0,0.22) ellipse (0.26 and 0.13);
    \fill[InkMain] (-0.08,0.26) circle (0.05) (0.1,0.18) circle (0.04);
    \fill[white, draw=InkMuted, line width=0.3pt] (0.3,0.28) ellipse (0.08 and 0.06);
    \draw[InkMuted, line width=0.8pt] (-0.15,0.12) -- (-0.15,0) (0.15,0.12) -- (0.15,0);},
  fs-hen/.pic={\fill[ZeroCell!60!BarnRed] (0,0.06) ellipse (0.07 and 0.05); \fill[BarnRed] (0.06,0.11) circle (0.025);},
  fs-tractor/.pic={\fill[BarnRed] (0,0.25) rectangle (1.0,0.65); \fill[BarnRed] (0.55,0.65) rectangle (0.95,1.05);
    \fill[SeqPale] (0.62,0.7) rectangle (0.88,0.98); \fill[InkMain!80] (0.2,0.22) circle (0.24) (0.92,0.18) circle (0.17);
    \fill[GridLine] (0.2,0.22) circle (0.09) (0.92,0.18) circle (0.06);},
  fs-barn/.pic={\fill[BarnRed] (0,0) rectangle (2.0,1.25); \fill[BarnRed!75!black] (-0.15,1.25) -- (1.0,1.95) -- (2.15,1.25) -- cycle;
    \fill[white] (0.7,0) rectangle (1.3,0.8); \draw[white, line width=0.8pt] (0.7,0) -- (1.3,0.8) (1.3,0) -- (0.7,0.8);
    \fill[white] (0.85,1.3) rectangle (1.15,1.55);
    \fill[GridLine] (2.25,0) rectangle (2.75,2.3); \fill[GridLine!70!InkMuted] (2.25,2.3) arc (180:0:0.25);
    \foreach \y in {0.4,0.9,1.4,1.9} \draw[InkMuted!60, line width=0.3pt] (2.25,\y) -- (2.75,\y);},
  fs-person/.pic={\fill[InkSec] (0,0.62) circle (0.11); \fill[InkSec!70] (-0.06,0.55) -- (0.06,0.55) -- (0,0.45) -- cycle;
    \fill[InkSec, rounded corners=2pt] (-0.12,0) rectangle (0.12,0.46);},
  fs-tree/.pic={\fill[HorseBrown!80] (-0.05,0) rectangle (0.05,0.2); \fill[CourtGreen!85!black] (-0.3,0.15) -- (0,0.95) -- (0.3,0.15) -- cycle;},
  fs-callout/.style={fill=white, fill opacity=0.92, text opacity=1, rounded corners=2pt, inner sep=2pt, font=\scriptsize, align=left},
  fs-lead/.style={InkSec, line width=0.5pt},
}
\providecolor{PoolBlue}{RGB}{110,170,215}
\providecolor{Glass1}{RGB}{200,80,70}
\providecolor{Glass2}{RGB}{80,120,190}
\providecolor{Glass3}{RGB}{225,185,70}
\providecolor{OldFrame}{RGB}{168,186,170}
\providecolor{OldSeat}{RGB}{128,52,48}
\providecolor{WallTone}{RGB}{226,232,238}
\providecolor{FloorTone}{RGB}{200,198,190}
\tikzset{
  fs-shadow/.style={fill=InkMain, opacity=0.12},
  fs-letters/.pic={\fill[fs-shadow] (0,-0.05) ellipse (0.7 and 0.1);
    \foreach \d/\r in {0/-8,0.08/4,0.16/-2} {\begin{scope}[shift={(\d,\d)}, rotate=\r]
      \fill[white, draw=InkSec, line width=0.5pt] (-0.5,0) rectangle (0.5,0.62); \draw[InkSec, line width=0.5pt] (-0.5,0.62) -- (0,0.28) -- (0.5,0.62);\end{scope}}
    \fill[BarnRed] (0.42,0.6) rectangle (0.56,0.72);},
  fs-books/.pic={\fill[fs-shadow] (0,-0.05) ellipse (0.75 and 0.1);
    \fill[SeqDark] (-0.6,0) rectangle (0.5,0.2); \fill[BarnRed] (-0.5,0.2) rectangle (0.45,0.38); \fill[CourtGreen] (-0.62,0.38) rectangle (0.4,0.56);
    \foreach \y in {0.1,0.29,0.47} \draw[white, line width=0.4pt] (-0.4,\y) -- (0.3,\y);},
  fs-food/.pic={\fill[fs-shadow] (0,-0.05) ellipse (0.62 and 0.1);
    \fill[white, draw=InkMuted, line width=0.5pt] (0,0.02) ellipse (0.6 and 0.14);
    \fill[HorseBrown!60] (-0.35,0.06) .. controls (-0.35,0.32) and (0.0,0.32) .. (0.0,0.06) -- cycle;
    \fill[BarnRed!90] (0.25,0.17) circle (0.15); \draw[CourtGreen!80!black, line width=0.8pt] (0.25,0.31) -- (0.29,0.42);},
  fs-dooron/.pic={\fill[SeqPale!60, draw=InkMuted, line width=0.5pt] (0,0) rectangle (1.6,1.75);},
  fs-pooltab/.pic={\fill[CourtGreen, draw=OldSeat, line width=1.4pt] (0,0.35) rectangle (1.0,0.6);
    \draw[OldSeat, line width=1.2pt] (0.08,0.35) -- (0.08,0) (0.92,0.35) -- (0.92,0);
    \foreach \x/\y in {0/0.35,1/0.35,0/0.6,1/0.6,0.5/0.6} \fill[InkMain] (\x,\y) circle (0.03);},
  fs-aircon/.pic={\fill[white, draw=InkMuted, line width=0.5pt, rounded corners=1.5pt] (0,0) rectangle (1.3,0.42);
    \foreach \v in {0.1,0.18,0.26} \draw[InkMuted, line width=0.3pt] (0.12,\v) -- (1.18,\v);
    \foreach \x in {0.3,0.65,1.0} \draw[SeqLight, line width=0.8pt] (\x,-0.08) .. controls (\x+0.08,-0.24) and (\x-0.08,-0.36) .. (\x,-0.52);},
  fs-court/.pic={\fill[BarnRed!35!ZeroCell] (-1.0,0) -- (1.0,0) -- (0.72,0.55) -- (-0.72,0.55) -- cycle;
    \draw[white, line width=0.6pt] (-1.0,0) -- (1.0,0) -- (0.72,0.55) -- (-0.72,0.55) -- cycle (-0.86,0.27) -- (0.86,0.27);
    \draw[InkMain, line width=0.8pt] (-0.9,0.27) -- (-0.9,0.62) (0.9,0.27) -- (0.9,0.62); \draw[InkMain!70, line width=0.4pt] (-0.9,0.6) -- (0.9,0.6);
    \foreach \x in {-0.8,-0.6,...,0.8} \draw[InkMain!35, line width=0.2pt] (\x,0.44) -- (\x,0.6);},
  fs-goal/.pic={\draw[white, line width=0.9pt] (0,0) -- (0,0.35) -- (0.7,0.35) -- (0.7,0);},
  fs-church/.pic={\fill[GridLine!55!InkMuted] (0,0) rectangle (1.8,1.1); \fill[GridLine!40!InkMuted] (-0.1,1.1) -- (0.9,1.55) -- (1.9,1.1) -- cycle;
    \fill[GridLine!55!InkMuted] (1.95,0) rectangle (2.4,1.9); \fill[GridLine!40!InkMuted] (1.95,1.9) -- (2.175,2.5) -- (2.4,1.9) -- cycle;
    \fill[Glass3] (0.75,0.35) -- (0.75,0.7) arc (180:0:0.15) -- (1.05,0.35) -- cycle;
    \fill[Glass1] (0.78,0.38) rectangle (0.88,0.66); \fill[Glass2] (0.92,0.38) rectangle (1.02,0.66);
    \fill[Glass2!70] (0.25,0.45) -- (0.25,0.65) arc (180:0:0.08) -- (0.41,0.45) -- cycle; \fill[Glass1!70] (1.39,0.45) -- (1.39,0.65) arc (180:0:0.08) -- (1.55,0.45) -- cycle;},
}

\subsection{Methodological Illustrations}

\noindent Within these sections, we detail some worked examples of code mappings, taken from the participants in this study, to explain how the abstraction hierarchy works in practice and to demonstrate some of the rules in action.
\subsubsection{S4.1 \& S4.2 Interactive Objects}
\label{sec:s4methoill}

\noindent As stipulated in the methods, those objects which are Interactive Objects are prospectively able to be reproduced at a higher fidelity, predominantly interaction wise. This is in reference to the basis of their derived presence being in the near vicinity field of vision wise to the user. 

\begin{center}
\textit{``dynamic items that can be interacted with (discussed extensively in Part V). These typically small objects are in personal space'' — [<2m] — ``when directly interacted with and most commonly in action space'' — [<20m] — ``when indirectly interacted with.''} \cite{jerald_vr_2016}
\end{center}

\noindent This does not inherently mean that there is more description or more affordances derived of the S4 scene artefact, just that we can possess a higher confidence in respect to defined affordance certainty that directly states it to be an interactive object. \newline

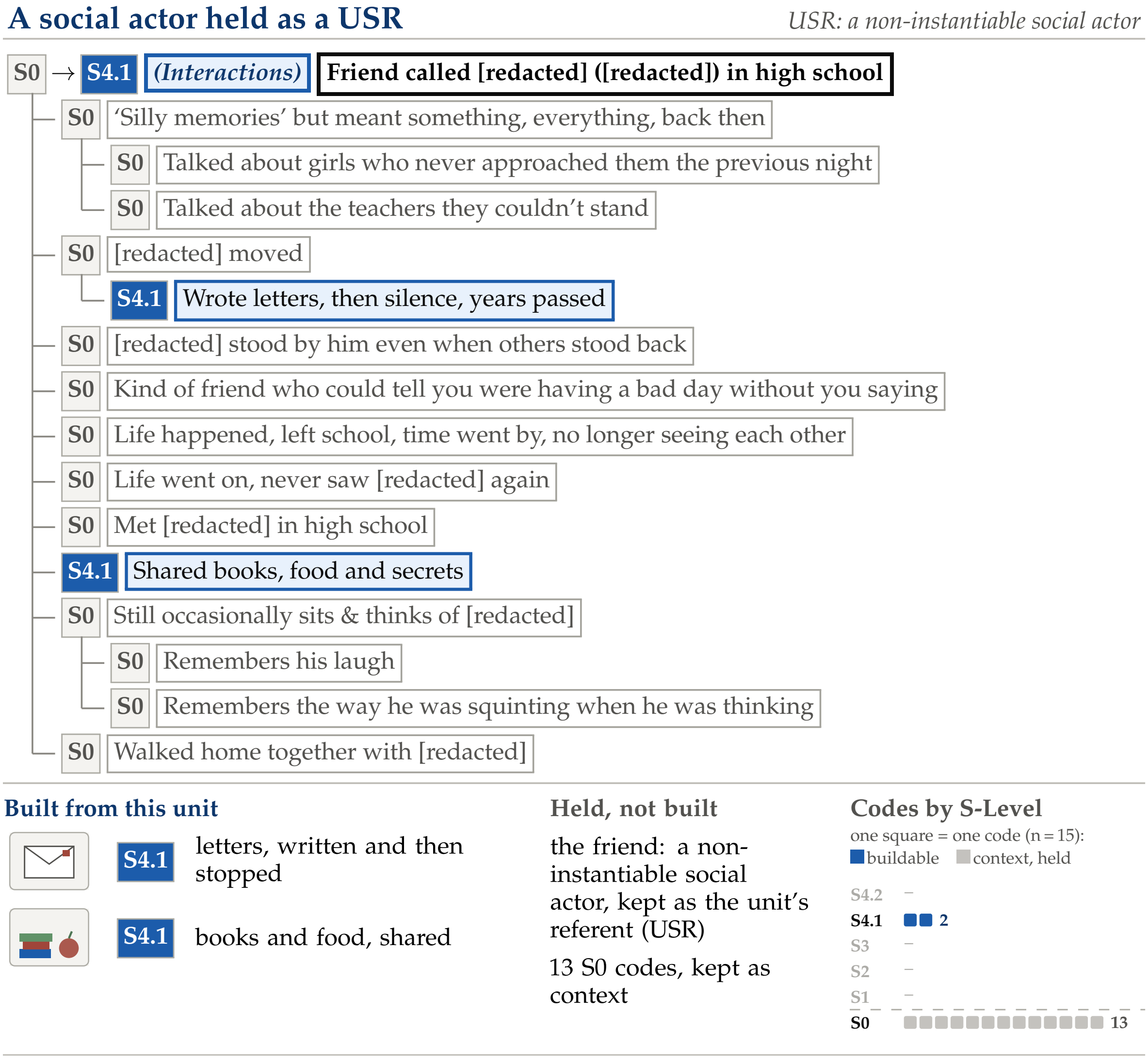
\begin{figure}[H]
\centering
\resizebox{\linewidth}{!}{%
\begin{tikzpicture}[font=\scriptsize, tline/.style={InkMuted, line width=0.5pt}]
\node[anchor=south west, inner sep=1pt, font=\small\bfseries, text=SeqDeep] at (0,0.42) {A social actor held as a USR};
\node[anchor=south east, inner sep=1pt] at (11.60,0.42) {{\color{InkSec}\itshape USR: a non-instantiable social actor}};
\draw[GridLine!60!InkMuted, line width=0.5pt] (0,0.36) -- (11.60,0.36);
\node[anchor=west, inner sep=1pt] (r0) at (0,0) {\rS\,{\scriptsize$\rightarrow$}\,\rD\ \itag\ \pcode{Friend called [redacted] ([redacted]) in high school}};
\node[anchor=west, inner sep=1pt] (r1) at (0.55,-0.460) {\rS\ \ccode{`Silly memories' but meant something, everything, back then}};
\draw[tline] (0.30,-0.460) -- (0.53,-0.460);
\node[anchor=west, inner sep=1pt] (r2) at (1.05,-0.920) {\rS\ \ccode{Talked about girls who never approached them the previous night}};
\draw[tline] (0.80,-0.920) -- (1.03,-0.920);
\node[anchor=west, inner sep=1pt] (r3) at (1.05,-1.380) {\rS\ \ccode{Talked about the teachers they couldn't stand}};
\draw[tline] (0.80,-1.380) -- (1.03,-1.380);
\node[anchor=west, inner sep=1pt] (r4) at (0.55,-1.840) {\rS\ \ccode{[redacted] moved}};
\draw[tline] (0.30,-1.840) -- (0.53,-1.840);
\node[anchor=west, inner sep=1pt] (r5) at (1.05,-2.300) {\rD\ \icode{Wrote letters, then silence, years passed}};
\draw[tline] (0.80,-2.300) -- (1.03,-2.300);
\node[anchor=west, inner sep=1pt] (r6) at (0.55,-2.760) {\rS\ \ccode{[redacted] stood by him even when others stood back}};
\draw[tline] (0.30,-2.760) -- (0.53,-2.760);
\node[anchor=west, inner sep=1pt] (r7) at (0.55,-3.220) {\rS\ \ccode{Kind of friend who could tell you were having a bad day without you saying}};
\draw[tline] (0.30,-3.220) -- (0.53,-3.220);
\node[anchor=west, inner sep=1pt] (r8) at (0.55,-3.680) {\rS\ \ccode{Life happened, left school, time went by, no longer seeing each other}};
\draw[tline] (0.30,-3.680) -- (0.53,-3.680);
\node[anchor=west, inner sep=1pt] (r9) at (0.55,-4.140) {\rS\ \ccode{Life went on, never saw [redacted] again}};
\draw[tline] (0.30,-4.140) -- (0.53,-4.140);
\node[anchor=west, inner sep=1pt] (r10) at (0.55,-4.600) {\rS\ \ccode{Met [redacted] in high school}};
\draw[tline] (0.30,-4.600) -- (0.53,-4.600);
\node[anchor=west, inner sep=1pt] (r11) at (0.55,-5.060) {\rD\ \icode{Shared books, food and secrets}};
\draw[tline] (0.30,-5.060) -- (0.53,-5.060);
\node[anchor=west, inner sep=1pt] (r12) at (0.55,-5.520) {\rS\ \ccode{Still occasionally sits \& thinks of [redacted]}};
\draw[tline] (0.30,-5.520) -- (0.53,-5.520);
\node[anchor=west, inner sep=1pt] (r13) at (1.05,-5.980) {\rS\ \ccode{Remembers his laugh}};
\draw[tline] (0.80,-5.980) -- (1.03,-5.980);
\node[anchor=west, inner sep=1pt] (r14) at (1.05,-6.440) {\rS\ \ccode{Remembers the way he was squinting when he was thinking}};
\draw[tline] (0.80,-6.440) -- (1.03,-6.440);
\node[anchor=west, inner sep=1pt] (r15) at (0.55,-6.900) {\rS\ \ccode{Walked home together with [redacted]}};
\draw[tline] (0.30,-6.900) -- (0.53,-6.900);
\draw[tline] (0.30,-0.190) -- (0.30,-6.900);
\draw[tline] (0.80,-0.650) -- (0.80,-1.380);
\draw[tline] (0.80,-2.030) -- (0.80,-2.300);
\draw[tline] (0.80,-5.710) -- (0.80,-6.440);
\draw[GridLine!60!InkMuted, line width=0.5pt] (0,-7.20) -- (11.60,-7.20);
\node[anchor=north west, inner sep=0pt, font=\scriptsize\bfseries, text=SeqDeep] (bhB) at (0.00,-7.35) {Built from this unit};
\node[anchor=north west, inner sep=0pt, text width=3.25cm, align=left, minimum height=0.62cm, execute at begin node={\hyphenpenalty=10000}] (btB0) at ($(bhB.south west -| 0.00,0)+(1.95,-0.14)$) {letters, written and then stopped};
\node[inner sep=0pt, anchor=west] at ($(btB0.west)+(-0.8,0)$) {\rD};
\pic at ($(btB0.west)+(-1.48,0)$) {ic-letter};
\node[anchor=north west, inner sep=0pt, text width=3.25cm, align=left, minimum height=0.62cm, execute at begin node={\hyphenpenalty=10000}] (btB1) at ($(btB0.south west -| 0.00,0)+(1.95,-0.14)$) {books and food, shared};
\node[inner sep=0pt, anchor=west] at ($(btB1.west)+(-0.8,0)$) {\rD};
\pic at ($(btB1.west)+(-1.48,0)$) {ic-books};
\path let \p1=(btB1.south) in coordinate (cbsw) at (0.00,\y1-0.04cm);
\node[anchor=north west, text width=2.70cm, align=left, inner sep=0pt, execute at begin node={\hyphenpenalty=10000}] (ch) at (5.55,-7.35) {{\bfseries\color{InkSec}Held, not built}\\[3pt]the friend: a non-instantiable social actor, kept as the unit's referent (USR)\\[3pt]13 S0 codes, kept as context};
\node[anchor=north west, inner sep=0pt, font=\scriptsize\bfseries, text=InkSec] at (8.60,-7.35) {Codes by S-Level};
\node[anchor=north west, inner sep=0pt, font=\tiny, text=InkSec] at (8.60,-7.65) {one square = one code (n\,=\,15):};
\node[anchor=north west, inner sep=0pt, font=\tiny, text=InkSec] at (8.60,-7.87) {\textcolor{SeqDark}{\rule{1.4mm}{1.4mm}}\,buildable\quad\textcolor{ZeroCell!55!InkMuted}{\rule{1.4mm}{1.4mm}}\,context, held};
\node[anchor=west, inner sep=0pt, font=\tiny\bfseries, text=InkMuted!70] at (8.60,-8.330) {S4.2};
\node[anchor=west, inner sep=0pt, font=\tiny, text=InkMuted!70] at (9.15,-8.330) {--};
\node[anchor=west, inner sep=0pt, font=\tiny\bfseries, text=InkMain] at (8.60,-8.590) {S4.1};
\fill[SeqDark, rounded corners=0.6pt] (9.150,-8.655) rectangle ++(0.13,0.13);
\fill[SeqDark, rounded corners=0.6pt] (9.308,-8.655) rectangle ++(0.13,0.13);
\node[anchor=west, inner sep=0pt, font=\tiny\bfseries, text=SeqDeep] at (9.506,-8.590) {2};
\node[anchor=west, inner sep=0pt, font=\tiny\bfseries, text=InkMuted!70] at (8.60,-8.850) {S3};
\node[anchor=west, inner sep=0pt, font=\tiny, text=InkMuted!70] at (9.15,-8.850) {--};
\node[anchor=west, inner sep=0pt, font=\tiny\bfseries, text=InkMuted!70] at (8.60,-9.110) {S2};
\node[anchor=west, inner sep=0pt, font=\tiny, text=InkMuted!70] at (9.15,-9.110) {--};
\node[anchor=west, inner sep=0pt, font=\tiny\bfseries, text=InkMuted!70] at (8.60,-9.370) {S1};
\node[anchor=west, inner sep=0pt, font=\tiny, text=InkMuted!70] at (9.15,-9.370) {--};
\node[anchor=west, inner sep=0pt, font=\tiny\bfseries, text=InkMain] at (8.60,-9.630) {S0};
\fill[ZeroCell!55!InkMuted, rounded corners=0.6pt] (9.150,-9.695) rectangle ++(0.13,0.13);
\fill[ZeroCell!55!InkMuted, rounded corners=0.6pt] (9.308,-9.695) rectangle ++(0.13,0.13);
\fill[ZeroCell!55!InkMuted, rounded corners=0.6pt] (9.466,-9.695) rectangle ++(0.13,0.13);
\fill[ZeroCell!55!InkMuted, rounded corners=0.6pt] (9.624,-9.695) rectangle ++(0.13,0.13);
\fill[ZeroCell!55!InkMuted, rounded corners=0.6pt] (9.782,-9.695) rectangle ++(0.13,0.13);
\fill[ZeroCell!55!InkMuted, rounded corners=0.6pt] (9.940,-9.695) rectangle ++(0.13,0.13);
\fill[ZeroCell!55!InkMuted, rounded corners=0.6pt] (10.098,-9.695) rectangle ++(0.13,0.13);
\fill[ZeroCell!55!InkMuted, rounded corners=0.6pt] (10.256,-9.695) rectangle ++(0.13,0.13);
\fill[ZeroCell!55!InkMuted, rounded corners=0.6pt] (10.414,-9.695) rectangle ++(0.13,0.13);
\fill[ZeroCell!55!InkMuted, rounded corners=0.6pt] (10.572,-9.695) rectangle ++(0.13,0.13);
\fill[ZeroCell!55!InkMuted, rounded corners=0.6pt] (10.730,-9.695) rectangle ++(0.13,0.13);
\fill[ZeroCell!55!InkMuted, rounded corners=0.6pt] (10.888,-9.695) rectangle ++(0.13,0.13);
\fill[ZeroCell!55!InkMuted, rounded corners=0.6pt] (11.046,-9.695) rectangle ++(0.13,0.13);
\node[anchor=west, inner sep=0pt, font=\tiny\bfseries, text=InkSec] at (11.244,-9.630) {13};
\draw[GridLine!40!InkMuted, line width=0.4pt, dashed] (8.60,-9.500) -- (11.60,-9.500);
\path let \p1=(cbsw), \p2=(ch.south), \n1={min(\y1,\y2,-9.780cm)-0.18cm} in coordinate (wy) at (0,\n1);
\draw[GridLine!60!InkMuted, line width=0.4pt] (wy) -- (wy -| {11.60,0});
\node[anchor=north west, inner sep=0pt, text width=11.60cm, align=left, text=InkMain, execute at begin node={\hyphenpenalty=10000}] at ($(wy)+(0,-0.12)$) {\textbf{Why this mapping:} Two S4.1 children afford interactions with the friend, so the parent is tagged \emph{(Interactions)}.};
\end{tikzpicture}%

}
\caption{Code unit for a participant's high-school friend. The parent names a person but no place, object or action, so on its own it sits at S0; two S4.1 children afford interactions with the friend, so it is tagged \emph{(Interactions)} and retained as a USR, a non-instantiable social actor (Section~\ref{sec:underspecsemantics}). Highlighted codes are instantiable; the remaining S0 codes are kept as context. Bottom: what the unit yields, and its codes by S-Level.}
\label{fig:s4friend}
\end{figure}

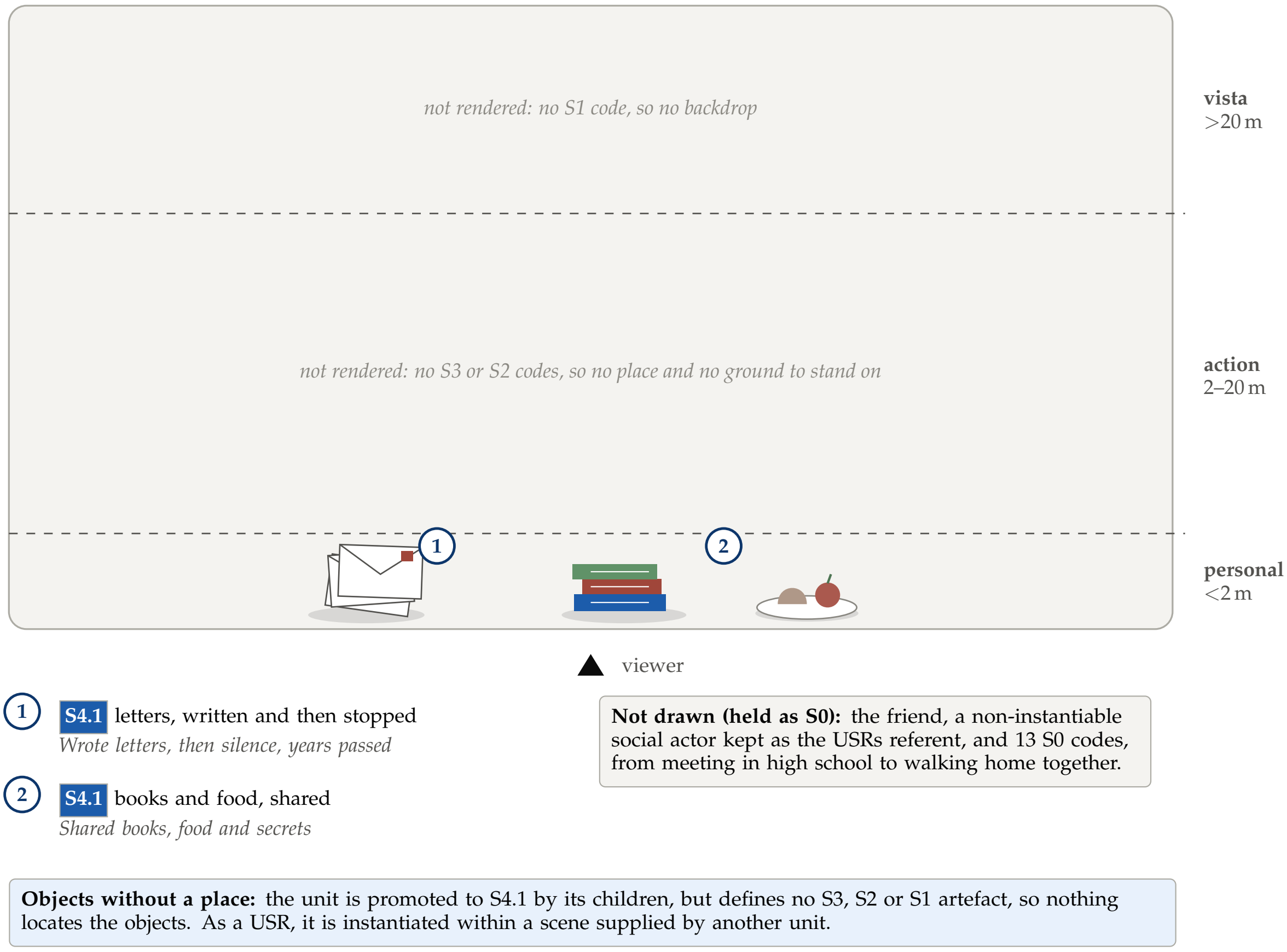
\begin{figure}[H]
\centering
\resizebox{\linewidth}{!}{%
\begin{tikzpicture}
\begin{scope}
\clip[rounded corners=6pt] (0,0) rectangle (14.00,7.50);
\def\W{14}\def\Hz{5.0}\def\Top{7.5}

\fill[ZeroCell] (0.00,1.15) rectangle (14.00,5.00);

\node[font=\scriptsize\itshape, text=InkMuted, align=center] at (7.00,3.08) {not rendered: no S3 or S2 codes, so no place and no ground to stand on};
\fill[ZeroCell] (0.00,5.00) rectangle (14.00,7.50);

\node[font=\scriptsize\itshape, text=InkMuted, align=center] at (7.00,6.25) {not rendered: no S1 code, so no backdrop};
\fill[ZeroCell] (0.00,0.00) rectangle (14.00,1.15);

\pic at (4.3,0.22) {fs-letters}; \pic at (7.4,0.22) {fs-books}; \pic at (9.6,0.24) {fs-food};
\end{scope}
\draw[GridLine!40!InkMuted, line width=0.6pt, rounded corners=6pt] (0,0) rectangle (14.00,7.50);
\draw[InkSec, dashed, line width=0.5pt] (0,1.15) -- (14.15,1.15);
\draw[InkSec, dashed, line width=0.5pt] (0,5.00) -- (14.15,5.00);
\node[anchor=west, font=\scriptsize, align=left, text=InkSec] at (14.25,0.58) {\textbf{personal}\\$<$2\,m};
\node[anchor=west, font=\scriptsize, align=left, text=InkSec] at (14.25,3.05) {\textbf{action}\\2--20\,m};
\node[anchor=west, font=\scriptsize, align=left, text=InkSec] at (14.25,6.25) {\textbf{vista}\\$>$20\,m};
\tikzset{fs-mark/.style={circle, fill=white, draw=SeqDeep, line width=0.9pt, inner sep=0pt, minimum size=4.2mm, font=\scriptsize\bfseries, text=SeqDeep}}
\node[fs-mark] at (5.15,1.00) {1};
\node[fs-mark] at (8.60,1.00) {2};
\fill[InkMain] (7.00,-0.3) -- (6.84,-0.56) -- (7.16,-0.56) -- cycle;
\node[font=\scriptsize, text=InkSec, anchor=west] at (7.25,-0.43) {viewer};
\tikzset{fs-key/.style={anchor=north west, font=\scriptsize, align=left, inner sep=0pt, text width=6.35cm, execute at begin node={\hyphenpenalty=10000}}}
\node[fs-mark, anchor=north west] at (0.00,-0.83) {1};
\node[fs-key] at (0.60,-0.85) {\rD\ letters, written and then stopped\\{\color{InkSec}\itshape Wrote letters, then silence, years passed}};
\node[fs-mark, anchor=north west] at (0.00,-1.83) {2};
\node[fs-key] at (0.60,-1.85) {\rD\ books and food, shared\\{\color{InkSec}\itshape Shared books, food and secrets}};
\node[anchor=north west, font=\scriptsize, text width=6.35cm, align=left, inner sep=4pt, draw=GridLine!40!InkMuted, rounded corners=2pt, fill=ZeroCell, execute at begin node={\hyphenpenalty=10000}] (held) at (7.1,-0.80) {\textbf{Not drawn (held as S0):} the friend, a non-instantiable social actor kept as the USRs referent, and 13 S0 codes, from meeting in high school to walking home together.};
\path let \p1=(held.south) in coordinate (lowk) at (0,{min(\y1,-2.85cm)-0.15cm});
\node[anchor=north west, font=\scriptsize, text width=13.75cm, align=left, inner sep=4pt, draw=GridLine!40!InkMuted, rounded corners=2pt, fill=UpPale, execute at begin node={\hyphenpenalty=10000}] at (lowk) {\textbf{Objects without a place:} the unit is promoted to S4.1 by its children, but defines no S3, S2 or S1 artefact, so nothing locates the objects. As a USR, it is instantiated within a scene supplied by another unit.};
\end{tikzpicture}%
}
\caption{Prospective scene preview for the friend unit (Figure~\ref{fig:s4friend}). Its two S4.1 children yield objects within reach, but with no S3, S2 or S1 codes there is no place, ground or backdrop to set them in (shaded). S0 codes, including the friend, are not drawn. An illustrative composition, not an implemented scene.}
\label{fig:s4friendscene}
\end{figure}

\noindent This is due to us following the ruling under the abstraction hierarchy. If the cohesive element has sufficient context elucidating child codes to add description which warrants promotion, one can promote it, so long as the code has an `(Interactions)' specifier, denoting it as a USR. This allows us to understand it is coded to that level because of the interactions it comprises. 

This therefore allows us to see that even though the prospective friend scene artefact cannot be instantiated, it will instead serve as a USR, specifically, a non-instantiable social actor.

Our rationale behind doing this is down to the fact that there are instantiable scene artefacts, with in this case child relation to the friend, which we can prospectively derive into a 3D-VR scene (see Section~\ref{sec:underspecsemantics}). We therefore treat the cohesive unit in an episodic manner, and pending later elucidation, we can immediately not only instantiate the prior USR with definitive affordances to its appropriate S-Level (S4 in this instance), but also then enhance the detail of the entire scene. We can see that, pending there being clarification upon the friend [redacted], every dependent child code to the definition of friend [redacted] will solely be capable of serving as a USR, with the friend artefact not being instantiable by itself in isolation.\newline

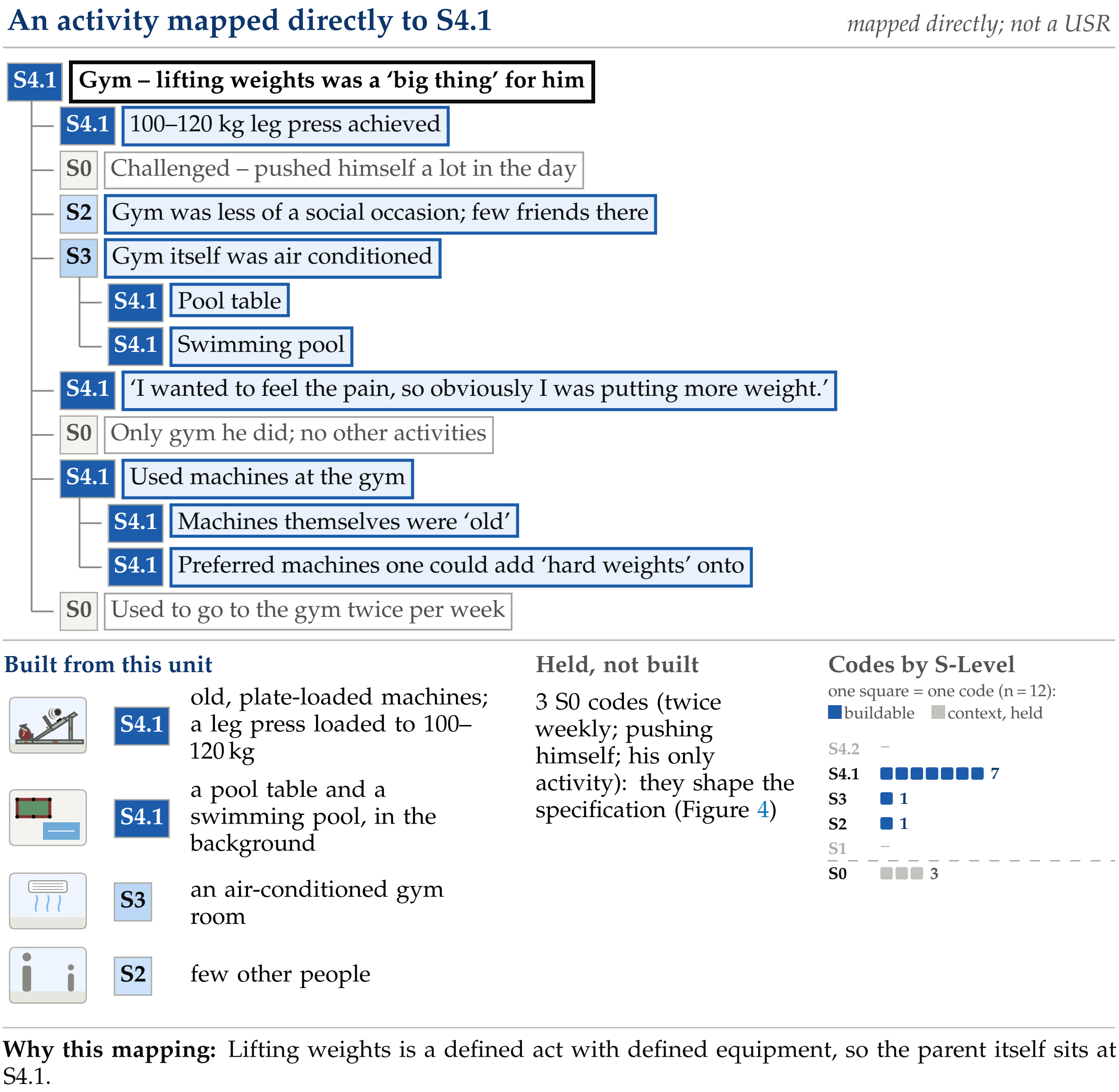
\begin{figure}[H]
\centering
\resizebox{\linewidth}{!}{%
\begin{tikzpicture}[font=\scriptsize, tline/.style={InkMuted, line width=0.5pt}]
\node[anchor=south west, inner sep=1pt, font=\small\bfseries, text=SeqDeep] at (0,0.42) {An activity mapped directly to S4.1};
\node[anchor=south east, inner sep=1pt] at (11.60,0.42) {{\color{InkSec}\itshape mapped directly; not a USR}};
\draw[GridLine!60!InkMuted, line width=0.5pt] (0,0.36) -- (11.60,0.36);
\node[anchor=west, inner sep=1pt] (r0) at (0,0) {\rD\ \pcode{Gym -- lifting weights was a `big thing' for him}};
\node[anchor=west, inner sep=1pt] (r1) at (0.55,-0.460) {\rD\ \icode{100--120 kg leg press achieved}};
\draw[tline] (0.30,-0.460) -- (0.53,-0.460);
\node[anchor=west, inner sep=1pt] (r2) at (0.55,-0.920) {\rS\ \ccode{Challenged -- pushed himself a lot in the day}};
\draw[tline] (0.30,-0.920) -- (0.53,-0.920);
\node[anchor=west, inner sep=1pt] (r3) at (0.55,-1.380) {\rB\ \icode{Gym was less of a social occasion; few friends there}};
\draw[tline] (0.30,-1.380) -- (0.53,-1.380);
\node[anchor=west, inner sep=1pt] (r4) at (0.55,-1.840) {\rC\ \icode{Gym itself was air conditioned}};
\draw[tline] (0.30,-1.840) -- (0.53,-1.840);
\node[anchor=west, inner sep=1pt] (r5) at (1.05,-2.300) {\rD\ \icode{Pool table}};
\draw[tline] (0.80,-2.300) -- (1.03,-2.300);
\node[anchor=west, inner sep=1pt] (r6) at (1.05,-2.760) {\rD\ \icode{Swimming pool}};
\draw[tline] (0.80,-2.760) -- (1.03,-2.760);
\node[anchor=west, inner sep=1pt] (r7) at (0.55,-3.220) {\rD\ \icode{`I wanted to feel the pain, so obviously I was putting more weight.'}};
\draw[tline] (0.30,-3.220) -- (0.53,-3.220);
\node[anchor=west, inner sep=1pt] (r8) at (0.55,-3.680) {\rS\ \ccode{Only gym he did; no other activities}};
\draw[tline] (0.30,-3.680) -- (0.53,-3.680);
\node[anchor=west, inner sep=1pt] (r9) at (0.55,-4.140) {\rD\ \icode{Used machines at the gym}};
\draw[tline] (0.30,-4.140) -- (0.53,-4.140);
\node[anchor=west, inner sep=1pt] (r10) at (1.05,-4.600) {\rD\ \icode{Machines themselves were `old'}};
\draw[tline] (0.80,-4.600) -- (1.03,-4.600);
\node[anchor=west, inner sep=1pt] (r11) at (1.05,-5.060) {\rD\ \icode{Preferred machines one could add `hard weights' onto}};
\draw[tline] (0.80,-5.060) -- (1.03,-5.060);
\node[anchor=west, inner sep=1pt] (r12) at (0.55,-5.520) {\rS\ \ccode{Used to go to the gym twice per week}};
\draw[tline] (0.30,-5.520) -- (0.53,-5.520);
\draw[tline] (0.30,-0.190) -- (0.30,-5.520);
\draw[tline] (0.80,-2.030) -- (0.80,-2.760);
\draw[tline] (0.80,-4.330) -- (0.80,-5.060);
\draw[GridLine!60!InkMuted, line width=0.5pt] (0,-5.82) -- (11.60,-5.82);
\node[anchor=north west, inner sep=0pt, font=\scriptsize\bfseries, text=SeqDeep] (bhB) at (0.00,-5.97) {Built from this unit};
\node[anchor=north west, inner sep=0pt, text width=3.25cm, align=left, minimum height=0.62cm, execute at begin node={\hyphenpenalty=10000}] (btB0) at ($(bhB.south west -| 0.00,0)+(1.95,-0.14)$) {old, plate-loaded machines; a leg press loaded to 100--120\,kg};
\node[inner sep=0pt, anchor=west] at ($(btB0.west)+(-0.8,0)$) {\rD};
\pic at ($(btB0.west)+(-1.48,0)$) {ic-press};
\node[anchor=north west, inner sep=0pt, text width=3.25cm, align=left, minimum height=0.62cm, execute at begin node={\hyphenpenalty=10000}] (btB1) at ($(btB0.south west -| 0.00,0)+(1.95,-0.14)$) {a pool table and a swimming pool, in the background};
\node[inner sep=0pt, anchor=west] at ($(btB1.west)+(-0.8,0)$) {\rD};
\pic at ($(btB1.west)+(-1.48,0)$) {ic-pool};
\node[anchor=north west, inner sep=0pt, text width=3.25cm, align=left, minimum height=0.62cm, execute at begin node={\hyphenpenalty=10000}] (btB2) at ($(btB1.south west -| 0.00,0)+(1.95,-0.14)$) {an air-conditioned gym room};
\node[inner sep=0pt, anchor=west] at ($(btB2.west)+(-0.8,0)$) {\rC};
\pic at ($(btB2.west)+(-1.48,0)$) {ic-aircon};
\node[anchor=north west, inner sep=0pt, text width=3.25cm, align=left, minimum height=0.62cm, execute at begin node={\hyphenpenalty=10000}] (btB3) at ($(btB2.south west -| 0.00,0)+(1.95,-0.14)$) {few other people};
\node[inner sep=0pt, anchor=west] at ($(btB3.west)+(-0.8,0)$) {\rB};
\pic at ($(btB3.west)+(-1.48,0)$) {ic-few};
\path let \p1=(btB3.south) in coordinate (cbsw) at (0.00,\y1-0.04cm);
\node[anchor=north west, text width=2.70cm, align=left, inner sep=0pt, execute at begin node={\hyphenpenalty=10000}] (ch) at (5.55,-5.97) {{\bfseries\color{InkSec}Held, not built}\\[3pt]3 S0 codes (twice weekly; pushing himself; his only activity): they shape the specification (Figure~\ref{fig:context})};
\node[anchor=north west, inner sep=0pt, font=\scriptsize\bfseries, text=InkSec] at (8.60,-5.97) {Codes by S-Level};
\node[anchor=north west, inner sep=0pt, font=\tiny, text=InkSec] at (8.60,-6.27) {one square = one code (n\,=\,12):};
\node[anchor=north west, inner sep=0pt, font=\tiny, text=InkSec] at (8.60,-6.49) {\textcolor{SeqDark}{\rule{1.4mm}{1.4mm}}\,buildable\quad\textcolor{ZeroCell!55!InkMuted}{\rule{1.4mm}{1.4mm}}\,context, held};
\node[anchor=west, inner sep=0pt, font=\tiny\bfseries, text=InkMuted!70] at (8.60,-6.950) {S4.2};
\node[anchor=west, inner sep=0pt, font=\tiny, text=InkMuted!70] at (9.15,-6.950) {--};
\node[anchor=west, inner sep=0pt, font=\tiny\bfseries, text=InkMain] at (8.60,-7.210) {S4.1};
\fill[SeqDark, rounded corners=0.6pt] (9.150,-7.275) rectangle ++(0.13,0.13);
\fill[SeqDark, rounded corners=0.6pt] (9.308,-7.275) rectangle ++(0.13,0.13);
\fill[SeqDark, rounded corners=0.6pt] (9.466,-7.275) rectangle ++(0.13,0.13);
\fill[SeqDark, rounded corners=0.6pt] (9.624,-7.275) rectangle ++(0.13,0.13);
\fill[SeqDark, rounded corners=0.6pt] (9.782,-7.275) rectangle ++(0.13,0.13);
\fill[SeqDark, rounded corners=0.6pt] (9.940,-7.275) rectangle ++(0.13,0.13);
\fill[SeqDark, rounded corners=0.6pt] (10.098,-7.275) rectangle ++(0.13,0.13);
\node[anchor=west, inner sep=0pt, font=\tiny\bfseries, text=SeqDeep] at (10.296,-7.210) {7};
\node[anchor=west, inner sep=0pt, font=\tiny\bfseries, text=InkMain] at (8.60,-7.470) {S3};
\fill[SeqDark, rounded corners=0.6pt] (9.150,-7.535) rectangle ++(0.13,0.13);
\node[anchor=west, inner sep=0pt, font=\tiny\bfseries, text=SeqDeep] at (9.348,-7.470) {1};
\node[anchor=west, inner sep=0pt, font=\tiny\bfseries, text=InkMain] at (8.60,-7.730) {S2};
\fill[SeqDark, rounded corners=0.6pt] (9.150,-7.795) rectangle ++(0.13,0.13);
\node[anchor=west, inner sep=0pt, font=\tiny\bfseries, text=SeqDeep] at (9.348,-7.730) {1};
\node[anchor=west, inner sep=0pt, font=\tiny\bfseries, text=InkMuted!70] at (8.60,-7.990) {S1};
\node[anchor=west, inner sep=0pt, font=\tiny, text=InkMuted!70] at (9.15,-7.990) {--};
\node[anchor=west, inner sep=0pt, font=\tiny\bfseries, text=InkMain] at (8.60,-8.250) {S0};
\fill[ZeroCell!55!InkMuted, rounded corners=0.6pt] (9.150,-8.315) rectangle ++(0.13,0.13);
\fill[ZeroCell!55!InkMuted, rounded corners=0.6pt] (9.308,-8.315) rectangle ++(0.13,0.13);
\fill[ZeroCell!55!InkMuted, rounded corners=0.6pt] (9.466,-8.315) rectangle ++(0.13,0.13);
\node[anchor=west, inner sep=0pt, font=\tiny\bfseries, text=InkSec] at (9.664,-8.250) {3};
\draw[GridLine!40!InkMuted, line width=0.4pt, dashed] (8.60,-8.120) -- (11.60,-8.120);
\path let \p1=(cbsw), \p2=(ch.south), \n1={min(\y1,\y2,-8.400cm)-0.18cm} in coordinate (wy) at (0,\n1);
\draw[GridLine!60!InkMuted, line width=0.4pt] (wy) -- (wy -| {11.60,0});
\node[anchor=north west, inner sep=0pt, text width=11.60cm, align=left, text=InkMain, execute at begin node={\hyphenpenalty=10000}] at ($(wy)+(0,-0.12)$) {\textbf{Why this mapping:} Lifting weights is a defined act with defined equipment, so the parent itself sits at S4.1.};
\end{tikzpicture}%

}
\caption{Code unit for a participant's gym activity. Lifting weights is a defined act with defined equipment, so the parent is mapped directly to S4.1. Highlighted codes are instantiable; the S0 codes shape how the artefact is specified (Figure~\ref{fig:context}). Bottom: what the unit yields, and its codes by S-Level.}
\label{fig:s4gym}
\end{figure}

\noindent Above, we can see the example of gym activity, mapped to S4.1 level. This code is not promoted as a USR like the prior example, but rather belongs to be mapped to the S4 abstraction level. There is arguably in cases a rather subtle distinction when determining whether a cohesive grouping such as the above gym-activity maps to S3 or S4, as much of such a prospective scene could be mapped to S3. The key distinction here is, the action of lifting weights is distinctly a defined activity, and possesses fairly consistently acknowledged affordances. Although gyms, of course, do inherently differ, the action of weight lifting is rather universal, and a gym-goer is going to be able to recognise, even if not explicitly recall somewhat universal gym exercises. In the case of the above S4 code, there is further definition within this grouping of the participant's favourites as well as child codes.

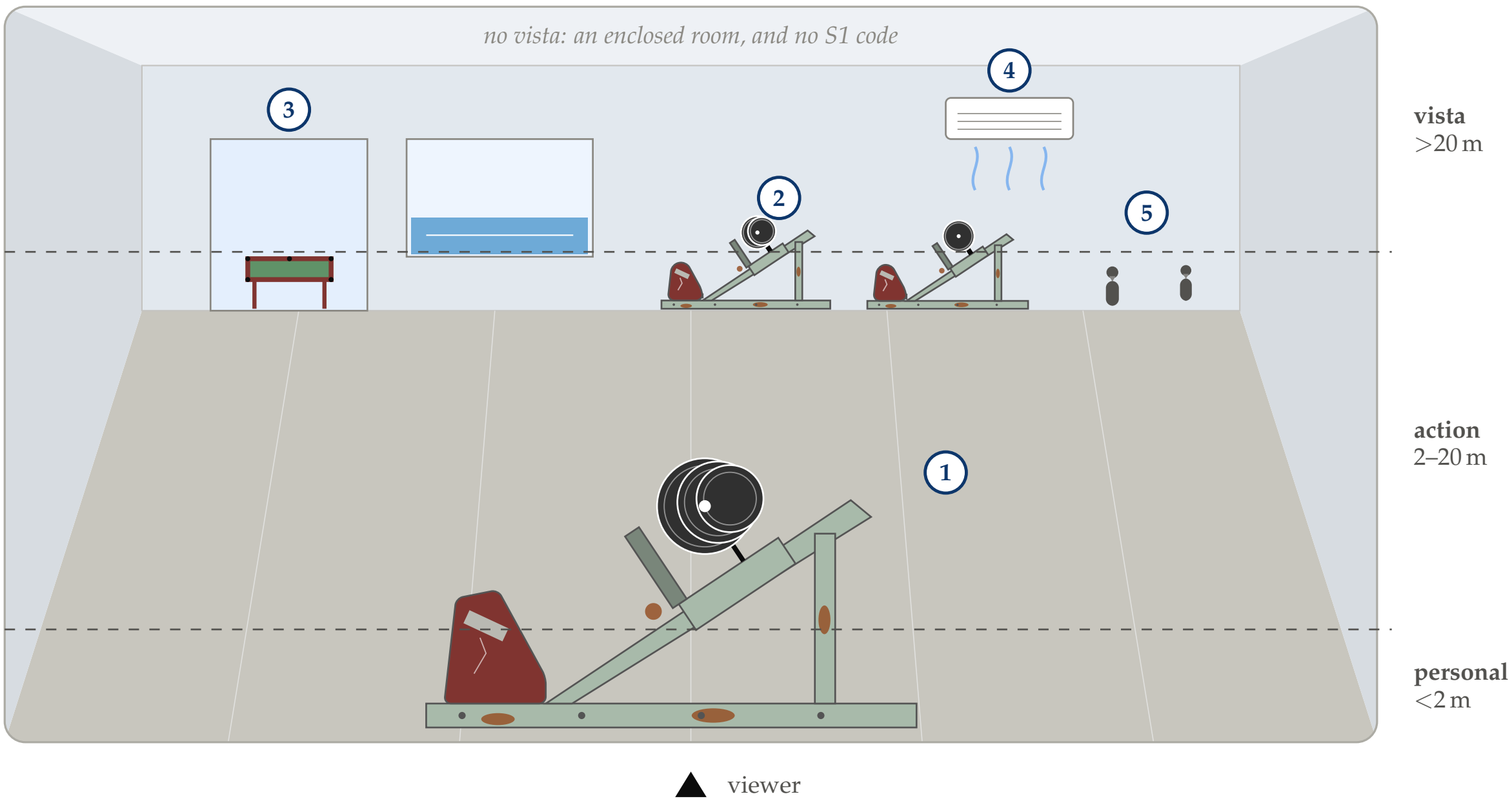
\begin{figure}[H]
\centering
\resizebox{\linewidth}{!}{%
\begin{tikzpicture}
\begin{scope}
\clip[rounded corners=6pt] (0,0) rectangle (14.00,7.50);
\def\W{14}\def\Hz{5.0}\def\Top{7.5}

\fill[FloorTone] (0,0) -- (\W,0) -- (12.6,4.4) -- (1.4,4.4) -- cycle;
\fill[WallTone] (1.4,4.4) rectangle (12.6,6.9);
\fill[WallTone!88!InkMuted] (0,0) -- (1.4,4.4) -- (1.4,6.9) -- (0,\Top) -- cycle;
\fill[WallTone!88!InkMuted] (\W,0) -- (12.6,4.4) -- (12.6,6.9) -- (\W,\Top) -- cycle;
\fill[WallTone!60!white] (0,\Top) -- (\W,\Top) -- (12.6,6.9) -- (1.4,6.9) -- cycle;
\draw[InkMuted!50, line width=0.4pt] (1.4,4.4) -- (12.6,4.4) -- (12.6,6.9) -- (1.4,6.9) -- cycle;
\foreach \x in {3.0,5.0,7.0,9.0,11.0} \draw[InkMuted!25, line width=0.3pt] (\x,4.4) -- (\x*1.18-1.26,0);
\fill[SeqPale!55, draw=InkMuted, line width=0.5pt] (2.1,4.4) rectangle (3.7,6.15);
\pic[scale=0.85] at (2.48,4.42) {fs-pooltab};
\fill[SeqPale!35, draw=InkMuted, line width=0.5pt] (4.1,4.95) rectangle (6.0,6.15);
\fill[PoolBlue] (4.15,4.98) rectangle (5.95,5.35); \draw[white, line width=0.4pt] (4.3,5.17) -- (5.8,5.17);
\pic at (9.6,6.15) {fs-aircon};
\begin{scope}[shift={(6.7,4.42)}, scale=0.42] \lpframe{OldFrame}{OldSeat}\lpold\lpplates{2} \end{scope}
\begin{scope}[shift={(8.8,4.42)}, scale=0.4] \lpframe{OldFrame}{OldSeat}\lpold\lpplates{1} \end{scope}
\pic[scale=0.55] at (11.3,4.45) {fs-person}; \pic[scale=0.5] at (12.05,4.5) {fs-person};
\begin{scope}[shift={(4.3,0.15)}, scale=1.22] \lpframe{OldFrame}{OldSeat}\lpold\lpplates{3} \end{scope}
\node[font=\scriptsize\itshape, text=InkMuted, align=center] at (7.0,7.2) {no vista: an enclosed room, and no S1 code};

\end{scope}
\draw[GridLine!40!InkMuted, line width=0.6pt, rounded corners=6pt] (0,0) rectangle (14.00,7.50);
\draw[InkSec, dashed, line width=0.5pt] (0,1.15) -- (14.15,1.15);
\draw[InkSec, dashed, line width=0.5pt] (0,5.00) -- (14.15,5.00);
\node[anchor=west, font=\scriptsize, align=left, text=InkSec] at (14.25,0.58) {\textbf{personal}\\$<$2\,m};
\node[anchor=west, font=\scriptsize, align=left, text=InkSec] at (14.25,3.05) {\textbf{action}\\2--20\,m};
\node[anchor=west, font=\scriptsize, align=left, text=InkSec] at (14.25,6.25) {\textbf{vista}\\$>$20\,m};
\tikzset{fs-mark/.style={circle, fill=white, draw=SeqDeep, line width=0.9pt, inner sep=0pt, minimum size=4.2mm, font=\scriptsize\bfseries, text=SeqDeep}}
\node[fs-mark] at (9.60,2.75) {1};
\node[fs-mark] at (7.90,5.55) {2};
\node[fs-mark] at (2.90,6.45) {3};
\node[fs-mark] at (10.25,6.85) {4};
\node[fs-mark] at (11.65,5.40) {5};
\fill[InkMain] (7.00,-0.3) -- (6.84,-0.56) -- (7.16,-0.56) -- cycle;
\node[font=\scriptsize, text=InkSec, anchor=west] at (7.25,-0.43) {viewer};
\tikzset{fs-key/.style={anchor=north west, font=\scriptsize, align=left, inner sep=0pt, text width=6.35cm, execute at begin node={\hyphenpenalty=10000}}}
\node[fs-mark, anchor=north west] at (0.00,-0.83) {1};
\node[fs-key] at (0.60,-0.85) {\rD\ an old leg press, loaded to 100--120\,kg\\{\color{InkSec}\itshape 100--120\,kg leg press achieved (+1)}};
\node[fs-mark, anchor=north west] at (0.00,-1.83) {2};
\node[fs-key] at (0.60,-1.85) {\rD\ other old machines that take `hard weights'\\{\color{InkSec}\itshape Used machines at the gym (+2)}};
\node[fs-mark, anchor=north west] at (0.00,-2.83) {3};
\node[fs-key] at (0.60,-2.85) {\rD\ a pool table and a pool, beyond the gym\\{\color{InkSec}\itshape Pool table; Swimming pool}};
\node[fs-mark, anchor=north west] at (7.10,-0.83) {4};
\node[fs-key] at (7.70,-0.85) {\rC\ the gym room, air-conditioned\\{\color{InkSec}\itshape Gym itself was air conditioned}};
\node[fs-mark, anchor=north west] at (7.10,-1.83) {5};
\node[fs-key] at (7.70,-1.85) {\rB\ few other people, at a distance\\{\color{InkSec}\itshape Gym was less of a social occasion\ldots}};
\node[anchor=north west, font=\scriptsize, text width=6.35cm, align=left, inner sep=4pt, draw=GridLine!40!InkMuted, rounded corners=2pt, fill=ZeroCell, execute at begin node={\hyphenpenalty=10000}] (held) at (7.1,-2.80) {\textbf{Not drawn (held as S0):} going twice a week; pushing himself; his only activity. They shape the specification (Figure~\ref{fig:context}).};
\path let \p1=(held.south) in coordinate (lowk) at (0,{min(\y1,-3.85cm)-0.15cm});
\node[anchor=north west, font=\scriptsize, text width=13.75cm, align=left, inner sep=4pt, draw=GridLine!40!InkMuted, rounded corners=2pt, fill=UpPale, execute at begin node={\hyphenpenalty=10000}] at (lowk) {\textbf{An enclosed scene:} the S3 room bounds the scene, and with no S1 code nothing lies beyond its walls. S4.1 artefacts dominate the personal and action space.};
\end{tikzpicture}%
}
\caption{Prospective scene preview for the gym unit (Figure~\ref{fig:s4gym}). Numbered artefacts are keyed to their S-Level and source code and placed in the distance band their level implies. The S3 room encloses the scene, so there is no vista. S0 codes are not drawn. An illustrative composition, not an implemented scene.}
\label{fig:s4gymscene}
\end{figure}

That being said, this S4 code could be mapped to S3 due to its high spatial affordance elucidation, though this would change the semantics of what is mapped; i.e. not mapping `Gym-lifting weights' but rather `Gym location'. 

It was a common occurrence across participants to bring up excerpts which fitted the precise constraints required for mapping to S4.1/S4.2. Many of these were derived via the concept of narrative cohesion, and how individuals reflexively orally narrated their autobiographical memories. They would make reference to an event, and then elucidate upon the details. When such narrative topics were on a level of granularity which corresponded to S4 (Interactive Objects), such as in the worked example above, the respective details elaborated upon were often implicitly suitable for elucidating the prospective scene artefact to a level necessary for defining affordances of the S4 object.

\subsubsection{S3 Fundamental Geometry}

Fundamental Geometry is defined as;

\begin{center}
    \textit{``nearby static components that add to the fundamental experience. Fundamental geometry includes items such as tables, instructions, and doorways.''}\cite{jerald_vr_2016}

\end{center}

\noindent We understand further that;

\begin{center}
    \textit{``Fundamental geometry often has some affordances,
    such as preventing users from walking through walls or providing the ability to
    set an object upon something. This geometry is most often located in personal
    space and action space.''}\cite{jerald_vr_2016}
\end{center}

\noindent From this, we have an S3 code. We see that it pertains to the fundamental area of a farm, and is comprised of a myriad of abstractions of codes:

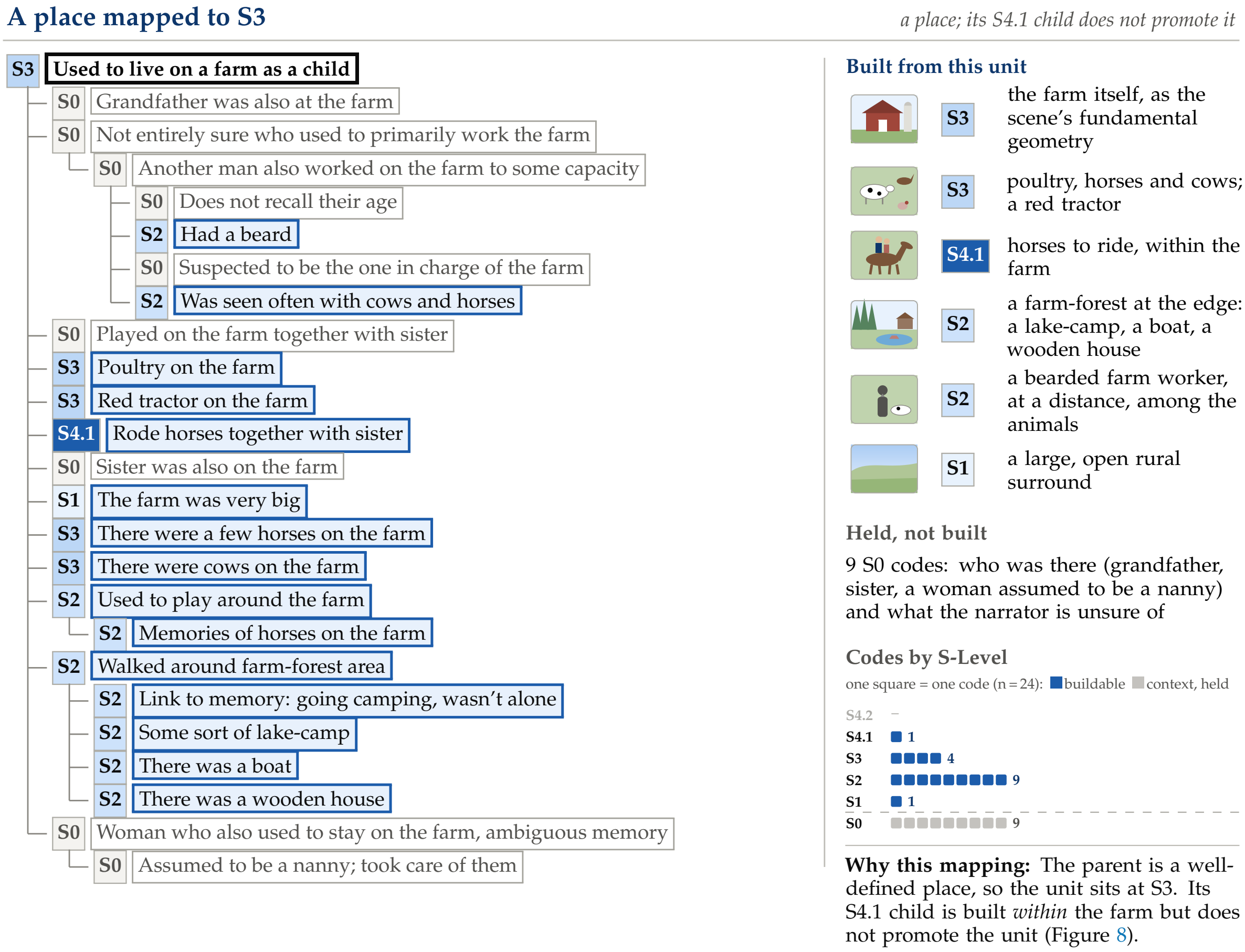
\begin{figure}[H]
\centering
\resizebox{\linewidth}{!}{%
\begin{tikzpicture}[font=\scriptsize, tline/.style={InkMuted, line width=0.5pt}]
\node[anchor=south west, inner sep=1pt, font=\small\bfseries, text=SeqDeep] at (0,0.42) {A place mapped to S3};
\node[anchor=south east, inner sep=1pt] at (14.90,0.42) {{\color{InkSec}\itshape a place; its S4.1 child does not promote it}};
\draw[GridLine!60!InkMuted, line width=0.5pt] (0,0.36) -- (14.90,0.36);
\node[anchor=west, inner sep=1pt] (r0) at (0,0) {\rC\ \pcode{Used to live on a farm as a child}};
\node[anchor=west, inner sep=1pt] (r1) at (0.55,-0.400) {\rS\ \ccode{Grandfather was also at the farm}};
\draw[tline] (0.30,-0.400) -- (0.53,-0.400);
\node[anchor=west, inner sep=1pt] (r2) at (0.55,-0.800) {\rS\ \ccode{Not entirely sure who used to primarily work the farm}};
\draw[tline] (0.30,-0.800) -- (0.53,-0.800);
\node[anchor=west, inner sep=1pt] (r3) at (1.05,-1.200) {\rS\ \ccode{Another man also worked on the farm to some capacity}};
\draw[tline] (0.80,-1.200) -- (1.03,-1.200);
\node[anchor=west, inner sep=1pt] (r4) at (1.55,-1.600) {\rS\ \ccode{Does not recall their age}};
\draw[tline] (1.30,-1.600) -- (1.53,-1.600);
\node[anchor=west, inner sep=1pt] (r5) at (1.55,-2.000) {\rB\ \icode{Had a beard}};
\draw[tline] (1.30,-2.000) -- (1.53,-2.000);
\node[anchor=west, inner sep=1pt] (r6) at (1.55,-2.400) {\rS\ \ccode{Suspected to be the one in charge of the farm}};
\draw[tline] (1.30,-2.400) -- (1.53,-2.400);
\node[anchor=west, inner sep=1pt] (r7) at (1.55,-2.800) {\rB\ \icode{Was seen often with cows and horses}};
\draw[tline] (1.30,-2.800) -- (1.53,-2.800);
\node[anchor=west, inner sep=1pt] (r8) at (0.55,-3.200) {\rS\ \ccode{Played on the farm together with sister}};
\draw[tline] (0.30,-3.200) -- (0.53,-3.200);
\node[anchor=west, inner sep=1pt] (r9) at (0.55,-3.600) {\rC\ \icode{Poultry on the farm}};
\draw[tline] (0.30,-3.600) -- (0.53,-3.600);
\node[anchor=west, inner sep=1pt] (r10) at (0.55,-4.000) {\rC\ \icode{Red tractor on the farm}};
\draw[tline] (0.30,-4.000) -- (0.53,-4.000);
\node[anchor=west, inner sep=1pt] (r11) at (0.55,-4.400) {\rD\ \icode{Rode horses together with sister}};
\draw[tline] (0.30,-4.400) -- (0.53,-4.400);
\node[anchor=west, inner sep=1pt] (r12) at (0.55,-4.800) {\rS\ \ccode{Sister was also on the farm}};
\draw[tline] (0.30,-4.800) -- (0.53,-4.800);
\node[anchor=west, inner sep=1pt] (r13) at (0.55,-5.200) {\rA\ \icode{The farm was very big}};
\draw[tline] (0.30,-5.200) -- (0.53,-5.200);
\node[anchor=west, inner sep=1pt] (r14) at (0.55,-5.600) {\rC\ \icode{There were a few horses on the farm}};
\draw[tline] (0.30,-5.600) -- (0.53,-5.600);
\node[anchor=west, inner sep=1pt] (r15) at (0.55,-6.000) {\rC\ \icode{There were cows on the farm}};
\draw[tline] (0.30,-6.000) -- (0.53,-6.000);
\node[anchor=west, inner sep=1pt] (r16) at (0.55,-6.400) {\rB\ \icode{Used to play around the farm}};
\draw[tline] (0.30,-6.400) -- (0.53,-6.400);
\node[anchor=west, inner sep=1pt] (r17) at (1.05,-6.800) {\rB\ \icode{Memories of horses on the farm}};
\draw[tline] (0.80,-6.800) -- (1.03,-6.800);
\node[anchor=west, inner sep=1pt] (r18) at (0.55,-7.200) {\rB\ \icode{Walked around farm-forest area}};
\draw[tline] (0.30,-7.200) -- (0.53,-7.200);
\node[anchor=west, inner sep=1pt] (r19) at (1.05,-7.600) {\rB\ \icode{Link to memory: going camping, wasn't alone}};
\draw[tline] (0.80,-7.600) -- (1.03,-7.600);
\node[anchor=west, inner sep=1pt] (r20) at (1.05,-8.000) {\rB\ \icode{Some sort of lake-camp}};
\draw[tline] (0.80,-8.000) -- (1.03,-8.000);
\node[anchor=west, inner sep=1pt] (r21) at (1.05,-8.400) {\rB\ \icode{There was a boat}};
\draw[tline] (0.80,-8.400) -- (1.03,-8.400);
\node[anchor=west, inner sep=1pt] (r22) at (1.05,-8.800) {\rB\ \icode{There was a wooden house}};
\draw[tline] (0.80,-8.800) -- (1.03,-8.800);
\node[anchor=west, inner sep=1pt] (r23) at (0.55,-9.200) {\rS\ \ccode{Woman who also used to stay on the farm, ambiguous memory}};
\draw[tline] (0.30,-9.200) -- (0.53,-9.200);
\node[anchor=west, inner sep=1pt] (r24) at (1.05,-9.600) {\rS\ \ccode{Assumed to be a nanny; took care of them}};
\draw[tline] (0.80,-9.600) -- (1.03,-9.600);
\draw[tline] (0.30,-0.190) -- (0.30,-9.200);
\draw[tline] (0.80,-0.990) -- (0.80,-1.200);
\draw[tline] (1.30,-1.390) -- (1.30,-2.800);
\draw[tline] (0.80,-6.590) -- (0.80,-6.800);
\draw[tline] (0.80,-7.390) -- (0.80,-8.800);
\draw[tline] (0.80,-9.390) -- (0.80,-9.600);
\draw[GridLine!60!InkMuted, line width=0.5pt] (9.90,0.15) -- (9.90,-9.600);
\node[anchor=north west, inner sep=0pt, font=\scriptsize\bfseries, text=SeqDeep] (bhS) at (10.15,0.15) {Built from this unit};
\node[anchor=north west, inner sep=0pt, text width=2.80cm, align=left, minimum height=0.62cm, execute at begin node={\hyphenpenalty=10000}] (btS0) at ($(bhS.south west -| 10.15,0)+(1.95,-0.14)$) {the farm itself, as the scene's fundamental geometry};
\node[inner sep=0pt, anchor=west] at ($(btS0.west)+(-0.8,0)$) {\rC};
\pic at ($(btS0.west)+(-1.48,0)$) {ic-barn};
\node[anchor=north west, inner sep=0pt, text width=2.80cm, align=left, minimum height=0.62cm, execute at begin node={\hyphenpenalty=10000}] (btS1) at ($(btS0.south west -| 10.15,0)+(1.95,-0.14)$) {poultry, horses and cows; a red tractor};
\node[inner sep=0pt, anchor=west] at ($(btS1.west)+(-0.8,0)$) {\rC};
\pic at ($(btS1.west)+(-1.48,0)$) {ic-animals};
\node[anchor=north west, inner sep=0pt, text width=2.80cm, align=left, minimum height=0.62cm, execute at begin node={\hyphenpenalty=10000}] (btS2) at ($(btS1.south west -| 10.15,0)+(1.95,-0.14)$) {horses to ride, within the farm};
\node[inner sep=0pt, anchor=west] at ($(btS2.west)+(-0.8,0)$) {\rD};
\pic at ($(btS2.west)+(-1.48,0)$) {ic-ride};
\node[anchor=north west, inner sep=0pt, text width=2.80cm, align=left, minimum height=0.62cm, execute at begin node={\hyphenpenalty=10000}] (btS3) at ($(btS2.south west -| 10.15,0)+(1.95,-0.14)$) {a farm-forest at the edge: a lake-camp, a boat, a wooden house};
\node[inner sep=0pt, anchor=west] at ($(btS3.west)+(-0.8,0)$) {\rB};
\pic at ($(btS3.west)+(-1.48,0)$) {ic-forest};
\node[anchor=north west, inner sep=0pt, text width=2.80cm, align=left, minimum height=0.62cm, execute at begin node={\hyphenpenalty=10000}] (btS4) at ($(btS3.south west -| 10.15,0)+(1.95,-0.14)$) {a bearded farm worker, at a distance, among the animals};
\node[inner sep=0pt, anchor=west] at ($(btS4.west)+(-0.8,0)$) {\rB};
\pic at ($(btS4.west)+(-1.48,0)$) {ic-worker};
\node[anchor=north west, inner sep=0pt, text width=2.80cm, align=left, minimum height=0.62cm, execute at begin node={\hyphenpenalty=10000}] (btS5) at ($(btS4.south west -| 10.15,0)+(1.95,-0.14)$) {a large, open rural surround};
\node[inner sep=0pt, anchor=west] at ($(btS5.west)+(-0.8,0)$) {\rA};
\pic at ($(btS5.west)+(-1.48,0)$) {ic-hills};
\path let \p1=(btS5.south) in coordinate (cbsw) at (10.15,\y1-0.04cm);
\node[anchor=north west, text width=4.75cm, align=left, inner sep=0pt, execute at begin node={\hyphenpenalty=10000}] (ch) at ($(cbsw)+(0,-0.3)$) {{\bfseries\color{InkSec}Held, not built}\\[3pt]9 S0 codes: who was there (grandfather, sister, a woman assumed to be a nanny) and what the narrator is unsure of};
\node[anchor=north west, inner sep=0pt, font=\scriptsize\bfseries, text=InkSec] (ct) at ($(ch.south west)+(0,-0.35)$) {Codes by S-Level};
\begin{scope}[shift={(ct.south west)}]
\node[anchor=north west, inner sep=0pt, font=\tiny, text=InkSec] at (0,-0.08) {one square = one code (n\,=\,24):\enspace\textcolor{SeqDark}{\rule{1.4mm}{1.4mm}}\,buildable\enspace\textcolor{ZeroCell!55!InkMuted}{\rule{1.4mm}{1.4mm}}\,context, held};
\node[anchor=west, inner sep=0pt, font=\tiny\bfseries, text=InkMuted!70] at (0,-0.550) {S4.2};
\node[anchor=west, inner sep=0pt, font=\tiny, text=InkMuted!70] at (0.55,-0.550) {--};
\node[anchor=west, inner sep=0pt, font=\tiny\bfseries, text=InkMain] at (0,-0.810) {S4.1};
\fill[SeqDark, rounded corners=0.6pt] (0.550,-0.875) rectangle ++(0.13,0.13);
\node[anchor=west, inner sep=0pt, font=\tiny\bfseries, text=SeqDeep] at (0.748,-0.810) {1};
\node[anchor=west, inner sep=0pt, font=\tiny\bfseries, text=InkMain] at (0,-1.070) {S3};
\fill[SeqDark, rounded corners=0.6pt] (0.550,-1.135) rectangle ++(0.13,0.13);
\fill[SeqDark, rounded corners=0.6pt] (0.708,-1.135) rectangle ++(0.13,0.13);
\fill[SeqDark, rounded corners=0.6pt] (0.866,-1.135) rectangle ++(0.13,0.13);
\fill[SeqDark, rounded corners=0.6pt] (1.024,-1.135) rectangle ++(0.13,0.13);
\node[anchor=west, inner sep=0pt, font=\tiny\bfseries, text=SeqDeep] at (1.222,-1.070) {4};
\node[anchor=west, inner sep=0pt, font=\tiny\bfseries, text=InkMain] at (0,-1.330) {S2};
\fill[SeqDark, rounded corners=0.6pt] (0.550,-1.395) rectangle ++(0.13,0.13);
\fill[SeqDark, rounded corners=0.6pt] (0.708,-1.395) rectangle ++(0.13,0.13);
\fill[SeqDark, rounded corners=0.6pt] (0.866,-1.395) rectangle ++(0.13,0.13);
\fill[SeqDark, rounded corners=0.6pt] (1.024,-1.395) rectangle ++(0.13,0.13);
\fill[SeqDark, rounded corners=0.6pt] (1.182,-1.395) rectangle ++(0.13,0.13);
\fill[SeqDark, rounded corners=0.6pt] (1.340,-1.395) rectangle ++(0.13,0.13);
\fill[SeqDark, rounded corners=0.6pt] (1.498,-1.395) rectangle ++(0.13,0.13);
\fill[SeqDark, rounded corners=0.6pt] (1.656,-1.395) rectangle ++(0.13,0.13);
\fill[SeqDark, rounded corners=0.6pt] (1.814,-1.395) rectangle ++(0.13,0.13);
\node[anchor=west, inner sep=0pt, font=\tiny\bfseries, text=SeqDeep] at (2.012,-1.330) {9};
\node[anchor=west, inner sep=0pt, font=\tiny\bfseries, text=InkMain] at (0,-1.590) {S1};
\fill[SeqDark, rounded corners=0.6pt] (0.550,-1.655) rectangle ++(0.13,0.13);
\node[anchor=west, inner sep=0pt, font=\tiny\bfseries, text=SeqDeep] at (0.748,-1.590) {1};
\node[anchor=west, inner sep=0pt, font=\tiny\bfseries, text=InkMain] at (0,-1.850) {S0};
\fill[ZeroCell!55!InkMuted, rounded corners=0.6pt] (0.550,-1.915) rectangle ++(0.13,0.13);
\fill[ZeroCell!55!InkMuted, rounded corners=0.6pt] (0.708,-1.915) rectangle ++(0.13,0.13);
\fill[ZeroCell!55!InkMuted, rounded corners=0.6pt] (0.866,-1.915) rectangle ++(0.13,0.13);
\fill[ZeroCell!55!InkMuted, rounded corners=0.6pt] (1.024,-1.915) rectangle ++(0.13,0.13);
\fill[ZeroCell!55!InkMuted, rounded corners=0.6pt] (1.182,-1.915) rectangle ++(0.13,0.13);
\fill[ZeroCell!55!InkMuted, rounded corners=0.6pt] (1.340,-1.915) rectangle ++(0.13,0.13);
\fill[ZeroCell!55!InkMuted, rounded corners=0.6pt] (1.498,-1.915) rectangle ++(0.13,0.13);
\fill[ZeroCell!55!InkMuted, rounded corners=0.6pt] (1.656,-1.915) rectangle ++(0.13,0.13);
\fill[ZeroCell!55!InkMuted, rounded corners=0.6pt] (1.814,-1.915) rectangle ++(0.13,0.13);
\node[anchor=west, inner sep=0pt, font=\tiny\bfseries, text=InkSec] at (2.012,-1.850) {9};
\draw[GridLine!40!InkMuted, line width=0.4pt, dashed] (0,-1.720) -- (4.75,-1.720);
\coordinate (chartlow) at (0,-2.000);
\end{scope}
\draw[GridLine!60!InkMuted, line width=0.4pt] ($(chartlow)+(0,-0.12)$) -- ++(4.75,0);
\node[anchor=north west, inner sep=0pt, text width=4.75cm, align=left, text=InkMain, execute at begin node={\hyphenpenalty=10000}] at ($(chartlow)+(0,-0.25)$) {\textbf{Why this mapping:} The parent is a well-defined place, so the unit sits at S3. Its S4.1 child is built \emph{within} the farm but does not promote the unit (Figure~\ref{fig:retention}).};
\end{tikzpicture}%

}
\caption{Code unit for a participant's childhood farm. The parent is a well-defined place, so the unit is mapped to S3; its S4.1 child, riding horses, is built within the farm without promoting the unit (Figure~\ref{fig:retention}). Highlighted codes are instantiable; S0 codes are kept as context. Right: what the unit yields, and its codes by S-Level.}
\label{fig:s3farm}
\end{figure}

\providecolor{BarnRed}{RGB}{160,70,58}
\providecolor{FieldGreen}{RGB}{150,182,120}
\providecolor{HillGreen}{RGB}{176,198,150}
\providecolor{HorseBrown}{RGB}{122,84,56}
\providecolor{OldSkin}{RGB}{226,186,150}
\providecolor{CourtGreen}{RGB}{96,146,104}
\providecolor{PoolBlue}{RGB}{110,170,215}
\tikzset{
  fs-horse/.pic={
    \fill[HorseBrown] (0,0.5) ellipse (0.55 and 0.24);
    \fill[HorseBrown] (0.35,0.55) -- (0.62,1.02) -- (0.8,0.96) -- (0.55,0.45) -- cycle;
    \fill[HorseBrown, rotate around={-28:(0.86,0.98)}] (0.86,0.98) ellipse (0.22 and 0.1);
    \draw[HorseBrown, line width=1.6pt] (-0.38,0.35) -- (-0.42,0) (-0.2,0.32) -- (-0.18,0) (0.25,0.32) -- (0.22,0) (0.42,0.35) -- (0.46,0);
    \draw[HorseBrown!70!black, line width=1.2pt] (-0.54,0.55) .. controls (-0.75,0.45) .. (-0.72,0.18);},
  fs-riders/.pic={
    \fill[HorseBrown] (0,0.5) ellipse (0.55 and 0.24);
    \fill[HorseBrown] (0.35,0.55) -- (0.62,1.02) -- (0.8,0.96) -- (0.55,0.45) -- cycle;
    \fill[HorseBrown, rotate around={-28:(0.86,0.98)}] (0.86,0.98) ellipse (0.22 and 0.1);
    \draw[HorseBrown, line width=1.6pt] (-0.38,0.35) -- (-0.42,0) (-0.2,0.32) -- (-0.18,0) (0.25,0.32) -- (0.22,0) (0.42,0.35) -- (0.46,0);
    \draw[HorseBrown!70!black, line width=1.2pt] (-0.54,0.55) .. controls (-0.75,0.45) .. (-0.72,0.18);
    \fill[SeqDeep] (-0.28,0.68) -- (-0.12,0.68) -- (-0.15,1.05) -- (-0.25,1.05) -- cycle; \fill[OldSkin] (-0.2,1.15) circle (0.1);
    \fill[BarnRed!80] (0.0,0.7) -- (0.16,0.7) -- (0.13,1.02) -- (0.03,1.02) -- cycle; \fill[OldSkin] (0.08,1.12) circle (0.09);
    \draw[SeqDeep, line width=1.2pt] (-0.2,0.7) -- (-0.15,0.42); \draw[BarnRed!80, line width=1.2pt] (0.08,0.7) -- (0.13,0.42);},
  fs-cow/.pic={\fill[white, draw=InkMuted, line width=0.3pt] (0,0.22) ellipse (0.26 and 0.13);
    \fill[InkMain] (-0.08,0.26) circle (0.05) (0.1,0.18) circle (0.04);
    \fill[white, draw=InkMuted, line width=0.3pt] (0.3,0.28) ellipse (0.08 and 0.06);
    \draw[InkMuted, line width=0.8pt] (-0.15,0.12) -- (-0.15,0) (0.15,0.12) -- (0.15,0);},
  fs-hen/.pic={\fill[ZeroCell!60!BarnRed] (0,0.06) ellipse (0.07 and 0.05); \fill[BarnRed] (0.06,0.11) circle (0.025);},
  fs-tractor/.pic={\fill[BarnRed] (0,0.25) rectangle (1.0,0.65); \fill[BarnRed] (0.55,0.65) rectangle (0.95,1.05);
    \fill[SeqPale] (0.62,0.7) rectangle (0.88,0.98); \fill[InkMain!80] (0.2,0.22) circle (0.24) (0.92,0.18) circle (0.17);
    \fill[GridLine] (0.2,0.22) circle (0.09) (0.92,0.18) circle (0.06);},
  fs-barn/.pic={\fill[BarnRed] (0,0) rectangle (2.0,1.25); \fill[BarnRed!75!black] (-0.15,1.25) -- (1.0,1.95) -- (2.15,1.25) -- cycle;
    \fill[white] (0.7,0) rectangle (1.3,0.8); \draw[white, line width=0.8pt] (0.7,0) -- (1.3,0.8) (1.3,0) -- (0.7,0.8);
    \fill[white] (0.85,1.3) rectangle (1.15,1.55);
    \fill[GridLine] (2.25,0) rectangle (2.75,2.3); \fill[GridLine!70!InkMuted] (2.25,2.3) arc (180:0:0.25);
    \foreach \y in {0.4,0.9,1.4,1.9} \draw[InkMuted!60, line width=0.3pt] (2.25,\y) -- (2.75,\y);},
  fs-person/.pic={\fill[InkSec] (0,0.62) circle (0.11); \fill[InkSec!70] (-0.06,0.55) -- (0.06,0.55) -- (0,0.45) -- cycle;
    \fill[InkSec, rounded corners=2pt] (-0.12,0) rectangle (0.12,0.46);},
  fs-tree/.pic={\fill[HorseBrown!80] (-0.05,0) rectangle (0.05,0.2); \fill[CourtGreen!85!black] (-0.3,0.15) -- (0,0.95) -- (0.3,0.15) -- cycle;},
  fs-callout/.style={fill=white, fill opacity=0.92, text opacity=1, rounded corners=2pt, inner sep=2pt, font=\scriptsize, align=left},
  fs-lead/.style={InkSec, line width=0.5pt},
}
\begin{figure}[H]
\centering
\resizebox{\linewidth}{!}{%
\begin{tikzpicture}
\def\W{14} \def\Hz{5.0} \def\Top{7.5}
\begin{scope}
  \clip[rounded corners=6pt] (0,0) rectangle (\W,\Top);
  \shade[top color=SeqLight!75, bottom color=SeqPale!45!white] (0,\Hz) rectangle (\W,\Top);
  \fill[HillGreen!80] (0,\Hz+0.1) .. controls (2.5,\Hz+0.95) and (4.6,\Hz+0.15) .. (7.2,\Hz+0.6) .. controls (9.6,\Hz+1.0) and (11.6,\Hz+0.25) .. (\W,\Hz+0.5) -- (\W,\Hz) -- (0,\Hz) -- cycle;
  \fill[FieldGreen!70] (0,0) rectangle (\W,\Hz+0.02);
  \fill[FieldGreen!95] (0,0) rectangle (\W,1.15);
  \foreach \x/\s in {0.35/0.9,0.9/1.1,1.45/0.85,2.0/1.0,2.55/0.8,3.05/0.95} \pic[scale=\s] at (\x,4.25) {fs-tree};
  \fill[PoolBlue] (2.25,4.05) ellipse (1.2 and 0.2);
  \fill[BarnRed!70] (1.95,4.03) -- (2.4,4.03) -- (2.32,4.14) -- (2.03,4.14) -- cycle;
  \fill[HorseBrown!80] (3.5,4.2) rectangle (4.1,4.55); \fill[HorseBrown] (3.42,4.55) -- (3.8,4.85) -- (4.18,4.55) -- cycle;
  \fill[SeqPale] (3.67,4.2) rectangle (3.83,4.4);
  \pic at (5.1,2.7) {fs-barn};
  \foreach \x/\y in {4.5/2.3, 4.75/2.1, 5.05/2.25, 5.35/2.05, 4.3/2.0} \pic[scale=1.3] at (\x,\y) {fs-hen};
  \pic[scale=1.15] at (8.35,2.25) {fs-tractor};
  \pic[scale=0.7] at (11.95,2.95) {fs-person};
  \pic[scale=0.55] at (10.65,2.45) {fs-horse}; \pic[scale=0.5] at (11.4,2.55) {fs-horse};
  \pic[scale=0.95] at (12.45,2.45) {fs-cow}; \pic[scale=0.9] at (13.1,2.6) {fs-cow};
  \draw[HorseBrown!70, line width=0.7pt] (10.0,2.4) -- (13.65,2.4) (10.0,2.65) -- (13.65,2.65);
  \foreach \x in {10.0,10.73,11.46,12.19,12.92,13.65} \draw[HorseBrown!70, line width=0.9pt] (\x,2.3) -- (\x,2.8);
  \pic[scale=1.6] at (2.6,0.12) {fs-riders};
\end{scope}
\draw[GridLine!40!InkMuted, line width=0.6pt, rounded corners=6pt] (0,0) rectangle (\W,\Top);

\draw[InkSec, dashed, line width=0.5pt] (0,1.15) -- (\W+0.15,1.15);
\draw[InkSec, dashed, line width=0.5pt] (0,\Hz) -- (\W+0.15,\Hz);
\node[anchor=west, font=\scriptsize, align=left, text=InkSec] at (\W+0.25,0.58) {\textbf{personal}\\$<$2\,m};
\node[anchor=west, font=\scriptsize, align=left, text=InkSec] at (\W+0.25,3.05) {\textbf{action}\\2--20\,m};
\node[anchor=west, font=\scriptsize, align=left, text=InkSec] at (\W+0.25,6.25) {\textbf{vista}\\$>$20\,m};

\tikzset{fs-mark/.style={circle, fill=white, draw=SeqDeep, line width=0.9pt, inner sep=0pt, minimum size=4.2mm, font=\scriptsize\bfseries, text=SeqDeep}}
\foreach \n/\x/\y in {1/12.3/5.75, 2/1.55/5.2, 3/6.15/4.95, 4/8.95/3.65, 5/11.0/3.25, 6/12.4/3.75, 7/3.85/2.05}
  \node[fs-mark] at (\x,\y) {\n};
\fill[InkMain] (\W/2,-0.3) -- (\W/2-0.16,-0.56) -- (\W/2+0.16,-0.56) -- cycle;
\node[font=\scriptsize, text=InkSec, anchor=west] at (\W/2+0.25,-0.43) {viewer};
\tikzset{fs-key/.style={anchor=north west, font=\scriptsize, align=left, inner sep=0pt, text width=6.35cm, execute at begin node={\hyphenpenalty=10000}}}
\foreach \n/\x/\y/\t in {
   1/0.0/-0.85/{\rA\ a large, open rural surround\\{\color{InkSec}\itshape The farm was very big}},
   2/0.0/-1.8/{\rB\ farm-forest edge: lake-camp, boat, cabin\\{\color{InkSec}\itshape Walked around farm-forest area (+4)}},
   3/0.0/-2.75/{\rC\ the farm: barn, silo and poultry\\{\color{InkSec}\itshape Used to live on a farm\ldots; Poultry on the farm}},
   4/0.0/-3.7/{\rC\ a red tractor\\{\color{InkSec}\itshape Red tractor on the farm}},
   5/7.1/-0.85/{\rC\ horses and cows in a paddock\\{\color{InkSec}\itshape There were a few horses / cows on the farm}},
   6/7.1/-1.8/{\rB\ a bearded farm worker, among the animals\\{\color{InkSec}\itshape Had a beard; Seen often with cows and horses}},
   7/7.1/-2.75/{\rD\ horse riding, with a sister\\{\color{InkSec}\itshape Rode horses together with sister}}} {
  \node[fs-mark, anchor=north west] at (\x,\y+0.02) {\n};
  \node[fs-key] at (\x+0.6,\y) {\t};
}
\node[anchor=north west, font=\scriptsize, text width=6.35cm, align=left, inner sep=4pt, draw=GridLine!40!InkMuted, rounded corners=2pt, fill=ZeroCell, execute at begin node={\hyphenpenalty=10000}] at (7.1,-3.65)
  {\textbf{Not drawn (held as S0):} grandfather, sister, an unknown man in charge, a woman assumed to be a nanny, and what the narrator is unsure of.};
\node[anchor=north west, font=\scriptsize, text width=13.75cm, align=left, inner sep=4pt, draw=GridLine!40!InkMuted, rounded corners=2pt, fill=UpPale, execute at begin node={\hyphenpenalty=10000}] at (0,-4.95)
  {\textbf{Placement follows the S-Level, not a recalled layout:} S4 near the viewer, S3 in the action space, S2 at its far edge, S1 as the vista \cite{cutting_perceiving_1995,jerald_vr_2016}.};
\end{tikzpicture}%
}
\caption{Prospective scene preview composed from the farm unit (Figure~\ref{fig:s3farm}). Numbered
artefacts are keyed to their S-Level and the code each derives from, and placed in the distance band their
level implies, since the participant described no layout. S0 codes are not drawn. This is an illustrative
composition of the specification, not an implemented scene.}
\label{fig:s3farmscene}
\end{figure}

\noindent As aforementioned, we understand that this is coded to S3 with the underlying rationale of the coding being a well-defined spatial area—a farm the narrator grew up on. It does contain interactive (S4.1) codes, but the overall code does not lend itself to being interactive/interaction as a place lived in/on, the interaction existing within the child codes. This therefore does not automatically promote the parent code to S4.\newline

\noindent We can see from this that we have a multitude of instantiable scene artefacts, and the background context of a farm. For some of these elements, we can confidently determine the affordances.

\subsubsection{S2 Contextual Geometry}

\noindent This is defined as 

\begin{center}
    \textit{``helps to define the environment one is in. Contextual geometry includes far landmarks (Section 21.5) that aid in wayfinding and are typically located in action space. Contextual geometry has no affordances (i.e., can’t be
    picked up; Section 25.2.1).'' \cite{jerald_vr_2016} }
\end{center}

\noindent A basis for which we are considering what we map to contextual geometry is the fact that:

\begin{center}
    \textit{``Contextual geometry is often far enough away that it
    can consist of simple faked geometry (e.g., 2D billboards/textures often used to
    portray more complex geometry such as trees).'' \cite{jerald_vr_2016}}
\end{center}

\noindent For context, the action space is defined as that between 2 and 20 metres away from the user, and can also afford public actions / interactions with others \cite{jerald_vr_2016}; the user has control within it.\newline

\begin{figure}[H]
\centering
\resizebox{\linewidth}{!}{%
\begin{tikzpicture}[font=\scriptsize, tline/.style={InkMuted, line width=0.5pt}]
\node[anchor=south west, inner sep=1pt, font=\small\bfseries, text=SeqDeep] at (0,0.42) {A place-type mapped to S2};
\node[anchor=south east, inner sep=1pt] at (11.60,0.42) {{\color{InkSec}\itshape a place-type, without layout or identity}};
\draw[GridLine!60!InkMuted, line width=0.5pt] (0,0.36) -- (11.60,0.36);
\node[anchor=west, inner sep=1pt] (r0) at (0,0) {\rB\ \pcode{Played on specific volleyball courts}};
\node[anchor=west, inner sep=1pt] (r1) at (0.55,-0.460) {\rA\ \icode{Fields in institutions}};
\draw[tline] (0.30,-0.460) -- (0.53,-0.460);
\node[anchor=west, inner sep=1pt] (r2) at (0.55,-0.920) {\rA\ \icode{Fields in schools}};
\draw[tline] (0.30,-0.920) -- (0.53,-0.920);
\node[anchor=west, inner sep=1pt] (r3) at (0.55,-1.380) {\rS\ \ccode{Or played at `own institution'}};
\draw[tline] (0.30,-1.380) -- (0.53,-1.380);
\node[anchor=west, inner sep=1pt] (r4) at (1.05,-1.840) {\rS\ \ccode{Three volleyball courts at own institution}};
\draw[tline] (0.80,-1.840) -- (1.03,-1.840);
\node[anchor=west, inner sep=1pt] (r5) at (0.55,-2.300) {\rS\ \ccode{You can't play volleyball in a football pitch or in a basketball pitch.}};
\draw[tline] (0.30,-2.300) -- (0.53,-2.300);
\draw[tline] (0.30,-0.190) -- (0.30,-2.300);
\draw[tline] (0.80,-1.570) -- (0.80,-1.840);
\draw[GridLine!60!InkMuted, line width=0.5pt] (0,-2.60) -- (11.60,-2.60);
\node[anchor=north west, inner sep=0pt, font=\scriptsize\bfseries, text=SeqDeep] (bhB) at (0.00,-2.75) {Built from this unit};
\node[anchor=north west, inner sep=0pt, text width=3.25cm, align=left, minimum height=0.62cm, execute at begin node={\hyphenpenalty=10000}] (btB0) at ($(bhB.south west -| 0.00,0)+(1.95,-0.14)$) {volleyball courts, more than one, as simple geometry or billboards in the action space};
\node[inner sep=0pt, anchor=west] at ($(btB0.west)+(-0.8,0)$) {\rB};
\pic at ($(btB0.west)+(-1.48,0)$) {ic-volley};
\node[anchor=north west, inner sep=0pt, text width=3.25cm, align=left, minimum height=0.62cm, execute at begin node={\hyphenpenalty=10000}] (btB1) at ($(btB0.south west -| 0.00,0)+(1.95,-0.14)$) {school or institution playing fields in the surround};
\node[inner sep=0pt, anchor=west] at ($(btB1.west)+(-0.8,0)$) {\rA};
\pic at ($(btB1.west)+(-1.48,0)$) {ic-fields};
\path let \p1=(btB1.south) in coordinate (cbsw) at (0.00,\y1-0.04cm);
\node[anchor=north west, text width=2.70cm, align=left, inner sep=0pt, execute at begin node={\hyphenpenalty=10000}] (ch) at (5.55,-2.75) {{\bfseries\color{InkSec}Held, not built}\\[3pt]3 S0 codes: which institution is unknown; but they fix the court \emph{type}: a volleyball court, not a generic sports pitch};
\node[anchor=north west, inner sep=0pt, font=\scriptsize\bfseries, text=InkSec] at (8.60,-2.75) {Codes by S-Level};
\node[anchor=north west, inner sep=0pt, font=\tiny, text=InkSec] at (8.60,-3.05) {one square = one code (n\,=\,5):};
\node[anchor=north west, inner sep=0pt, font=\tiny, text=InkSec] at (8.60,-3.27) {\textcolor{SeqDark}{\rule{1.4mm}{1.4mm}}\,buildable\quad\textcolor{ZeroCell!55!InkMuted}{\rule{1.4mm}{1.4mm}}\,context, held};
\node[anchor=west, inner sep=0pt, font=\tiny\bfseries, text=InkMuted!70] at (8.60,-3.730) {S4.2};
\node[anchor=west, inner sep=0pt, font=\tiny, text=InkMuted!70] at (9.15,-3.730) {--};
\node[anchor=west, inner sep=0pt, font=\tiny\bfseries, text=InkMuted!70] at (8.60,-3.990) {S4.1};
\node[anchor=west, inner sep=0pt, font=\tiny, text=InkMuted!70] at (9.15,-3.990) {--};
\node[anchor=west, inner sep=0pt, font=\tiny\bfseries, text=InkMuted!70] at (8.60,-4.250) {S3};
\node[anchor=west, inner sep=0pt, font=\tiny, text=InkMuted!70] at (9.15,-4.250) {--};
\node[anchor=west, inner sep=0pt, font=\tiny\bfseries, text=InkMuted!70] at (8.60,-4.510) {S2};
\node[anchor=west, inner sep=0pt, font=\tiny, text=InkMuted!70] at (9.15,-4.510) {--};
\node[anchor=west, inner sep=0pt, font=\tiny\bfseries, text=InkMain] at (8.60,-4.770) {S1};
\fill[SeqDark, rounded corners=0.6pt] (9.150,-4.835) rectangle ++(0.13,0.13);
\fill[SeqDark, rounded corners=0.6pt] (9.308,-4.835) rectangle ++(0.13,0.13);
\node[anchor=west, inner sep=0pt, font=\tiny\bfseries, text=SeqDeep] at (9.506,-4.770) {2};
\node[anchor=west, inner sep=0pt, font=\tiny\bfseries, text=InkMain] at (8.60,-5.030) {S0};
\fill[ZeroCell!55!InkMuted, rounded corners=0.6pt] (9.150,-5.095) rectangle ++(0.13,0.13);
\fill[ZeroCell!55!InkMuted, rounded corners=0.6pt] (9.308,-5.095) rectangle ++(0.13,0.13);
\fill[ZeroCell!55!InkMuted, rounded corners=0.6pt] (9.466,-5.095) rectangle ++(0.13,0.13);
\node[anchor=west, inner sep=0pt, font=\tiny\bfseries, text=InkSec] at (9.664,-5.030) {3};
\draw[GridLine!40!InkMuted, line width=0.4pt, dashed] (8.60,-4.900) -- (11.60,-4.900);
\path let \p1=(cbsw), \p2=(ch.south), \n1={min(\y1,\y2,-5.180cm)-0.18cm} in coordinate (wy) at (0,\n1); 
\draw[GridLine!60!InkMuted, line width=0.4pt] (wy) -- (wy -| {11.60,0});
\node[anchor=north west, inner sep=0pt, text width=11.60cm, align=left, text=InkMain, execute at begin node={\hyphenpenalty=10000}] at ($(wy)+(0,-0.12)$) {\textbf{Why this mapping:} The parent names a place-type (volleyball courts) but no layout or identifying fixtures, so the unit sits at S2: enough to retrieve a court without assuming its affordances.};
\end{tikzpicture}%

}
\caption{Code unit for a participant's volleyball memory. The parent names a place-type but no layout or identifying fixtures, so the unit is mapped to S2, as contextual geometry in the action space. Its S0 children fix the type of court without being built. Highlighted codes are instantiable; S0 codes are kept as context. Bottom: what the unit yields, and its codes by S-Level.}
\label{fig:s2volley}
\end{figure}
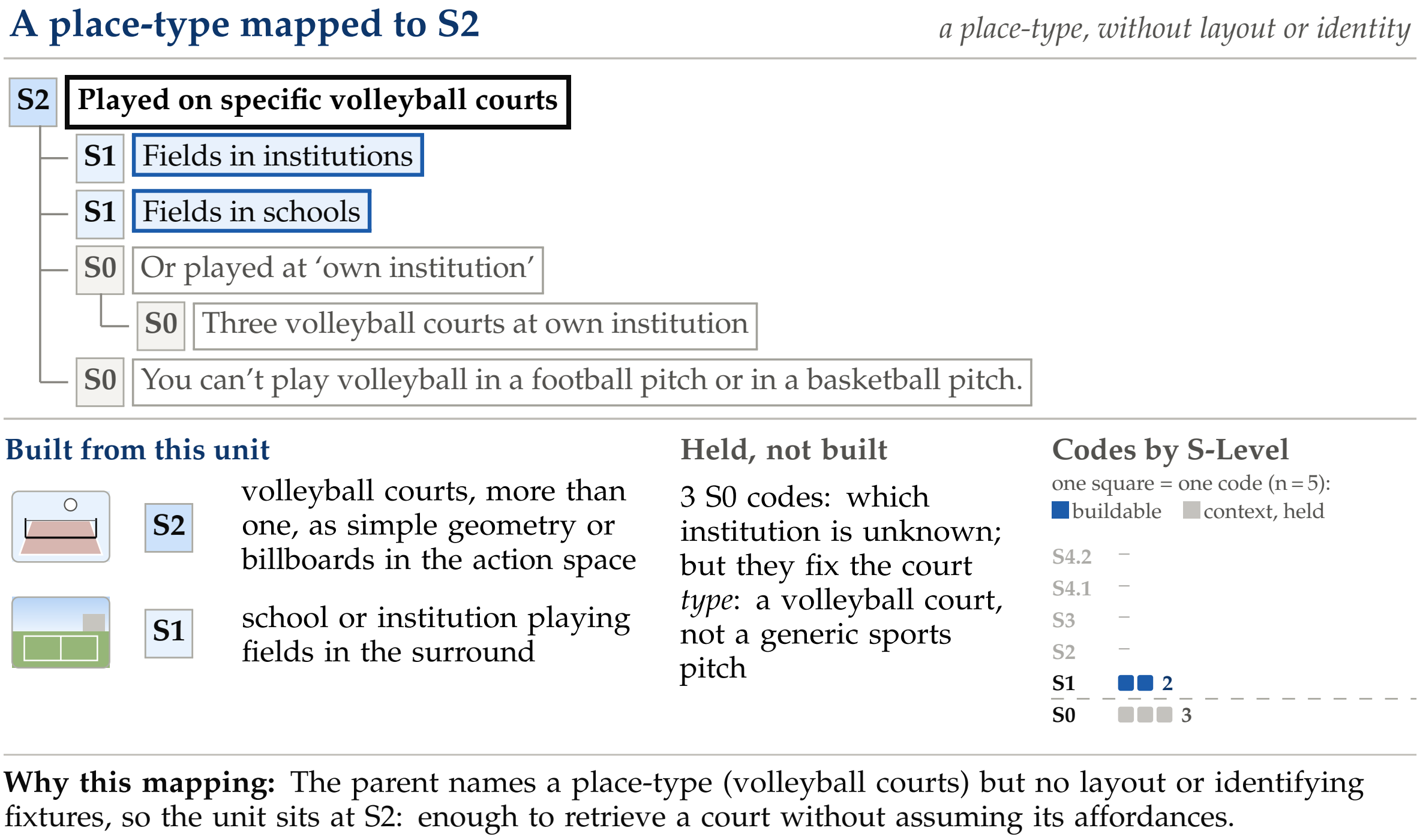

\noindent We can see that the above example of an S2 scene artefact is considerably more vague than an S3 counterpart. There is no specific direct set of instantiable `objects' as with S3 — and no blatantly obvious set of defined affordances — but rather more abstract scene context. With volleyball courts, we may not have direct tangible mappings to anything other than the higher level space of said court, but this is sufficient context to retrieve such a court without taking too many assumptions on affordances. There are more defined affordances here than with a more abstract S1 element, where we may be working with completely abstract scenery. \newline

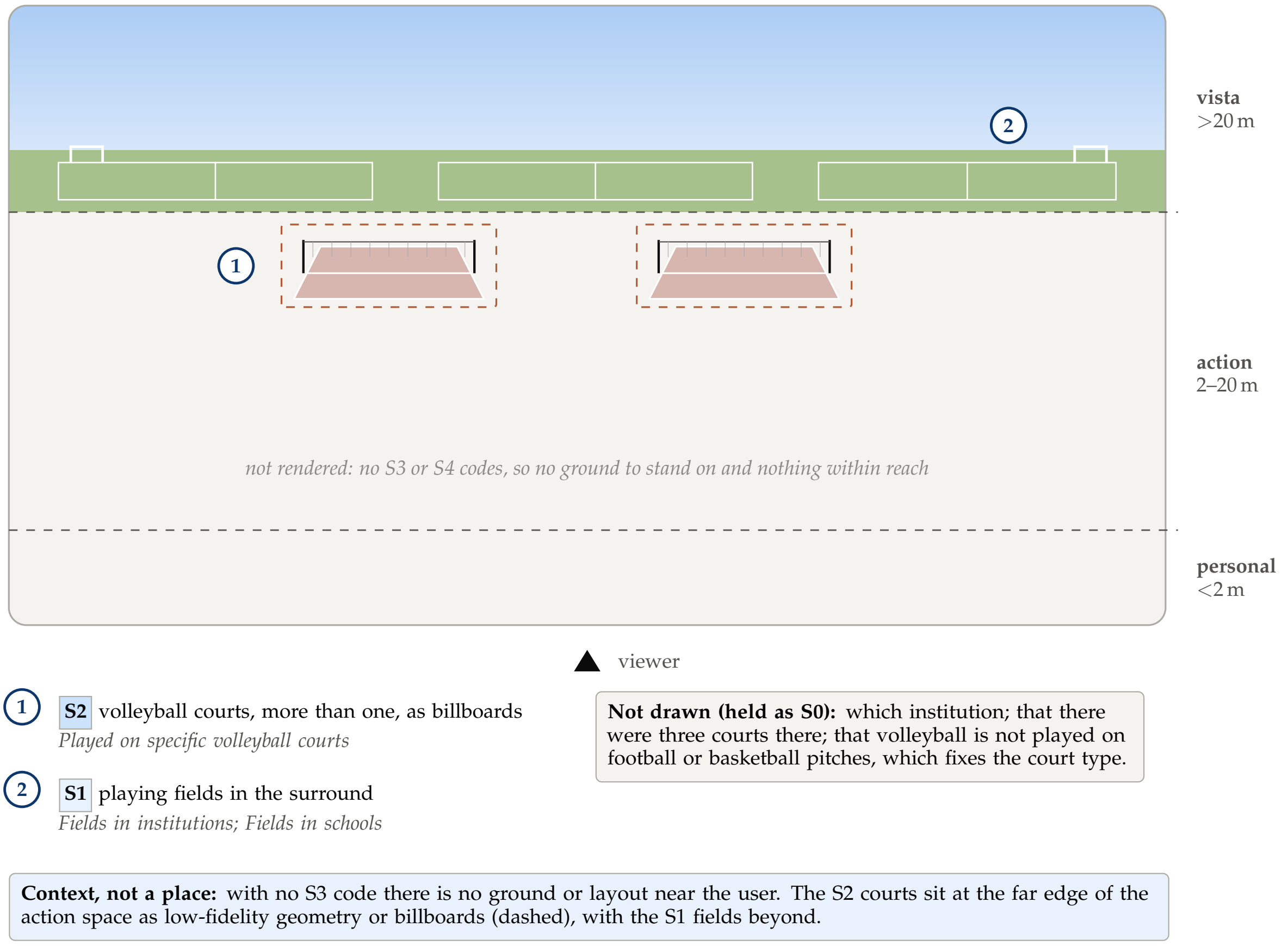
\begin{figure}[H]
\centering
\resizebox{\linewidth}{!}{%
\begin{tikzpicture}
\begin{scope}
\clip[rounded corners=6pt] (0,0) rectangle (14.00,7.50);
\def\W{14}\def\Hz{5.0}\def\Top{7.5}

\shade[top color=SeqLight!70, bottom color=SeqPale!45!white] (0,\Hz) rectangle (\W,\Top);
\fill[FieldGreen!85] (0,\Hz) rectangle (\W,5.75);
\draw[white, line width=0.5pt] (0.6,5.15) rectangle (4.4,5.6) (2.5,5.15) -- (2.5,5.6) (5.2,5.15) rectangle (9.0,5.6) (7.1,5.15) -- (7.1,5.6) (9.8,5.15) rectangle (13.4,5.6) (11.6,5.15) -- (11.6,5.6);
\pic[scale=0.55] at (0.75,5.6) {fs-goal}; \pic[scale=0.55] at (12.9,5.6) {fs-goal};

\fill[ZeroCell] (0.00,0.00) rectangle (14.00,3.75);

\node[font=\scriptsize\itshape, text=InkMuted, align=center] at (7.00,1.88) {not rendered: no S3 or S4 codes, so no ground to stand on and nothing within reach};
\fill[ZeroCell] (0.00,3.75) rectangle (14.00,5.00);

\foreach \x in {4.6,8.9} {\pic[scale=1.15] at (\x,3.95) {fs-court}; \draw[BackOff, dashed, line width=0.6pt, rounded corners=1pt] (\x-1.3,3.85) rectangle (\x+1.3,4.85);}
\end{scope}
\draw[GridLine!40!InkMuted, line width=0.6pt, rounded corners=6pt] (0,0) rectangle (14.00,7.50);
\draw[InkSec, dashed, line width=0.5pt] (0,1.15) -- (14.15,1.15);
\draw[InkSec, dashed, line width=0.5pt] (0,5.00) -- (14.15,5.00);
\node[anchor=west, font=\scriptsize, align=left, text=InkSec] at (14.25,0.58) {\textbf{personal}\\$<$2\,m};
\node[anchor=west, font=\scriptsize, align=left, text=InkSec] at (14.25,3.05) {\textbf{action}\\2--20\,m};
\node[anchor=west, font=\scriptsize, align=left, text=InkSec] at (14.25,6.25) {\textbf{vista}\\$>$20\,m};
\tikzset{fs-mark/.style={circle, fill=white, draw=SeqDeep, line width=0.9pt, inner sep=0pt, minimum size=4.2mm, font=\scriptsize\bfseries, text=SeqDeep}}
\node[fs-mark] at (2.75,4.35) {1};
\node[fs-mark] at (12.10,6.05) {2};
\fill[InkMain] (7.00,-0.3) -- (6.84,-0.56) -- (7.16,-0.56) -- cycle;
\node[font=\scriptsize, text=InkSec, anchor=west] at (7.25,-0.43) {viewer};
\tikzset{fs-key/.style={anchor=north west, font=\scriptsize, align=left, inner sep=0pt, text width=6.35cm, execute at begin node={\hyphenpenalty=10000}}}
\node[fs-mark, anchor=north west] at (0.00,-0.83) {1};
\node[fs-key] at (0.60,-0.85) {\rB\ volleyball courts, more than one, as billboards\\{\color{InkSec}\itshape Played on specific volleyball courts}};
\node[fs-mark, anchor=north west] at (0.00,-1.83) {2};
\node[fs-key] at (0.60,-1.85) {\rA\ playing fields in the surround\\{\color{InkSec}\itshape Fields in institutions; Fields in schools}};
\node[anchor=north west, font=\scriptsize, text width=6.35cm, align=left, inner sep=4pt, draw=GridLine!40!InkMuted, rounded corners=2pt, fill=ZeroCell, execute at begin node={\hyphenpenalty=10000}] (held) at (7.1,-0.80) {\textbf{Not drawn (held as S0):} which institution; that there were three courts there; that volleyball is not played on football or basketball pitches, which fixes the court type.};
\path let \p1=(held.south) in coordinate (lowk) at (0,{min(\y1,-2.85cm)-0.15cm});
\node[anchor=north west, font=\scriptsize, text width=13.75cm, align=left, inner sep=4pt, draw=GridLine!40!InkMuted, rounded corners=2pt, fill=UpPale, execute at begin node={\hyphenpenalty=10000}] at (lowk) {\textbf{Context, not a place:} with no S3 code there is no ground or layout near the user. The S2 courts sit at the far edge of the action space as low-fidelity geometry or billboards (dashed), with the S1 fields beyond.};
\end{tikzpicture}%
}
\caption{Prospective scene preview for the volleyball unit (Figure~\ref{fig:s2volley}). The S2 courts and S1 fields are placed in the bands their levels imply; with no S3 or S4 codes, nothing is rendered within reach of the user (shaded). S0 codes are not drawn. An illustrative composition, not an implemented scene.}
\label{fig:s2volleyscene}
\end{figure}

\noindent The delineation between S2 and S1 classification is not stark, but the presence of contextual geometry in the action space means one should only back off below this when there are too many assumptions being made surrounding how to instantiate the specific geometry/scene in the action space. Between 2 and 20 metres of action space is specified within which contextual geometry can be placed. This has been considered within our proposed methodology, therefore as practically anything which is not so abstract, that it must be illustrated as, for instance, abstract ambience within the further away vista space (beyond 20-metres, little immediate control). \newline

\noindent In this case, the defined affordances are more abstract than with S3 codes, but they allow a further degree of inference than simply defining them as scenery only within the relatively distant vista space, as would be the case with S1 related artefacts:

\begin{itemize}
    \item Volleyball courts in schools / institutions; find common scenery to utilise.
    \item There being multiple volleyball courts at the institution 
    \item The clear distinction for this participant that volleyball can't be played on a different pitch, so that therefore any nuance in the pitch should be demonstrated as opposed to constructing a more abstract sports pitch.
\end{itemize}

\noindent With that being said, an S2 code can generally be easily abstracted to an S1, breaking down the underlying semantics, and taking the higher-level concepts derived from such a code.

\subsubsection{S1 Background Scenery}

S1 Background is the most abstract instantiable S-Level. This is specified as:

\begin{center}
    \textit{``scenery in the periphery of the scene located in far vista space.
Examples are the sky, mountains, and the sun. The background can simply be
a textured box since non-pictorial depth cues (Section 9.1.3) at such a distance
are non-existent.'' \cite{jerald_vr_2016}}
\end{center}

\noindent The `vista space' is defined as any space beyond 20 metres, with little immediate control \cite{jerald_vr_2016}. This also means perceptual cues are fairly consistent, so little to no binocular vision \cite{jerald_vr_2016} meaning less overall immersion \cite{cummings_how_2016}. We can therefore link this to a higher level of abstraction, bearing fewer affordances to the viewer. As there are fewer, non-interactive affordances, there is an extent of presumption that can be taken in cases, with less risk in causing scene confabulation. More definitive ambience can be interpreted as a means of setting a more abstract skybox for instance. \newline

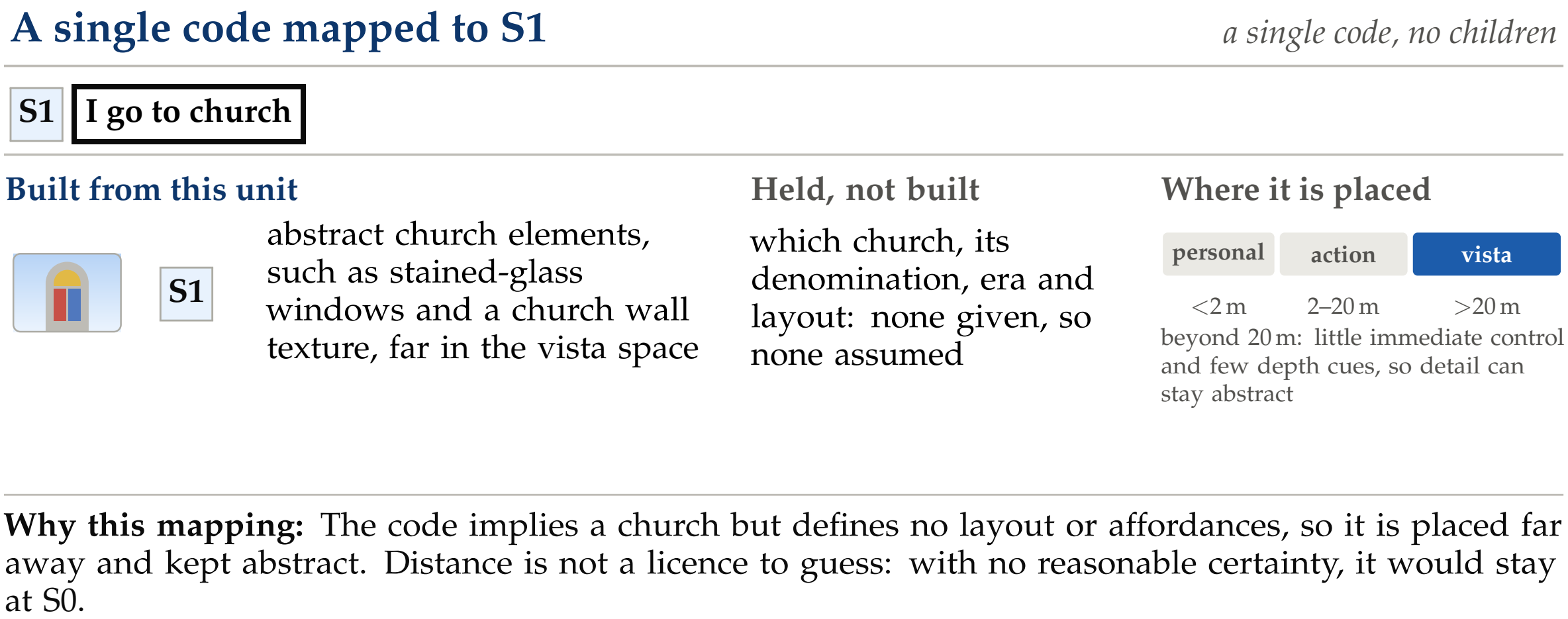
\begin{figure}[H]
\centering
\resizebox{\linewidth}{!}{%
\begin{tikzpicture}[font=\scriptsize, tline/.style={InkMuted, line width=0.5pt}]
\node[anchor=south west, inner sep=1pt, font=\small\bfseries, text=SeqDeep] at (0,0.42) {A single code mapped to S1};
\node[anchor=south east, inner sep=1pt] at (11.60,0.42) {{\color{InkSec}\itshape a single code, no children}};
\draw[GridLine!60!InkMuted, line width=0.5pt] (0,0.36) -- (11.60,0.36);
\node[anchor=west, inner sep=1pt] (r0) at (0,0) {\rA\ \pcode{I go to church}};
\draw[GridLine!60!InkMuted, line width=0.5pt] (0,-0.30) -- (11.60,-0.30);
\node[anchor=north west, inner sep=0pt, font=\scriptsize\bfseries, text=SeqDeep] (bhB) at (0.00,-0.45) {Built from this unit};
\node[anchor=north west, inner sep=0pt, text width=3.25cm, align=left, minimum height=0.62cm, execute at begin node={\hyphenpenalty=10000}] (btB0) at ($(bhB.south west -| 0.00,0)+(1.95,-0.14)$) {abstract church elements, such as stained-glass windows and a church wall texture, far in the vista space};
\node[inner sep=0pt, anchor=west] at ($(btB0.west)+(-0.8,0)$) {\rA};
\pic at ($(btB0.west)+(-1.48,0)$) {ic-church};
\path let \p1=(btB0.south) in coordinate (cbsw) at (0.00,\y1-0.04cm);
\node[anchor=north west, text width=2.70cm, align=left, inner sep=0pt, execute at begin node={\hyphenpenalty=10000}] (ch) at (5.55,-0.45) {{\bfseries\color{InkSec}Held, not built}\\[3pt]which church, its denomination, era and layout: none given, so none assumed};
\node[anchor=north west, inner sep=0pt, font=\scriptsize\bfseries, text=InkSec] at (8.60,-0.45) {Where it is placed};
\fill[GridLine!70, rounded corners=1pt] (8.620,-1.20) rectangle (9.450,-0.88);
\node[font=\tiny\bfseries, text=InkSec] at (9.035,-1.04) {personal};
\node[font=\tiny, text=InkSec, anchor=north] at (9.035,-1.24) {$<$2\,m};
\fill[GridLine!70, rounded corners=1pt] (9.490,-1.20) rectangle (10.440,-0.88);
\node[font=\tiny\bfseries, text=InkSec] at (9.965,-1.04) {action};
\node[font=\tiny, text=InkSec, anchor=north] at (9.965,-1.24) {2--20\,m};
\fill[SeqDark, rounded corners=1pt] (10.480,-1.20) rectangle (11.580,-0.88);
\node[font=\tiny\bfseries, text=white] at (11.030,-1.04) {vista};
\node[font=\tiny, text=InkSec, anchor=north] at (11.030,-1.24) {$>$20\,m};
\node[anchor=north west, inner sep=0pt, font=\tiny, text=InkSec, text width=3.00cm, align=left, execute at begin node={\hyphenpenalty=10000}] at (8.60,-1.58) {beyond 20\,m: little immediate control and few depth cues, so detail can stay abstract};
\path let \p1=(cbsw), \p2=(ch.south), \n1={min(\y1,\y2,-2.650cm)-0.18cm} in coordinate (wy) at (0,\n1);
\draw[GridLine!60!InkMuted, line width=0.4pt] (wy) -- (wy -| {11.60,0});
\node[anchor=north west, inner sep=0pt, text width=11.60cm, align=left, text=InkMain, execute at begin node={\hyphenpenalty=10000}] at ($(wy)+(0,-0.12)$) {\textbf{Why this mapping:} The code implies a church but defines no layout or affordances, so it is placed far away and kept abstract. Distance is not a licence to guess: with no reasonable certainty, it would stay at S0.};
\end{tikzpicture}%

}
\caption{A single code from one participant, mapped to S1. `I go to church' implies a church but defines no layout or affordances, so only abstract elements are built, placed far away in the vista space. Bottom: what the code yields, and where it is placed.}
\label{fig:s1church}
\end{figure}

\noindent Take \fbox{I go to church}. This implies a church that the participant visits. We can't infer a lot of definitive affordances, but we can instantiate some abstract elements of the church; stained glass windows, church wall texture. Further, this could be positioned relatively far in the distance from the user in the 3D-VR space.\newline

\begin{figure}[H]
\centering
\resizebox{\linewidth}{!}{%
\begin{tikzpicture}
\begin{scope}
\clip[rounded corners=6pt] (0,0) rectangle (14.00,7.50);
\def\W{14}\def\Hz{5.0}\def\Top{7.5}

\shade[top color=SeqLight!55, bottom color=SeqPale!40!white] (0,\Hz) rectangle (\W,\Top);
\fill[HillGreen!55] (0,\Hz) rectangle (\W,5.35);
\begin{scope}[opacity=0.85] \pic[scale=0.85] at (8.6,5.3) {fs-church}; \end{scope}

\fill[ZeroCell] (0.00,0.00) rectangle (14.00,5.00);

\node[font=\scriptsize\itshape, text=InkMuted, align=center] at (7.00,2.50) {not rendered: no S4, S3 or S2 codes, so nothing near the user or within reach};

\end{scope}
\draw[GridLine!40!InkMuted, line width=0.6pt, rounded corners=6pt] (0,0) rectangle (14.00,7.50);
\draw[InkSec, dashed, line width=0.5pt] (0,1.15) -- (14.15,1.15);
\draw[InkSec, dashed, line width=0.5pt] (0,5.00) -- (14.15,5.00);
\node[anchor=west, font=\scriptsize, align=left, text=InkSec] at (14.25,0.58) {\textbf{personal}\\$<$2\,m};
\node[anchor=west, font=\scriptsize, align=left, text=InkSec] at (14.25,3.05) {\textbf{action}\\2--20\,m};
\node[anchor=west, font=\scriptsize, align=left, text=InkSec] at (14.25,6.25) {\textbf{vista}\\$>$20\,m};
\tikzset{fs-mark/.style={circle, fill=white, draw=SeqDeep, line width=0.9pt, inner sep=0pt, minimum size=4.2mm, font=\scriptsize\bfseries, text=SeqDeep}}
\node[fs-mark] at (8.25,6.55) {1};
\fill[InkMain] (7.00,-0.3) -- (6.84,-0.56) -- (7.16,-0.56) -- cycle;
\node[font=\scriptsize, text=InkSec, anchor=west] at (7.25,-0.43) {viewer};
\tikzset{fs-key/.style={anchor=north west, font=\scriptsize, align=left, inner sep=0pt, text width=6.35cm, execute at begin node={\hyphenpenalty=10000}}}
\node[fs-mark, anchor=north west] at (0.00,-0.83) {1};
\node[fs-key] at (0.60,-0.85) {\rA\ abstract church elements: stained glass and church walls, far away\\{\color{InkSec}\itshape I go to church}};
\node[anchor=north west, font=\scriptsize, text width=6.35cm, align=left, inner sep=4pt, draw=GridLine!40!InkMuted, rounded corners=2pt, fill=ZeroCell, execute at begin node={\hyphenpenalty=10000}] (held) at (7.1,-0.80) {\textbf{Not drawn (held as S0):} which church, its denomination, era and layout: none given, so none assumed.};
\path let \p1=(held.south) in coordinate (lowk) at (0,{min(\y1,-1.85cm)-0.15cm});
\node[anchor=north west, font=\scriptsize, text width=13.75cm, align=left, inner sep=4pt, draw=GridLine!40!InkMuted, rounded corners=2pt, fill=UpPale, execute at begin node={\hyphenpenalty=10000}] at (lowk) {\textbf{Backdrop only:} an S1 code yields only what can sit beyond 20\,m, where there is little immediate control and few depth cues, so detail can stay abstract. Distance is not a licence to guess.};
\end{tikzpicture}%
}
\caption{Prospective scene preview for a single S1 code (Figure~\ref{fig:s1church}). Only an abstract backdrop is rendered, in the vista; everything nearer is left unrendered (shaded). An illustrative composition, not an implemented scene.}
\label{fig:s1churchscene}
\end{figure}
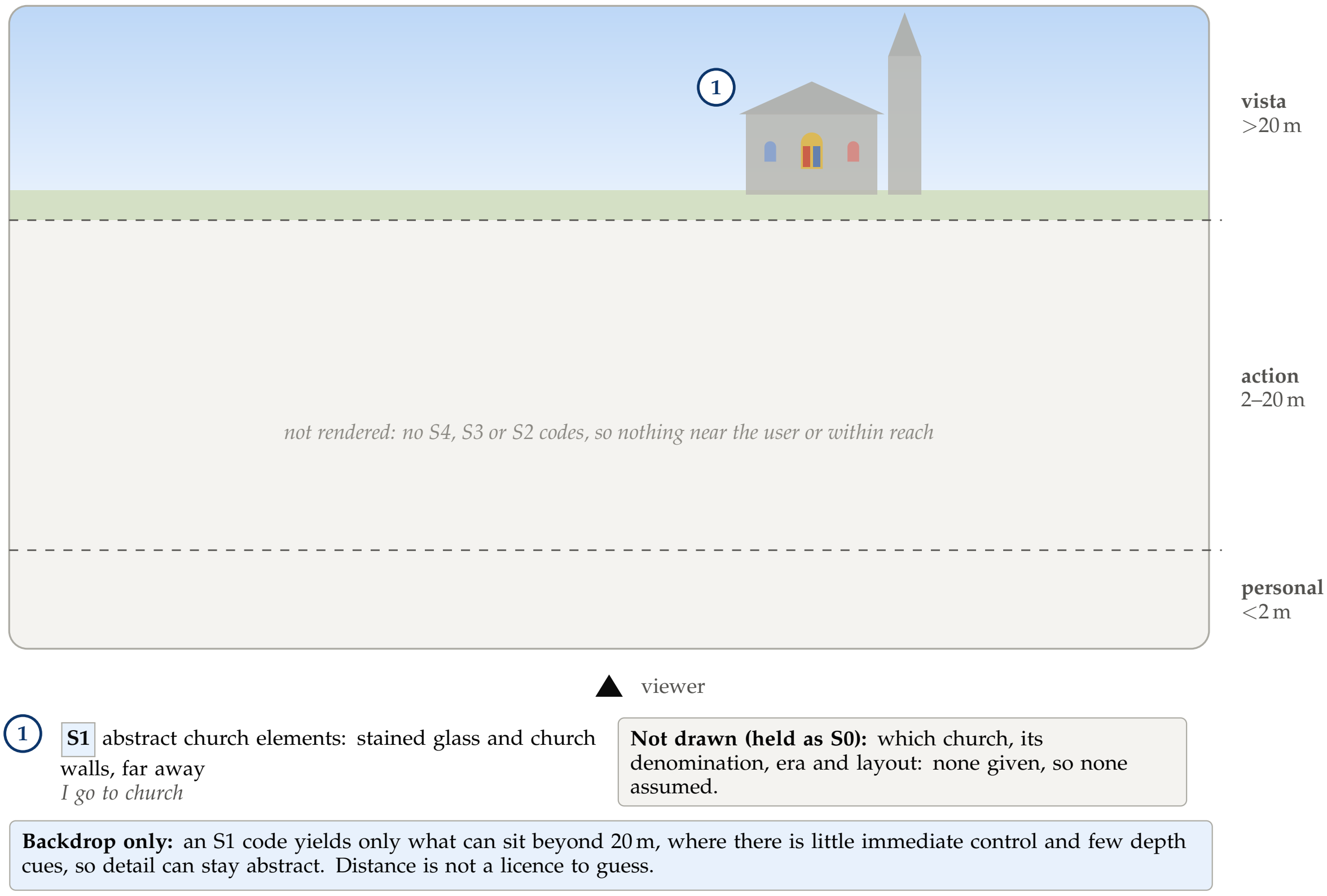

\noindent However, having something a vast distance away as opposed to only 20 metres away is a difference, so sensibility and pragmatism must be considered carefully before employing the S1 level as a code to map the most abstract of codes to. If there is nothing with a reasonable degree of certainty, even with few affordances, it should not contravene the methodological basis of avoiding scene confabulation. We must not assume that just because there is less overall immersion to the facets, that this means we can be more relaxed with respect to the strictness of our mapping.

\subsubsection{S0 Scene Context}
\label{sec:s0methill}

S0 codes are unable to be instantiated as scene artefacts. They exist because of the uncertainty, or lack, of defined affordances within the specified code. This does not, in that particular context, allow them to be instantiated as a scene artefact of any abstraction level. They serve an important purpose of defining further context for non-physical affordances or overall properties, potentially being down to other layout and behavioural / relational characteristics of the scene.

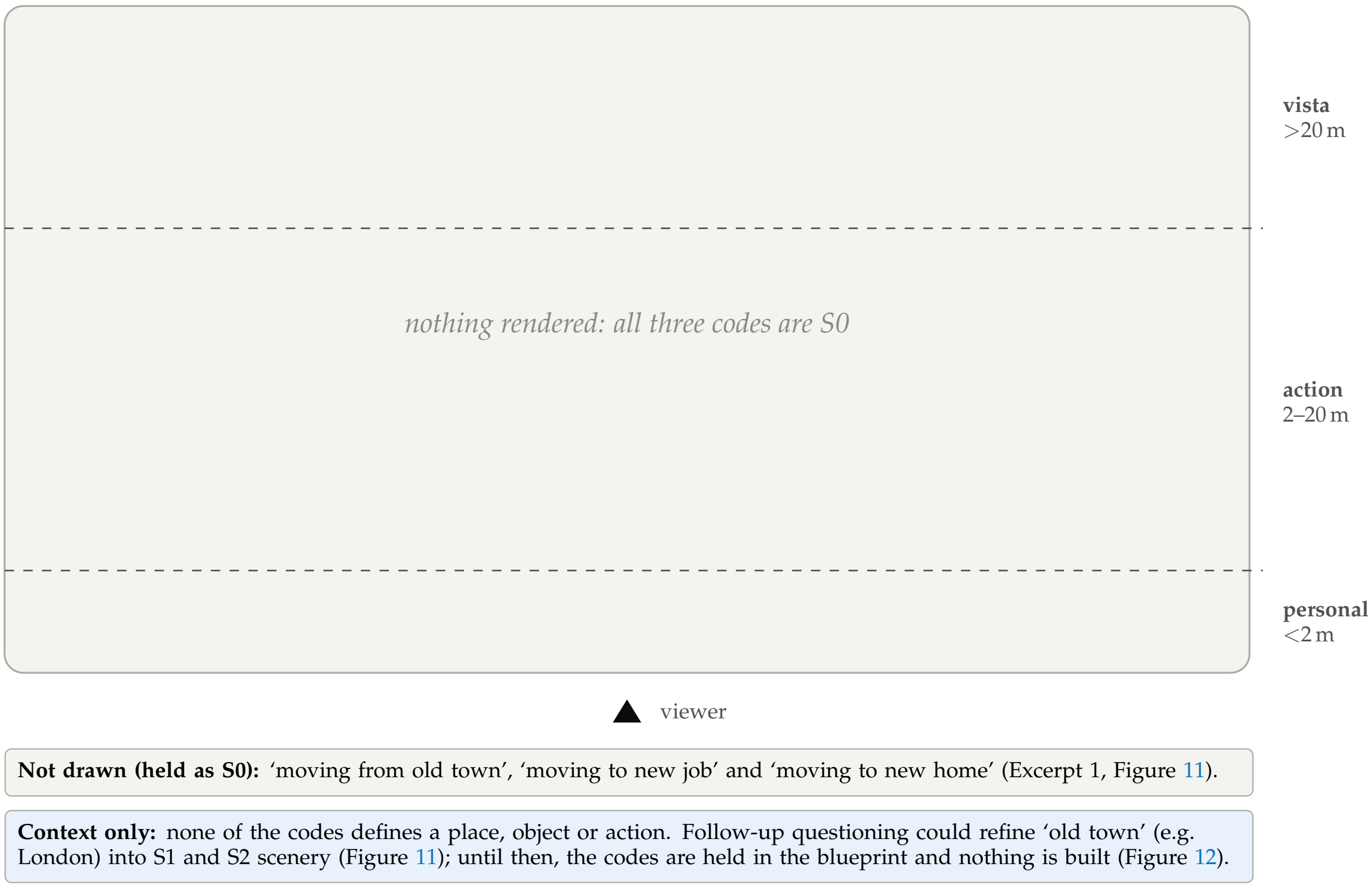
\begin{figure}[H]
\centering
\resizebox{\linewidth}{!}{%
\begin{tikzpicture}
\begin{scope}
\clip[rounded corners=6pt] (0,0) rectangle (14.00,7.50);
\def\W{14}\def\Hz{5.0}\def\Top{7.5}

\fill[ZeroCell] (0.00,0.00) rectangle (14.00,7.50);

\node[font=\small\itshape, text=InkMuted, align=center] at (7.0,3.9) {nothing rendered: all three codes are S0};
\end{scope}
\draw[GridLine!40!InkMuted, line width=0.6pt, rounded corners=6pt] (0,0) rectangle (14.00,7.50);
\draw[InkSec, dashed, line width=0.5pt] (0,1.15) -- (14.15,1.15);
\draw[InkSec, dashed, line width=0.5pt] (0,5.00) -- (14.15,5.00);
\node[anchor=west, font=\scriptsize, align=left, text=InkSec] at (14.25,0.58) {\textbf{personal}\\$<$2\,m};
\node[anchor=west, font=\scriptsize, align=left, text=InkSec] at (14.25,3.05) {\textbf{action}\\2--20\,m};
\node[anchor=west, font=\scriptsize, align=left, text=InkSec] at (14.25,6.25) {\textbf{vista}\\$>$20\,m};
\tikzset{fs-mark/.style={circle, fill=white, draw=SeqDeep, line width=0.9pt, inner sep=0pt, minimum size=4.2mm, font=\scriptsize\bfseries, text=SeqDeep}}
\fill[InkMain] (7.00,-0.3) -- (6.84,-0.56) -- (7.16,-0.56) -- cycle;
\node[font=\scriptsize, text=InkSec, anchor=west] at (7.25,-0.43) {viewer};
\tikzset{fs-key/.style={anchor=north west, font=\scriptsize, align=left, inner sep=0pt, text width=6.35cm, execute at begin node={\hyphenpenalty=10000}}}
\node[anchor=north west, font=\scriptsize, text width=13.75cm, align=left, inner sep=4pt, draw=GridLine!40!InkMuted, rounded corners=2pt, fill=ZeroCell, execute at begin node={\hyphenpenalty=10000}] (held) at (0,-0.85) {\textbf{Not drawn (held as S0):} `moving from old town', `moving to new job' and `moving to new home' (Excerpt~1, Figure~\ref{fig:workedexample}).};
\coordinate (lowk) at ($(held.south west)+(0,-0.15)$);
\node[anchor=north west, font=\scriptsize, text width=13.75cm, align=left, inner sep=4pt, draw=GridLine!40!InkMuted, rounded corners=2pt, fill=UpPale, execute at begin node={\hyphenpenalty=10000}] at (lowk) {\textbf{Context only:} none of the codes defines a place, object or action. Follow-up questioning could refine `old town' (e.g.\ London) into S1 and S2 scenery (Figure~\ref{fig:workedexample}); until then, the codes are held in the blueprint and nothing is built (Figure~\ref{fig:illaffordances}).};
\end{tikzpicture}%
}
\caption{Prospective scene preview for an all-S0 excerpt (Excerpt~1, Figure~\ref{fig:workedexample}). No artefact can be built at any distance; the codes are kept as context only. An illustrative composition, not an implemented scene.}
\label{fig:s0scene}
\end{figure}

S0 level codes also serve an important purpose within the analysis itself; they stipulate where one has attained some detail and context, but not sufficiently to the extent of instantiating an object. This could therefore identify patterns as to where the process can potentially be improved, or affordances be elucidated upon by re-iterating the process.

Generally, most codes could conform to S0 if they lacked an easily mappable physical set of affordances, even as abstract as for example, a generic colour or texture for an S1 scene artefact located far away in the vista space from the participant. The general premise is, there should be little which cannot fall into the S0 Scene Context level, linking to the underlying phenomenological nature of the study. Through this, it is not our role to subjectively decide whether we feel a coded derivation of the transcript can pose value in informing the design of the VR Scene—this is a job to be undertaken post-hoc during analysis, and prospectively be elucidated upon during later iterations of the process. If we are to simply disregard any codes down to our own perception and prejudice as the researcher, we are letting our personal epistemology serve as a filter as to what we can subsequently map to S1-S4 in the future. It is better for us to code such insights to this non instantiable level, so they are included even if the affordances are lacking at that present moment in time. This may lead to there being substantial context omitted. One must also consider, the direct scene artefacts are only part of the bigger picture of the scene. The relations and behaviours of these artefacts may, in cases, be implicitly defined, but this will not always be the case. S0 codes can provide valuable underpinning context to further allow us to understand how the scene artefacts should be instantiated and what layout they should possess, even if not directly implicating the internal S3 affordances of spatiality. This may be as simple as identifying a preference or lack thereof for a specific thing, and this informing the inclusion/exclusion of scene artefacts.

\section{Results}

\noindent Our results were the codes mapped to the S-Levels and the inductively added categories. We followed an ethos to allow for inductive coding of new categories, if deemed necessary.

\subsection{Coding Statistics}

\begin{table}[H]
\caption{Number of codes by S-Level and category, by coding depth.\label{tab:vrrt_depth_counts}}
\begin{tabularx}{\textwidth}{llCCC}
\toprule
\textbf{S-Level} & \textbf{Category} & \textbf{Top-Level (L0)} & \textbf{Children (L1)} & \textbf{Total}\\
\midrule
S0 & Scene Context & 94 & 186 & 280\\
S1 & Background & 18 & 27 & 45\\
S2 & Contextual Geometry & 68 & 118 & 186\\
S3 & Fundamental Geometry & 22 & 95 & 117\\
S4.1 \& S4.2 & Interactive Objects & 57 & 269 & 326\\
-- & Olfactory & 3 & 0 & 3\\
-- & Auditory & 5 & 16 & 21\\
\midrule
\multicolumn{2}{l}{\textbf{Total}} & \textbf{267} & \textbf{711} & \textbf{978}\\
\bottomrule
\end{tabularx}
\noindent{\footnotesize{Total = L0 + L1. Top-level (L0) counts are codes applied directly to the parent node (e.g., \emph{Interactive Objects} itself). Children (L1) are codes applied to the node's immediate children, excluding deeper descendants. Olfactory and auditory aspects are the inductively added non-geometric categories (Section~\ref{sec:abshier}), which have no S-Level (--). No tactile codes were derived.}}
\end{table}

\begin{table}[H]
\caption{Number of codes by S-Level and participant.\label{tab:vrrt-coding-matrix}}
\setlength{\tabcolsep}{4pt}
\begin{tabularx}{\textwidth}{lCCCCCCCCC}
\toprule
\textbf{S-Level} & \textbf{P1} & \textbf{P2} & \textbf{P3} & \textbf{P4} & \textbf{P5} & \textbf{P6} & \textbf{P7} & \textbf{P8} & \textbf{Total}\\
\midrule
S0 & 35 & 33 & 28 & 39 & 51 & 17 & 59 & 18 & 280\\
S1 & 5 & 10 & 3 & 12 & 9 & 1 & 4 & 1 & 45\\
S2 & 41 & 29 & 29 & 8 & 28 & 6 & 24 & 21 & 186\\
S3 & 17 & 0 & 2 & 8 & 8 & 28 & 33 & 21 & 117\\
S4 & 121 & 25 & 54 & 12 & 9 & 4 & 64 & 37 & 326\\
Olfactory & 0 & 0 & 0 & 0 & 0 & 0 & 3 & 0 & 3\\
Auditory & 0 & 0 & 8 & 0 & 0 & 0 & 13 & 0 & 21\\
\midrule
\textbf{Total} & \textbf{219} & \textbf{97} & \textbf{124} & \textbf{79} & \textbf{105} & \textbf{56} & \textbf{200} & \textbf{98} & \textbf{978}\\
\bottomrule
\end{tabularx}
\noindent{\footnotesize{S4 combines S4.1 and S4.2. Olfactory and auditory aspects are non-geometric categories with no S-Level. No tactile codes were derived for any participant.}}
\end{table}

\pgfplotsset{compat=1.18}
\definecolor{T10-1}{RGB}{31,119,180}  
\definecolor{T10-2}{RGB}{255,127,14}  

\subsubsection{Coding Visualisations}

This figure shows how the codes vary between parent, top-level depth (L0), and parent+child (L1) depth to demonstrate the variance of total artefact derivation across all the S-Levels, amalgamated for all participants. Child codes generally contain insights informing affordances of parental artefacts, cascading up the code hierarchy, so a greater quantity of child codes can generally allow derivation of a higher granularity for artefacts. 

\def\FigALabels{%
\node[white, font=\scriptsize\bfseries] at (axis cs:S0,47)  {94};
\node[SeqDeep, font=\scriptsize\bfseries] at (axis cs:S0,187) {186};
\node[white, font=\scriptsize\bfseries] at (axis cs:S1,9)   {18};
\node[SeqDeep, font=\scriptsize\bfseries] at (axis cs:S1,31)  {27};
\node[white, font=\scriptsize\bfseries] at (axis cs:S2,34)  {68};
\node[SeqDeep, font=\scriptsize\bfseries] at (axis cs:S2,127) {118};
\node[white, font=\scriptsize\bfseries] at (axis cs:S3,11)  {22};
\node[SeqDeep, font=\scriptsize\bfseries] at (axis cs:S3,69)  {95};
\node[white, font=\scriptsize\bfseries] at (axis cs:S4,28)  {57};
\node[SeqDeep, font=\scriptsize\bfseries] at (axis cs:S4,191) {269};
\node[InkSec, font=\scriptsize, anchor=south] at (axis cs:Aud,26) {5+16};
\node[InkSec, font=\scriptsize, anchor=south] at (axis cs:Olf,8)  {3};
\node[InkMain, font=\footnotesize\bfseries, anchor=south] at (axis cs:S0,290)  {2.0$\times$};
\node[InkMain, font=\footnotesize\bfseries, anchor=south] at (axis cs:S1,55)   {1.5$\times$};
\node[InkMain, font=\footnotesize\bfseries, anchor=south] at (axis cs:S2,196)  {1.7$\times$};
\node[InkMain, font=\footnotesize\bfseries, anchor=south] at (axis cs:S3,127)  {4.3$\times$};
\node[InkMain, font=\footnotesize\bfseries, anchor=south] at (axis cs:S4,336)  {4.7$\times$};
\node[InkMain, font=\footnotesize\bfseries, anchor=south] at (axis cs:Aud,46)  {3.2$\times$};
}
\begin{figure}[H]
\centering
\begin{tikzpicture}
\begin{axis}[
  ybar stacked,
  ymin=0, ymax=395,
  width=\linewidth, height=0.52\linewidth,
  bar width=17pt,
  enlarge x limits=0.09,
  ymajorgrids, grid style={GridLine},
  axis line style={draw=none},
  ylabel={Codes (n)},
  ylabel style={font=\footnotesize, color=InkSec},
  ytick={0,100,200,300},
  yticklabel style={font=\footnotesize, color=InkSec},
  tick style={draw=none},
  symbolic x coords={S0,S1,S2,S3,S4,Aud,Olf},
  xtick=data,
  xticklabels={
    {S0\\Scene\\Context},{S1\\Background},{S2\\Contextual\\Geometry},
    {S3\\Fundamental\\Geometry},{S4\\Interactive\\Objects},
    {Auditory},{Olfactory}},
  xticklabel style={font=\scriptsize, color=InkSec, align=center},
  legend style={font=\footnotesize, draw=none, fill=none,
    at={(0.02,0.98)}, anchor=north west,
    /tikz/every even column/.append style={column sep=4pt}},
  legend cell align=left,
  clip=false,
  after end axis/.code={\FigALabels},
]
\addplot+[draw=white, line width=1.2pt, fill=SeqDark] coordinates {
  (S0,94) (S1,18) (S2,68) (S3,22) (S4,57) (Aud,5) (Olf,3) };
\addplot+[draw=white, line width=1.2pt, fill=SeqLight] coordinates {
  (S0,186) (S1,27) (S2,118) (S3,95) (S4,269) (Aud,16) (Olf,0) };
\legend{Top-level codes (L0), Child codes (L1)}
\end{axis}
\end{tikzpicture}
\caption{Top-level (L0) and child (L1) code counts per S-Level and category, in ladder order. The multiplier above each bar is the ratio of
child to top-level codes: S4 (4.7$\times$) and S3 (4.3$\times$)
accumulate child codes elucidating affordances, whereas S2 (1.7$\times$), S1 (1.5$\times$) and S0 (2.0$\times$) show
markedly lower child-to-parent ratios. No tactile codes were derived; olfactory codes
(n = 3) occurred for one participant only.}
\label{fig:parent-child}
\end{figure}
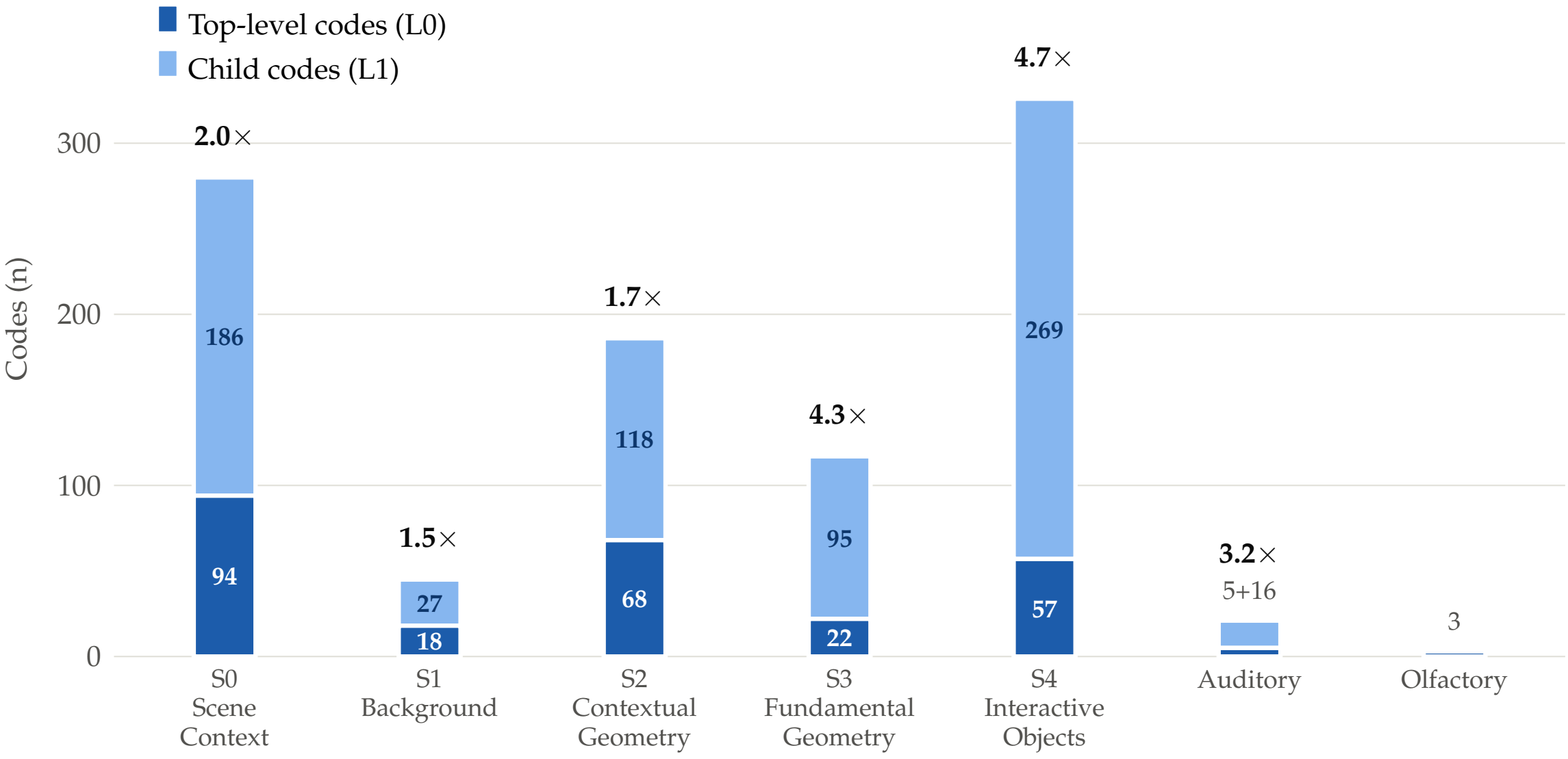

What is immediately apparent when looking to the S4 category overall is the quantity of codes (n=57 \textbf{L0}), (n=326 \textbf{L0+L1}) conforming to \textit{`Interactive Objects'}. We note that we do not differentiate between S4.1 \& S4.2. The number of codes is so high, largely down to the (n=269 \textbf{L1}) child codes.

There are (n=22 \textbf{L0}) S3 codes (n=117 \textbf{L0+L1}), so around a third as many S3 codes as S4 codes. As with S4 codes, there is a higher proportion of child codes (n=95 \textbf{L1}) inherited by S3 codes, following their inherently complex nature that necessitates detail of the child code for reproduction and affordance elucidation.

For S0, S1 and S2, child codes accumulate far less per parent (2.0$\times$,
1.5$\times$ and 1.7$\times$ respectively), than for S3 (4.3$\times$) and S4
(4.7$\times$). This indicates that these levels are characterised by parent codes which comparatively contain less elaborating detail.

\begin{figure}[H]
\centering
\begin{tikzpicture}[x=1.28cm, y=1.02cm]
\def\heatrows{%
  {P1/{35/16,5/2,41/19,17/8,121/55,0/0,0/0}/219},%
  {P2/{33/34,10/10,29/30,0/0,25/26,0/0,0/0}/97},%
  {P3/{28/23,3/2,29/23,2/2,54/44,8/6,0/0}/124},%
  {P4/{39/49,12/15,8/10,8/10,12/15,0/0,0/0}/79},%
  {P5/{51/49,9/9,28/27,8/8,9/9,0/0,0/0}/105},%
  {P6/{17/30,1/2,6/11,28/50,4/7,0/0,0/0}/56},%
  {P7/{59/30,4/2,24/12,33/16,64/32,13/6,3/2}/200},%
  {P8/{18/18,1/1,21/21,21/21,37/38,0/0,0/0}/98}}
\foreach \h [count=\c from 0] in {S0,S1,S2,S3,S4,Aud.,Olf.}
  \node[InkSec, font=\footnotesize] at (\c+0.5, 0.75) {\h};
\node[InkSec, font=\footnotesize] at (7.55, 0.75) {Total};
\foreach \pname/\rowdata/\rowtotal [count=\r from 0] in \heatrows {
  \node[InkSec, font=\footnotesize] at (-0.55, -\r-0.5) {\pname};
  \node[InkSec, font=\footnotesize] at (7.55, -\r-0.5) {\rowtotal};
  \foreach \n/\s [count=\c from 0] in \rowdata {
    \pgfmathsetmacro{\shade}{min(100, \s*100/56)}
    \ifnum\n>0
      \fill[SeqDeep!\shade!SeqPale] (\c+0.04, -\r-0.96)
        rectangle (\c+0.96, -\r-0.04);
      \pgfmathtruncatemacro{\isdark}{\s>28 ? 1 : 0}
      \ifnum\isdark=1
        \node[white, font=\footnotesize\bfseries] at (\c+0.5, -\r-0.38) {\n};
        \node[SeqLight!70!white, font=\tiny] at (\c+0.5, -\r-0.72) {\s\%};
      \else
        \node[InkMain, font=\footnotesize\bfseries] at (\c+0.5, -\r-0.38) {\n};
        \node[InkSec, font=\tiny] at (\c+0.5, -\r-0.72) {\s\%};
      \fi
    \else
      \fill[ZeroCell] (\c+0.04, -\r-0.96) rectangle (\c+0.96, -\r-0.04);
      \node[InkMuted, font=\footnotesize] at (\c+0.5, -\r-0.5) {$\cdot$};
    \fi
  }
}
\end{tikzpicture}
\caption{Codes per participant, by S-Level and category. Cell shading
shows the share of that participant's total codes (row-normalised);
printed values are the raw count and row share. Dots mark categories
with no codes. Tactile codes (zero throughout) are omitted.}
\label{fig:heatmap}
\end{figure}

This shows how participants' total transcript coding compositions vary across the differing abstraction hierarchy levels. The idiosyncrasy of each life story is clearly apparent: P1 having codings dominated within the S4 category (interactive objects) — with a 55\% representation — whereas P6 being dominated conversely by S3 (fundamental geometry) — 50\% of the codes being of this category. Some participants, i.e. P2, produced no S3 codes whatsoever.

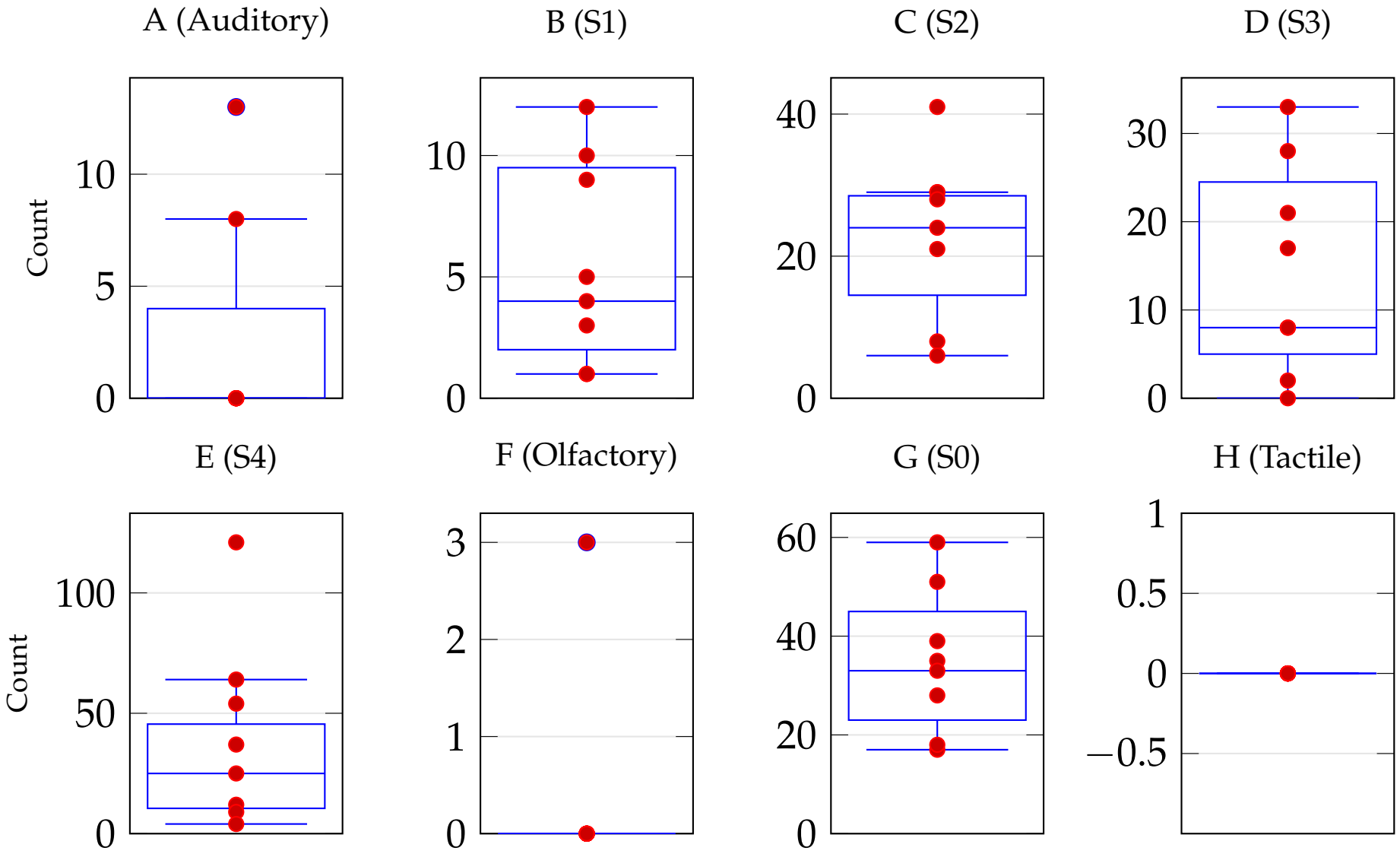
\begin{figure}[H]
\centering
\begin{tikzpicture}
\begin{groupplot}[
  group style={
    group size=4 by 2,
    horizontal sep=12mm,
    vertical sep=10mm
  },
  width=0.22\linewidth,
  height=0.28\linewidth,
  ymin=0, ymajorgrids,
  grid style={black!10},
  boxplot/draw direction=y,
  boxplot/box extend=0.25,
  tick style={black},
  xtick=\empty,
  ylabel style={font=\scriptsize},
  title style={font=\footnotesize},
]

\nextgroupplot[title={A (Auditory)}, ylabel={Count}]
\addplot+[boxplot] table[row sep=\\, y index=0] {data
0\\ 0\\ 8\\ 0\\ 0\\ 0\\ 13\\ 0\\
};
\addplot+[only marks, mark=*, mark size=1.8pt] coordinates {(1,0) (1,0) (1,8) (1,0) (1,0) (1,0) (1,13) (1,0)};

\nextgroupplot[title={B (S1)}]
\addplot+[boxplot] table[row sep=\\, y index=0] {data
5\\ 10\\ 3\\ 12\\ 9\\ 1\\ 4\\ 1\\
};
\addplot+[only marks, mark=*, mark size=1.8pt] coordinates {(1,5) (1,10) (1,3) (1,12) (1,9) (1,1) (1,4) (1,1)};

\nextgroupplot[title={C (S2)}]
\addplot+[boxplot] table[row sep=\\, y index=0] {data
41\\ 29\\ 29\\ 8\\ 28\\ 6\\ 24\\ 21\\
};
\addplot+[only marks, mark=*, mark size=1.8pt] coordinates {(1,41) (1,29) (1,29) (1,8) (1,28) (1,6) (1,24) (1,21)};

\nextgroupplot[title={D (S3)}]
\addplot+[boxplot] table[row sep=\\, y index=0] {data
17\\ 0\\ 2\\ 8\\ 8\\ 28\\ 33\\ 21\\
};
\addplot+[only marks, mark=*, mark size=1.8pt] coordinates {(1,17) (1,0) (1,2) (1,8) (1,8) (1,28) (1,33) (1,21)};

\nextgroupplot[title={E (S4)}, ylabel={Count}]
\addplot+[boxplot] table[row sep=\\, y index=0] {data
121\\ 25\\ 54\\ 12\\ 9\\ 4\\ 64\\ 37\\
};
\addplot+[only marks, mark=*, mark size=1.8pt] coordinates {(1,121) (1,25) (1,54) (1,12) (1,9) (1,4) (1,64) (1,37)};

\nextgroupplot[title={F (Olfactory)}]
\addplot+[boxplot] table[row sep=\\, y index=0] {data
0\\ 0\\ 0\\ 0\\ 0\\ 0\\ 3\\ 0\\
};
\addplot+[only marks, mark=*, mark size=1.8pt] coordinates {(1,0) (1,0) (1,0) (1,0) (1,0) (1,0) (1,3) (1,0)};

\nextgroupplot[title={G (S0)}]
\addplot+[boxplot] table[row sep=\\, y index=0] {data
35\\ 33\\ 28\\ 39\\ 51\\ 17\\ 59\\ 18\\
};
\addplot+[only marks, mark=*, mark size=1.8pt] coordinates {(1,35) (1,33) (1,28) (1,39) (1,51) (1,17) (1,59) (1,18)};

\nextgroupplot[title={H (Tactile)}]
\addplot+[boxplot] table[row sep=\\, y index=0] {data
0\\ 0\\ 0\\ 0\\ 0\\ 0\\ 0\\ 0\\
};
\addplot+[only marks, mark=*, mark size=1.8pt] coordinates {(1,0) (1,0) (1,0) (1,0) (1,0) (1,0) (1,0) (1,0)};

\end{groupplot}
\end{tikzpicture}
\caption{One box plot per S-Level showing median, IQR, and min–max whiskers, with participant points overlaid.}
\end{figure}

This figure shows the spread of coding quantities per participant, allowing us to acknowledge the divergence of many S-Level artefacts per distinct participant, including the respective minimums and maximums of coding counts.

\section{Discussion}

\noindent When interpreting the results, the presence of any codes mapped from the Lifeworld facets to the S-Level abstraction hierarchy (Section~\ref{sec:abshier}) is in itself an inherent metric of success. The overall LREF-to-S-Level pipeline yielded feasible VR scene artefacts across all participants, all informing prospective VR-RT scene design. Codes concentrated in S4 (interactive objects) with fewer S3 fixtures; S1–S2 served as principled back-offs; S0 held underspecified items for later upgrade. However, indicative from the background literature and our empirical results, a full VR-scene is not comprised of atomistic S-Levels. The case is rather that some, if not a myriad of artefacts, span the entire range of abstraction levels (S1-S4), in logical coordination and relation to one another.

The less abstract prospective artefacts (S3--S4) can in most cases afford more attributes and properties, often permitting placement in closer proximity to the participant — in the personal ($<$ 2m), and/or action space, ($<$ 20m) \cite{jerald_vr_2016}.

They can, subsequently, prospectively afford more functionality as an interactive or detailed spatial object, allowing for more proximal immersive interactions, especially in contrast to more peripheral and distant contextual/background geometry. It is worth stating, this does not objectively represent a greater `success factor' with respect to attaining insights on a holistic level— there is inherent value to all scene artefacts, but those with more affordances simply can afford more functionality, and thus more likely be proximal to the participant.

All elements serve a distinct purpose in comprising the holistic, idiosyncratic set of scene artefacts respective to each participant's life story. It is naïve to claim a scene can be inherently complete with only specific abstraction level elements, i.e. solely S3 or S4 artefacts, on the sole basis they afford more in isolation. The basis of a successful scene should be representative and faithful to the phenomenological basis of the participant, retaining the ecological scene context, derived from the life review data corpus— in this case the transcript data.

Therefore, looking at Figure~\ref{fig:heatmap} notably, we can identify life reviews where there is a seemingly disproportionate distribution of the different S-Levels. This does not inherently indicate a lack of content, or absence of affordances defined in the first place, but rather, that there is a lack of elucidation of said affordances, resulting in the abstraction of prospective scene artefacts being higher. From this, we can begin to make considerations as to whether the life reviews should have placed more emphasis on uncovering artefacts conforming to specific abstraction levels, and what imposing this emphasis could materially manifest as in terms of methodological improvements. 

\subsection{The prevalence of S4 Codes}

 There are rarely instances where a reference is made to an `Interactive Object' in isolation of additional coded context, resulting in coding as inherited child codes, grouped under the higher-level code via narrative cohesion, as discussed in Section~\ref{sec:s4methoill}. This also includes discretely promoted USRs for the purpose of their inherited coded interactions.  P1 is indeed an outlier here for the proportion of coded S4 artefacts— comprising 37\% of the total S4 codes. It is worth further noting that this participant held the longest interview of 140 minutes, and, anecdotally, gave incredibly intricate descriptions when broadly comparing their transcript corpus to that of the other participants'. The underlying life review process was conducted homogeneously, but this is an example of how idiosyncratic the responses, thus overall data corpus can be, even when being consistent with the procedural process. Subsequently, there were more codes in total for P1. However, all participants displayed at least some mapped codes to the S4 level. 

The high prevalence of S4 codes is in some aspects beneficial for prospective scene reproduction, but it is worth noting the inconsistency between participants. P1, as aforementioned, possesses 37\% of all the S4 level codes (n=121), yet P4 (n=12), P5 (n=9) and P6 (n=4) only possess a total of (n=25) S4 codes. This demonstrates that not all participants discussed their life to an adequate level of detail, or alternatively, possessed no such memories to permit mapping to S4 level codes. Due to the idiosyncratic nature of each LREF narration session, and PwDs' memories, this can be expected. The coding quantity was also not directly proportionate to session length; P5 being the 3rd longest session at 91 minutes long, yet possessing close to the smallest coded quantity of the S4 codes. 

As aforementioned, S4 (Interactive Object) codes can in cases possess context for deriving other more abstract scene artefacts inherently, sometimes elucidating the more abstract scene design levels alongside the S4 level affordances. They generally implicitly possess the context necessary to be displayed independently from other scene codes, taking the example of a car not requiring any other more abstract scene level, for instance. Therefore, even if there is a lack of a spatial scene constructed, one could present them in isolation, focusing on the detail of the defined affordances of this object itself. This makes them valuable, and they could be considered to possess fewer constraints to work with and reproduce in a virtual environment subsequently.

\subsection{The relative scarcity of S3 Codes}

 To conform to an S3 code, spatial affordances had to be defined to a high degree of confidence, and this was challenging to obtain from the LREF process of all participants. This was the only abstraction level where a participant (P2) possessed no mappings to it. Through the fact this same participant possessed mappings to all other abstraction levels, including (n=25) to S4, we can postulate that S3 is indeed more demanding on elucidated affordances than S4. Only a single participant (P6) possessed more codes mapped to S3 than S4.
 
 As we discussed, S4 codes were in cases able to be more abstract than S3 codes; a partial reasoning behind there being fewer codes in total mapped across to the S3 scene level. Therefore, unless participants were highly explicit about specifying all affordances conforming to the spatial aspects of the code, edge-case prospective S3 codes often had to be mapped to S0, instead of being backed off marginally to S2 or S1 levels of abstraction, prohibiting instantiation whatsoever, even as a USR. \newline 

 An example of how prospective S3 codes ended up as S0 would be \newline \vspace{1pt} 
S0 \fbox{Science fair attendance sparked passion for chemistry}. \newline

 At the face of it, this may appear a detailed spatial scene. However, as there is no further context to this code, there is little we can even derive to define any spatial code—even less abstract (S2 or S1) — downgraded from it. Therefore, it must be downgraded directly to S0. Although at face value it is a descriptive setting, we possess no known affordances about said science fair, even for a less descript scene artefact as abstract as S1 within this prospective science fair scene. 

 In natural life review conversation, participants would not always naturally describe a space in intricate spatial detail. When they did, they often declared affordances without elucidating sufficient detail for them to be mapped above the level of S0 (Scene Context), due to risks of confabulation. This raises the consideration of proposing tailored prompts to gain further sufficient spatial insights to lower the cases of USRs arising. 

\subsection{S2 Codes: predominantly fallbacks from S3 \& S4}

 The S2 codes were generally fallback definitions when artefact affordances were undefined or lacking elucidation. This S-Level comprised approximately 25\% of top level codes (n=68), 19\% of all codes (n=186), second only to S0 (Scene Context). However, as per the specification of this abstraction level, these codes are generally less descriptive, and thus less affordance-bearing.

We see that each S2 parent code accumulated on average only 1.7 immediate child codes, in contrast to 4.3
for S3 and 4.7 for S4 (Figure~\ref{fig:parent-child}). This therefore upholds the underlying theory of the abstraction hierarchy, that more descriptive attributes will allow for less abstract coding, and thus the codes within S2 are lacking elucidation in cases through sufficient child code context, standing against their prospective promotion to less abstract scene levels.

 As the S2 codes allow for ambient scenes involving the vista space to be defined, they are still valuable, and we can largely declare that they were easily mapped from the data we collected, there being no obvious challenges in attaining sufficient insights for us to map them. 

\subsection{S1 Codes: backoffs from S2}

\noindent The fact there were only (n=18 \textbf{L0}) S1 codes (n=45 \textbf{L0+L1}) can be considered a success metric in one perspective, due to S1 representing the lowest level of affordance for instantiable artefacts/scenery within the scene. Participants all possessed at least (n=1) S1 code each. S1 codes possess the lowest child-to-parent ratio of any level (1.5$\times$; n=27 L1 in n=18 L0), again aligning with our rationale that fewer child codes result in fewer artefact definitions with regard to affordances and general properties of the material.

\noindent As with S2, there are genuine cases for mapping to this abstraction level, but it is intrinsically a level which possesses few to no affordances whatsoever. As we previously stated, there are few cases where a level as abstract as S1 cannot be derived by intentionally backing off from an S2 or above level artefact (except for less affording, abstract S4 codes). Therefore possessing few of these inherently is not a weakness in the overall process.

\subsection{Scene Context (S0)}

\noindent This was an abstraction level which did not exist within the source defining these \cite{jerald_vr_2016}, but is effectively an alternate name for `unmapped' codes. S0 accounted for the bulk of the top-level codes, but fewer depth $\leq$ 1 codes than S4. The S0 codes are not implicitly failures in the process of deriving scene artefacts, as they are valuable for defining higher level aspects of the VR-RT scene, even if in omission to the instantiation of scene artefacts (see Section~\ref{sec:s0methill}). That being said, there is definitive value in reducing the abstraction of the codes, and that further partially serves as a rationale for their retention. 

\subsection{The bipartite value of the life review process}

\noindent Literature acknowledges that there is intrinsic value to the life review process, independent of the artefacts it produces: in people with dementia, quality of life and autobiographical memory improved over the course of the life review sessions, before the resulting life story books had been received \cite{subramaniam_life_2014}. Our participants' own reflections echoed this finding. \newline

\noindent One participant reflected on this directly, stipulating:

\begin{center}
    \textit{``It was more than just a conversation''}
\end{center}

\noindent Another said:
\begin{center}
    \textit{``the questions were utterly so intriguing and they were perfect for me to be able to relieve those memories again.''}
\end{center}

\noindent And a third stated:

\begin{center}
    \textit{``Those memories, they they make me feel good, man. They make me feel good.''}
\end{center}

\noindent Therefore, this poses the added benefit that one's means of eliciting insights for life review is in itself an inherently beneficial process for PwDs. Even if this was the sole value derived from the process, this presents a clear therapeutic benefit in isolation, rationalising it being undertaken as a partial therapeutic modality from the start of the process, not solely presenting benefits once the resources are elicited post-hoc.

\noindent 

\subsection{Limitations}

\subsubsection{The Pre-Implementation Scope of the study}

\noindent The overall study is underpinned by established qualitative analytical methodologies: Manifest Content Analysis \cite{krippendorff_content_2019}, sensitised by Max van Manen's lifeworld existentials \cite{van_manen_researching_2016}, and Jerald's scene components \cite{jerald_vr_2016}. Its pre-implementation scope is deliberate: the aim was to assess whether design artefacts could be derived, not to build or evaluate them. Nonetheless, no artefacts were instantiated or tested in VR, and this remains a limitation. Evaluating the implementation of the pipeline's outputs within a VR-RT environment is a direct line of future work. 

\subsubsection{Participants and Sampling}

Recruitment was challenging, as the demographic of PwD who also possess CDR 0.5--1 is a marginalised subset of the population. Subsequently, our participant base is not a perfect distribution, comprised of 5 male, 2 female, and 1 non-binary participant, so we must acknowledge that it is somewhat disproportionate. Further, age-wise,  we are looking at a mean age of 62 for the participants. It would have been desirable to recruit a greater participant age-range distribution, including more older individuals. Further, this specific demographic, requiring online recruitment, is marginalised, and meant age constraints could not be imposed too stringently without resulting in a significant degree of exclusion for eligible participants. \newline 

\subsubsection{Elicitation Procedure}

As these are PwDs with CDR 0.5--1, we must consider that reminiscence will favour salient memories, and that this means we must treat absences as `not elicited' as opposed to `non-existent', thus there being a potential of intrinsic recall bias in our results. \newline

\noindent The session length ranged from just over an hour, to 2 hours and 20 minutes in the case of one participant. Although participants were reminded of their right to terminate the session at any point, we must acknowledge that this variance in session length was a differentiating factor inherently. Further, we must acknowledge that as with any spoken exercise, speaking for a length of time will be cognitively draining. For individuals with potential cognitive impairments, we must consider the fact that this poses a potential to reduce their lucidity over the course of the life review session, potentially altering the clarity or depth of their insights towards the latter stage.

\subsection{Explicit Participant Reflections}

Subsequent to our questioning of the participants as to their reflections on the overall sessions, we received useful suggestions for improvements and/or alterations to the overall questioning process. The vast majority of reflections were positive, but some individuals presented some insightful points. \newline

\noindent One participant found that their fluency got worse as the session progressed:

\begin{center}
    \textit{``you noticed, even during this talk that my fluency gradually got worse and worse.''}
\end{center}

\noindent This is an important factor to consider, and although it is solely anecdotal from one individual, it is not unreasonable to assume other individuals with dementia may similarly struggle to maintain fluency over a long period of time, linking in with our identified limitation. This also demonstrates that adding further burden should be handled carefully, there being a balance between depth of probing, and prospective cognitive impact. \newline

\noindent Another stated that the overall flow of the ordering made sense:

\begin{center}
\textit{``the way you start this conversation, like from the childhood memories to adult life, is something that is flowing.''}
\end{center}

\noindent This further rationalises the ordering of the LREF itself. \newline

\noindent A third stated that the overall review and artefact derivation process was good at covering their life span:

\begin{center} \textit{``I think you've covered everything [of my life]''} \end{center}

\subsection{Future Work}

\subsubsection{Integrating Spatial Prompting}

Explicit prompting, derived from narrative immersion concepts such as verisimilitude \cite{grethlein_experience_2019} could offer a means of improving derivation of such spatiality from a narrative. This could be especially valuable for S4 and S3 elements, promoting that the narrative `evokes a lifelike (‘vivid’) mental representation of persons, objects, actions, and their setting' \cite{grethlein_experience_2019}. Integration will, however, require balancing the length and complexity of such prompting, so that it is a net benefit to the study outcomes, against its potential impact on participant fatigue.

\subsubsection{Focusing on clarity, and avoiding ambiguity}

Related to spatial prompting, but less formalised, ensuring clarification of statements within the narrative process could allow for some more consistent mapping at lower abstraction levels. This may not always be apparent, but keeping an awareness as to whether there are any undefined people, or vague objects, and asking for a follow up may be a valuable step in ensuring more scene artefacts are mapped to lower abstraction levels, elucidating affordances which may be prospectively undefined in absence of such clarification. Further analysis and limitations which manifest within the direct implementation of the coded insights will be able to inform precisely where there is a lack of detail within said insights.

\section{Conclusions}

This work delivers a repeatable framework for deriving prospective scene design artefacts (digital 3D-VR `props') from a transcribed life review narrative, allowing immediate transposition from textual narratives, to a prospective 3D-VR design blueprint, minimising interpretation/translation biases for the design process. The insights produced are designed to be adaptive to digital systems implemented for supporting the final 3D-VR design process.

The framework can, theoretically, be operationalised upon other textual data corpora, assuming the S-Level hierarchy is employed. This opens up future prospects of use for utilising other archival data sources, such as diary, email, or other textual communication archives as a source for 3D-VR-RT scene design. 

Future work will operationalise this method alongside a dedicated software platform. This is intended to facilitate the evaluation of the resource elicitation step for later permitting end-to-end (narrative to full VR-RT experience) therapeutic instantiation. The initial step of this pipeline will enable selection of candidate S3–S4 items for implementation as scene artefacts, testing S1–S2 pairing/fit in VR, and integrating prompting to upgrade underspecified elements into instantiable artefacts, even if initially underspecified, or of greater immediate abstraction. This is intended to be undertaken in a technologically agnostic manner with a web framework such as WebXR, continuing the technological agnosticism for final therapeutic deployment. Figure~\ref{fig:positioning} shows where the present work sits within this wider pipeline.

\providecommand{\MMTPname}{Multimedia Tailoring Pipeline}
\newcommand{\posset}[5]{\def\posdraw{#1}\def\posfill{#2}\def\poshead{#3}\def\posheadtext{#4}\def\posdash{#5}}
\newcommand{\posstage}[8]{%
  \begin{scope}[shift={(#1,0)}]
    \fill[\posfill, rounded corners=4pt] (0,0) rectangle (\posw,-\posh);
    \begin{scope}
      \clip[rounded corners=4pt] (0,0) rectangle (\posw,-\posh);
      \fill[\poshead] (0,0) rectangle (\posw,-1.78);
      \fill[white, opacity=0.55] (0,-\posh+1.5) rectangle (\posw,-\posh);
    \end{scope}
    \draw[\posdraw, \posdash, line width=1pt, rounded corners=4pt] (0,0) rectangle (\posw,-\posh);
    \node[circle, fill=\posheadtext, text=\poshead, font=\scriptsize\bfseries, inner sep=0pt, minimum size=4.4mm]
      at (0.38,-0.36) {#2};
    \node[anchor=west, inner sep=0pt, font=\small\bfseries, text=\posheadtext] at (0.72,-0.36) {#3};
    \node[anchor=north west, inner sep=0pt, font=\scriptsize, text=\posheadtext, text width=\posw cm-0.36cm, align=left,
          execute at begin node={\hyphenpenalty=10000}] at (0.18,-0.68) {#4};
    \node[anchor=south west, inner sep=0pt, font=\scriptsize\itshape, text=\posheadtext] at (0.18,-1.66) {#5};
    \node[anchor=north west, inner sep=0pt, font=\scriptsize, text=InkMain, text width=\posw cm-0.36cm, align=left,
          execute at begin node={\hyphenpenalty=10000}] at (0.18,-1.96) {#6};
    \node[anchor=north west, inner sep=0pt, font=\scriptsize, text=InkMain, text width=\posw cm-0.36cm, align=left,
          execute at begin node={\hyphenpenalty=10000}] at (0.18,-\posh+1.38)
      {{\bfseries\color{SeqDeep}Hands on}\\[1pt]#7};
    \node[rounded corners=2pt, draw=\posdraw, \posdash, line width=0.7pt, fill=white, font=\scriptsize\bfseries,
          text=SeqDeep, inner xsep=5pt, inner ysep=2.5pt] at (0.5*\posw,\posaxis) {#8};
  \end{scope}}
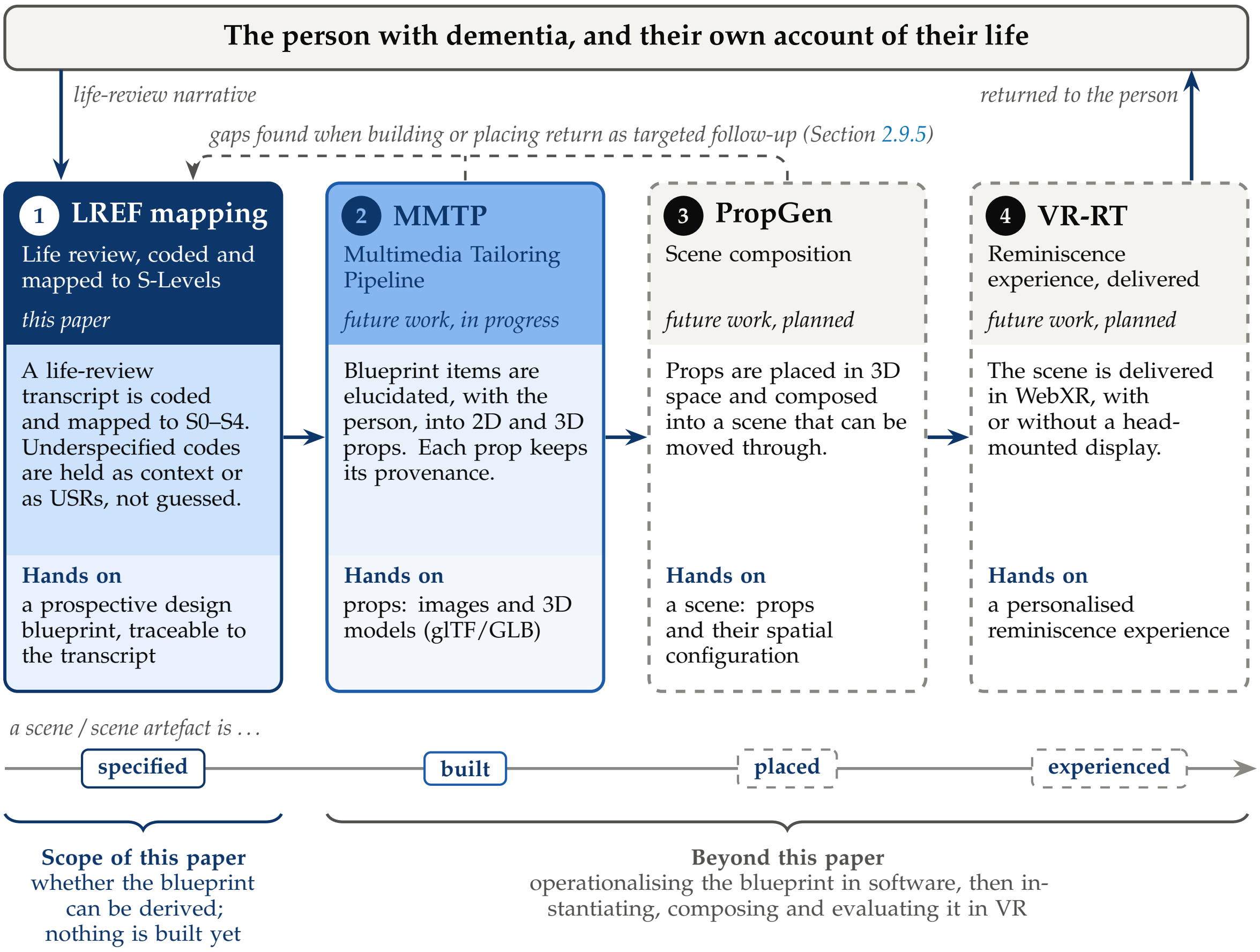
\begin{figure}[H]
\centering
\resizebox{\linewidth}{!}{%
\begin{tikzpicture}[
  font=\scriptsize,
  flow/.style={-{Stealth[length=2.4mm]}, line width=1.1pt, draw=SeqDeep},
  loop/.style={-{Stealth[length=2.2mm]}, line width=0.8pt, draw=InkSec, dashed, rounded corners=5pt},
  note/.style={font=\scriptsize\itshape, text=InkSec, inner sep=1.5pt},
]
\def\posw{3.05}      
\def\posgap{0.5}     
\def\posh{5.6}       
\def\posaxis{-6.45}  
\pgfmathsetmacro{\xb}{\posw+\posgap}
\pgfmathsetmacro{\xc}{2*(\posw+\posgap)}
\pgfmathsetmacro{\xd}{3*(\posw+\posgap)}
\pgfmathsetmacro{\xend}{4*\posw+3*\posgap}

\draw[rounded corners=4pt, draw=InkSec, line width=0.9pt, fill=ZeroCell] (0,1.25) rectangle (\xend,1.95);
\node[font=\small\bfseries, text=InkMain] at (0.5*\xend,1.6) {The person with dementia, and their own account of their life};

\draw[-{Stealth[length=2.6mm]}, line width=0.9pt, draw=InkMuted] (0,\posaxis) -- (\xend+0.1,\posaxis);
\node[anchor=south west, note] at (0,\posaxis+0.24) {a scene / scene artefact is \ldots};

\posset{SeqDeep}{SeqPale}{SeqDeep}{white}{solid}
\posstage{0}{1}{LREF mapping}{Life review, coded and mapped to S-Levels}{this paper}
  {A life-review transcript is coded and mapped to S0--S4. Underspecified codes are held as context or as USRs, not guessed.}
  {a prospective design blueprint, traceable to the transcript}
  {specified}
\posset{SeqDark}{UpPale}{SeqLight}{SeqDeep}{solid}
\posstage{\xb}{2}{MMTP}{\MMTPname}{future work, in progress}
  {Blueprint items are elucidated, with the person, into 2D and 3D props. Each prop keeps its provenance.}
  {props: images and 3D models (glTF/GLB)}
  {built}
\posset{InkMuted}{white}{ZeroCell}{InkMain}{dashed}
\posstage{\xc}{3}{PropGen}{Scene composition}{future work, planned}
  {Props are placed in 3D space and composed into a scene that can be moved through.}
  {a scene: props and their spatial configuration}
  {placed}
\posstage{\xd}{4}{VR-RT}{Reminiscence experience, delivered}{future work, planned}
  {The scene is delivered in WebXR, with or without a head-mounted display.}
  {a personalised reminiscence experience}
  {experienced}

\draw[flow] (0.62,1.25) -- (0.62,0.03);
\node[anchor=west, note] at (0.7,0.95) {life-review narrative};
\foreach \x in {0,\xb,\xc}
  \draw[flow] (\x+\posw+0.02,-0.5*\posh) -- (\x+\posw+\posgap-0.02,-0.5*\posh);
\draw[flow] (\xd+\posw-0.62,0.03) -- (\xd+\posw-0.62,1.25);
\node[anchor=east, note] at (\xd+\posw-0.7,0.95) {returned to the person};

\draw[loop] (\xc+0.5*\posw,0.03) -- (\xc+0.5*\posw,0.3) -- (0.5*\posw+0.55,0.3) -- (0.5*\posw+0.55,0.03);
\draw[loop, -] (\xb+0.5*\posw,0.03) -- (\xb+0.5*\posw,0.3);
\node[note, anchor=south] at (0.5*\xb+0.5*\xc+0.5*\posw-0.6,0.33)
  {gaps found when building or placing return as targeted follow-up (Section~\ref{sec:iterative})};

\draw[decorate, decoration={brace, amplitude=5pt, mirror}, line width=0.9pt, draw=SeqDeep]
  (0,\posaxis-0.5) -- (\posw,\posaxis-0.5)
  node[midway, below=7pt, font=\scriptsize, text=SeqDeep, align=center, text width=\posw cm,
        execute at begin node={\hyphenpenalty=10000}]
  {\textbf{Scope of this paper}\\whether the blueprint can be derived; nothing is built yet};
\draw[decorate, decoration={brace, amplitude=5pt, mirror}, line width=0.9pt, draw=InkSec]
  (\xb,\posaxis-0.5) -- (\xend,\posaxis-0.5)
  node[midway, below=7pt, font=\scriptsize, text=InkSec, align=center, text width=9.5cm]
  {\textbf{Beyond this paper}\\operationalising the blueprint in software, then instantiating, composing and evaluating it in VR};
\end{tikzpicture}%
}
\caption{Where this paper sits in the wider pipeline from life-review narrative to VR-RT.
This paper covers the first stage only: a life-review transcript is coded and mapped to
S-Levels, giving a prospective, evidence-traceable design blueprint in which each scene
artefact is specified but not built. Three further stages are future work. In the second,
blueprint items are elucidated into props (\MMTPname, MMTP); in the third, props are
composed into a scene (PropGen); in the fourth, the scene is delivered as a VR-RT
experience and returned to the person whose narrative it began with. The lower axis gives
the state of a scene artefact after each stage. Gaps found when building or placing an
artefact return to the life review as targeted follow-up (Section~\ref{sec:iterative}).
Solid outlines mark work completed or in progress; dashed outlines mark planned work.}
\label{fig:positioning}
\end{figure}



\vspace{6pt} 





\authorcontributions{Conceptualization, N.Q.S. and C.B.; methodology, N.Q.S.; validation, N.Q.S. and C.B.; formal analysis, N.Q.S. and C.B.; investigation, N.Q.S.; resources, N.Q.S.; data curation, N.Q.S.; writing---original draft preparation, N.Q.S.; writing---review and editing, N.Q.S., C.B. and V.V.; visualization, N.Q.S.; supervision, C.B. and V.V.; project administration, N.Q.S. All authors have read and agreed to the published version of the manuscript.}


\funding{This research received no external funding.}


\institutionalreview{Ethical approval was attained from the SAgE ethics committee, reference 25-024-SMI.}


\informedconsent{Written informed consent has been obtained from the participants to publish this paper.}



\dataavailability{The study data is not available due to its sensitive nature, to ensure that the anonymity of participants is maintained. This ensures that we can adhere to the privacy and ethical considerations which laid out the basis of the ethical approval we attained from SAgE ethics, and informed consent we attained from study participants for the study.}

\acknowledgments{Generative AI has been employed for generation of diagrams, and employed as a grammar checker. Claude Opus 4.7, 4.8, 5.5, and Fable 5 were employed for grammar checking and assisting with provisioning LaTeX diagrams. All outputs were validated and checked from original data sources. The authors have reviewed and edited the output and take full responsibility for the content of this publication.


}

\conflictsofinterest{The authors declare no conflicts of interest.}



\abbreviations{Abbreviations}{
The following abbreviations are used in this manuscript:
\\

\noindent 
\begin{tabular}{@{}ll}
VR & Virtual Reality\\
RT & Reminiscence Therapy\\
VR-RT & Virtual Reality--based Reminiscence Therapy\\
ICT-RT & Information Communication Technology Reminiscence Therapy\\
PwD & Person with Dementia\\
BPSD & Behavioural and Psychological Symptoms of Dementia\\
LREF & Life Review Experiencing Form\\
LSW & Life Story Work\\
CDR & Clinical Dementia Rating\\
USR & Underspecified Scene Referent\\
HMD & Head-Mounted Display\\
AR & Augmented Reality\\
MR & Mixed Reality\\
glTF & GL Transmission Format\\
GLB & GL Transmission Format (Binary)\\
WebXR & Web Extended Reality (Device API)\\
\end{tabular}
}


\reftitle{References}


\bibliography{references}

\end{document}